\documentclass[11pt,a4paper]{article}
\usepackage{amssymb}
\usepackage{amsmath}
\usepackage{amsfonts}
\usepackage{bm}
\usepackage{bbm}
\usepackage{amsthm}
\usepackage{mathrsfs}
\usepackage{hyperref}
\usepackage{color}
\usepackage{mathdots}
\usepackage{tabularx}
\usepackage[margin=2.41cm]{geometry}
\usepackage[all,cmtip]{xy}
\usepackage[utf8]{inputenc}
\usepackage{graphicx}
\usepackage{varwidth}
\usepackage{comment}
\usepackage{enumitem}
\usepackage{refcount}
\usepackage{fancyhdr} 
\usepackage{framed}
\usepackage{mathtools}
\usepackage[style=alphabetic]{biblatex}  
\usepackage{upgreek}
\usepackage{rotating}

\usepackage{tikz}
\usetikzlibrary{shapes.geometric}
\usetikzlibrary{patterns.meta}
\usetikzlibrary{arrows.meta}
\usetikzlibrary{calc} 
\usetikzlibrary{cd}
\usetikzlibrary{matrix,calc}
\usetikzlibrary{decorations.pathreplacing,positioning}
\usetikzlibrary{decorations.markings,shapes.geometric,shapes.misc}    
\usetikzlibrary{graphs,decorations.pathmorphing,decorations.markings}

\tikzcdset{
  smooth squiggle/.style={
    decorate,
    decoration={
      snake,
      amplitude=0.45mm,
      segment length=2.2mm,
      pre length=0mm,
      post length=0.5mm
    },
    ->
  }
}

\definecolor{darkred}{rgb}{0.8,0.1,0.1}
\hypersetup{
	colorlinks=true,         
	urlcolor=darkred,
	linkcolor=darkred,
	citecolor=blue,
}

\theoremstyle{plain}
\newtheorem{theo}{Theorem}[section]
\newtheorem{lem}[theo]{Lemma}
\newtheorem{propo}[theo]{Proposition}
\newtheorem{cor}[theo]{Corollary}

\theoremstyle{definition}
\newtheorem{defi}[theo]{Definition}



\newtheorem{exx}[theo]{Example}
\newenvironment{ex}
{\pushQED{\qed}\exx}
{\popQED\endexx}

\newtheorem{remm}[theo]{Remark}
\newenvironment{rem}
{\pushQED{\qed}\remm}
{\popQED\endremm}

\numberwithin{equation}{section}

\def\nn{\nonumber}

\def\PT{\mathbb{PT}}
\def\PTE{\mathbb{PT}_{\mathbb{E}}}
\def\PN{\mathbb{PN}}
\def\R{\mathbb{R}}
\def\CP{\mathbb{CP}} 
\def\ker{\text{Ker}}
\def\d{{\rm d}}

\def\c{{ \texttt{c}}}

\def\id{\mathrm{id}}

\def\dd{\mathrm{d}}

\def\dim{\mathrm{dim}}
\def\1{I}

\newcommand*\circled[1]{\footnotesize\tikz[baseline=(char.base)]{%
            \node[shape=circle,fill=black!20,draw,inner sep=2pt] (char) {#1};}}

\DeclareMathAlphabet{\mathdutchcal}{U}{dutchcal}{m}{n}

\def\gfour{\mathfrak{g}}

\definecolor{DCviolet}{RGB}{140, 43, 226}

\definecolor{JSred}{RGB}{140, 0, 0}

\makeatletter
\let\@fnsymbol\@alph
\makeatother

\title{Integrable structures from holomorphic Chern-Simons}

\author{%
Dimitrios Chatzis$^{1,4,a }$, Ryan A.~Cullinan$^{2,b}$,
Jake Stedman$^{3,c}$ and Daniel C.~Thompson$^{4,d}$ \\[6mm]
{\small ${}^1$ Instituto de F\'isica Te\'orica,
UNESP - Universidade Estadual Paulista}\\
{\small R. Dr. Bento T. Ferraz 271, Bl. II,
S\~ao Paulo 01140-070, SP, Brazil}\\[2mm]
{\small ${}^2$ Department of Mathematics,
University of York,}\\
{\small Heslington, York YO10 5GH, United Kingdom}\\[2mm]
{\small ${}^3$ Department of Mathematics, King's College London,} \\ {\small Strand Campus, Strand, London, WC2R 2LS}\\[4mm]
{\small ${}^4$ Centre for Quantum Fields and Gravity, Department of Physics, Swansea University,}\\
{\small Singleton Park Campus, Swansea SA2 8PP, United Kingdom}\\[2mm]
{\small
\begin{tabular}{@{}ll@{}}
Email:
& ${}^a$~\href{mailto:dchatzis@proton.me}
{\texttt{dchatzis@proton.me}}\\
& ${}^b$~\href{mailto:ryan.cullinan@york.ac.uk}
{\texttt{ryan.cullinan@york.ac.uk}}\\
& ${}^c$~\href{mailto:jake_troy.stedman_williams@kcl.ac.uk}
{\texttt{jake{\_}troy.stedman{\_}williams@kcl.ac.uk}}\\
& ${}^d$~\href{mailto:d.c.thompson@swansea.ac.uk}
{\texttt{d.c.thompson@swansea.ac.uk}}
\end{tabular}}\\[2mm]
}
\date{December 2026}

\newcommand{\rmi}{\mathrm{i}} 

\newcommand{\dr}{\textup{d}} 
\newcommand{\doldr}{\bar \partial} 

\newcommand{\MT}{\mathbb{MT}} 
\newcommand{\mtc}{\mathbb{PN}} 

\newcommand{\gaugegroup}{\mathcal G} 
\newcommand{\gaugealgebra}{\mathfrak g} 
\newcommand{\tr}{\textup{tr}} 

\newcommand{\sixdfield}{\bar{\mathcal A}} 
\newcommand{\varsixdfield}{\delta \bar{\mathcal A}} 

\newcommand{\psixdfield}{\bar{\mathcal A}^\prime} 
\newcommand{\Dsixd}{\bar{\mathcal D}} 

\newcommand{\gsix}{\hat{g}} 
\newcommand{\antiholocurv}{\bar{\mathcal F}} 

\newcommand{\omegacoefs}[2]{\kappa_{#1}^{[#2]}} 

\newcommand{\hCS}{\textup{hCS}_6}
\newcommand{\CSfour}{\textup{CS}_4}
\newcommand{\WZWfour}{\textup{WZW}_4} 

\newcommand{\one}{\texttt{1}}
\newcommand{\two}{\texttt{2}} 
\newcommand{\Cquad}{\mathsf{C}_{\one \two}}

\newcommand{\q}[1]{\bm{q}_{#1}}

\newcommand{\y}{\bm{y}}
\newcommand{\threedfield}{\bm{a}}

\newcommand{\VRsix}{\hat{V}}   
\newcommand{\remsph}{\mathbb{CP}^1} 

\newcommand{\pullback }{i^*} 
\newcommand{\sigintwpb}{\int_{\Sigma_5} i^* \!}

\newcommand{\sixdcur}{\bar{\mathcal{R}}}

\begin{document}

\maketitle
  
\begin{abstract}
\noindent

We investigate the Hamiltonian structures underlying integrability in a class of four-dimensional field theories that can be obtained from holomorphic Chern-Simons theory on twistor space.  

We use covariant phase space methods to establish the symplectic structure  at the level of both the six-dimensional parent theory and its descendants.  Using this, we derive the Hamiltonians associated with diffeomorphisms, and identify the semi-local symmetries of the four-dimensional theories as improper gauge transformations in six dimensions.  We exhibit a Takiff current algebra which yields a four-dimensional analogue of the Maillet bracket.

By analogy with transport operators in two-dimensional integrable theories, we construct fundamental solutions of the spatial auxiliary linear problem. Exploiting its Dolbeault structure, we define these solutions, which we call Cauchy transport operators,  by their Born series.    We establish the Poisson algebra of these operators in full generality.  We further specialise to the case of ``overlapping'' operators and, via a point-splitting procedure, formally resolve their end-point coincident limit, yielding a higher-dimensional analogue of RTT relations.    
 
 Under dimensional reduction, the Lax bracket becomes the two-dimensional Maillet bracket, and the Cauchy transport operator reduces to the usual transport operator. We illustrate our constructions by considering the four-dimensional Wess-Zumino-Witten and Leznov-Mukhtarov-Parkes models, showing agreement with direct calculations in these examples.
\end{abstract}


\newpage
\renewcommand{\baselinestretch}{0.8}\normalsize
\tableofcontents
\renewcommand{\baselinestretch}{1.0}\normalsize

\newpage


\section{\label{sec:intro}Introduction and summary of key results}
 
The study of integrable systems in the 1980s gave rise to two influential proposals concerning their origins. The first, due to Ward \cite{Ward:1985gz}, established a deep affinity between integrability and twistor geometry, leading to the conjecture that many, if not all, integrable differential equations could be obtained as reductions of the four-dimensional self-dual Yang–Mills equations. In this picture, the integrability of lower-dimensional field theories can be understood as inherited from the underlying geometric structures of a higher-dimensional gauge theory.  A rather different perspective was advanced by Witten \cite{Witten:1989wf}, who exploited the close relationship between the Yang–Baxter equation, central to the theory of integrable systems, and the Reidemeister moves of knot theory to give a Chern–Simons description of certain integrable lattice models.

Whilst compelling, these two perspectives had complementary limitations. Ward's conjecture was formulated at the level of equations of motion and did not in itself provide a prescription for obtaining the actions of the descendant theories. Witten's construction, on the other hand, whilst founded upon an action principle, lacked a spectral parameter and, being rooted in a topological field theory, offered no immediate route to dynamical integrable field theories. 

Remarkably, it is through higher-dimensional generalisations of Chern–Simons theory that these two perspectives have recently been brought together.   Four-dimensional Chern–Simons theory ($\CSfour$) was  originally proposed by Nekrasov \cite{Nekrasov},   independently rediscovered by Costello \cite{Costello:2013zra,Costello:2013sla}, and   subsequently developed by  Costello, Witten and Yamazaki \cite{Costello:2017dso,Costello:2018gyb} as a framework for understanding integrability.   In four-dimensional Chern-Simons, the spectral parameter is geometrised as a local complex coordinate $\zeta$ on a Riemann surface $C$ equipped with a meromorphic differential $\omega = \varphi(\zeta) \dr \zeta$. On the product manifold $\Sigma_2 \times C $, $\CSfour$ is defined by the action functional 
\begin{equation}
    S_{\CSfour}[A] = \int_{\Sigma_2 \times C}  \omega \wedge \tr\left(  A \wedge \dr A + \tfrac{2}{3} A\wedge A \wedge A \right) \, . 
\end{equation}
Initially, this proposal provided a gauge-theoretic origin for solutions of the Yang–Baxter equation, with the $R$-matrix arising from correlators of crossing Wilson lines, with its form accessible through perturbative calculations.   It was soon realised in \cite{CY3,DLMV,Vicedo:2019dej}  that the scope of this construction was considerably broader, providing a Lagrangian realisation of a wide class of two-dimensional integrable field theories that admit a description as affine Gaudin models. In this framework, different integrable field theories are engineered through the choice of meromorphic data encoded in the twist function $\varphi(\zeta)$, together with the conditions imposed on the Chern–Simons gauge field at defects located at its poles. This provides a unified description of a large family of integrable non-linear $\sigma$-models, including the principal chiral model, the Wess–Zumino–Witten model and various integrable deformations thereof, several of which find applications in the context of string worldsheet theories.

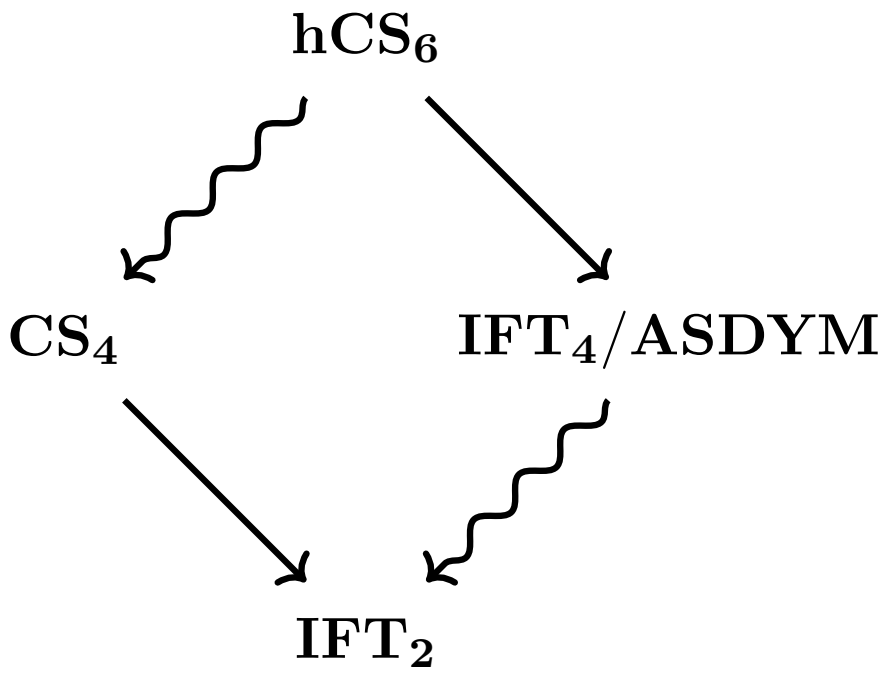
\begin{figure}\label{fig:diamond}
\centering
\begin{tikzpicture}
\node at (0,2) {$\mathbf{hCS_6}$};
\node at (-2,0) {$\mathbf{CS_4}$};
\node at (2,0) {$\mathbf{IFT_4} /  \mathbf{ASDYM} $};
\node at (0,-2) {$\mathbf{IFT_2}$ };
\draw[->,very thick,decorate, decoration={snake, segment length=12pt, amplitude=2pt}] (-0.4,1.6)--(-1.6,0.4);
\draw[->,very thick] (0.4,1.6)--(1.6,0.4);
\draw[->,very thick,decorate, decoration={snake, segment length=12pt, amplitude=2pt}] (1.6,-0.4)--(0.4,-1.6);
\draw[->,very thick] (-1.6,-0.4)--(-0.4,-1.6);
\end{tikzpicture}
\caption{The diamond correspondence of integrable avatars, in which wavy arrows indicate a descent by reduction and straight arrows involve localisation i.e. integration over $\mathbb{CP}^1$.  }
\label{diagram:diamond}
\end{figure}

Likewise, the connection between anti-self-dual Yang–Mills, twistor geometry and integrable field theories has been made explicit at the Lagrangian level in the work of Bittleston and Skinner \cite{Bittleston:2020hfv}, following a proposal by Costello  \cite{Costello2020}.   The starting point is a six-dimensional holomorphic Chern–Simons ($\hCS$) theory on twistor space $\PT$, whose field content is a $(0,1)$-form partial-connection, $\sixdfield$.   In close analogy with its four-dimensional counterpart the definition of the theory requires some meromorphic data, in this case a $(3,0)$-form $\Omega$ together with conditions imposed on the gauge field at defects defined by the locations of its poles.     The action takes the form 
\begin{equation}
    S_{\hCS}[ \sixdfield ] =\frac{1}{2\pi \rmi \c} \int_{\mathbb{PT_E}} \Omega  \wedge  \tr \left(  \sixdfield  \wedge  \bar{\partial}   \sixdfield  +\tfrac{2}{3}   \sixdfield  \wedge   \sixdfield \wedge   \sixdfield \right)    \,  . 
\end{equation}  
The theory localises onto the defects, yielding four-dimensional dynamical field theories whose equations of motion can be recast as the anti-self-dual Yang–Mills equations. 
Their field content and interactions are dictated by the choice of meromorphic data and defect conditions. Moreover, through a combination of localisation onto defects and dimensional reduction, these theories fit together into an elegant structure, referred to as the integrable diamond, depicted in Figure \ref{fig:diamond}, aspects of which have been developed in works~\cite{Bittleston:2020hfv,Penna_2021,He:2021xoo, Penna_2021,Liniado:2023uoo,Cole:2023umd,Cole:2024sje,Cole:2024skp,Chatzis:2025lly, Moosavian:2025nyv,Ashwinkumar:2026zrr}. 

These Lagrangian realisations, in principle, provide a direct route to understanding their symmetries, Hamiltonian formulation, underlying integrable structures, and ultimately furnish a starting point for their quantisation.    In two dimensions, many of these classical structures are well understood, notably through Maillet's $r/s$-matrix formalism for non-ultralocal integrable field theories and the associated exchange algebras of transport operators~\cite{Maillet1986,MAILLET1986401}.    Significant progress has already been made in understanding the origins of these structures within four-dimensional Chern--Simons theory, both through the Hamiltonian analysis of the theory and the emergence of the Maillet algebra upon symplectic reduction \cite{Vicedo:2019dej,Schmidtt:2020dbf}, and through a more systematic understanding of the gauge symmetries, defect algebras and associated edge modes \cite{Benini:2020skc,Lacroix:2020flf}. Aspects of the covariant Hamiltonian formulation have also been explored in this setting \cite{Caudrelier:2020xtn,Stedman:2026awg}.

 In contrast, the interplay between the Hamiltonian and integrable structures of four-dimensional field theories realising anti-self-dual Yang–Mills and those of their parent six-dimensional holomorphic Chern–Simons theory remains much less understood. It is the primary purpose of this work to explore these structures along the right-hand side of the integrable diamond, establishing their origins in six dimensions, their manifestation in four dimensions and their relationship, upon dimensional reduction, to the familiar structures of two-dimensional integrable field theories.  In particular, in this work we establish seven key results:
\begin{enumerate}[label=\protect\circled{\arabic*}]
    \item \textbf{Covariant phase space and localisation.}

    \item \textbf{Moment maps and the origin of semi-local symmetries.}

    \item \textbf{Hamiltonians associated to admissible diffeomorphisms.}

    \item \textbf{Universal defect Takiff algebras and their 
    symplectic reduction.}

    \item \textbf{A four-dimensional Maillet algebra for Lax operators.}

    \item \textbf{Cauchy transport operators (CTOs) and  their Poisson 
    algebra.}

    \item \textbf{A four-dimensional avatar of the exchange algebras  and reduced CTOs.}
\end{enumerate}

 We provide here a summary of these results that also serves as a road map for this manuscript.      
 \\
 \noindent
\textbf{Covariant phase space and localisation.}   In \S \ref{sec:CPS}, we employ the covariant phase space approach of Zuckerman \cite{Zuckerman:1986vzu} and  Crnkovi\'c and Witten \cite{CrnkovicWitten1987} to establish the symplectic structure of $\hCS$. Central to this construction is the choice of a five-dimensional hypersurface $\Sigma_5$ in twistor space, over which the symplectic current is integrated. Of particular interest to us is the choice of hypersurface induced by a translation vector $V$ on $\mathbb{R}^4$, for which $\Sigma_5$ can be identified with the mini-twistor correspondence space $ \mtc \cong \mathbb{R}^3\times\mathbb{CP}^1$. In \S \ref{subsec:Edge Modes} we show that, upon introducing a St\"uckelberg parametrisation of the gauge field,
\begin{equation}
\sixdfield = \gsix^{-1} \psixdfield  \gsix +  \gsix^{-1} \bar{\partial}  \gsix \, , 
\end{equation}
the symplectic form localises onto the intersections of $\Sigma_5$ with the polar divisors of $\Omega$. Whilst the pole conditions serve to determine $\psixdfield$ in terms of the St\"uckelberg field $\gsix$, we can proceed without invoking their explicit form. In this way we arrive at a universal expression for the localised symplectic form (Proposition~\ref{prop:omega_expression1}),
\begin{equation}\label{omega_intro}
\omega = \frac{1}{2\pi \rmi \c}\int_{\Sigma_5}    \bar{\partial} \Omega \wedge \tr \left(    \delta \gsix \gsix^{-1}  \Dsixd^\prime (\delta \gsix \gsix^{-1})  + 2 \delta \gsix \gsix^{-1}   \delta \psixdfield   \right) \, ,  
\end{equation} 
which provides the starting point for our Hamiltonian analysis of four-dimensional integrable field theories.
\\

\noindent
\textbf{Moment maps and the origin of semi-local symmetries.}   Associated to an ``external'' gauge transformation of $\sixdfield$, generated by the parameter $\epsilon$, is  a vector field $\mathscr Q_\epsilon$  on field space  defined by its contraction $  
    \iota_{ \mathscr Q_{ \epsilon } }   \delta \sixdfield =  \Dsixd \epsilon$. 
Proper gauge transformations, with support away from the polar divisor, have a vanishing moment map and constitute gauge redundancies, acting trivially on the physical field content supported at these defects.   
However,  improper   transformations,  that are additionally constrained to preserve conditions placed on $\sixdfield$ at the poles, admit a moment map (Proposition~\ref{prop:external_moment}) 
 \begin{equation}
        \iota_{ \mathscr{Q}_{ \epsilon } }  \omega = - \delta \mathcal{Q}[\epsilon] \, , \quad  \mathcal{Q}[\epsilon] = -\frac{2}{2\pi\rmi\c}\int_{\Sigma_5} \bar{\partial}\Omega \wedge \tr \left(  \epsilon \sixdfield \right)\, . 
\end{equation} 
When   $\mathcal{Q}[\epsilon] \neq 0$,   these charges generate global or semi-local symmetries of the descendant field theory and furnish a centrally extended Poisson algebra (Proposition~\ref{prop:Poisson_algebra_of_improper_charges})
\begin{equation}
\{ \mathcal{Q}[ \epsilon ]  , \mathcal{Q} [ \eta]   \}    = - \mathcal{Q}[ [ \epsilon,  \eta  ] ]  +    \frac{2}{2\pi\rmi\c} \int_{\Sigma_5}   \bar{\partial}\Omega \wedge \tr( \eta  \bar{ \partial }  \epsilon  )  \, . 
\end{equation}  
This is realised in the $\WZWfour$ as a higher dimensional avatar of affine KM symmetries. 

Owing to the jet structure of the $\mathbb{CP}^1$-dependent 
gauge parameter $\epsilon$, the moment map in general encodes 
a number of independent charges. It can happen that some 
components of the moment map vanish identically upon imposition 
of the pole conditions, signalling residual gauge symmetries 
inherited by the dynamical theory supported at the defects.
The occurrence of such symmetries, and the corresponding 
symplectic reduction, are model dependent.  

Of a rather different nature is the redundancy associated to the St\"uckelberg parametrisation, dubbed an ``internal'' gauge transformation. These act by $\mathbb{R}^4$-dependent $\mathbb{CP}^1$-independent left multiplication $\iota_{\check{\mathscr Q}_{\check{\epsilon}}}\delta \gsix= -\check{\epsilon}\gsix$.   This is a genuine redundancy for which we have  $\check{\mathscr Q}_{\check{\epsilon}}\in \ker \, \omega$, such that $\omega$ is more properly presymplectic.   With the choice of a distinguished defect, there is a canonical gauge-fixing choice. This allows us to perform a symplectic reduction, or, as we shall do in explicit calculations, to implement this reduction through the construction of a Dirac bracket. 
\\

\noindent
\textbf{Hamiltonians associated to admissible diffeomorphisms.}
For a diffeomorphism generated by $W\in T \PTE$, under which the action transforms covariantly, the Iyer-Wald procedure~\cite{Iyer:1994ys} yields an on-shell closed Noether current $\mathcal J_W$.  We establish the conditions under which its integral provides a moment map, $\mathcal H_W$, for the corresponding symplectic vector field $\mathscr H_W$. Admissibility of such a vector requires in particular that it stabilise $\Omega$ and that $\delta_{\mathscr H_W} \sixdfield$ satisfies both the linearised field equations and pole conditions.   The corresponding Hamiltonian is shown to be (proposition~\ref{theo:Hamiltonian_current})   
\begin{equation} 
\mathcal H_W = -\frac{1}{2 \pi \rmi \c}\int_{\Sigma_5} \left( \iota_W \Omega  \wedge \tr \left( \sixdfield \wedge \dr  \sixdfield + \tfrac{2}{3} \sixdfield\wedge \sixdfield\wedge \sixdfield \right)    +  \bar{\partial}\Omega \wedge \tr\left(\sixdfield  \iota_{W} \sixdfield  \right) \right)\, .
\end{equation} 
When $W$ is the real lift to twistor space of the translation vector $V$ used to define the hypersurface $\Sigma_5$,  the Hamiltonian plays a distinguished role as the generator of ``time'' translation for the defect theory.    Upon invoking the St\"uckelberg parametrisation, we demonstrate that this Hamiltonian comprises a contribution that is manifestly localised on the polar divisor, and a ``bulk'' contribution that gives rise to a Wess-Zumino term for $\gsix$.  In \S \ref{sec:examples}, we demonstrate explicitly for both the $\WZWfour$ model and the LMP model that  $\mathcal{H}_V$ matches directly to the canonical Hamiltonian of the descendant four-dimensional field theories. 
\\

\noindent
\textbf{Universal defect Takiff algebras and their symplectic reduction.} 
The meromorphic structure of $\Omega$ is given by a function, $\phi(\zeta)$, with a set of isolated poles at $\zeta = \zeta_i$ of finite order $n_i$.  As a result, $\bar{\partial}\Omega$ produces delta functions, and $\zeta$-derivatives thereof, thus localising the above symplectic structures to the $\mathbb{R}^3$ planes located at the poles.   The pre-symplectic form in eq.~\eqref{omega_intro} is shown to collapse to a sum, $\omega= \sum_i \omega_i $, of closed two-forms $\omega_i$, associated with each pole.   

In \S \ref{subsec:Foliations} we demonstrate that the CR structure on $\Sigma_5$, which follows from its identification with $\mtc$,  singles out a spectral parameter-dependent complex null direction $\bm{q}_\zeta $ in the complexified tangent space of $\mathbb{R}^3$.  The spatial component of the St\"uckelberg connection enters naturally in the combination $\mathscr{A}_\zeta =\bm{q}_\zeta \cdot \bm{a}' $.   Expanding  $\Gamma = \phi(\zeta) \mathscr{A}_\zeta $  around the poles gives rise to a set of currents $\Gamma_i^{[n]}$.  Considering each  $\omega_i$ as an independent symplectic form,  we obtain (\S \ref{sec:Poisson_structures} proposition~\ref{prop:MetaTakiff})   a `meta-Takiff' Poisson algebra,  
\begin{equation}
\frac{2}{\rmi \c }  \{ \Gamma_i^{[p]}(y)_{\one} ,  \Gamma_i^{[q]}(y')_{\two} \} =  [ \Gamma_{i}^{[p+q]}(y)_{  \one} , \Cquad] \delta^{(3)}(y-y') +  \nabla^{[p+q]}_{i}  \delta^{(3)}(y-y')\Cquad \, , 
\end{equation} 
in which $\nabla^{[p]}_{i}$ are vectors in $\mathbb{R}^3$ obtained from the expansion of the operator $\nabla_\zeta = \bm{q}_\zeta \cdot  \bm{\nabla} $.  

This result must be modified to take into account a universal first-class constraint, arising from the St\"uckelberg redundancy, that relates level-zero generators across defects.   Using Dirac's algorithm in \S \ref{sec:reduced_Takiff_and_4d_Maillet}, we pass from this meta-Takiff algebra to a reduced Takiff algebra.   The important feature here is that this algebra does not depend on the pole conditions that, in a model dependent way, determine $\bm{a}'$ in terms of $\hat{g}$ and as such is expected to be universal in nature.   We corroborate this universality in our exemplar field 
theories in \S \ref{sec:examples}, recovering the reduced Takiff algebra directly in terms of their physical field content.  

It is particularly striking that the Hamiltonian structures
encountered here bear a close resemblance to those of
constrained affine Gaudin models
\cite{Vicedo:2017cge,Lacroix:2019xeh}, particularly with regard
to the level-zero sum constraint, the associated diagonal
gauge symmetry and the subsequent Hamiltonian reduction.
\\

\noindent
\textbf{A four-dimensional Maillet algebra for Lax operators.}
 The equations of anti-self-dual Yang-Mills can be given a Lax presentation $[\mathscr{L}_\zeta , \mathscr{M}_{\zeta} ] = 0  $.  We work with a representation that is adapted to the $3+1$ split in which the ``spatial'' Lax operator is given by $\mathscr{L}_\zeta = \nabla_\zeta + \mathscr{A}_\zeta  $. Proposition~\ref{prop:4dMaillet} establishes that, as a direct consequence of the reduced Takiff algebra,   this operator furnishes a universal Poisson bracket 
  \begin{equation}\label{eq:Maillet_intro}
        \{ \mathscr{A}_\zeta(y)_{\one },  \mathscr{A}_{\zeta'}(y')_{\two }  \}_{red} = [  \mathscr{L}_\zeta(y)_{\one} , \mathscr{R}_{\zeta,\zeta'} ] - [  \mathscr{L}_{\zeta'}(y)_{\two} , \mathscr{R}_{\zeta',\zeta} ] \, ,  
    \end{equation}
in which $\mathscr{R}_{\zeta,\zeta'}  = R_{\zeta , \zeta'}  \delta^{(3)}(y-y') \Cquad   $ with $R_{\zeta , \zeta'} $ specified in terms  of $\phi(\zeta')$ and a universal kernel that depends, in a simple fashion,  only on the choice of the defect in which gauge-fixing was implemented.  This result yields the four-dimensional counterpart of the Maillet r/s formalism. 
\\

\noindent
\textbf{Cauchy transport operators, their Poisson algebra and reduction.}   An important class of objects are the Cauchy transport operators, $U_{\zeta}(y, y_0)$, introduced in \cite{Mason:2010yk,Bullimore:2011ni} as non-Abelian holomorphic Wilson surfaces and here realised as based fundamental solutions to
\begin{equation}
\mathscr{L}_\zeta U_{\zeta}(y, y_0) = 0 \, .
\end{equation} 
At a fixed value of $\zeta$, the CR structure on $\Sigma_5$ induces a splitting $\mathbb{R}^3= \mathbb{R}\times \mathbb{C}_{z_\zeta} $  under which the operator  $\nabla_\zeta$ is identified with the  antiholomorphic derivative (see \S \ref{subsec: CTO}). The marked points $y, y_0$ of $U_\zeta$ are then located in a common transverse plane $\mathbb{C}_{z_\zeta}$.    Unlike the familiar one-dimensional auxiliary linear problem,
the normalisation $U_\zeta(y_0,y_0)=\mathrm{id}$ leaves a
holomorphic ambiguity in the choice of fundamental solution.  We resolve this by prescribing a   Cauchy-Green kernel  with which to invert $\nabla_\zeta$.     The resulting integral equation of Fredholm type over the transverse plane $\mathbb{C}_{z_\zeta}$ uniquely determines the CTO as a formal Born series (equation~\eqref{eq:BornSeries}).  We establish that two CTOs $\mathsf{U}_{\one} = U_\zeta (y_1, y_0)_{\one}$ and $\mathsf{U}'_{\two} = U_{\zeta'} (y'_1, y'_0)_{\two}$  furnish an algebra under the reduced Poisson bracket with the general form (equation~\eqref{eq:Poisson_algebra_of_CTOs})
    \begin{equation}
  \begin{aligned}
     \{  \mathsf{U}_\one   , \mathsf{U}'_\two  \}    =    R_{\zeta' \zeta}  \left(  \frac{\delta  \mathsf{U}_\one }{\delta    \mathscr{A}_{\two}(y'_1) } \mathsf{U}'_\two      -      \mathsf{U}'_\two  \frac{\delta  \mathsf{U}_\one }{\delta    \mathscr{A}_{\two}(y'_0) }    \right)  -  R_{\zeta \zeta'}   \left(  \frac{\delta  \mathsf{U}'_\two }{\delta    \mathscr{A}'_{\one}(y_1) } \mathsf{U}_\one      -     \mathsf{U}_\one    \frac{\delta  \mathsf{U}'_\two }{\delta    \mathscr{A}'_{\one}(y_0) }    \right)   \, .
\end{aligned}  
  \end{equation}
 \\

\noindent
\textbf{A four-dimensional avatar of the exchange algebras and reduced CTOs.} 
It is useful to characterise the marked points of CTOs above by the line $\bm{l}$, defined by $y_1, y_0$. This suggests a natural limit in which, for a fixed line direction, the affine distance between endpoints is taken to infinity, an object that could be thought of as a natural precursor to the two-dimensional transport operator characterising $\text{IFT}_2$.  Indeed, under the reduction ansatz that fields vary only in this affine direction (see \S \ref{subsec:reduction}), the two-dimensional integral equation defining $U_\zeta$ compresses to the standard one-dimensional Volterra integral equation whose solution is the path-ordered exponential of $ (\bm{q}_\zeta \cdot \bm{l})^{-1} \mathscr{A}_\zeta$. Under the same reduction, the 4d Maillet algebra of eq.~\eqref{eq:Maillet_intro} descends to the anticipated two-dimensional Maillet algebra with $\mathsf{r}_{\one \two}, \mathsf{s}_{\one \two}$ given in affine Gaudin form by a twist function $\varphi(\zeta) = \bm{q}_\zeta \cdot \bm{l} \phi(\zeta)$. 

Even without reduction, we observe avatars of this two-dimensional exchange algebra.  We consider collinear CTOs, and employ a point-split averaging procedure to regulate the singularities associated with coincident endpoints.  When these endpoints are at large affine distance $\pm L$, the algebra becomes (eq.~\eqref{eq:rtt_average2}), 
  \begin{equation}
  \begin{aligned}
  4 \pi \{\mathsf{U}_\one , \mathsf{U}_\two' \}_{av}  &\sim   r(L ,\zeta ,\zeta' )  \mathsf{U}_\one  \mathsf{U}_\two'  - \mathsf{U}_{\one} \mathsf{U}_{\two}' r(- L ,\zeta ,\zeta' )  - \frac{2}{L} [ \mathsf{r}_{\one \two} , \mathsf{U}_\one \mathsf{U}_\two'  ]   \, ,
\end{aligned}
\end{equation} 
in which $\sim$ denotes suppression of transverse $\delta$ factors. 
Whilst this is reminiscent of its two-dimensional cousin, the extent to which this exchange algebra encodes an underlying symmetry structure intrinsic to four dimensions remains an intriguing open question. 
\\

\noindent
\textbf{Apologia.} This is necessarily a rather lengthy paper, so to assist the reader we have adopted a somewhat formal presentation with results presented as propositions followed by their proofs. This is not intended to signify mathematical sophistication as the results are generally obtained through algebraic manipulation.  Instead, it is to enable the reader to postpone consideration of the proofs on a first reading.   For completeness,  in  \S \ref{sec:PTandMT} we provide a summary of the relevant aspects of twistor geometry, though, by and large, the remaining presentation performs explicit calculations using a local patch of $\mathbb{CP}^1 \times \mathbb{R}^4$ parametrised by inhomogeneous coordinates $(\zeta, x)$ and does not lean heavily on twistorial technology other than occasionally presenting coordinates as $x^{a \dot{a}}$.



\section{Twistor Space, Foliations and Minitwistor Space}\label{sec:PTandMT}
 Since its introduction by Penrose \cite{Penrose:1967wn}, twistor theory has proved a framework for integrability. It recasts physical field equations, such as anti-self-dual Yang-Mills and Einstein equations, as problems in holomorphic geometry, and since many of the best-known integrable models arise as reductions of these equations \cite{Ward:1985gz}, they too acquire a twistorial description (see \cite{Mason:1991rf} for a comprehensive textbook account). Here we give a concise introduction to the notions we use throughout the paper; for a fuller exposition, see \cite{Adamo:2017qyl}.

\par
\noindent
\subsection{Euclidean Twistor Space}
\begin{defi}
\emph{Projective twistor space} $\PT$ is defined as the complex 3-fold given by the total space of the holomorphic vector bundle 
$$\PT = \mathrm{Tot}(\mathcal{O}(1) \oplus \mathcal{O}(1) \rightarrow \CP^{1}) \subset \CP^{3}\, .$$
\end{defi} 
\noindent
Using a pair of two-spinors\footnote{Here dotted/undotted indices $\dot{a}=\dot{0},\dot{1}$/$a=0,1$ denote positive/negative chirality spinor indices. Contraction of spinors is given by
$$
\langle \alpha \beta \rangle = \alpha_0 \beta_1 - \alpha_1 \beta_0 = \alpha^a \beta_a \, , \quad [\mu \kappa] =\mu_{\dot{0}} \kappa_{\dot{1}} - \mu_{\dot{1}} \kappa_{\dot{0}}   = \mu^{\dot{a}} \kappa_{\dot{a}} \, ,
$$
and spinor indices are raised as
$$
\alpha^a = \epsilon^{ab }\alpha_b \, , \quad \mu^{\dot{a}} = \epsilon^{\dot{a} \dot{b}} \mu_{\dot{b}} , \quad \epsilon^{01} = \epsilon^{\dot{0} \dot{1}} = - \epsilon^{10}= -\epsilon^{ \dot{1}\dot{0}} =-1 \,, 
$$
and with $\epsilon^{a b} \epsilon_{b c} = \delta^{a}_{c}$ lowered as 
 $\alpha_a = \epsilon_{ab}\alpha^b \,, \quad \mu_{\dot{a}} = \epsilon_{\dot{a}\dot{b}}\mu^{\dot{b}} $.}
 one can adopt homogeneous coordinates $Z^{\alpha}=(\omega^{\dot a},\pi_{a})$ on $\CP^{3}$, subject to $Z^{\alpha}\sim\lambda Z^{\alpha}$ for $\lambda\in\mathbb{C}^{*}$ such that 
\begin{equation}\label{eq:PT}
  \PT=\big\{[Z^{\alpha}]\in\CP^{3} \mid \pi_{a}\neq (0,0)\big\} \, . 
\end{equation}
The coordinates on $\PT$ differ from generic homogeneous coordinates in $\CP^{3}$ as we exclude the projective line given by $\pi_{a} = 0$. This restriction reflects the fact that ${\pi_{a}}$ are the coordinates along the $\CP^{1}$ base of $\PT$. Likewise, the holomorphic coordinates along the fibres are given by the global holomorphic sections of the bundle $\mathcal{O}(1) \oplus \mathcal{O}(1) \rightarrow \CP^{1}$, hence one has 
\begin{equation}\label{eq:incidence} 
\omega^{\dot{a}} = x^{a \dot{a}} \pi_{a} \, , 
\end{equation}
for a unique $x^{a\dot a}\in\mathbb{C}^{4}$; that is, $H^{0}(\CP^{1},\mathcal{O}(1)\oplus\mathcal{O}(1))\cong\mathbb{C}^{4}$. For fixed $x^{a \dot a}$, the image of this section is a holomorphically embedded projective line $L_{x}\cong\CP^{1}\subset\PT$, called a \emph{twistor line}. The \emph{incidence relation} \eqref{eq:incidence} thus identifies the space of twistor lines in $\PT$ with complexified spacetime $\mathbb{C}^{4}$.

\begin{defi}
\emph{Euclidean twistor space} $\PTE$ is given by the $\PT$ subspace preserved by the following choice of real structure
\begin{equation}\label{eq:real}
  \sigma\colon\PT\to\PT, \qquad [\omega^{\dot a},\pi_{a}]\mapsto[\hat{\omega}^{\dot a},\hat{\pi}_{a}],
\end{equation}
where $\hat{\pi}_{a}=(-\bar{\pi}_{1},\bar{\pi}_{0})$ and $\hat{\omega}^{\dot a}=(-\bar{\omega}^{\dot 1},\bar{\omega}^{\dot 0})$. This is an antiholomorphic involution of $\PT$ without fixed points. It maps twistor lines to twistor lines, $\sigma(L_{x})=L_{\hat{x}}$, where $x\mapsto\hat{x}$ is an antiholomorphic involution of $\mathbb{C}^{4}$ whose fixed points form a copy of Euclidean $\mathbb{R}^{4}$. The \emph{real} twistor lines, i.e.\ those preserved by $\sigma$, are therefore the $L_{x}$ with $x\in\mathbb{R}^{4}$. Every $Z\in\PT$ lies on exactly one of them, namely the line through $Z$ and $\sigma(Z)$.
\end{defi}
\noindent
The resulting correspondence between $\mathbb{R}^{4}$ and $\PTE$ is encoded in the double fibration
\begin{equation}\label{eq:PT double-fibration}
  \begin{tikzcd}
    & \mathbb{PS} \arrow[ld, "p"'] \arrow[rd, "q"] & \\
    \PTE & & \mathbb{R}^{4}
  \end{tikzcd}
\end{equation}
where $\mathbb{PS}=\mathbb{R}^{4}\times\CP^{1}$ is the projective spin bundle of $\mathbb{R}^{4}$, with coordinates $(x^{a\dot a},[\pi_{a}])$, and
\begin{equation}\label{eq:pq}
  p(x^{a\dot a},[\pi_{a}])=[x^{b\dot a}\pi_{b},\pi_{a}], \qquad q(x^{a\dot a},[\pi_{a}])=x^{a\dot a}.
\end{equation}
A point $x\in\mathbb{R}^{4}$ corresponds to the real twistor line $L_{x}=p(q^{-1}(x))$. Since every point of $\PTE$ lies on a unique real twistor line, $p$ is a diffeomorphism. The double fibration therefore reduces to the smooth fibration $q\circ p^{-1}\colon\PTE \rightarrow \mathbb{R}^{4}$, whose fibres are the real twistor lines (in the sequel where the meaning is evident we suppress the $p$ diffeomorphism and simply write $ q \colon\PTE \rightarrow \mathbb{R}^{4} $). By contrast, on the complexified correspondence space $\mathbb{C}^{4}\times\CP^{1}$ the fibres of $p$ are the totally null 2-planes $\{x\in\mathbb{C}^{4} : x^{a\dot a}\pi_{a}=\omega^{\dot a}\}$.
\\

\noindent
\textbf{Inhomogeneous coordinates.} Homogeneous coordinates define in a natural way a choice of affine inhomogeneous coordinates on the two open subsets $U_0$ and $U_1$ covering $\PTE$. The open set $U_0 \cong \mathbb{C}^{3}$ is defined such that $\pi_{0} \neq 0$ with coordinates
\begin{subequations}\label{eq:inhomogeneous}
\begin{equation}\label{eq:inhomogeneous-a}
(v^{\dot{a}} , \zeta) =  \left( \frac{\omega^{\dot{0}}}{\pi_{0}}, \frac{\omega^{\dot{1}}}{\pi_{0}} ,\frac{\pi_{1}}{\pi_{0}}\right)\,, 
\end{equation}
and similarly on $U_1 \cong \mathbb{C}^{3}$ we have $\pi_{1} \neq 0$ and coordinates 
\begin{equation}\label{eq:inhomogeneous-b}
(\tilde{v}^{\dot{a}} , \tilde{\zeta}) =  \left( \frac{\omega^{\dot{0}}}{\pi_{1}}, \frac{\omega^{\dot{1}}}{\pi_{1}} ,\frac{\pi_{0}}{\pi_{1}}\right)\,. 
\end{equation}
\end{subequations}
On $U_{0}\cap U_{1}$ they are related by
\begin{equation}\label{eq:transition}
  \tilde{\zeta}=\zeta^{-1}, \qquad \tilde{v}^{\dot a}=\zeta^{-1}\,v^{\dot a},
\end{equation}
which are precisely the transition functions of $\mathcal{O}(1)\oplus\mathcal{O}(1)\to\CP^{1}$.
\subsection{Differential Forms and Calculus on $\PTE$} \label{subsec:PTE calculus}
We use the following choice of frame for the cotangent bundle of twistor space, $T^{*} \PTE$, adapted to the complex structure of $\PTE$ described above:
\begin{equation}\label{eq:coframe}
  e^{0} = \langle \pi\,\dr\pi \rangle , \quad
  e^{\dot a} = \pi_{a}\,\dr x^{a\dot a} ,\quad
  \bar e^{0} = \frac{\langle \hat\pi\,\dr\hat\pi \rangle}{\langle \pi\hat\pi \rangle^{2}} , \quad
  \bar e^{\dot a} = \frac{\hat\pi_{a}\,\dr x^{a\dot a}}{\langle \pi\hat\pi \rangle} .
\end{equation}
Since $\pi_a$ and $\omega^{\dot a}=x^{a\dot a}\pi_a$ are holomorphic, $e^{0}$ and $e^{\dot a}=\dr\omega^{\dot a}-x^{a\dot a}\dr\pi_a$ are $(1,0)$-forms. Likewise, $\bar e^{0}$ and $\bar e^{\dot a}=\langle\pi\hat\pi\rangle^{-1}(\dr\hat\omega^{\dot a}-x^{a\dot a}\dr\hat\pi_a)$ are $(0,1)$-forms. In this choice of frame, we introduce powers of the Fubini-Study factor $\langle\pi\hat\pi\rangle$ so as to remove all occurrences of antiholomorphic weights, so that $e^{0}$, $e^{\dot a}$, $\bar e^{0}$ and $\bar e^{\dot a}$ are valued in the holomorphic line bundles $\mathcal{O}(2)$, $\mathcal{O}(1)$, $\mathcal{O}(-2)$ and $\mathcal{O}(-1)$, respectively. The frame we use to describe sections of $T \PTE$ is given by
\begin{equation}\label{eq:twistorderivatives}
  \partial_{0} = \frac{\hat\pi_{a}}{\langle\pi\hat\pi\rangle}\frac{\partial}{\partial\pi_{a}} , \quad
  \partial_{\dot a} = -\frac{\hat\pi^{a}\,\partial_{a\dot a}}{\langle\pi\hat\pi\rangle} , \quad
  \bar\partial_{0} = -\langle\pi\hat\pi\rangle\,\pi_{a}\frac{\partial}{\partial\hat\pi_{a}} , \quad
  \bar\partial_{\dot a} = \pi^{a}\,\partial_{a\dot a} ,
\end{equation}
where $\partial_{a\dot a}=\partial/\partial x^{a\dot a}$. In this frame the Dolbeault operators are expressed as 
\begin{equation}\label{eq:dolbeault}
  \partial=e^{0}\,\partial_{0}+e^{\dot a}\,\partial_{\dot a} ,\qquad
  \bar\partial=\bar e^{0}\,\bar\partial_{0}+\bar e^{\dot a}\,\bar\partial_{\dot a} .
\end{equation}
It is worth pointing out a subtlety that comes with this choice of frame. The de Rham differential $\dr_{\CP^{1}}$ decomposes as
\begin{equation}\label{eq:d-split-CP1}
  \dr_{\CP^{1}}=\dr\pi^{a}\frac{\partial}{\partial\pi^{a}}+\dr\hat\pi^{a}\frac{\partial}{\partial\hat\pi^{a}}
  =e^{0}\partial_{0}+\bar e^{0}\bar\partial_{0}
  +\frac{\langle\dr\pi\,\hat\pi\rangle}{\langle\pi\hat\pi\rangle}\,\Upsilon
  +\frac{\langle\pi\,\dr\hat\pi\rangle}{\langle\pi\hat\pi\rangle}\,\bar\Upsilon\,,
\end{equation}
where $\Upsilon=\pi_a\partial/\partial\pi_a$ is the Euler vector field and $\bar\Upsilon=\hat\pi_a\partial/\partial\hat\pi_a$ its conjugate. This is the differential on $\mathbb{C}^2\setminus\{0\}$ rather than on $\CP^1$, with the last two terms differentiating along the fibres of $\mathbb{C}^2\setminus\{0\}\to\CP^1$. On functions on $\CP^{1}$ these terms vanish, and $\dr_{\CP^{1}}=e^{0}\partial_{0}+\bar e^{0}\bar\partial_{0}$. However, on a section $f$ of $\mathcal{O}(n)$, one has  $\Upsilon f=nf$ and $\bar\Upsilon f=0$, so that
\begin{equation}\label{eq:d-on-On}
  \dr_{\CP^{1}}f=e^{0}\partial_{0}f+\bar e^{0}\bar\partial_{0}f+n\,\frac{\langle\dr\pi\,\hat\pi\rangle}{\langle\pi\hat\pi\rangle}\,f\,.
\end{equation}
This expression is not covariant; instead the covariant derivative is obtained by removing the components along the fibre,
\begin{equation}\label{eq:chern-horizontal}
  \nabla^{\text{C}}=\dr_{\CP^{1}}-\frac{\langle\dr\pi\,\hat\pi\rangle}{\langle\pi\hat\pi\rangle}\,\Upsilon- \frac{\langle\pi\,\dr\hat\pi\rangle}{\langle\pi\hat\pi\rangle}\,\bar\Upsilon=e^{0}\partial_{0}+\bar e^{0}\bar\partial_{0}\,,
\end{equation}
which is the Chern connection. Its $(1,0)$-part is $e^{0}\partial_{0}$ and so one sees that the frame operator $\partial_0$ is in fact the covariant derivative which one can readily use to compute derivatives of sections of $\mathcal{O}(n)$. For computations, it is important to note that this choice of frame is not holonomic. Its structure equations are
\begin{equation}\label{eq:structure}
  \bar\partial e^{\dot a}=e^{0}\wedge\bar e^{\dot a} ,\qquad
  \partial\bar e^{\dot a}=e^{\dot a}\wedge\bar e^{0} ,
\end{equation}
while $\partial$ and $\bar\partial$ annihilate $e^{0}$ and $\bar e^{0}$, and $\partial e^{\dot a}=\bar\partial\bar e^{\dot a}=0$. Furthermore, the non-vanishing commutators of the frame are
\begin{equation}\label{eq:commutators}
  [\partial_{0} ,\bar{\partial}_{0}] = \Upsilon - \bar{\Upsilon} \, , \qquad [\bar\partial_{0},\partial_{\dot a}]=\bar\partial_{\dot a} ,\qquad
  [\bar\partial_{\dot a},\partial_{0}]=\partial_{\dot a} .
\end{equation}

\noindent

\textbf{The frames in inhomogeneous coordinates.}
 On $U_0$ we adopt the representative $\pi_a=(1,\zeta)$, so that  $\hat\pi_a=(-\bar\zeta,1)$ and $\langle\pi\hat\pi\rangle =1+\zeta\bar\zeta$. Therefore, adopting the inhomogeneous coordinates \eqref{eq:inhomogeneous} on $U_0$ the frame \eqref{eq:coframe} is expressed as
 \begin{subequations}
\begin{equation} \label{eq U_0 forms}
   \theta^{0} =  \dr \zeta \, , \quad  \theta^{\dot{a}}= \dr x^{0 \dot{a}} + \zeta \dr x^{1 \dot{a}} \, , \quad \bar{\theta}^{0} =  \frac{\dr \bar{\zeta}}{(1 + |\zeta|^{2})^{2}} \, , \quad \bar{\theta}^{\dot{a}}= \frac{\dr x^{1 \dot{a}} - \bar{\zeta }\dr x^{0 \dot{a}}}{1 + |\zeta|^{2}} \, .
\end{equation}
Likewise, the frame for $T\PTE$ \eqref{eq:twistorderivatives} is represented on $U_0$ by
\begin{equation}\label{eq: tangent frame-U0}
  \partial_{0}=\frac{\partial}{\partial\zeta}\,, \quad
  \partial_{\dot a}=\frac{\partial_{0\dot a}+\bar\zeta\,\partial_{1\dot a}}{1+|\zeta|^{2}}\,, \quad
  \bar\partial_{0}=(1+|\zeta|^{2})^{2}\,\frac{\partial}{\partial\bar\zeta}\,, \quad
  \bar\partial_{\dot a}=\partial_{1\dot a}-\zeta\,\partial_{0\dot a}\,, \\
\end{equation}
where $  \partial_{0} = \partial/\partial\zeta$ acts on weight-zero functions and is taken at fixed $x^{a\dot a}$ rather than fixed $v^{\dot a}$; in the holomorphic chart, $\partial_{0}=\partial_\zeta|_{v}+x^{1\dot a}\,\partial/\partial v^{\dot a}$.
\end{subequations}
Analogous expressions are obtained on the $U_1$  patch and on the overlap, where  $\tilde{\zeta} = \zeta^{-1}$, they are related by    
\begin{subequations}
\begin{equation}\label{eq: inhomo coframe- ransition}
  \tilde\theta^{0}=\zeta^{-2}\,\theta^{0}\,,\qquad
  \tilde\theta^{\dot a}=\zeta^{-1}\,\theta^{\dot a}\,,\qquad
  \tilde{\bar\theta}^{0}=\zeta^{2}\,\bar\theta^{0}\,,\qquad
  \tilde{\bar\theta}^{\dot a}=\zeta\,\bar\theta^{\dot a}\,, 
\end{equation}
\begin{equation} 
 \tilde\partial_{0}=\zeta^{2}\,\partial_{0} \, , \qquad \tilde\partial_{\dot a}=\zeta\,\partial_{\dot a}\, , \qquad   \tilde{\bar\partial}_{0}=\zeta^{-2}  \bar\partial_{0} \, , \qquad \tilde{\bar\partial}_{\dot a}=\zeta^{-1}\,\bar\partial_{\dot a} \, ,
\end{equation}
 \end{subequations}
 which establishes that the above frame is indeed the local representative of its homogeneous counterpart \eqref{eq:coframe} as one would expect.


\subsection{Foliations and Cauchy-Riemann structures}\label{subsec:Foliations} 
In this section, we introduce the geometrical structures that will allow us to describe twistorial theories using the covariant phase space formalism. We begin by choosing a direction in four-dimensional Euclidean space to serve as the ``time'' direction. The space of possible directions is parametrised by the homogeneous space $S^{3}\cong SO(4)/SO(3)$. Each choice determines a three-dimensional orthogonal complement, on which the stabiliser SO(3) acts by rotations.
\\

\noindent
\textbf{Foliating Euclidean Space.}
Let ${V}=V^{a \dot{a}} \partial_{a \dot{a}}$ be the constant vector field generating translations along the distinguished time direction,
\begin{equation}\label{eqn: time translation}
x^{a \dot{a}} \mapsto x^{a \dot{a}}  + V^{a \dot{a}} \, ,
\end{equation}
normalised such that $V^{a \dot{a}} V_{a \dot{a}} = 1$. Its integral curves are lines diffeomorphic to $\mathbb{R}$, which we denote $\mathbb{R}_{t}$ parametrised by the coordinate
\begin{equation}
    t = V^{a \dot{a}} x_{a \dot{a}} \, . 
\end{equation}
One can define a projection mapping $\pi: \mathbb{R}^{4} \rightarrow \mathbb{R}_{t}$, for which the level sets $\pi^{-1}(t)= \Sigma_{3} \cong \mathbb{R}^{3}$ define three-dimensional hypersurfaces transverse to $\mathbb{R}_{t}$. Describing such hypersurfaces is tantamount to establishing the collection of invariant quantities along $\mathbb{R}_{t}$. Such quantities will naturally be in the kernel of the vector field $V$ and any three functionally independent invariant quantities will provide coordinates for $\Sigma_{3}$. One can verify the following symmetric\footnote{Symmetrisation $(a_1 a_2 \dots a_n)$ of indices is defined to carry a weight of $\tfrac{1}{n!} $.  } spinor is invariant along $\mathbb{R}_{t}$,
\begin{equation}
y^{ab} = 2 \epsilon_{\dot{a} \dot{b}} V^{(a \dot{a}} x^{b) \dot{b}} \, ,
\end{equation}
and as $x^{a \dot{a}}$ is real, it consists of three real degrees of freedom. As such $y^{ab}$ defines a natural choice of coordinates for the transverse hyperspace $\Sigma_{3}$. The above choice of coordinates defines an embedding $i_{V}:\Sigma_{3} \rightarrow \mathbb{R}^{4}$, such that $i_{V}:y^{ab} \mapsto (t ,y^{ab})$. We are then able to use such a map to pull-back quantities from $\mathbb{R}^{4}$ to the equal time hypersurfaces. Consider the decomposition of the basis one form $\dr{x}^{a \dot{a}}$ on $\mathbb{R}^{4}$ with respect to $V$, 
\begin{equation}
\dr{x}^{a\dot{a}} = V^{a \dot{a}} \dr t - V^{b \dot{a}} {\dr y_{b}}^{a} \, ,
\end{equation}
by definition $i^{*}_{V}(\dr t)=0$, and so one has
\begin{equation}
i^{*}_{V} (\dr x^{a \dot{a}}) = - V^{b \dot{a}} {\dr y_{b}}^{a} \,. 
\end{equation}
\noindent
\textbf{Foliating Twistor Space.} One can readily lift the translation action \eqref{eqn: time translation} from Euclidean space to define an action on the holomorphic coordinates on $\PT$ by 
\begin{equation} \omega^{\dot{a}} =x^{a \dot{a}}\pi_{a} \mapsto (x^{a \dot{a}}  + V^{a \dot{a}})\pi_{a} = \omega^{\dot{a}} +  V^{a \dot{a}}\pi_{a} \, .
\end{equation}
As such we have that the action of $V$ on $\mathbb{R}^{4}$ naturally lifts to an action on $\PTE$ generated by the holomorphic vector field 
$\mathcal{V} = \mathcal{V}^{\dot{a}} \partial_{\dot{a}}$ on $\PTE$, where
$$\mathcal{V}^{\dot{a}} =V^{a \dot{a}}\pi_{a} \, .$$
Similarly, the corresponding action on the antiholomorphic coordinates is given by $\hat{\omega}^{\dot{a}} \mapsto \hat{\omega}^{\dot{a}} + V^{a \dot{a}} \hat{\pi}_{a} $, and is generated by an antiholomorphic vector field $\bar{\mathcal{V}}=\bar{\mathcal{V}}^{\dot{a}} \bar{\partial}_{\dot{a}}$. 
The holomorphic vector field $\mathcal{V}$ defines a complex one dimensional integral curve in $\PTE$. 
Again we want to consider the directions transverse to these integral curves.  

Since $ \mathcal{V}$ is horizontal to the fibre directions parametrised by $\pi_{a}$  the holomorphic function 
\begin{equation}\label{eq: Minitwistor incidence relations}
    \gamma =  \mathcal{V}^{\dot{a}}\omega_{\dot{a}} = y^{ab}\pi_{a} \pi_{b}  \, ,
\end{equation}
is also annihilated by $\mathcal{V}$, i.e. is constant along the orbit of $\mathcal{V}$.   The pair $(\gamma , \pi_{a}) \sim (\lambda^{2} \gamma, \lambda \pi_{a})$ form holomorphic coordinates for the transverse complex 2-fold. The resulting complex manifold is exactly \emph{minitwistor space} $\mathbb{MT} \cong \mathrm{Tot}(\mathcal{O}(2) \rightarrow \mathbb{CP}^{1})$. Just as the incidence relations \eqref{eq:incidence} define a non-local relationship between $\PT$ and spacetime, equation \eqref{eq: Minitwistor incidence relations} defines a non-local correspondence between objects in $\mathbb{R}^{3}$ and $\mathbb{MT}$ via the double fibration
\begin{equation}\label{eq:MT double-fibration}
  \begin{tikzcd}
    & \mathbb{PN} \arrow[ld, "f"'] \arrow[rd, "g"] & \\
    \mathbb{MT} & & \mathbb{R}^{3}
  \end{tikzcd}
\end{equation}
where $\mathbb{PN} \cong \mathbb{MT} \times \mathbb{R}\cong \mathbb{R}^{3} \times \mathbb{CP}^{1}$ denotes minitwistor correspondence space. Adopting the coordinates $(y^{ab} , [\pi_{a}] )$ on $\mathbb{PN}$ one has 
\begin{equation}
    f(y^{ab},[\pi_{a}]) = (\gamma,[\pi_{a}]) \, ,\qquad g(y^{ab},[\pi_{a}]) = y^{ab} \, .
\end{equation}
Concretely, a point $p\in\mathbb{MT}$ corresponds to the oriented line $g(f^{-1}(p))$ in $\mathbb{R}^{3}$, and a point $y\in\mathbb{R}^{3}$ to the holomorphic section $f(g^{-1}(y))$ of $\mathcal{O}(2)\to\mathbb{CP}^{1}$. The smooth function 
\begin{equation}
    \tau = \frac{1}{2} n^{ab} y_{ab} , \quad \text{where} \quad  n^{ab}= \rmi \frac{\pi^{a} \hat{\pi}^{b}+\pi^{b} \hat{\pi}^{a}}{\langle \pi \hat{\pi} \rangle} \, ,
\end{equation}
is annihilated by the  real vector field\footnote{To avoid introducing further   notation, we simply denote the real horizontal lift of a four-dimensional vector $V = V^{a\dot{a}} \partial_{a \dot{a}} $  with the same symbol $V$.}  $V = \mathcal{V} + \bar{\mathcal{V}}$.   As such, the choice of $(\gamma , \hat{\gamma} , \tau, \pi_{a} , \hat{\pi}_{a})$ naturally parametrises our transverse manifold $\Sigma_{5} \cong\mathbb{PN} \cong \mathbb{R}^{3} \times \mathbb{CP}^{1}$.
\\

\noindent
\textbf{Inhomogeneous Coordinates on $\PN$:} For future discussions, it will be advantageous to work with the explicit local inhomogeneous coordinates defined on the patches ${U}_{0}$ and $U_{1}$. The relationship between the coordinates $\bm{y}=(y_1,y_2,y_3) \in \mathbb{R}^{3}$ and the symmetric bispinor is made explicit by
\begin{equation}
y^{ab} = \begin{pmatrix}
    y_2 + \rmi  y_3   & - \rmi y_1 \\ - \rmi y_1  &  y_2 -  \rmi  y_3 
\end{pmatrix}\, ,  \quad \partial_{ab } = \begin{pmatrix}
    \partial_2 - \rmi  \partial_3  & \rmi \partial_1 \\ 
    \rmi  \partial_1 & \partial_2 + \rmi  \partial_3 
\end{pmatrix}
\end{equation}
such that 
\begin{equation}
\dr s^2 =  \frac{1}{2}  \dr y^{ab} \dr y_{ab} = \dr y_1^2 + \dr y_2^2 + \dr y_3^2   \, ,   \quad \frac{1}{2} u^{ab}\partial_{ab} = u^i \frac{\partial}{\partial y^i} = \bm{u}\cdot \bm{\nabla} \, .
\end{equation}
On ${U_{0}}$ we will take the representative  $\pi_a = ( 1 , \zeta)$, so that $\hat{\pi} = (-\bar{\zeta},1)$ and $\langle \pi \hat{\pi} \rangle = 1 +|\zeta|^{2}$. The invariants take the following form on $U_0$
\begin{equation}
\begin{aligned}
    \gamma &= (y_2 + \rmi y_3) - 2\rmi y_1\zeta + (y_2 - \rmi y_3)\zeta^2 \,, \\
    \bar{\gamma} &= (y_2 - \rmi y_3) + 2\rmi y_1\bar{\zeta} + (y_2 + \rmi y_3)\bar{\zeta}^2
      \vphantom{\smash[b]{\frac{2}{1+\zeta\bar{\zeta}}}} \,, \\
    \tau &= \frac{1}{1+|\zeta|^{2}}\big( y_1(1-|\zeta|^{2}) + \rmi y_2(\zeta-\bar{\zeta}) + y_3(\zeta+\bar{\zeta}) \big) \,.
\end{aligned}
\end{equation}
This observation motivates the introduction of the vectors
\begin{equation}
    \begin{aligned} \label{eq: minitwistor vector fields}
    \bm{q}_{\zeta}&=\Big(\zeta, \frac{\rmi }{2}(1+\zeta^{2}),\, -\frac{1}{2}(1-\zeta^{2})\Big) \, , \\
    \bm{\bar{q}}_{\zeta}&= \Big(\bar{\zeta},\, -\frac{\rmi}{2}(1+\bar{\zeta}^{2}),\, -\frac{1}{2}(1-\bar{\zeta}^{2})\Big) 
      \vphantom{\smash[b]{\frac{2}{1+\zeta\bar{\zeta}}}} \,, \\
    \bm{n}_{\zeta}&=
\frac{1}{1+\zeta\bar{\zeta}}
\left(1-\zeta\bar{\zeta},\, \rmi (\zeta-\bar{\zeta}),\, \zeta+\bar{\zeta}\right) \, ,
\end{aligned}
\end{equation}
which allows us to express the coordinates as
\begin{equation}\label{eq:inhomogeneous coords MT incidence relations}
    \gamma = -2\rmi  \bm{q}_{\zeta} \cdot \bm{y} \, , \quad  \bar{\gamma} = 2\rmi  \bm{\bar{q}}_{\zeta} \cdot \bm{y} \, , \quad \tau =  \bm{n}_{\zeta} \cdot \bm{y} \, .
\end{equation}
\noindent
\textbf{The minitwistor incidence relations.} The vectors \eqref{eq: minitwistor vector fields} give a rich picture of the relationship between the minitwistor correspondence space $\mathbb{PN}$ and $\mathbb{R}^{3}$. Firstly, the map $\zeta \mapsto \bm{n}_{\zeta}$ satisfies $\bm{n}_{\zeta} \cdot \bm{n}_{\zeta} = 1$ and identifies the minitwistor $\mathbb{CP}^{1}$ with the unit sphere $S^{2}$, the space of directions of oriented lines in $\mathbb{R}^{3}$. Moreover, $\bm{q}_{\zeta}\cdot\bm{n}_{\zeta}=\bar{\bm{q}}_{\zeta}\cdot\bm{n}_{\zeta}=0$, so $\bm{q}_{\zeta}$ and $\bar{\bm{q}}_{\zeta}$, which are independent since $\bm{q}_{\zeta}\cdot\bm{q}_{\zeta}=0\neq\bm{q}_{\zeta}\cdot\bar{\bm{q}}_{\zeta}$, span the complexification of the plane orthogonal to $\bm{n}_{\zeta}$, namely the tangent space $T_{\bm{n}_{\zeta}}S^{2}$. These relations shed light on the incidence relation $\gamma=-2\rmi \,\bm{q}_{\zeta}\cdot\bm{y}$. Indeed, for fixed $(\gamma,\zeta)\in\MT$, the solutions of \eqref{eq:inhomogeneous coords MT incidence relations} form the line $\{\bm{y}_0+t\,\bm{n}_{\zeta} : t\in\mathbb{R}\}$ through any one solution $\bm{y}_0$, since $\bm{q}_{\zeta}\cdot\bm{n}_{\zeta}=0$. The point $(\gamma,\zeta)\in\MT$ therefore corresponds to an oriented line in $\mathbb{R}^{3}$ with direction $\bm{n}_{\zeta}$. Conversely, for fixed $\bm y$ the incidence relation determines $\gamma$ as a quadratic polynomial in $\zeta$, that is, a holomorphic section of $\mathcal{O}(2)\to\CP^{1}$, called a minitwistor line. Together, these make the double fibration \eqref{eq:MT double-fibration} explicit with the oriented line in $\mathbb{R}^{3}$ given by $g(f^{-1}(\gamma,\zeta))$, and the minitwistor line by $f(g^{-1}(\bm y))$.
\\

\subsection{Differential forms and Calculus on $\mathbb{PN}$}\label{subsec: calculus PN}
Fixing the choice of coordinates \eqref{eq:inhomogeneous coords MT incidence relations} along the $\mathbb{R}^{3}$ fibres of $\mathbb{PN}$, we will adopt the following choice of frame for $T^{*} \mathbb{PN}$; 
\begin{equation}\label{eq:coframe PN space}
\alpha= \bm{n} \cdot \dr \bm{y} \, , \quad \eta^{\alpha} = \big \lbrace  \dr \zeta, \, 2 \bm{q} \cdot \dr\bm{y} \big \rbrace \, 
 , \quad \bar{\eta}^{\alpha} = \left\{ \frac{\dr \bar{\zeta}}{(1+|\zeta|^{2})^{2}} , \,\frac{2 \bar{\bm{q}} \cdot \dr \bm{y} }{(1+|\zeta|^{2})^{2}} \right\} 
\end{equation} 
Indeed, as $2\bm{q} \cdot \dr\bm{y} = \rmi \dr \gamma - 2 (\partial_{\zeta}\bm{q}) \cdot \bm{y} \, \dr \zeta $ the collection $\eta^{\alpha} \in \Omega^{(1,0)}(\MT , \mathcal{O}(2))$ forms a choice of frame for the $(1,0)$-forms on $\MT$ and $\bar{\eta}^{\alpha} \in \Omega^{(0,1)}(\MT, \mathcal{O}(-2))$ likewise form a frame for the $(0,1)$-forms on $\MT$. A distinguished role is played by the one-form $\alpha$, defining a representative of a contact structure on $\PN$. Indeed,
\begin{equation}\label{eq:vol_PN}
    \alpha \wedge \dr \alpha \wedge \dr \alpha = -2 \, \alpha \wedge \eta^{0} \wedge \eta^{1} \wedge \bar{\eta}^{0} \wedge \bar{\eta}^{1} = -4 \rmi \, \mathrm{vol}_{\PN} \, , 
\end{equation}
where 
$$\quad \mathrm{vol}_{\PN}=\frac{ \dr \zeta \wedge \dr \bar{\zeta}}{(1+|\zeta|^{2})^{2}}\wedge \dr y_{1} \wedge \dr y_{2} \wedge \dr y_{3} \, .$$
Contact structures appear very naturally when considering smoothly varying fixed dimension subspaces of the tangent space. One such subspace of particular interest is the characteristic bundle of $\alpha$, $R_{\alpha}$, defined as the rank-four subbundle 
$$
   R_{\alpha}:= \big\{ s \in T \PN \mid \iota_{s}\alpha = 0 \big \} \, .
$$

\noindent
One can establish that $R_{\alpha}$ is given by the span of the distributions dual to the frames $\eta^{\alpha}$ and $\bar{\eta}^{\alpha}$, given by
\begin{equation}
     \quad L_{\alpha} = \big \lbrace  \partial_{\zeta}, \, (1+|\zeta|^{2})^{-2} \bar{\bm{q}} \cdot \bm{\nabla} \big \rbrace \, 
 ,\quad  \bar{L}_{\alpha} = \left\{ (1+|\zeta|^{2})^{2} \partial_{\bar{\zeta}}  , \, \bm{q} \cdot  \bm{\nabla} \right\} \, ,
\end{equation}
Associated to $\alpha$ is the  Reeb vector field characterised by the conditions  $ \iota_{U} \alpha = 1 $ and  $ \iota_{U} \dr \alpha = 0 $.  In these coordinates it is given by 
\begin{equation}
U = \bm{n} \cdot \bm{\nabla} \equiv \partial_\tau  \, . 
\end{equation}  
On $\PN$, $U$ is the generator of the integral curve equal to the oriented line in $\mathbb{R}^{3}$ corresponding to a fixed point in $\MT$.   
From definitions we have the immediate result that: 
\begin{propo}
    The choice of coordinates $(\gamma, \bar{\gamma}, \tau, \zeta, \bar{\zeta})$ endows $\Sigma_{5} \cong\mathbb{R}^{3} \times \mathbb{CP}^{1}$ with a Cauchy-Riemann structure.   Namely, $L$ and $\bar{L}$ define integrable sub-distributions that span $R_\alpha$, and for which their commutator closes on the Reeb vector: 
   \[
    [L_{\alpha}, \bar{L}_{\beta}]
    = -\dr\alpha(L_{\alpha}, \bar{L}_{\beta}) U
    \mod \,{\mathrm{ker}(\alpha)}.
\]
\end{propo}
In later sections we will be interested in the projection $\Sigma_3= q (\Sigma_5)$, which is the $\mathbb{R}^3$ parametrised by $\bm{y}$. Via the mini-twistor correspondence, the projection of the CR structure endows   $\Sigma_3$ with a  preferred decomposition  $\Sigma_3 \cong \mathbb{R}_\tau \times \mathbb{C}_{\gamma_\zeta}$  for any fixed choice $\zeta \in \CP^1$.


\section{Anti-self-dual Yang-Mills and Gauge theories on Twistor Space} 
\textbf{Anti-self-dual connections.}  A connection\footnote{We introduce some apparently superfluous primes on objects in this section so as to  ensure homogeneity with later notation. } $D'=\dr + A'$ on $\mathbb{R}^{4}$ is  anti-self-dual  if its curvature two-form satisfies  
\begin{equation}
    F'+ \star_{4} F' =0 \, .
\end{equation}
It is a standard fact that with a choice of complex structure on $\mathbb{R}^4$,   the three independent equations that follow from this can be given a Lax pair formulation.  The following proposition establishes a Lax pair formulation adapted to the $3+1$ splitting induced by the foliation described above. 
 \begin{propo} \label{prop:Lax3plus1} Let $\mathbb{R}^4$ be equipped with  the standard Euclidean metric $\dr s^{2} = \dr t^{2} + \delta_{ij} \dr y^{i} \dr y^{j}$ and let the connection be  given by $A' =  \bm{a}' \cdot \dr \bm{y} +  A'_{t} \dr t $.  
Then the equations of anti-self-dual Yang-Mills are equivalent to the commutativity, for all $\zeta \in \mathbb{C}$,  of the operators
\begin{equation}\label{eq:ASDYMlax}
\mathscr{L}_\zeta = \bm{q}_\zeta \cdot \left( \bm{\nabla} + \bm{a}'  \right)  \, , \quad \mathscr{M}_\zeta = \partial_t + A'_t   +  \rmi \partial_\zeta\bm{q}_\zeta \cdot  \left( \bm{\nabla} + \bm{a}'  \right)   \, . 
\end{equation} 
\end{propo}
\begin{proof}
Let us assume an orientation\footnote{In terms of the $x^{a \dot{a}} $ coordinates this orientation is fixed by $ \textrm{vol}_4 = \dr x^{0 \dot{0}} \wedge \dr x^{0 \dot{1}} \wedge \dr x^{1 \dot{0}} \wedge \dr x^{1 \dot{1}}   =  \dr x_0 \wedge \dr x_1 \wedge \dr x_2 \wedge \dr x_3  $  where  $$  
x^{a \dot{a}} = \frac{1}{\sqrt{2}} \begin{pmatrix}
x_0 +\rmi x_1 & x_2 +\rmi x_3 \\ -x_2 + \rmi x_3 & x_0 - \rmi x_1
\end{pmatrix} \, .
$$  }  $\textrm{vol}_4 = \dr t\wedge  \dr y^1 \wedge \dr y^2 \wedge \dr y^3  $ such that  the action of the Hodge star is
$$
\star_4 (\dr y^i \wedge \dr y^j) =-    \epsilon^{ijk } \dr y^k \wedge \dr t \,, \quad   \star_4 (\dr y^i \wedge \dr t  ) =  -  \frac{1}{2} \epsilon^{ijk } \dr y^j \wedge \dr y^k\, . 
$$
Adapted to these coordinates, the curvature has components $
F' = \frac{1}{2} \epsilon_{ijk} f_{k}  \dr y^{i} \wedge \dr y^{j} + F_{it} \dr y^{i} \wedge \dr t 
$,   
and the ASDYM equations are 
$$
F'+ \star_4F'  = \left(f_{i} -F_{it}    \right)  \left( \frac{1}{2} \epsilon_{i jk} \dr{y}^j\wedge \dr{y}^k   -\dr y^i \wedge \dr t     \right) = 0  \, . 
$$ 
Consider first the operator 
$$ \widetilde{\mathscr{M}}_{\zeta,\bar{\zeta} }  = \partial_t + A'_t  + \rmi  \bm{n}_\zeta  \cdot \left( \bm{\nabla} + \bm{a}' \right)  \, .   $$
 Using $\bm{q}\times \bm{n} =  \rmi \bm{q}$ it follows directly that 
$$
[\mathscr{L},\widetilde{\mathscr{M}} ] = q^i   \left(F_{it}   -f_i  \right) \, . 
$$
Since the components of $\bm{q}_\zeta$ are linearly independent polynomials\footnote{More precisely, $\bm{q}_\zeta$ is understood to be an inhomogeneous representative whose homogeneous lift  $q_{ab} = \pi_a \pi_b$ forms a basis of $H^{0}( \mathbb{CP}^1, \mathcal{O}(2) )$. } in $\zeta$, the vanishing of this commutator for all $\zeta$ is equivalent to $ f_{i} - F_{it}  =0 $.   The operator $\widetilde{\mathscr{M}}_{\zeta,\bar{\zeta} } $ has non-holomorphic dependence on $\bar\zeta$ with 
$$
\partial_{\bar{\zeta}} \widetilde{\mathscr{M}}_{\zeta,\bar{\zeta} }  = - \frac{2 \rmi }{(1+ \zeta \bar{\zeta})^2  } \mathscr{L}_\zeta \, . 
$$
Then $  \mathscr{M}_\zeta  = \widetilde{\mathscr{M}}_{\zeta,\bar{\zeta} }   +  \frac{2 \rmi  \bar{\zeta}}{(1+ \zeta \bar{\zeta})} \mathscr{L}_\zeta  $ is holomorphic in $\zeta$ and $[ \mathscr{M},\mathscr{L} ] \equiv [ \widetilde{\mathscr{M}} ,\mathscr{L} ] $.   Finally the observation that $\bm{n} +  \frac{2 \bar{\zeta}
}{1+ \zeta \bar{\zeta}  } \bm{q} = \partial_\zeta \bm{q} (\zeta) $ gives the form presented in the proposition. 
\end{proof}

\begin{rem}
    Restoring homogeneous coordinates on $\mathbb{CP}^1$, we obtain a pair of Lax operators $\mathscr L_\pi$  and $\mathscr M_\pi$  of projective weights two and one, respectively.  With $\mu_a = (1,0)$ such that $\pi_a = \mu_a + \zeta \hat{\mu}_a$ we have that in terms of $D'_{a \dot{a}} =  \partial_{a \dot{a}} + A'_{a\dot{a}}$
\begin{equation}
      \mathscr{L}_\pi = \rmi \pi^a \pi^b V_{b}^{\dot{a}} D'_{a\dot{a} }\, , \quad  \mathscr{M}_\pi =    -2 \pi^{a}\hat{\mu}^{b} V_{b}{}^{\dot{a}} D'_{a \dot{a}} \, . 
\end{equation} 
 A somewhat unusual consequence is  that the integrability condition of these operators has homogeneity three, compared to the more conventional homogeneity two formulation.  Nonetheless we have that the integrability condition invokes that the self-dual components of field strength,  $F_{ab}$ in spinor notation, are vanishing: 
\begin{equation}
\begin{aligned}
[\mathscr{L}_\pi , \mathscr{M}_\pi ] &= -2 \rmi  \pi^a \pi^c V_{c}^{\dot{a}}  \pi^b\hat{\mu}^d V_{d}{}^{\dot{b} }[D'_{a \dot{a}} , D'_{b \dot{b}} ]  =  -2 \rmi \pi^a \pi^c V_{c}^{\dot{a}}  \pi^b\hat{\mu}^d V_{d}{}^{\dot{b} }\epsilon_{\dot{a}\dot{b}} F'_{ab} \\ &=   2 \rmi  \pi^a \pi^c V_{c \dot{b}}  V_{d}{}^{\dot{b} }\pi^b\hat{\mu}^d   F'_{ab}  =  - \rmi \langle \pi \hat{\mu} \rangle  \pi^a  \pi^b F'_{ab} \, . 
\end{aligned}
\end{equation}
\end{rem}

\begin{rem}
When a dimensional reduction ansatz is invoked, such that $\partial_t \equiv 0$ the operator $\widetilde{\mathscr{M}}_{\zeta \bar{\zeta}}$  introduced in the proof of the above proposition plays a central role.  
The time component of the connection becomes the  Higgs field of a Bogomolny pair $(\bm{a}', \Phi = A'_t)$.   The key result of Hitchin \cite{Hitchin:1982gh} is that solutions of the Bogomolny equation $F' = \star_3 D'\Phi$ are in one-to-one correspondence with holomorphic vector bundles  $E \rightarrow \MT $  whose fibre over a point    is given by   solutions to 
$$
\widetilde{\mathscr{M}}_{\zeta \bar{\zeta}} s = 0 \,. 
$$
Moreover, the Wilson line of   $-\rmi  \widetilde{\mathscr{M}}_{\zeta \bar{\zeta}} = \partial_\tau  + \bm{n}\cdot \bm{a}' - \rmi \Phi $ encodes the scattering data, from which the monopole spectral curve can be obtained, and eventually through the Nahm construction the monopole solution recovered  \cite{Nahm:1979yw}.  One anticipates that this  Wilson line should hold significance directly for the $\text{IFT}_{4}$ (i.e. without asserting a dimensional reduction), however this remains to be more fully elucidated. In the context of this investigation, our analysis will instead centre on a non-local object associated with solutions of $\mathscr{L}_\zeta s =0 $. 
\end{rem}
 
Underpinning much of this work is a key result by Ward that relates anti-self-duality in four dimensions to holomorphicity in six dimensions:
\begin{theo}\label{theo:Ward Correspondence}
(\textbf{Ward Correspondence} \cite{Ward:1977ta})
There is a one-to-one correspondence between i) Holomorphic vector bundles over $\PTE$, which are holomorphically trivial over each twistor line $\CP^{1}_{x}$,  and, ii)  Anti-self-dual connections on Euclidean space $\mathbb{R}^{4}$.
\end{theo}
\begin{proof}[Outline of proof]  We refer to \cite{Ward:1990vs} for details and recall here only those steps of the construction that will be relevant to the subsequent discussion.  We work locally on $U_0$ and with some abuse of notation we set   $\pi_a= (1 ,\zeta) $ but retain $\pi_a$ in formulae.   A holomorphic vector bundle over $\PTE$ is characterised by a partial connection $\Dsixd = \bar{e}^{0} \Dsixd_{0}+ \bar{e}^{\dot{a}} \Dsixd_{\dot{a}}$   obeying $\Dsixd^2 = 0 $.    Holomorphic triviality over each twistor line allows the choice of frame for which  the components of $\Dsixd$ are 
$$
\Dsixd_{0}= \partial_{\bar{\zeta}} \, , \quad \Dsixd_{\dot{a}} = \bar{\partial}_{\dot{a} } + \sixdfield_{\dot{a}} \, . 
$$
The condition $[\Dsixd_{0},\Dsixd_{\dot{a}}] = 0  $ implies holomorphicity i.e. $\partial_{\bar{\zeta} } \sixdfield_{\dot{a}}= 0 $. Since it is homogeneous of weight one in $\pi$, it defines a holomorphic section of $\mathcal{O}(1)$  over each twistor line and hence must take the form
$$
\sixdfield_{\dot{a}} (\zeta, x) = \pi^a A_{a \dot{a}}(x)\, . 
$$
 The remaining integrability condition becomes $0 = [\Dsixd_{\dot{a}} , \Dsixd_{\dot{b}} ] = \pi^a \pi^b F_{a \dot{a} b \dot{b} } = \pi^a \pi^b \epsilon_{\dot{a}\dot{b}}F_{ab} $. Since this holds for all $\zeta$,   it follows that $F_{ab}=0$.   The three components of $F_{ab}$  correspond to, in spinor notation, the three components of self dual projections of the field strength of $A$.   We omit the converse direction for brevity. 
\end{proof}
\begin{rem}
    As stated, this correspondence applies to connections with gauge group $GL(n,\mathbb C)$. By imposing additional conditions on the holomorphic vector bundle, such as appropriate reality and determinant conditions, one may restrict the correspondence to other gauge groups, including $U(n)$   and $SU(n)$.
\end{rem}

The above discussion takes place directly at the level of solutions to equations of motion.  Whilst for many purposes this is  sufficient,   it is certainly desirable to elevate these connections to the level of  Lagrangian  and Hamiltonian dynamics.  Not only would this afford an opportunity to establish the underlying symmetries and Hamiltonian structures -- the concern of the present work -- it could provide a likely route towards any eventual quantum treatment.     

That the six-dimensional formulation amounts to a flatness condition for a (partial) connection suggests a natural way forward.   In three dimensions, flatness follows from extremisation of a Chern-Simons functional.  To pursue an analogous construction in six dimensions requires additional geometric data with which to furnish a six-form Lagrangian density.     This is precisely the setting of the holomorphic Chern-Simons theory on $\PTE$ to which we now turn. 
 \\
 
\noindent
\begin{defi}[Holomorphic Chern-Simons theory on $\PTE$]
Let $G$ be a complex semi-simple Lie group whose corresponding Lie algebra, $\mathfrak g$, is  equipped with a symmetric non-degenerate invariant bilinear form that we will realise as $\tr$.   
Given a $G$-bundle $P \longrightarrow  \PTE$  equipped with a partial connection $\Dsixd$,   locally represented as $\Dsixd = \bar{\partial} + \sixdfield$, the holomorphic six-dimensional Chern-Simons ($\text{hCS}_6$) action is defined as, 
\begin{equation} \label{eq:hCSaction}
    S_{\text{hCS}_{6}}[\sixdfield] = \frac{1}{2\pi \rmi \c } \int_{\PTE} \Omega  \wedge \text{CS}[\sixdfield] \, , \quad    \text{CS}[\sixdfield] =  \tr\left(\sixdfield \wedge \bar{\partial} \sixdfield  +\tfrac{2}{3} \sixdfield \wedge \sixdfield \wedge \sixdfield \right)   \, , 
\end{equation} 
where  $\bar \partial$ is the Dolbeault derivative on $\PTE$.  Here $\Omega$ is a meromorphic $(3,0)$-form chosen such that it has poles located only in the $\mathbb{CP}^1$ fibre of $\PTE \xrightarrow[]{q} \mathbb{R}^4$. 
\end{defi} 

\begin{rem}
Gauge transformations of the partial connection, which we shall term \textit{external transformations} (viz. internal transformations that will soon appear)  are described by  
\begin{equation}\label{deltagauge}
    \delta_{  \epsilon  } {\sixdfield } = \bar\Dsixd  \epsilon  =  \bar{\partial}  \epsilon  + [\sixdfield ,  \epsilon ]  \in \Omega^{(0,1)}(\PTE, \textrm{ad}~P)
\end{equation}
where $\epsilon\in\Gamma(\textrm{ad}~P)$.   The associated $(0,2)$ field strength  is given by $\antiholocurv  =  \bar\Dsixd^2 =  \bar{\partial}  \sixdfield +  \sixdfield\wedge \sixdfield$.  Finite transformations $h\in \Gamma( \textrm{Ad}~P)$ act on the connection form in a local trivialisation as 
$$
{\sixdfield}^{(h)} =  h^{-1} \sixdfield h   +  h^{-1}   \bar{\partial}  h     \, . 
$$
Applied to the Chern-Simons form we have
\begin{equation}
\text{CS}[{\sixdfield}^{(h)}] = \text{CS} [{\sixdfield} ]  + \bar{\partial} \tr \left( \sixdfield \wedge \bar{\partial} h h^{-1} \right) -   \frac{1}{3} \tr \left[ ( h^{-1}   \bar{\partial}  h )^3 \right] \, . \label{eq: chern-simons gauge transform}
\end{equation}
Note that, although $\sixdfield$ is of type $(0,1)$
and only $\bar{\partial}h$ appears in the transformation
rule, both the components of $\sixdfield$ and the gauge
transformation $h$ may depend on holomorphic and
antiholomorphic coordinates.\end{rem}

\begin{rem} Under an arbitrary infinitesimal field variation, gauge or otherwise, we have 
\begin{equation} \label{eq:deltaAct}
  \delta    S_{\text{hCS}_{6}}[\bar{\mathcal A}] =  \frac{1}{2\pi \rmi \c} \int_{\mathbb{PT_E}}   \Omega  \wedge  \tr \left[ 2  \antiholocurv   \wedge \delta \sixdfield  - \bar{\partial}\left( \sixdfield  \wedge\delta \sixdfield \right) \right] \, .   
\end{equation}
Wherever required we will assume suitable fall-off behaviour such that any contributions from integration by parts arising from spatial infinity (or any finite volume regularisation of $\mathbb{R}^4$) may be safely ignored.  Integration by parts  on the final term then produces a contribution of the form
$$
  \int_{\mathbb{PT_E}}  \bar{\partial} \Omega \wedge \tr\left[ \sixdfield \wedge \delta \sixdfield \right] \, . 
$$
The full specification of the $\hCS$ thus requires a condition, which we shall refer to as a  \textit{global defect condition}  on $\sixdfield$, and its admissible field variations, that ensures this term is strictly zero.   This is also true for infinitesimal gauge transformations which are constrained to obey 
\begin{equation}\label{eq:inf-gauge-transformation-of-action}
    \delta_\epsilon    S_{\text{hCS}_{6}}[\bar{\mathcal A}]  =   \frac{1}{2\pi\rmi \c}  \int_{\mathbb{PT_E}}   \bar{\partial}\Omega\wedge   \tr  \left[ \sixdfield \wedge  \bar{\partial } \epsilon  \right]   \,  , 
\end{equation}
subject to the \textit{global defect condition}.    Now our stipulation of the theory means that the gauge transformations must lie in the space of admissible field variations and thus this ensures this contribution must vanish and the theory be well defined.  This does not mean that the gauge parameter must vanish identically  on the polar divisor, and indeed we shall shortly see such  residual transformations will play an important role. 

With this in place, extremisation of the action is achieved by the   Euler Lagrange equations (we use   $\simeq$ to denote an on-shell condition) 
$$
\Omega \wedge \antiholocurv \simeq 0 \, . 
 $$
On the non-vanishing support of  $\Omega$ this enforces the desired six-dimensional holomorphic flatness condition per the Ward correspondence.

\end{rem}

\begin{rem}
    In adapted coordinates, $\{ x^{a \dot{a}} ,  \pi_a \} $ we consider 
$$
\Omega = \frac{1}{2} \Phi(\pi ) \epsilon_{\dot{a}\dot{b}} \pi_a \textrm{d} x^{a\dot{a}} \wedge  \pi_b \textrm{d} x^{b\dot{b}} \wedge  \langle \pi  \textrm{d} \pi \rangle \, , 
$$
where $\Phi(\pi)$ is homogeneous of degree $-4$, i.e. a section of ${\mathcal O}(-4)\rightarrow \mathbb{CP}^1 $.   Because it is {\em meromorphic}, one has that $\bar{\partial}\Omega \neq 0$, possessing distributional support at the poles of $\Phi$. We choose the affine patch $U_0$ such that its complement, $\zeta=\infty$, is neither a zero nor a pole of $\Omega$.  The meromorphic structure contained within $\Omega$ is then characterised by a function $\phi(\zeta)$ which we further assume to have a set of isolated poles at $\zeta = \zeta_i$, $i=1, \dots N_p$ of finite order $n_i$.  In terms of this $\Omega$ can be expressed as a partial fraction expansion 
\begin{equation} 
    \Omega = \frac{1}{2} \phi(\zeta) \epsilon_{\dot a \dot b} \theta^{\dot a} \wedge \theta^{\dot b} \wedge \dr \zeta = \sum_{i=1}^{N_p} \sum_{m=0}^{n_i-1} \frac{\omegacoefs{i}{m}\wedge\dr \zeta}{(\zeta-\zeta_i)^{m+1}} \, .   \label{eq: Omega definition}
\end{equation} 
If $\sum_i n_i > 4$ then $\phi(\zeta)$  will necessarily also have zeros of order $m_a$ at locations $\chi_a$ with $\sum_{a} m_a =\sum_i n_i-4$.  
Since we have chosen our affine patch such that $\infty$ is a regular point, and assuming also that it not be a zero,  we require  $\phi(\zeta) \sim \zeta^{-4}$ asymptotically.  
\end{rem}

Throughout this paper we encounter integrals over $\PTE$, or a submanifold $\Sigma_5 \subset \PTE$, in which the integrand contains a factor $\bar{\partial} \Omega$.  By means of the following proposition such integrals \textit{localise} to contributions on the polar divisor that we will call \textit{defects}:  
  
\begin{propo}[Defect localisation] \label{prop: defect integrals}
Let $X$ be either $\PTE$ or a hypersurface $\iota: \Sigma_5 \hookrightarrow \PTE$ that is saturated by the fibres of the twistor fibration $q:\PTE\to\mathbb R^4$  such that   $\Sigma_5 = q^{-1} (\Sigma_3)$ for some $\Sigma_3 \subset \mathbb{R}^4$, and let $Y$ represent   $\mathbb{R}^4$ or $\Sigma_3$ accordingly.  Let $\eta\in\Omega^{\dim_{\mathbb R}X-4}(X)$
be a smooth differential form of the appropriate degree, with appropriate support or decay conditions to ensure convergence of the integrals below.    Then the integral 
\begin{equation}
    I = \frac{1}{2 \pi \rmi} \int_{X} \bar \partial \Omega \wedge \eta \, ,
\end{equation}
reduces to the following sum over poles:  
    \begin{equation}
        I = \sum_{i=1}^{N_p} \sum_{m=0}^{n_i-1} \frac{1}{m!} \int_{Y}    \kappa_i^{[m]} \wedge \partial_\zeta^m  \eta  |_{\zeta_i} \, , 
    \end{equation} 
    where $|_{\zeta_i}$ denotes the pull-back and  evaluation at the defect corresponding to  $\zeta = \zeta_i$ . 
    \begin{proof} 
    The proof mainly serves to fix conventions for the Cauchy kernel identity 
    \begin{equation}\label{eq:Cauchy}
        \int \dr^2 \zeta \delta^{(2)}(\zeta- \zeta_i) f(\zeta, \bar{\zeta}) =    \frac{1}{\pi}  \int \dr^2 \zeta  \partial_{\bar{\zeta}}  \left( \frac{1}{ \zeta - \zeta_i }  \right) f(\zeta, \bar{\zeta}) = f(\zeta_i , \bar{\zeta}_i) \, , 
    \end{equation}
in which $\dr^2 \zeta    = \frac{i}{2} \dr  \zeta \wedge \dr \bar{ \zeta} $ (here, and in applications we again assume $\infty$ to be a regular point such that it is sufficient to work in the local patch described by the inhomogeneous coordinate $\zeta$).  Using the partial fraction expansion given in eq. \eqref{eq: Omega definition} we have   
 \begin{equation}
 \begin{aligned}
    I &= \sum_{i=1}^{N_p} \sum_{m=0}^{n_i-1}  \frac{1}{\pi} \int  \kappa_i^{[m]} \wedge \eta  \wedge \dr^2 \zeta\,  \partial_{\bar{\zeta}} \frac{1}{(\zeta - \zeta_i)^{m+1}}  = \sum_{i=1}^{N_p} \sum_{m=0}^{n_i-1}  \frac{1}{\pi} \int  \kappa_i^{[m]}\wedge \eta  \wedge \dr^2 \zeta\,  \frac{(-1)^m}{m!}\partial_{\bar{\zeta}} \partial_{\zeta}^m  \frac{1}{(\zeta - \zeta_i)}  \\ 
    & =\sum_{i=1}^{N_p} \sum_{m=0}^{n_i-1}    \int  \kappa_i^{[m]}\wedge \eta  \wedge \dr^2 \zeta\,  \frac{(-1)^m}{m!} \partial_{\zeta}^m   \delta^{(2)}(\zeta - \zeta_i) \, , 
 \end{aligned}
 \end{equation}
 from which the result then follows from integration by parts and  integrating against the $\delta$-function.  
    \end{proof}
\end{propo}
\begin{rem}
This localisation can be applied to the condition,  
$  \int _{\PTE}\bar{\partial} \Omega \wedge \tr\left[ \sixdfield \wedge \delta \sixdfield \right] =0  $,  to express it   as a sum of contributions at each defect.  A particular defect condition can be expressed in some cases as independent conditions located at  each defect (e.g. a Dirichlet condition $\sixdfield\vert_{\zeta_i} = 0 $ ) or as more nuanced conditions that relate fields at different defects as per~\cite{Cole:2023umd}. 

\end{rem}

In much the same way that three-dimensional Chern-Simons theory sources propagating edge modes in the presence of boundaries,   $\hCS$ encodes the dynamics of an  (integrable) field theory supported on its defects.  This is the central proposal of \cite{Bittleston:2020hfv,Costello2020} which we summarise as the following:
\begin{propo}  \label{prop: edge modes} For an admissible choice of defect condition on $\sixdfield$,  $\hCS$ admits a description as a four-dimensional integrable field theory, $\text{IFT}_{4}$ on $\mathbb{R}^4$.   This is exposed by means of the St\"uckelberg parametrisation 
\begin{equation}\label{eq:stuck_sec_3}
    \sixdfield = {}^{\hat g} \! \! \sixdfield' \equiv \gsix^{-1} \psixdfield  \gsix + \gsix^{-1} \bar{\partial} \gsix \, , \quad  \psixdfield_0 = 0 \, . 
\end{equation}
The field content of the  $\text{IFT}_{4}$ is given by the ``jet'' of $\hat{g}$ consisting of $\hat{g}$ and its $\zeta$ derivatives evaluated at each pole.   On shell, and in the bulk of $\PTE$,  $\psixdfield $ is constrained  to be the holomorphic lift of a connection $A'_{a \dot{a}}$  on $\mathbb{R}^4$ which encodes the Lax connection of proposition \ref{prop:Lax3plus1}.    The defect condition serves to determine $A'_{a \dot{a}}$ in terms of the field content of the $\text{IFT}_{4}$.   The action for the four-dimensional theory then follows by application of the localisation proposition \ref{prop: defect integrals}.
\end{propo}

\begin{rem}  When eq.~\eqref{eq:stuck_sec_3} is substituted into the $\hCS$-action one can employ the Chern-Simons gauge transformation formula \eqref{eq: chern-simons gauge transform} to obtain \begin{equation}\label{eq:hcsA'g'}
S_{\mathrm{hCS}_6} [\sixdfield  ] =  S_{\mathrm{hCS}_6}[\sixdfield^{\prime}]+ \frac{1}{2\pi \rmi \c} \int_{\PTE} \doldr \Omega \wedge \tr \big( \sixdfield^\prime \wedge \doldr \hat{g} \hat{g}^{-1} \big) - \frac{1}{6 \pi \rmi \c} \int_{\PTE\times[0,1]} \bar \partial\Omega \wedge \tr ((\hat{g}^{-1} \dr \hat{g})^3) \, , 
\end{equation}
where, with a slight abuse of notation, we are also denoting by $\hat g$ a smooth homotopy to a constant map in the last term.   

With the choice $\psixdfield_0 = 0 $,  the bulk equations of motion constrain $\psixdfield$ to be the holomorphic lift of a four-dimensional gauge field.   The defect conditions placed on the theory then  algebraically determine this in terms of  the \emph{jets} of $\hat{g}$ (i.e. the collection of   $\hat{g}$  and its $\zeta$-derivatives evaluated at the poles of $\Omega$).

The current status of the above proposition is perhaps best characterised by a collection of examples rather than a general classification. In particular, we leave open the precise characterisation of admissible defect conditions for which the proposition holds. By analogy with four-dimensional Chern--Simons theory, one might expect such conditions to be characterised by Lagrangian subalgebras of a defect algebra constructed from the jets of $\sixdfield$ at the poles of $\Omega$. However, the examples constructed in \cite{Cole:2024sje} demonstrate that this characterisation is unnecessarily restrictive: conditions coupling the gauge fields at distinct poles can define a maximally isotropic subspace of the full defect field space without arising from an isotropic Lie subalgebra of the defect algebra. A systematic classification of admissible defect conditions, together with possible duality relations between the resulting theories, remains an open problem. One of the virtues of the present analysis is that several of the resulting Hamiltonian and integrable structures can be established universally, without specifying the particular defect conditions.
\end{rem}

The   St\"uckelberg parametrisation introduces an additional redundancy,  here called  an \textit{internal} transformation, that acts as a gauge transformation of $\psixdfield$ leaving $\sixdfield$ fixed.     Whilst the \textit{external} transformations are generically broken on the defects, with certain choices of pole structures and defect conditions there can be  some residual \textit{external} gauge symmetry.   We will return to a more detailed study of this edge mode localisation and the ensuing symmetry analysis in the subsequent section. For now we close this discussion simply by mentioning two examples of intrinsic significance that will serve to provide benchmarks for our investigation to which we shall return in   \S \ref{sec:examples}.   
 \begin{exx}[4d Wess-Zumino-Witten Model ($ \WZWfour  $)]\label{ex:WZW4}
 The $\WZWfour$ is obtained from a meromorphic structure with two double poles 
\begin{equation}\label{eq:phiwzw}
   \phi(\zeta) = \frac{(\alpha - \beta)^2}{(\zeta- \alpha)^2 (\zeta -\beta)^2}  \, , 
\end{equation}
subject to Dirichlet defect conditions  
\begin{equation}\label{eq:WZW_BC}
 \bar{ \mathcal{A}}\vert_{\zeta= \alpha} = 0 \, , \quad \bar{\mathcal{A}}\vert_{\zeta =\beta} = 0 \, .   
\end{equation}
The edge mode field content is
\renewcommand{\gfour}{g}
\renewcommand{\v}{\mathsf{v}}
\renewcommand{\u}{\mathsf{u}}
$$
\gsix \vert_{\zeta= \alpha}= \tilde{\gfour} \gfour \, , \quad \gsix \vert_{\zeta= \beta}= \tilde{\gfour} \, ,   \quad  \,  \gsix^{-1} \partial_\zeta \gsix  \vert_{\zeta=  \alpha} = u  \, , \quad     \gsix^{-1}   \partial_\zeta   \gsix \vert_{\zeta= \beta} = \tilde{u} \, , 
$$
with further $\zeta$ derivatives unimportant and not entering the theory. 
The   internal St\"uckelberg  redundancies are fixed by setting $\tilde{\gfour} =\textrm{id}$ and residual external gauge redundancies can be used to fix $\tilde{u}=  u=0 $.    Doing so,  the localisation results~\cite{Bittleston:2020hfv,Penna_2021} in  the WZW$_{4}$ theory defined by~\cite{Donaldson:1985zz,Losev:1995cr,Nair:1990aa,Nair:1991ab} 
\begin{equation} \label{eq:WZW4}
\begin{aligned}
-\c S_{\text{WZW}_{4}} & = \frac{1}{2} \int_{\mathbb{R}^{4}} \, \tr \big( \gfour^{-1} \dr \gfour \wedge \star_4 \gfour^{-1} \dr \gfour \big)
+ \int_{\mathbb{R}^{4} \times I } \kappa_{\alpha , \beta} \wedge L_{\text{WZ}}[ \gfour ] \ ,
\end{aligned}
\end{equation}
in which  $L_{\text{WZ}}[ \gfour ]$ denotes the Wess-Zumino three form and in which   we have introduced a 2-form defined by 
\begin{equation} \kappa_{\alpha,\beta} =\frac{1}{ \beta-\alpha  }  \, \epsilon_{\dot a \dot b}  \theta_{\alpha}^{\dot{a}}\wedge \theta_{\beta}^{\dot{b}} \, ,
\end{equation}
where $\theta_\alpha^{\dot{a}} = \theta^{\dot{a}} \vert_{\zeta= \alpha}$. 
\end{exx} 
\begin{exx}[The Leznov–Mukhtarov–Parkes Model (LMP)] \label{ex:LMP}
 Here the meromorphic structure is a single fourth-order pole 
\begin{equation}\label{eq:twist_function_LMP}
    \phi(\zeta) = \frac{k}{(\zeta-\alpha)^4}\,,
\end{equation}
and the global defect conditions are solved with  
\begin{equation}
   \bar{ {\cal A}}|_{\alpha}=0=\partial_\zeta \bar{\cal A}|_{\alpha}\, .
\end{equation}
Upon gauge-fixing the internal redundancy  by $    \hat{g}|_\alpha= \text{id}$ and the residual external redundancy by $\partial_\zeta^2\log\hat{g}|_\alpha=0=\partial^3_\zeta\log\hat{g}|_\alpha $, the only dynamical edge mode field is\footnote{Equivalently, at the level of holomorphic jets we can choose the representative $\gsix=\exp ((\zeta-\alpha)u)+\mathcal{O}((\zeta-\alpha)^4)$.}
\begin{equation}
    \hat{g}^{-1}\partial_\zeta\hat{g}|_\alpha=u\, \,. 
\end{equation}
Localisation on $\mathbb{CP}^1$ then leads to the $\text{IFT}_{4}$  known as the LMP model~\cite{Leznov:1986up,Leznov:1986mx,Parkes:1992rz} with action  
\begin{equation}\label{eq:ex_LMP_action}
 -\c    S_{\text{LMP}}=k\int_{\mathbb{R}^4} \tr  \Bigl( \frac{1}{2}\dd u\wedge \star_4 \dd u -\frac{1}{6}  \epsilon_{\dot a\dot b} \theta_\alpha^{\dot{a}} \wedge \theta_\alpha^{\dot{b}}  \wedge u[\dd u,\dd u ]\Bigr)\, .
\end{equation}

\end{exx}


\section{Covariant Phase Space and Application to Holomorphic Chern-Simons Theory} \label{sec:CPS}

The classical dynamics of a field theory can be described in either the Lagrangian or Hamiltonian formalism.   In general, we use the Lagrangian approach when we wish to take advantage of a gauge or spacetime symmetry,  while for other questions, such as the analysis of Poisson algebras, the Hamiltonian approach is more useful.  
The Hamiltonian formalism, however, requires a choice of time slicing that somewhat obscures manifest spacetime covariance. The covariant phase space (CPS) formalism, first introduced in \cite{CrnkovicWitten1987} and further developed in subsequent works by Iyer, Lee and Wald \cite{LeeWald1990, Wald:1993nt, Iyer:1994ys}, equips the space of classical solutions with a (pre)-symplectic structure derived directly from the Lagrangian, providing a covariant framework for the study of symmetries and charges. Although this construction involves integration over a spacetime hypersurface, the resulting structure is independent of its choice under suitable conditions.  For our study of $\hCS$, the CPS formalism provides a natural framework for extracting the symplectic structure, constructing Hamiltonians, and identifying residual symmetries and their charges. 

\subsection{The Covariant Phase Space Formalism} 

Consider a theory of fields,  collectively denoted $\phi_i$, on a boundary-less $d$-dimensional manifold $M$,  of any signature  defined through the action  
\begin{equation}
	S[\phi_i] = \int_M L[\phi_i] \, ,
\end{equation} 
where the Lagrangian $L[\phi_i]\in \Omega^{d}(M)$ is a top form. Varying $L[\phi_i]$ and integrating by parts produces: 
\begin{equation}
	\delta L[\phi_i] = E^j [\phi_i] \delta \phi_j + \dr \vartheta[\phi_i,\delta \phi_i] \, , \label{eq: action variation}
\end{equation} 
in which $E^j[\phi_i] = 0$ are the equations of motion. 
\\
\noindent
 The configuration space of fields, $\mathscr C$, is treated as a manifold\footnote{Since $\mathscr C$ is infinite-dimensional, these statements are to be understood formally. They can be made precise by regarding $\mathscr C$ as an infinite-dimensional (e.g.\ Fr\'echet) manifold, see \cite{KrieglMichor1997}.}  
with tangent and cotangent bundles, $T \mathscr C$ and $T^* \mathscr C$,   spanned by $\delta/ \delta \phi_i(x)$ and $\delta \phi_i(x)$, respectively.

The field variation symbol $\delta$ is promoted to the exterior derivative acting on the space of smooth functions $C^{\infty}(\mathscr{C})$ via
\begin{equation}\label{eq: field space diff}
	\delta = \int_M \dr^d x \, \delta \phi_i(x) \frac{\delta}{\delta \phi_i(x)} \, . 
\end{equation}
We adopt the   convention in which the field space exterior derivative $\delta$ commutes with the differentials on spacetime de Rham and Dolbeault complexes. In the familiar fashion, one can use the action of $\delta$ to define a differential on the de Rham complex of forms on $\mathscr{C}$, $\Omega^{\bullet}(\mathscr{C})$. To lighten notation, we often leave  implicit wedge products between elements of $\Omega^{\bullet}(\mathscr{C})$.  For a generic vector field on $\mathscr C$
$$ 
\mathscr V = \int_M \dr^d x \, \mathscr V_j (x,\phi_i) \frac{\delta}{\delta \phi_j (x)} \,  , 
$$
we have the Cartan Formula $\mathscr{L}_{\mathscr{V}} = \iota_{\mathscr{V}} \delta + \delta\iota_{\mathscr{V}} $. 

Foliating $M \cong \Sigma \times \R$, where $\Sigma$ is a $d-1$-dimensional hypersurface\footnote{When $M$ is a Lorentzian manifold, $\Sigma$ is required to be a Cauchy surface. However, in this manuscript we work in Euclidean signature.}, the action induces a natural  symplectic structure, \textit{i.e.} a $\delta$-closed two-form on $\mathscr C\vert_\Sigma $,
\begin{equation}
	\omega = \int_\Sigma \pullback  \varpi \, , \hspace{5mm} \text{where } \varpi = \delta \vartheta \, , 
\end{equation}
and in which $\pullback $ is the pull-back of the embedding map $i : \Sigma \rightarrow M$. 
As constructed, $\omega$ is guaranteed to be $\delta$-closed because $\varpi$ is $\delta$-exact. 

As defined, $\omega$ is not a covariant object as it depends upon the choice of $\Sigma$.   However, restricting to the space of \textit{on-shell} configurations, $\mathscr Z \subset \mathscr C$,  $\varpi$ is $\dr$-closed and thus, via Stokes' theorem,  $\omega$ is invariant under smooth deformations of $\Sigma$.   As  tangents to $\mathscr{Z}$ are required to satisfy the linearised equation of motion,   we have
\begin{equation}
	0 = \delta^2 L[\phi_i] = \delta E^j[ \phi_i] \delta \phi_j + \dr \varpi \simeq \dr \varpi \, ,
\end{equation}  
where $\simeq$ indicates that an expression holds on shell.   We call the (pre)-symplectic manifold $(\mathscr{Z},\omega)$ the  \emph{covariant phase space}.  

 The \emph{canonical phase space}, $\mathscr P_\Sigma$,   is also a  symplectic manifold, which in the absence of   constraints,  is  identified with  $T^* \mathscr C_{\Sigma}$   equipped with the canonical symplectic form $\omega_{\text{can}} = \int_\Sigma \pullback  (\delta \pi^{i} \wedge \delta \phi_{i})$, where the fields and their conjugate momenta $\pi_{i}$  furnish  (locally) Darboux coordinates.   Here $\mathscr P_\Sigma$ is understood to be this, subject to any second-class constraints induced by the Lagrangian (as may arise, for instance, in first-order theories), but prior to any reduction required by gauge symmetries.

A key result of \cite{CrnkovicWitten1987} is that these two notions of phase space are in fact equivalent:
\begin{propo}
 Assuming that $\textup{ker} \,  \omega = \{ 0 \} $, and that the Cauchy problem on
$\Sigma$ has existence, uniqueness and smooth dependence on
canonical initial data,   evaluation on $\Sigma$ induces
a symplectomorphism $ (\mathscr Z, \omega)\cong (\mathscr{P}_\Sigma, \omega_{can} )  $.
\end{propo} 

Given the symplectic structure of a classical field theory, one can compute a Poisson algebra of classical observables. 
For a function $F\in C^{\infty}(\mathscr{Z})$ its Hamiltonian vector field $\mathscr F$ is defined to satisfy 
\begin{equation} \label{eq: Hamiltonian vec field defn}
{\scalebox{1.2}{$\iota$}}_{\! \scalebox{0.7}{$\mathscr{F}$}} \, \scalebox{1.2}{$\omega$} = -\delta F \, .
\end{equation} 
The Poisson bracket between two functions, $F,G\in C^{\infty}(\mathscr{Z})$, is defined in terms of their respective vector fields, $\mathscr F$ and $\mathscr G$ 
\begin{equation}
    \{ F  , G  \} = -\omega ( \mathscr F, \mathscr G ) = -\delta_{\mathscr F} G = \delta_{\mathscr G} F  . 
\end{equation}  
in which we denote contractions $\iota_{\mathscr{F}} \delta G \equiv \delta_{\mathscr{F}}  G $. 

\begin{defi}[A spacetime symmetry]
    Let $W \in \Gamma(TM)$ be the infinitesimal generator of a diffeomorphism of $M$. 
    The action of $W$   lifts to configuration space, on which it is generated by
    \begin{equation}
        \mathscr H_W = \int_M \dr^d x \, L_W \phi_i(x) \frac{\delta}{\delta \phi_i(x)} \in \Gamma(T\mathscr C) \, .
    \end{equation}
    $W$ is said to generate a \emph{spacetime symmetry} if the Lagrangian is covariant 
    \begin{equation}
        \mathscr L_{\mathscr H_W} L[\phi_i] = \delta_{\mathscr H_W} L[\phi_i] = L_W L [\phi_i] \, ,
    \end{equation} 
    which in particular implies $\mathscr{L}_{\mathscr{H}_W} \vartheta = L_W \vartheta$. 
\end{defi} 

\begin{propo} \label{prop:NoetherWald}
    Let $W$  generate a spacetime symmetry and $\mathscr H_W$ be its lift to configuration space. Then the  Noether current   
    \begin{equation}
         J_W =  \vartheta (\mathscr H_W) - \iota_W L[\phi_i]\, , 
    \end{equation}  is closed when restricted to $\mathscr{Z}$, and \begin{equation}
        H_W = \int_{\Sigma} \pullback  J_W \, ,
    \end{equation}
    is the Hamiltonian function for $\mathscr H_W$.  Acting on functions of $\mathscr{Z}$, $H_W $ generates Lie derivative through its Poisson bracket $L_W F + \{ H_W, F\} = 0$.
    \begin{proof}  
        Using the covariance of $L[\phi_i]$ under the action of $W$, we have, from $E^j[\phi_i] \delta_{\mathscr H_W} \phi_j = \delta_{\mathscr H_W} L[\phi_i] - \dr \vartheta (\mathscr H_W)$ and $L_W L[\phi_i] = \dr (\iota_W L[\phi_i])$, that
        \begin{equation}
            \dr J_W= \dr ( \vartheta(\mathscr{H}_W) - \iota_W L[\phi_i]) \simeq 0 \, , 
        \end{equation} 
        proving conservation. 
        That $H_W$ is Hamiltonian for $\mathscr H_W$ follows from
        \begin{align}
            \delta J_W &= \delta \vartheta (\mathscr H_W) - \iota_W \delta L \simeq \delta \vartheta (\mathscr H_W) - \iota_W (\dr \vartheta ) \nn \\
            &= \mathscr{L}_{\mathscr H_W} \vartheta - \varpi(\mathscr H_W) - L_W \vartheta + \dr (\iota_W \vartheta) = - \varpi(\mathscr H_W) + \dr (\iota_W \vartheta) \, , 
        \end{align}
        in which  $\mathscr{L}_{\mathscr H_W} \vartheta = L_W \vartheta$ has been used.   The final remark that $H_W$ generates Lie derivative follows immediately from the definition of $\mathscr{H}_W$ appropriately restricted to $\mathscr{Z}$ since $\delta_{\mathscr H_W} F = \{ F, H_W \}  $ .
    \end{proof}
\end{propo}

\begin{rem}
    The covariant phase space formalism has been further developed for manifolds with boundaries and includes treatment of additional boundary localised contributions to the action \cite{Harlow:2019yfa}.  Although the polar divisor of $\Omega$ resembles a boundary\footnote{One could consider a prescription where the poles are excised from  $\PTE$, and replaced with actual boundaries. We do not pursue this approach here.},  we need not invoke the full scope of  their work as our assumed defect conditions do not require additional contributions beyond the Chern-Simons edge modes. 
\end{rem}
\noindent
\textbf{Gauge Redundancy.} In the case of a gauge theory modelled on a principal $G$-bundle $P\rightarrow M$, with a group of gauge transformations  $\gaugegroup$ infinitesimally generated by a Lie algebra $\mathfrak{G}$, whose elements are sections of $\textrm{ad}~P$, the above situation has to be modified. The reason is there are vector fields on $\mathscr Z$ that form a non-trivial kernel of $\omega$ and generate a subalgebra $\mathfrak{G}_0$ of $\mathfrak G$.   Thus, $(\mathscr Z, \omega) $ is pre-symplectic (we refer to $\mathscr Z$ and $\omega$ as the covariant pre-phase space and pre-symplectic form, respectively)  and must be reduced to a physical symplectic manifold $\mathscr Z_{red} = \mathscr Z / \mathcal{G}_0$, where $\mathcal G_0 \subseteq \mathcal G$ is a group with Lie algebra $\mathfrak G_0$.   Whilst this is somewhat standard,  in the presence of boundaries/defects one needs to carefully distinguish between proper and improper gauge transformations.   

\begin{defi}
    Let $\gaugegroup$ be a group acting on a (pre)-symplectic manifold $(\mathscr Z, \omega)$ by symplectomorphisms, and denote by $\mathscr F_{\epsilon}$ the vector field generated by $\epsilon \in \mathfrak{G}$. A \textit{moment map} is a map $\mathcal F : \mathscr Z \rightarrow \mathfrak{G}^*$ obeying the Hamiltonian condition 
    \begin{equation}
        \delta \mathcal F[\epsilon] = - \omega(\mathscr F_{\epsilon}) \hspace{0.5cm} \forall \epsilon \in \mathfrak{G} \, ,
    \end{equation}
     where $\mathcal F[\epsilon]$ denotes the pairing of $\mathcal F$ with $\epsilon$.    
   
\end{defi}  

\begin{defi}
 $\gaugegroup_0 \subseteq \gaugegroup $  is said to consist of \textit{proper} gauge transformations if it is infinitesimally generated by vector fields that fall in the kernel  of $\omega$.    Necessarily, for any $\epsilon \in \mathfrak G_0   $, the corresponding Hamiltonian function $\mathcal F[\epsilon]$ is required to be constant across each connected component of $\mathscr{Z}$.  In our analysis the Hamiltonian functions are normalised globally across $\mathscr{Z}$ such that $\mathcal F[\mathfrak G_0 ] = 0$.

\end{defi}

The infinitesimal generators of proper gauge transformations form an ideal subalgebra of $\mathfrak{G}$ which integrates to a connected normal subgroup $ \gaugegroup_0 \subseteq \gaugegroup$.    For simplicity,  we assume here that the generators of $ \gaugegroup_0$ span $\ker \, \omega$.   The physical covariant phase space is obtained by descending to the quotient $\pi: \mathscr{Z} \rightarrow \mathscr{Z}_{red} = \mathscr{Z}/ \gaugegroup_0$ with $\pi^* \omega_{red} = \omega $.   We denote $(\mathscr{Z}_{\text{red}}, \omega_{\text{red}})$ the corresponding reduced covariant phase space.  This leads to the gauged version of the CPS proposition which we state in a somewhat schematic form and defer to the original literature  \cite{LeeWald1990,BarnichHenneauxSchomblond1991}  for a detailed account

\begin{propo}  
Let $\mathscr{P}_\Sigma$ be the canonical phase space on which the vanishing moment maps associated to       $ \gaugegroup_{0 , \Sigma} $, the $\gaugegroup_0$ restricted to $\Sigma$,    are imposed as weak (first class) constraints $\mathscr{F}_{can}[\epsilon] \approx 0 $.   Then, under appropriate Cauchy assumptions, there is a symplectomorphism between the reduced covariant phase space and the symplectic quotient  of $\mathscr{P}_\Sigma$
$$
\mathscr{Z}_{\text{red}} \cong \mathscr{P}_\Sigma /\!\!/ \gaugegroup_{0,\Sigma} = \mathcal{F}_{can}^{-1}(0) /   \gaugegroup_{0,\Sigma} \, . 
$$
\end{propo}

For the case of Chern-Simons theory for which $\mathscr{P}_\Sigma$ is identified with $\mathscr{C}_\Sigma$, the space of connections on $\Sigma$, these steps were articulated in the original work of Witten \cite{Witten:1988hf}, and then subsequently in \cite{Axelrod:1989xt}.   One useful takeaway from those works, that we shall employ here, is that it is often easier to establish results in the upstairs description and infer their consequences without having to work directly in the quotient, which can be far less tractable.    Indeed, one can form the Poisson algebra on  $\mathscr{P}_\Sigma$, and extract the corresponding Poisson algebra on $\mathscr{Z}_{red}$ by means of Dirac brackets, but the algebra of gauge-invariant observables on $\mathscr{P}_\Sigma$ is insensitive to the Dirac procedure and can be computed before performing symplectic reduction, without introducing any explicit gauge-fixing. 

An immediate observation is that the Hamiltonians associated
to admissible diffeomorphisms through the Iyer-Wald 
construction \cite{Iyer:1994ys} are invariant under proper gauge transformations,
as follows directly from the Hamiltonian condition and the
fact that the generators of proper gauge transformations
lie in $\ker \, \omega$  (i.e. $\delta_\epsilon  H_W = \omega( \mathscr{F}_\epsilon, \mathscr{H}_W) \simeq 0$). Consequently, these Hamiltonians
descend to the reduced covariant phase space, even though
their construction is performed entirely in the upstairs
description.

In this work we shall employ both perspectives.  We will illustrate our results on specific examples in which we directly descend to the reduced theory with all gauge-fixing implemented.  We will also work in the upstairs description to establish the Poisson algebra of observables invariant under a substantial part of the gauge symmetry, before implementing a Dirac reduction to account for the residual gauge freedom. The agreement between these complementary approaches will provide a stringent consistency check on our results.

When $M$ has additional features, e.g. a boundary;  defects; marked points or non trivial topology,  there is a possibility of a further \textit{improper gauge transformations} in  $\mathcal G$, but not $\mathcal G_0$.   For these the corresponding moment map is non zero, and the associated transformations  are  not associated to gauge redundancies but instead yield physical symmetries $\mathcal G/ \mathcal G_0 $ acting on $(Z_{\text{red}}, \omega_{\text{red}})$. We will see in examples, as is famously the case for Chern-Simons theory with a boundary, that the associated improper transformations may furnish a centrally extended algebra.

\subsection{Application to $\hCS$}

Our goal in this subsection is to apply the covariant phase space formalism detailed above to $\hCS$ for an arbitrary foliation. 
This analysis is split into three parts, beginning by defining the space of solutions $\mathscr Z $ to the equations of motion and deriving its covariant symplectic two-form $\omega$. 
In the second part, we define the set of spacetime symmetries for $\hCS$, compute their Noether currents, and calculate the Poisson brackets between their Hamiltonians. 
Finally, we show that gauge symmetries act on $(\mathscr Z ,\omega)$ as symplectomorphisms with an associated moment map. 
From this map, we construct a set of charges and compute their Poisson algebra, both with each other and with the Hamiltonians. 
\\
\noindent
\textbf{$\hCS$ covariant phase space.} A partial connection $\sixdfield$ is a solution to the $\hCS$ equations of motion if it satisfies both of the following
\begin{equation}
    \Omega \wedge \antiholocurv = 0 \, , \qquad \int_{\PTE} \doldr \Omega \wedge \tr (\sixdfield \wedge \varsixdfield) = 0 \, . \label{eq: hCS eom repeat}
\end{equation} 
For a fixed $\Omega$, each choice of  `solution' to the latter is a set of  conditions on the $\sixdfield$ and its jets of $\partial_\zeta$ derivatives, and therefore also $\varsixdfield$, at the polar divisor of $\Omega$.   We call this choice a \textit{defect condition}, and assume that these conditions hold pointwise on $\mathbb{R}^4$: 
$$
\int_{\CP^1} \doldr \Omega \wedge \tr (\sixdfield \wedge \varsixdfield) = 0 \; .
$$
It is worth noting that we don't strictly insist on $\doldr \Omega \wedge \tr (\sixdfield \wedge \varsixdfield) =0 $ as an ambient differential form on $\PTE$, we need only consider it to be vanishing when pulled back to any surface that saturates the $\CP^1$ directions of the fibration.   We will not, except when dealing with specific examples, make an explicit choice of \emph{how} this defect condition is implemented on fields; we will, however, assume that a choice for which  the defect conditions are satisfied has been made when constructing the on-shell field space $\mathscr{Z}$.  
 
The space of solutions $\mathscr Z$ to eq. \eqref{eq: hCS eom repeat} for a fixed defect configuration has a cotangent bundle $T^*\mathscr{Z}$ spanned by one-forms $\varsixdfield$ defined to satisfy said conditions and the linearised equation of motion
\begin{equation}
    \Omega \wedge \Dsixd \varsixdfield = 0 \, . 
\end{equation}
Using these two requirements, one can equip $\mathscr{Z}$ with a covariant symplectic two-form $\omega$ and thus identify $(\mathscr{Z},\omega)$ as the covariant phase space of $\hCS$. Explicitly, one has the following: 

\begin{propo}{\label{prop:hCS symplectic two-form}}
    The covariant presymplectic two-form of $\hCS$ is 
    \begin{equation}
        \omega = \int_\Sigma \pullback  \varpi \, , \qquad \text{with} \qquad \varpi = \frac{1}{2 \pi \rmi \c} \Omega \wedge \tr \left( \varsixdfield \wedge \varsixdfield \right) \, .
    \end{equation}
    \begin{proof}

        The variation of the $\hCS$ Lagrangian is
        \begin{equation}
            2 \pi \rmi \c \delta L[\sixdfield] = \Omega \wedge \tr ( 2 \varsixdfield \wedge \antiholocurv ) - \bar\partial \Omega \wedge \tr ( \sixdfield \wedge \varsixdfield ) + \dr \left( \Omega \wedge \tr (\sixdfield \wedge \varsixdfield ) \right) \label{eq: hcs lagrangian variation}
        \end{equation}
        from which we read off
        \begin{equation}
            \vartheta = \frac{1}{2 \pi \rmi \c} \Omega \wedge \tr ( \sixdfield \wedge \varsixdfield) \, ,
        \end{equation}
        and thus $\varpi = \delta \vartheta$ produces the stated two-form density. To understand covariance of the symplectic form  consider
$$
\omega[\Sigma] - \omega[\Sigma'] = \int_{\Xi} \dr \varpi \, , 
$$
in which   $\Sigma -  \Sigma' = \partial \Xi$.  This clearly vanishes if $\dr \varpi\simeq 0$,  and here we have   
\begin{equation}
    \begin{aligned}
        2 \pi \rmi \c \dr \varpi =  \bar{\partial}\Omega \wedge\tr (\delta \sixdfield \wedge \delta \sixdfield) - 2  \Omega \wedge \tr (\Dsixd \delta \sixdfield \wedge \delta \sixdfield ) \simeq \bar{\partial}\Omega \wedge\tr (\delta \sixdfield \wedge \delta \sixdfield) \, ,  
    \end{aligned}
\end{equation}
by the equations of motion for  $\delta  \sixdfield$.  The remaining term, which has support only on the polar divisor, requires a little care since the defect conditions set it to zero but only upon integration over\footnote{All defect conditions are assumed to be enforced pointwise on $\mathbb{R}^4$.  } $\mathbb{CP}^1$ and not, necessarily, as an ambient form.  When $\Xi$ wraps the entire $\mathbb{CP}^1 $,   then  $\int_{\Xi} \dr \varpi = 0$ and, 
 as is entirely sufficient for our goal\footnote{ A qualification is, however, required should one wish to consider a $\Sigma_5$ that does not wrap $\mathbb{CP}^1$.   
There is a large class of defect conditions in which constraints placed on $\sixdfield$ at each pole are independent of the others.  For these, $\int_{\Xi} \dr \varpi = 0$ for all $\Xi$, because all contributions in the integral domain on the support of the polar divisor defined by $\Omega $ vanish by defect conditions.  This includes all examples we explicitly consider in this work. There are more involved defect conditions which involve cancellation of contributions between two or more distinct poles.  For such cases, one needs care since the support of $\Xi$ may only capture one of these.  For these it is  harder to establish complete covariance of $\omega$ beyond our case of interest where $\Sigma$   saturates the $\mathbb{CP}^1$ fibration.}     of describing the dynamics of the edge mode dynamics,  the construction is completely covariant under all deformations of $\Sigma$ generated by the lift of a vector field on $\mathbb{R }^4 $.

\end{proof} 
\end{propo}

\noindent
\textbf{$\hCS$ Hamiltonians.} We turn now to the subject of spacetime symmetries for $\hCS$ and their associated charges. 
In particular, a real diffeomorphism is such a symmetry if, in addition to leaving the action invariant, it also preserves: 
\begin{enumerate}[label=\roman*)]
    \item the complex structure $J$ on $\PTE$, in which case it is a \textit{biholomorphism} and, 
    \item the defect configuration required of $\sixdfield$. 
\end{enumerate}
 The biholomorphism property ensures $L_W \sixdfield$ is of type $(0,1)$, and the compatibility with the defect condition ensures that  $\mathscr H_W$ is a valid tangent to $\mathscr{C}$. We call these symmetries admissible biholomorphisms.   

Let $W \in \Gamma (T\PTE)$ be the infinitesimal generator of a defect configuration-preserving biholomorphism whose action therefore lifts to configuration space $\mathscr{C}$, on which it is generated by
\begin{equation}
    \mathscr H_W = \int \textup{vol}_{\PTE} (L_W \sixdfield)_\alpha \frac{\delta}{\varsixdfield_\alpha} \in \Gamma(T \mathscr{C })\, . 
\end{equation} 
$W$ is admissible when the following condition is satisfied: 
\begin{lem}
    Suppose $W$ generates a defect configuration-preserving biholomorphism with lift $\mathscr H_W$. $W$ generates a symmetry of the action, and $\mathscr H_W$ is a tangent vector to $\mathscr Z$, if and only if $L_W \Omega = 0$. 
    \begin{proof}
        Acting on $L_{\hCS} [\sixdfield]$ with $\delta_{\mathscr H_W}$ gives 
        \begin{align}
            \delta_{\mathscr H_W} L_{\hCS} [\sixdfield] &= \frac{1}{2 \pi \rmi \c} \Omega \wedge \tr \left( L_W \sixdfield \wedge \doldr \sixdfield + \sixdfield \wedge \doldr \left( L_W \sixdfield \right) + 2 L_W \sixdfield \wedge \sixdfield^2 \right) \nn \\
            &= \frac{1}{2 \pi \rmi \c}\Omega \wedge L_W \tr \left( \sixdfield \wedge \dr \sixdfield + \tfrac{2}{3} \sixdfield^3\right)  \nn \\ 
            &= L_W(L_{\hCS} [\sixdfield]) - \frac{1}{2 \pi \rmi \c} L_W \Omega \wedge \tr \left( \sixdfield \wedge \dr \sixdfield \right) \nn \\
            &= L_W(L_{\hCS} [\sixdfield])
        \end{align} 
        where in the second equality we use the commutativity of the exterior and Lie derivatives 
        \begin{equation}
            \Omega \wedge \tr \left( \sixdfield \wedge \doldr \left( L_W \sixdfield \right) \right) = \Omega \wedge \tr \left( \sixdfield \wedge \dr \left( L_W \sixdfield \right) \right) = \Omega \wedge \tr \left( \sixdfield \wedge L_W \left( \dr \sixdfield \right) \right) \, ,  
        \end{equation} 
        and in the final one, we see that for arbitrary $\sixdfield$ both  $(L_W \Omega)^{(3,0)} = 0$ and $(L_W \Omega)^{(2,1)} = 0$ are required to vanish. 

        That $\mathscr H_W$ is tangent to $\mathscr Z$ requires both that any boundary conditions are preserved under its action, which is true by assumption, and that $\delta_{\mathscr H_W} \sixdfield$ satisfies the linearised equations of motion. 
        Using $L_W \Omega = 0$, one can show that this second condition is indeed satisfied
        \begin{equation}
            \Omega \wedge \Dsixd \delta_{\mathscr H_W} \sixdfield = \Omega \wedge L_W (\dr \sixdfield + \sixdfield^2) = L_W (\Omega \wedge \antiholocurv) \simeq 0 \, , 
        \end{equation} 
        where, in the first equality, the wedge product with $\Omega$ allows one to formally replace $\bar{\partial}$ with the de Rham derivative $\dr$, which then commutes with $L_W$. 
    \end{proof} 
\end{lem} 

Three natural classes of  admissible symmetry generators are obtained by lifting constant vectors on $\R^4$ to $\PTE$. 
In particular, any given constant vector field $W = W^\mu \partial_{\mu}$ on $\R^4$ lifts, respectively, to the following real-horizontal, antiholomorphic, and holomorphic vectors
\begin{equation}
    W= W^{a \dot a} \partial_{a \dot a} \, , \quad \overline{\mathcal W} = \frac{\hat \pi_a W^{a \dot a}}{\langle\pi\hat\pi\rangle} \bar \partial_{\dot a} \, , \quad  \mathcal W = \pi_a W^{a \dot a} \partial_{\dot a} \, , 
\end{equation}
on $\PTE$. 
The Lie derivative along each of these preserves the  antiholomorphic cotangent bundle, i.e. maps $(0,1)$-forms to $(0,1)$-forms, and all of these preserve $\Omega$ so represent admissible vectors\footnote{In general, one should also verify on a case by case basis that each of these lifts does indeed preserve the defect conditions placed on $\sixdfield$.}. The real lift has one additional feature, namely that if it acts on a six-dimensional gauge field which is itself an antiholomorphic lift of a four-dimensional one, then the action is equivariant with respect to this lift.   This will be relevant to obtaining a Hamiltonian encoding the physical dynamics on the defect theory.

\begin{theo} \label{theo:Hamiltonian_current}
    Let $W$ be an admissible biholomorphism of $\hCS$ with lift $\mathscr H_W$. 
    The associated  Noether current is
    \begin{equation}
        \mathcal J_W \simeq -\frac{1}{2 \pi \rmi \c} \left[ \iota_W \Omega \wedge \textup{CS}^\dr [\sixdfield] + \doldr \Omega \wedge \tr \left( \sixdfield \iota_W \sixdfield \right) \right] \label{eq: general W-current}
    \end{equation}
    where $\textup{CS}^\dr [\sixdfield] = \tr \left( \sixdfield \wedge \dr \sixdfield + \tfrac{2}{3} \sixdfield^3 \right)$, and its charge $\mathcal H_W = \int_{\Sigma} \pullback  \mathcal J_W$ is the Hamiltonian function for $\mathscr H_W$. 
    \begin{proof}
        One can compute $\mathcal J_W$ using the formula in proposition \ref{prop:NoetherWald}. 
        To avoid any mistakes, care must be taken when manipulating complex graded forms within $\iota_W L_{\hCS} [\sixdfield]$. 
        So that these subtleties are clear, we present each step in sequence
        \begin{align}
            \iota_W L_{\hCS}[\sixdfield] &= \frac{1}{2\pi \rmi \c} \left[ \iota_W \Omega \wedge \text{CS} [\sixdfield] - \Omega \wedge \tr \left( 2\iota_W \sixdfield \wedge \antiholocurv - \iota_W \sixdfield \wedge \doldr \sixdfield - \sixdfield \wedge \iota_W ( \doldr \sixdfield ) \right) \right] \nn \\
            &=\frac{1}{2\pi \rmi \c} \left[ \iota_W \Omega \wedge \text{CS} [\sixdfield] - \Omega \wedge \tr \left( 2\iota_W \sixdfield \wedge \antiholocurv - \sixdfield \wedge L_W \sixdfield \right) \right. \nn \\
            & \hspace{2cm} \left. -\Omega \wedge \tr \left( \sixdfield \wedge \iota_W ( \partial \sixdfield )- \iota_W \sixdfield \wedge \doldr \sixdfield + \sixdfield \wedge \dr (\iota_W \sixdfield ) \right) \right] \nn \\
            &=\frac{1}{2\pi \rmi \c} \left[ \iota_W \Omega \wedge \text{CS} [\sixdfield] - \Omega \wedge \tr \left( 2\iota_W \sixdfield \wedge \antiholocurv - \sixdfield \wedge L_W \sixdfield \right) \right. \nn \\
            &\hspace{2cm} \left. - \Omega \wedge \tr \left( \sixdfield \wedge \mathcal W (\sixdfield) \right) + \doldr \Omega \wedge \tr \left( \sixdfield \iota_W \sixdfield \right) - \dr \left (\Omega \wedge \tr \left( \sixdfield \iota_W \sixdfield \right) \right) \right] \label{eq: W interior product with L}
        \end{align}
        where in the first equality, we have expanded out the action of $\iota_W$; in the second, used the identity $\iota_W (\doldr \sixdfield) = \iota_W(\dr \sixdfield )-\iota_W (\partial \sixdfield)$ followed by Cartan's magic formula; and in the final one, performed two integration-by-parts-style manipulations on $\Omega \wedge \tr \left( \sixdfield \wedge \dr (\iota_W \sixdfield) \right)$, and also substituted in $\Omega \wedge \tr ( \sixdfield \wedge \iota_W (\partial \sixdfield)) = - \iota_W \Omega \wedge \tr ( \sixdfield \wedge \partial \sixdfield )$. 
        This latter step is possible because $\Omega \wedge \partial \sixdfield$, being $(4,1)$-form, vanishes, ensuring that $\iota_W (\Omega \wedge \tr ( \sixdfield \wedge \partial \sixdfield))$ yields the stated substitution. 
        Hence, using eq. \eqref{eq: W interior product with L}, and 
        \begin{equation}
            \vartheta(\mathscr H_W) = \frac{1}{2 \pi \rmi \c} \Omega \wedge \tr \left( \sixdfield \wedge L_W \sixdfield \right) \, , 
        \end{equation}
        we find the expression for $\mathcal J_W$ given in eq. \eqref{eq: general W-current}, after dropping a total derivative that, due to boundary conditions\footnote{i.e. the conditions placed asymptotically in $\mathbb{R}^4$.} on $\sixdfield$, is assumed to vanish upon integration. 

        Conservation of $\mathcal J_W$ follows from the covariance of the action, yielding
        \begin{align}
            \dr \mathcal J_W &= \frac{1}{2 \pi \rmi \c} \left[ \doldr \Omega \wedge \tr \left( \sixdfield \wedge L_W \sixdfield \right) - \Omega \wedge \tr \left( 2 L_W \sixdfield \wedge \antiholocurv \right) \right] \nn \\
            &\simeq \frac{1}{2 \pi \rmi \c} \doldr \Omega \wedge \tr \left( \sixdfield \wedge L_W \sixdfield \right) \simeq0  \, , 
        \end{align}
 in which we reuse the argument from proposition \ref{prop:hCS symplectic two-form} to show that, upon integrating over any $\Xi$, this vanishes for the defect configurations under consideration.

        Although guaranteed by construction, we feel it is still useful to show that $H_W$ is a Hamiltonian function for $\mathscr{H}_W$. 
        To this end we introduce $F = \dr \mathcal{A} + \mathcal{A}\wedge \mathcal{A}$, whose $(0,2)$ part is $\antiholocurv$ and in terms of which the equations of motion are $\Omega \wedge F \simeq 0$. 
        When contracted with $W$, the on-shell and pole conditions give, respectively
        \begin{align}
            \iota_W \Omega \wedge F &\simeq  \Omega \wedge \iota_WF  \, , \\
            \iota_W \Omega \wedge  \dr (\sixdfield \wedge \varsixdfield )  &= - \dr \Omega \wedge  \iota_W( \sixdfield \wedge  \varsixdfield)  + \dr ( \iota_W \Omega \wedge  \sixdfield \wedge  \varsixdfield )\, , 
        \end{align} 
        having used $L_W \Omega = 0$ in the second of these equations. 
        The algebra then proceeds, assuming that there are no boundary contributions to $\Sigma_5$, 
        \begin{align}
            -\delta \mathcal H_W &=  \frac{1}{2 \pi \rmi \c} \sigintwpb \left( \iota_W \Omega \wedge \tr (2 F \wedge \varsixdfield - \dr ( \sixdfield \wedge \varsixdfield) ) + \bar{\partial} \Omega \wedge \tr\left(\delta \mathcal{A}   \iota_{W} \sixdfield  +  \sixdfield   \iota_{W} \varsixdfield  \right) \right) \nn \\  
            &\simeq  \frac{2}{2 \pi \rmi \c} \sigintwpb \left( \Omega \wedge \tr (  \iota_W F  \wedge \varsixdfield  )  + (\dr \Omega) \wedge\tr  ( \iota_W \sixdfield \varsixdfield) \right) \nn \\ 
            & =  \frac{2}{2 \pi \rmi \c} \sigintwpb \left( \Omega \wedge \tr ( \iota_W F  \wedge \varsixdfield  + \dr( \iota_W \sixdfield ) \wedge \varsixdfield  + \iota_W\sixdfield \dr \varsixdfield) \right) \nn \\  
            &=  \frac{2}{2 \pi \rmi \c} \sigintwpb \left( \Omega \wedge \tr (  L_W \sixdfield \wedge \varsixdfield   +  \iota_W \sixdfield \Dsixd\varsixdfield) \right) \nn \\  
            &\simeq \frac{2}{2 \pi \rmi \c} \sigintwpb \left( \Omega \wedge \tr ( L_W \sixdfield \wedge \varsixdfield ) \right) = \omega(\mathscr H_W) \, , 
        \end{align}  
        verifying our claim. 
    \end{proof}
\end{theo} 

\begin{propo} 
    The Poisson bracket of the Hamiltonians $H_W$ and $H_{W'}$ is a Lie homomorphism  
    \begin{equation}
        \{ H_W , H_{W'} \} =  H_{[W,W']} \, . 
    \end{equation} 
    \begin{proof}
    Noting that 
 $$
 \{ H_W , H_{W'} \} = - \omega(\mathscr H_W,\mathscr H_{W'} ) = -\frac{2}{2 \pi \rmi \c} \sigintwpb ( \Omega \wedge \tr\left(L_W \sixdfield \wedge L_{W'} \sixdfield \right) )
 $$
we have a Lie homomorphism
 $$
 H_{[W,W']} -  \{ H_W , H_{W'} \} =  \int_{\Sigma_5} \iota^* \left[ \iota_{W'} \dr J_W - \iota_W \dr J_{W'} \right]  \simeq 0 \, . 
 $$
    \end{proof}
\end{propo}

\noindent
\textbf{$\hCS$ Gauge Symmetries and Improper Charges} 

\begin{propo} \label{prop:external_moment} 
    Let $\epsilon$ be an element of $\mathfrak G$. 
    A gauge transformation of $\sixdfield$ with parameter $\epsilon$ is generated by the vector field 
    \begin{equation}
        \mathscr Q_\epsilon = \int \textup{vol}_{\PTE} \; \Dsixd_\alpha \epsilon \frac{\delta}{\varsixdfield_\alpha} \, , 
    \end{equation}
    and the action of $\mathscr Q_\epsilon$ is Hamiltonian, $\omega (\mathscr Q_\epsilon) = - \delta \mathcal Q[\epsilon]$, with moment map
    \begin{equation}
        \mathcal Q\simeq -\frac{2}{2 \pi \rmi \c} \doldr \Omega \wedge \sixdfield \, , 
    \end{equation} 
    and pairing $\mathcal Q[\epsilon] = \int_\Sigma \pullback  \tr(\epsilon \mathcal Q)$. 
    \begin{proof}

        A short calculation produces $\delta_{\mathscr Q_\epsilon} \sixdfield = \Dsixd \epsilon$, demonstrating that $\mathscr Q_\epsilon$ does indeed generate infinitesimal gauge transformations. 
        That the action of $\mathscr Q_\epsilon$ is Hamiltonian with the stated moment map follows from 
        \begin{align}
            \omega (\mathscr Q_\epsilon) &= \frac{2}{2 \pi \rmi \c} \sigintwpb \left( \Omega \wedge \tr (\Dsixd \epsilon \wedge \varsixdfield ) \right) \nn \\
            &= \frac{2}{2 \pi \rmi \c} \sigintwpb \left( \doldr \Omega \wedge \tr (\epsilon \varsixdfield) - \Omega \wedge \text{tr} (\epsilon \Dsixd \varsixdfield )\right) \nn \\
            &\simeq \delta \left(\frac{2}{2 \pi \rmi \c} \sigintwpb \left( \doldr \Omega \wedge \tr ( \epsilon \sixdfield ) \right) \right) \, , 
        \end{align}
        where in the second equality we have integrated by parts twice and used the symmetry of the trace, and in the final one, imposed the equations of motion for $\varsixdfield$. 
    \end{proof}
\end{propo} 
\begin{rem}
    Generically, the $\mathscr Q[ \epsilon]$ generate improper transformations, encoding physical symmetries of the theory. 
    However, any given defect configuration allows for a subclass of gauge parameters, $\epsilon$, determined on a case-by-case basis, whose Hamiltonian functions $\mathcal Q[\epsilon]$ vanish identically. 
    Their associated vector fields produce proper gauge transformations, i.e. true redundancies of the theory. 
\end{rem}

Gauge invariance of the action requires that $\doldr \epsilon$ satisfies the defect conditions of $\sixdfield$ as this ensures eq. \eqref{eq:inf-gauge-transformation-of-action} vanishes. Furthermore, preservation of the boundary conditions requires that $\Dsixd \epsilon$, and therefore also $[\sixdfield,\epsilon]$, satisfy said conditions. 
Hence, we have the following: 

\begin{propo} The charge, $\mathcal Q[\epsilon]$, of an improper gauge transformation has a conserved current $K_\epsilon = \tr (\epsilon \mathcal Q)$. 
    \begin{proof}
        A short calculation using that $\Omega \wedge \antiholocurv \simeq 0$ implies $\antiholocurv \simeq 0$ at the polar divisor of $\Omega$ produces 
        \begin{align}
            \dr K_{\epsilon} &= - \frac{2}{2 \pi \rmi \c} \doldr \Omega \wedge \tr (\doldr \epsilon \wedge \sixdfield + \epsilon \doldr \sixdfield) \nn \\
            &\simeq - \frac{2}{2 \pi \rmi \c} \doldr \Omega \wedge \tr (\doldr \epsilon \wedge \sixdfield - \tfrac{1}{2}\sixdfield \wedge [\sixdfield , \epsilon]) \, . 
        \end{align}  
        Again, we can reuse the argument from proposition \ref{prop:hCS symplectic two-form} to show that, upon integrating over any $\Xi$, this vanishes for the defect configurations under consideration. 
        
    \end{proof}
\end{propo}

\begin{propo}\label{prop:Poisson_algebra_of_improper_charges} The improper charges satisfy the Poisson algebra 
    \begin{equation}
        \{ \mathcal Q[\epsilon], \mathcal Q[\eta] \} = - \mathcal Q[[\epsilon,\eta]] + c(\epsilon,\eta) \, , \label{eq: improper charges PB}
    \end{equation}
    with central extension
    \begin{equation}
        c(\epsilon,\eta) = \frac{2}{2 \pi \rmi \c} \sigintwpb \left( \doldr \Omega \wedge \tr (\doldr \epsilon \eta) \right) \, . 
    \end{equation}
    \begin{proof}
        Using the definition of the Poisson bracket and the action of $\mathscr Q_\epsilon$ on $\sixdfield$ we find
        \begin{align}
            \{ Q[\epsilon], Q[\eta] \} &= \frac{2}{2 \pi \rmi \c} \sigintwpb \left( \doldr \Omega \wedge \tr ( \eta \delta_{\mathscr Q_{\epsilon}} \sixdfield ) \right) =- \mathcal Q[[\epsilon,\eta]] + c(\epsilon,\eta) \, , 
        \end{align}
        where in the second equality, we use the symmetry of the trace. 
        That this bracket satisfies the Jacobi identity is easily verified from repeated uses of eq. \eqref{eq: improper charges PB}, which give
        \begin{equation}
            \{ \mathcal Q[\epsilon_1], \{ \mathcal Q[\epsilon_2], \mathcal Q[\epsilon_3] \} \} = Q[[\epsilon_1,[\epsilon_2,\epsilon_3]]] - c(\epsilon_1,[\epsilon_2,\epsilon_3]) \, . 
        \end{equation}
        Thus, after using the Lie algebra Jacobi identity for $\gaugealgebra$ on the test functions, we find a vanishing Jacobiator
        \begin{align}
            \{ \mathcal Q[\epsilon_1], \{ \mathcal Q[\epsilon_2], \mathcal Q[\epsilon_3] \} \}_{\circlearrowleft} &= - c(\epsilon_1,[\epsilon_2,\epsilon_3]) - c(\epsilon_2,[\epsilon_3,\epsilon_1]) - c(\epsilon_3,[\epsilon_1,\epsilon_2]) \nn \\
            &= - \frac{2}{2 \pi \rmi \c} \sigintwpb \left( \doldr \Omega \wedge \doldr \tr \left( \epsilon_1 [\epsilon_2, \epsilon_3] \right) \right) = 0 \, .
        \end{align} 
    \end{proof}
\end{propo} 

\begin{propo}
    Let $\mathcal{H}_W$ be the Hamiltonian function associated with the action of $W$, and $\mathcal Q[\epsilon]$ an improper charge. 
    The Poisson bracket between $\mathcal{H}_W$ and $\mathcal Q[\epsilon]$ is: 
    \begin{equation}
        \{ \mathcal{H}_W, \mathcal Q[\epsilon] \} = \mathcal Q[L_W \epsilon] \, . 
    \end{equation} 
    \begin{proof} 
        The necessary computation proceeds as follows
        \begin{align}
            \{ \mathcal{H}_W, \mathcal Q[\epsilon] \} &= - \omega(\mathscr H_W, \mathscr Q_\epsilon ) = - \frac{2}{2 \pi \rmi \c} \sigintwpb \left( \Omega \wedge \tr ( L_W \sixdfield \wedge \Dsixd \epsilon ) \right) \simeq \frac{2}{2 \pi \rmi \c} \sigintwpb \left( \doldr \Omega \wedge \tr ( L_W \sixdfield \epsilon ) \right) \nn \\
            &=   - \frac{2}{2 \pi \rmi \c} \sigintwpb \left( \doldr \Omega \wedge \tr (\sixdfield L_W \epsilon ) \right) \simeq \mathcal Q[L_W \epsilon] \, .
        \end{align} 
        In the first equality, we use the fact that $\mathcal{H}_W$ is Hamiltonian for $\mathscr H_W$; in the third, that the $W$-Lie derivative of $\Omega \wedge \antiholocurv \simeq 0$ implies $\Omega \wedge \Dsixd L_W \sixdfield \simeq 0$ due to $L_W \Omega = 0$ and that wedge products with $\Omega$ annihilate forms with non-trivial holomorphic grading; in the fourth, we perform an integration by parts in $L_W$, after which we again use $L_W \Omega = 0$ and drop the resulting boundary term, under the assumption that boundary conditions force it to vanish; and finally, $i^*\dr K_\epsilon=0$ as $\dr K_\epsilon$ is a six-form. 

    We can directly verify the Jacobiator 
\begin{align}
   \{\mathcal{H}_W , \{ \mathcal Q[\epsilon], \mathcal{Q}[\eta] \} \}_{\circlearrowleft}  &=\{ \mathcal{H}_W , -\mathcal{Q}[[\epsilon ,\eta]]+ c(\epsilon, \eta) \}  + \{ \mathcal{Q}[\eta] , \mathcal{Q}[L_W \epsilon]\} -  \{ \mathcal{Q}[{\epsilon }], \mathcal{Q}[{L_W \eta}]\}  \nonumber \\
  &=  -\mathcal{Q}[L_W( [\epsilon,\eta]) ] - \mathcal{Q}[[\eta, L_W \epsilon]]  + c( \eta, L_W \epsilon ) + \mathcal{Q}[[\epsilon, L_W \eta ]]  - c(  \epsilon,  L_W \eta   ) \nonumber \\
  &= - \frac{2}{2 \pi \rmi \c} \sigintwpb( L_W \left( \dr \Omega \wedge \tr( \eta \dr \epsilon)  \right) ) \nonumber  \\
  &=- \frac{2}{2 \pi \rmi \c}  \sigintwpb( L_W \left( \dr \Omega \wedge \tr( \eta  \Dsixd \epsilon -[\epsilon,\eta] A )  \right) ) \nonumber  \\  
        &= \sigintwpb( L_W \left( \delta_{\epsilon} K_\eta - K_{[\epsilon,\eta]} \right) )
\end{align} 
  and indeed the on-shell conservation requirement of $\dr K_\epsilon \simeq 0$ ensures that the integrand is a total derivative and the Jacobi identity holds .  

The Jacobi identity for two Hamiltonians, $\mathcal{H}_W$ and $\mathcal{H}_{W'}$, and one charge, $ \mathcal Q[\epsilon]$,  is automatic given the linearity of dependence on the transformation parameter 
\begin{align}
    \{\mathcal{H}_W , \{ \mathcal{H}_{W'}, \mathcal Q[\epsilon]  \} \}_{\circlearrowleft}  &=  \{ \mathcal{H}_W , \mathcal{Q}[L_{W'} \epsilon]\} + \{ \mathcal{Q}[\epsilon], \mathcal{H}_{[W,{W'}]} \} - \{ \mathcal{H}_{W'} , \mathcal{Q}[L_W \epsilon]\} \nonumber \\
    &= \mathcal{Q}[L_W L_{W'} \epsilon] - \mathcal{Q}[L_{[W, {W'}]}\epsilon] - \mathcal{Q}[L_{W'} L_W \epsilon] = 0 \, . 
\end{align}
    \end{proof}
\end{propo}
 

\subsection{St\"uckelberg Parametrisation}\label{subsec:Edge Modes}
 
To proceed to the symplectic phase space, one could consider implementing the reduction of the above symplectic structures by the full proper gauge symmetry, consisting of both bulk gauge transformations, and any residual proper transformations supported on the polar divisor.   Since all bulk degrees of freedom will be gauge trivial in this picture one anticipates that physical dynamics are supported only on the polar divisor encoded in a set of edge modes. 

To expose the edge modes we choose instead to invoke a St\"uckelberg parametrisation as per proposition \ref{prop: edge modes} of the gauge field
\begin{equation}
    \label{eq:edgemodes}
    \sixdfield = {}^{\hat{g}}\!\!\sixdfield^\prime \equiv \hat{g}^{-1} \sixdfield^\prime \hat{g} + \hat{g}^{-1} \bar{\partial} \hat{g} \, . 
\end{equation}
This has a redundancy sourced by {\em internal} gauge transformations
\begin{equation} \label{eq:internalgt}
    \sixdfield^\prime \mapsto  {}^{\check{h}}\!\!\sixdfield^\prime = \check{h}^{-1} \sixdfield^\prime \check{h} + \check{h}^{-1}\bar{\partial} \check{h} \,,  \qquad \hat{g} \mapsto \check{h}^{-1}\hat{g} \, ,
\end{equation}
that leave the original gauge field $\sixdfield$ invariant.  
We choose to partially fix this (or if one prefers consider a restricted  St\"uckelberg parametrisation from the outset)  by setting $\sixdfield'_0 = 0$, preservation of which requires that any residual transformations satisfy $\doldr_0 \check h = 0$, meaning that $\check h$ is constant on $\remsph$.   We denote by $\mathcal{H}$ the group of these internal St\"uckelberg  gauge transformations.

\begin{rem}
    By doing this St\"uckelberg procedure we will explicitly show that the presymplectic form has support only on the polar divisor. Bulk (i.e those with support away from the polar divisor) external gauge transforms, which generically furnish $\mathcal{G}_0$,  act trivially on the edge mode field content, and thus we can immediately claim the quotient by these to yield a    $\mathscr{Z}/\mathcal G_{\text{bulk}}$.  As remarked previously it can, non-generically, be the case that some portion of the external gauge transformations with support on the polar divisor remain proper;    and a further reduction of these needs to be additionally implemented on a case by case basis.     However the result will still be presymplectic with respect to the internal gauge transformations in $\mathcal{H}$.   We will postpone treatment of the reduction of these until later, which we shall carry out in two ways; first in all generality by means of   Dirac's algorithm and secondly on explicit examples by  directly performing the relevant quotient.  
\end{rem}

Since we are working with on-shell phase space we appeal to the bulk equation of motion, which simply becomes   $\Omega \wedge \doldr_0 \sixdfield'_{\dot a} = 0$.  When combined with the homogeneity of $\sixdfield'$, this requires that 
\begin{equation}
\sixdfield^\prime = \pi^a A^\prime_{a \dot{a}} \bar{e}^{\dot{a}} \, , 
\end{equation} 
where $A^\prime_{a \dot{a}} $ is a four-dimensional $\remsph$-independent field that is self-dual by the remaining equations of motion. 
The boundary conditions imposed on $\sixdfield$ determine $A^\prime$ in terms of the edge modes formed from $\hat{g}$, \emph{i.e.} the evaluation of the $\zeta$-jet  $\hat{g}^{[m]} = \frac{1}{m!} \partial^{m}_\zeta \hat{g}$ at the poles.  This results in a four-dimensional action, with a redundancy generated by the internal gauge transformation.  Typically, this is fixed by imposing conditions on $\hat{g}$ at one of the poles.

For notational convenience in the following we introduce 
\begin{equation}
\sixdcur = \bar{\partial}\hat{g} \hat{g}^{-1} \,  ,  \quad \mathcal{J} = \delta \hat{g} \hat{g}^{-1} \, , \quad  \mathcal{K} =  \hat{g}^{-1}   \delta \hat{g} \, , 
\end{equation}
and note the relation 
\begin{equation} \label{eq:deltarelation}
  \varsixdfield = \hat{g}^{-1 }( \varsixdfield^\prime + \Dsixd^\prime  \mathcal{J}  )\hat{g}  \, , 
\end{equation}
where $\Dsixd^\prime$ is the covariant derivative with respect to $\sixdfield'$. 

\begin{propo}\label{prop:omega_expression1} The  two-form on $\mathscr{Z}/\mathcal G_0$,  presymplectic with respect to $\mathcal{H}$,  is given by 
    \begin{equation}\label{omega_expression1}
        \omega \simeq \frac{1}{2 \pi \rmi \c} \int_{\Sigma_5}  i^*   \left( \bar{\partial} \Omega \wedge \tr(  \mathcal{J} \Dsixd^\prime  \mathcal{J}  + 2 \mathcal{J} \varsixdfield^\prime    )   \right) \, . 
    \end{equation} 
    \begin{proof}
To begin, we substitute eq. \eqref{eq:deltarelation} into the presymplectic density, producing
\begin{align}
    2 \pi \rmi \c \varpi &= \Omega \wedge \tr( \varsixdfield  \wedge \varsixdfield ) \nonumber   \\
    &=    \Omega \wedge \tr( \varsixdfield^\prime \wedge \varsixdfield^\prime + 2 \Dsixd^\prime  \mathcal{J} \wedge  \varsixdfield^\prime +  \Dsixd^\prime  \mathcal{J}    \wedge \Dsixd^\prime  \mathcal{J}  ) \nonumber \\
    & =  \Omega \wedge \tr(  \doldr ( 2 \mathcal{J} \varsixdfield^\prime+ \mathcal{J} \Dsixd^\prime  \mathcal{J} ) - 2 \mathcal{J} \Dsixd^\prime \varsixdfield^\prime   + 2\antiholocurv' \mathcal{J}^2+ \varsixdfield^\prime \wedge \varsixdfield^\prime) \nonumber \\
    & \simeq \Omega \wedge\bar{\partial} \tr(   2   \mathcal{J} \varsixdfield^\prime +  \mathcal{J} \Dsixd^\prime  \mathcal{J}) + \Omega \wedge \tr( \varsixdfield^\prime  \wedge \varsixdfield^\prime) \, 
\end{align}
where in the third equality we have used the product rule, and in the fourth, imposed the equations of motion for $\sixdfield'$ and its variation
\begin{equation}\label{eq:onshell}
    \Omega \wedge  \antiholocurv' = 0 \, , \quad \Omega \wedge \Dsixd^\prime \varsixdfield^\prime = 0 \, . 
\end{equation}  

Since we are demanding that $\Sigma_5$ wraps the $\remsph$ fibre, a non-vanishing five-form on $\Sigma_5$ must contain both real fibre legs, however, by construction $\sixdfield^\prime$, and its tangent variation $\varsixdfield^\prime$, have no antiholomorphic  $\mathbb{CP}^1$ leg and $\iota^*(\Omega \wedge \tr( \varsixdfield^\prime \wedge \varsixdfield^\prime ))= 0 $.   Similar reasoning will be deployed in multiple places and we shall call it the ``no-leg-pull-back'' argument. 
Hence, after integrating and performing an integration by parts we recover eq. \eqref{omega_expression1}

For completeness' sake, we also include a proof that $\omega$ is $\delta$-closed. 
The most elegant method for proving that this is indeed the case is to partially reinstate $\sixdfield$, in terms of which we have
\begin{equation}\label{eq:omega_expression2}
    \omega \simeq \frac{1}{2 \pi \rmi \c} \int_{\Sigma_5}  \iota^*   \left( \bar{\partial} (\Omega) \wedge \tr(  \mathcal{K}  \wedge \varsixdfield  +   \mathcal{J}  \wedge    \varsixdfield^\prime    )   \right) \, .
\end{equation}  
In this form it is easy to verify $\delta \omega = 0$; we simply use the $\delta$-Maurer-Cartan identities $\delta \mathcal{J} =  \mathcal{J}^2$ and $\delta \mathcal{K} = -  \hat g^{-1} \mathcal{J}^2 \hat g$, as well as eq. \eqref{eq:deltarelation} to obtain 
\begin{equation}\label{omega_expression2}
 \delta \omega =  -\frac{1}{2 \pi \rmi \c} \int_{\Sigma_5}  \iota^*   \left( \bar{\partial} \Omega \wedge \tr(     \mathcal{J}^2  \Dsixd'   \mathcal{J} )  \right)  =  - \frac{1}{6 \pi \rmi \c} \int_{\Sigma_5}  \iota^*   \left( \bar{\partial} \Omega \wedge  
\bar{\partial} \tr(     \mathcal{J}^3  \right)  =  0  \, , 
\end{equation}  
in which we recognise the final term as the integral of a total derivative. 
    \end{proof}
\end{propo} 
The internal transformations are infinitesimally generated by vector fields lying in the kernel of $\omega$: 
\begin{lem} Let $\check h = \exp \check \epsilon$ be the generator of an internal transformation as in eq. \eqref{eq:internalgt}, with $\check{\mathscr Q}_{\check \epsilon}$ its corresponding vector field, defined to act by 
\begin{equation}
    \delta_{\check{\mathscr Q}_{\check \epsilon}} \psixdfield = \Dsixd' \check{\epsilon} \, , \qquad \delta_{\check{\mathscr Q}_{\check \epsilon}} \hat g = - \check{\epsilon} \hat g
\end{equation}
These are proper with vanishing moment map. 
    \begin{proof} 
        A short calculation produces a Hamiltonian function for $\check{\mathscr Q}_{\check \epsilon}$
        \begin{equation}
            \check{\mathcal Q}_{\check \epsilon} = \frac{2}{2 \pi \rmi \c} \sigintwpb( \doldr \Omega \wedge \tr(\check \epsilon \sixdfield'))
        \end{equation}
        which guarantees $\mathscr L_{\check{\mathscr Q}_{\check \epsilon}} \omega = 0$ and therefore that the transformation acts by symplectomorphism, preserving the symplectic structure.  
        That these represent proper gauge transformations follows since $\delta \check{\mathcal{Q}}_{\check{\epsilon}}  \simeq 0 $ subject to the same on-shell conditions invoked in the derivation of eq.~\eqref{omega_expression1}.     To see this, one reverses the integration by parts
\begin{align}
      \delta \check{\mathcal{Q}}_{\check{\epsilon}} 
     &= \frac{2}{2 \pi \rmi \c} \sigintwpb ( \Omega  \wedge  \bar{\partial} \tr( \check{\epsilon}\varsixdfield^\prime   ) )\nonumber \\
        &= \frac{2}{2 \pi \rmi \c}  \sigintwpb (  \Omega  \wedge   \tr( \Dsixd^\prime \check{\epsilon} \wedge \varsixdfield^\prime +  \check{\epsilon}  \Dsixd^\prime \varsixdfield^\prime    ) )\nonumber \\ 
         &\simeq \frac{2}{2 \pi \rmi \c} \sigintwpb ( \Omega  \wedge   \tr( \Dsixd' \check{\epsilon} \wedge   \varsixdfield^\prime ) ) = 0
\end{align}
where we have imposed the linearised equations of motion, and observed that the final expression vanishes by the no-leg-pull-back argument since  $\doldr_0 \epsilon = 0$. 
Thus, we see that on shell $\check{\mathcal{Q}}_{\check{\epsilon}} $ is constant on each connected component of field space, and indeed vanishes on the component connected to the affine origin\footnote{Providing indeed that $\sixdfield^\prime = 0$ is contained in the solution space to the equations of motion}.  Thus $ \check{\mathcal{Q}}_{\check{\epsilon}} $ does not contribute any physical charge (although it could provide a topological label for sectors).   
    \end{proof}
\end{lem}

In summary,  we have extended field space by the introduction of a  St\"uckelberg parametrisation.  This yields a presymplectic form on the extended phase space that only depends on the pole-localised edge mode content.    The vectors that generate the internal redundancy in the St\"uckelberg parametrisation are in the kernel of this presymplectic form.  The physical symplectic form must then be obtained by taking the quotient (i.e. fixing) of the orbit of the internal redundancy (subject of course to the similar reduction of any other residual gauge symmetries that may be present). 

In contrast to this, the improper external transformations inherit their action on $(\sixdfield',\hat g)$ from that on $\sixdfield$, where in particular one finds 
\begin{equation}
    \delta_{\mathscr Q_\epsilon} \sixdfield' = 0 \, , \qquad \delta_{\mathscr Q_\epsilon} \hat g = \hat g \epsilon \, . 
\end{equation}
The moment map for this transformation is as before,  with $\sixdfield$ replaced by its St\"uckelberg parametrisation 
\begin{equation}
  \mathcal{Q}_{ \epsilon } = -\frac{2}{2 \pi \rmi \c}  \sigintwpb (\bar{\partial}\Omega \wedge \tr( \epsilon \sixdfield ) )  = -\frac{2}{2 \pi \rmi \c} \sigintwpb(\bar{\partial}\Omega \wedge \tr\left[   \epsilon ( \hat{g}^{-1} \sixdfield^\prime \hat{g} + \hat{g}^{-1} \doldr \hat{g} )  \right]    )
\end{equation}

\begin{propo} Let $W$ be a vector field on $\PTE$ whose lift $\mathscr H_W$ to $\mathscr Z$ generates a spacetime symmetry of $\hCS$.  
The Hamiltonian function $\mathcal H_W$ for $\mathscr H_W$ is the sum of three contributions  
\begin{equation} \label{eq:Htwistor}
\begin{aligned}
 \mathcal H_1 &= -\frac{1}{2 \pi \rmi \c} \sigintwpb (\dr \Omega \wedge \tr(\iota_W (\gsix^{-1} \dr \gsix) \sixdfield   + \iota_W \dr \gsix \gsix^{-1} \sixdfield^\prime ))  \, , \quad \mathcal H_2=- \frac{1}{2 \pi \rmi \c} \sigintwpb   ( \iota_W [   \doldr\Omega
\wedge \tr(\sixdfield' \wedge \sixdcur)  ] ) \, , \\
&\hspace{4cm}\mathcal H_{\tiny \textup{WZ}} =    \frac{1}{2 \pi \rmi \c} \sigintwpb ( \iota_W \Omega \wedge L_{WZ}^{\dr}[\hat g] )\, .  
\end{aligned}
\end{equation} 
    \begin{proof} 
        Our first step in this proof is to determine the action of $\mathscr H_W$ on the pair $(\sixdfield',\hat g)$ by substituting eq. \eqref{eq:edgemodes} into $\delta_{\mathscr H_W} \sixdfield = L_W \sixdfield$. 
        When doing so, care must be taken with Lie derivatives of de Rham and Dolbeault derivatives, as they commute through the former but not the latter. 
        With this in mind, one finds
        \begin{equation}
            L_W \sixdcur = \doldr (\iota_W \dr \hat g \hat g^{-1}) + [\iota_W \dr \hat g \hat g^{-1}, \sixdcur] + \left([L_W, \bar{\partial}] \hat g \right)\hat g^{-1}  \, , 
        \end{equation}
        and thus
        \begin{equation}
            \hat g( L_W \sixdfield)\hat g^{-1} = L_W \sixdfield' + \left([L_W, \bar{\partial}] \hat g \right)\hat g^{-1}  + \Dsixd^\prime (\iota_W \dr \hat g \hat g^{-1})   \, . 
        \end{equation}
        As $\hat g$ is a scalar function, it is natural to set $\delta_{\mathscr H_W} \hat g = L_W \hat g$ which thus implies $\iota_{\mathscr H_W} \mathcal J = \iota_W \dr \hat g \hat g^{-1}$. 
        Taking a variation of eq. \eqref{eq:edgemodes} that we then contract with $\mathscr H_W$ gives
        \begin{equation}
            \hat g ( \delta_{\mathscr H_W} \sixdfield ) \hat g^{-1} \equiv  \delta_{\mathscr H_W} \sixdfield' + \Dsixd^\prime (\delta_{\mathscr H_W} \hat g \hat g^{-1} ) \, . 
        \end{equation}
  It follows that 
        \begin{equation}
            \delta_{\mathscr H_W} \sixdfield' = L_W \sixdfield' + \left([L_W, \bar{\partial}] \hat g \right)\hat g^{-1} \, . 
        \end{equation}

Since $\delta_{\mathscr H_W}\sixdfield$ is assumed to be an admissible field variation, the induced variation $\delta_{\mathscr H_W}\sixdfield'$ must be a well-defined variation of the $\sixdfield'$ and in particular be of type $(0,1)$ with no $\mathbb{CP}^1$ antiholomorphic leg. 
When $W$ is a real vector, it generates a biholomorphism, preserving the complex structure, so that $[L_W, \bar{\partial}] \equiv 0$, and therefore the standard tensorial transformation, $\delta_{\mathscr H_W} \sixdfield' = L_W \psixdfield$ is recovered. 
Despite this subtle point, the difference is rendered relatively unimportant since  $\Omega \wedge \left([L_W, \bar{\partial}] \hat g \right)\hat g^{-1} \equiv 0 $.\footnote{That $\Omega \wedge \left([L_W, \bar{\partial}] \hat g \right)\hat g^{-1} \equiv 0 $   follows from taking the Lie derivative of  the trivial $\Omega \wedge \partial \hat g \hat g^{-1} \equiv 0 $, and using that $\Omega$ is Lie invariant. }  
On the locus where $\Omega \neq 0 $ this implies that $\left([L_W, \bar{\partial}] \hat g \right)\hat g^{-1}$ is of type (1,0), and hence, by assuming suitable smoothness, this holds globally. 
Integrability of the complex structure then implies that  $\dr \left([L_W, \bar{\partial}] \hat g \right)\hat g^{-1} \in \Omega^{(2,0)} \oplus \Omega^{(1,1)}$ and consequently $\Omega \wedge \dr \left([L_W, \bar{\partial}] \hat g \right)\hat g^{-1} = 0 $, and also $\dr \Omega \wedge \left([L_W, \bar{\partial}] \hat g \right)\hat g^{-1}  = 0 $.   

To extract the Hamiltonian in terms of edge mode localised data, the expedient route is to first calculate $\delta \mathcal H_W=   - \omega(\mathscr{H}_W) $ from the localised symplectic form of eq.~\eqref{eq:omega_expression2}.  
Using $\delta_{\mathscr H_W} \hat g = W(\hat g)$ we have 
  \begin{equation} 
-2\pi \rmi \c  \delta \mathcal H_W=   \int_{\Sigma_5}   \bar{\partial} (\Omega) \wedge \tr(  \iota_W (\hat g^{-1} \dr \hat g )    \varsixdfield  +   \iota_W \dr \hat g \hat g^{-1}    \varsixdfield^\prime -  \mathcal{K}L_W   \sixdfield  -     \mathcal{J}  L_W \sixdfield^\prime         )    \, . 
\end{equation}  
Our aim is to extract the Hamiltonian by directly integrating this. 
To do so, we employ $L_W \mathcal{J} = \hat g \delta \iota_W (\hat g^{-1} \dr \hat g ) \hat g^{-1}$, $ L_W \mathcal{K} = \hat g^{-1} \delta \iota_W \dr \hat g \hat g^{-1} \hat g  $  and the St\"uckelberg relation to obtain 
  \begin{equation} 
 -2\pi \rmi \c  \delta \mathcal H_W =   \int_{\Sigma_5}  \bar{\partial} (\Omega) \wedge \tr\left(   \delta ( \iota_W (\hat g^{-1} \dr \hat g )      \sixdfield  +   \iota_W \dr \hat g \hat g^{-1}       \sixdfield^\prime )   -  L_W(  \mathcal{K}  \sixdfield  +\mathcal{J}  \sixdfield^\prime )        +\iota_W (\mathcal{J} \dr  (\d \hat g \hat g^{-1}) )  \right) \, . 
\end{equation}   
With the introduction of the canonical three-form 
$$
L_{WZ}^{\dr}[\hat g] = \frac{1}{3} \tr((\hat \d \hat g g^{-1})^3) \, , \quad \dr L_{WZ}^{\dr}[\hat g] = 0 \, ,\quad  \delta L_{WZ}^{\dr}[\hat g] =   \tr( \dr \mathcal{J}  \wedge \dr  (\d \hat g \hat{g}^{-1})) \, ,
$$
we find, after discarding total derivatives and using $L_W\Omega= 0$, that
\begin{equation}
\begin{aligned} 
 -2\pi \rmi \c  \delta \mathcal H_W =&  \int_{\Sigma_5}  \Big(  \dr \Omega \wedge \tr(  \delta ( \iota_W (\hat g^{-1} \dr \hat g ) \sixdfield + \iota_W \dr \hat g \hat g^{-1} \sixdfield^\prime )) \\
  & - \iota_W \Omega  \wedge \delta L_{WZ}^{\dr}[\hat g] + \iota_W [ \doldr\Omega
\wedge  \tr\left( \mathcal{J}\doldr \sixdcur  -\bar{\partial}( \sixdfield' \mathcal{J} + \sixdfield\mathcal{K} )   \right)   ] \Big) \, .
\end{aligned}  
\end{equation}
For the final term we make use of the algebraic identity 
$$
\tr(\delta(\sixdfield' \sixdcur) + \sixdfield \varsixdfield - \sixdfield' \delta\sixdfield' ) \equiv  \tr\left( -\bar{\partial}( \sixdfield' \mathcal{J} + \sixdfield\mathcal{K} ) + \mathcal{J}\doldr \sixdcur +  2 \antiholocurv' \mathcal{J} \right) \, , 
$$
which when wedged against $\doldr\Omega$ is reduced by the  pole condition and equation of motion  to 
$$
\doldr\Omega
\wedge \tr(\delta(\sixdfield' \sixdcur)   - \sixdfield' \delta\sixdfield' ) \simeq  \doldr\Omega
\wedge  \tr\left( -\bar{\partial}( \sixdfield' \mathcal{J} + \sixdfield\mathcal{K} ) + \mathcal{J}\doldr \sixdcur  \right) \, . 
$$ 
We thus have 
\begin{equation}
\begin{aligned} 
 -2\pi \rmi \c  \delta \mathcal H_W =   &\int_{\Sigma_5}  \big(  \dr \Omega \wedge \tr(  \delta ( \iota_W (\hat g^{-1} \dr \hat g ) \sixdfield  +   \iota_W \dr \hat g \hat g^{-1} \sixdfield^\prime ))
  \\
&- \iota_W \Omega \wedge \delta L_{WZ}^{\dr}[\hat g] + \iota_W [   \doldr\Omega
\wedge \tr(\delta(\sixdfield' \sixdcur)   - \sixdfield' \wedge \delta\sixdfield' )  ] \big) \, . 
\end{aligned}   
\end{equation}
The final term,    $\iota_W [   \doldr\Omega \wedge  \tr(\sixdfield' \wedge \delta\sixdfield')]  $, vanishes due to the following brief argument.    If we let $\Psi = \tr(\sixdfield' \wedge \delta\sixdfield')  $, the on-shell condition and the no $\mathbb{CP}^1$ leg condition immediately show that $\Omega \wedge \dr \Psi \simeq 0 $ and hence   $\iota_W( \dr \Omega \wedge \Psi ) \simeq \iota_W \dr (\Omega \wedge \Psi)  =  L_W(\Omega \wedge \Psi) + \dr(\dots)  =  (\Omega \wedge L_W\Psi) + \dr(\dots)$.    Although the term  $\Omega \wedge L_W\Psi$ need not vanish as an ambient form, the no-leg-pull-back condition ensures it does vanish on $\Sigma_5$.    
We thus find eq. \eqref{eq:Htwistor}. 
    \end{proof}
\end{propo}

\section{Poisson Structures on $\Sigma_3$} \label{sec:Poisson_structures}

In the previous section we performed the covariant phase space analysis of $\hCS$ and, via a St{\"u}ckelberg parametrisation, specialised to the case of hypersurfaces $i: \Sigma_5 \hookrightarrow \PTE$ wrapping $\remsph$. 
In this section we develop this line of reasoning further, by localising the symplectic structure in eq. \eqref{omega_expression1} onto the defects located at $\Omega$'s poles. 
Having done so, we then compute the resulting Poisson algebra, from which we find a four-dimensional `Meta-Takiff algebra' and Maillet bracket \eqref{eq:4dMaillet}. 
We conclude this section with a proof that this algebra reduces to its two-dimensional counterpart upon symmetry reduction. 

 \subsection{Pulling Back to Minitwistor Correspondence Space } \label{subsec: Pulling back to MT}
 
 In this subsection, we specialise to the hypersurfaces $i: \Sigma_5 \hookrightarrow \PTE$ that wrap $\remsph$ and thus satisfy $q(\Sigma_5) = \Sigma_3\cong \mathbb{R}^3$.  As described in \S \ref{sec:PTandMT}, $\Sigma_3$ is a hyperplane transverse to the flow generated by a translation vector $V = V^{a \dot{a}} \partial_{a\dot{a}}$ with adapted  Euclidean time coordinate $t$.  We coordinatise $\Sigma_3$ by the symmetric spinor $y^{ab}$, or equivalently its vectorisation $\bm y$. This choice of foliation seeds a $3+1$ decomposition $A = A_{a\dot{a}} \dd x^{a \dot{a}} \rightarrow (\bm{a} , A_t)$ defined by pull-back of $i: \Sigma_3 \hookrightarrow \mathbb{R}^4$ and contraction with $V$
\begin{equation}
    \pullback  A = \bm{a} \cdot \dr \bm{y} \, , \quad  \iota_V A = A_t \, . 
\end{equation}
We denote the derivative operator on $\Sigma_3$ by $\bm{\nabla}$ and use $\bm{D} = \bm{\nabla} + \bm{a}$ to denote the corresponding connection. 

We now turn to $\Sigma_5$, which is viewed as the hypersurface at fixed $t$ transverse to the real lift of $V \in \Gamma(T \mathbb{R}^4)$ to $\VRsix\in \Gamma( T \PTE)$.  Under the pull-back of $\hat{i}: \Sigma_5 \hookrightarrow \PTE$ and the contraction of $\VRsix $ we have that the  $\sixdfield = \pi^a A_{a\dot{a}} \bar{e}^{\dot{a}} + \sixdfield_{0} \bar{e}^0  $ obeys
\begin{equation}
   \hat{i}^* \sixdfield = - \rmi (\iota_{\VRsix} \sixdfield ) \alpha + \sixdfield_{0} \bar{\eta}^{0}  +  \bm{q}\cdot \bm{a}   \bar{\eta}^{1} \, , \quad  \iota_{\VRsix} \sixdfield = \frac{\rmi}{2} \left(\bm{n}\cdot \bm{a} - \rmi A_t  \right) \, . 
\end{equation}
Pull-backs of scalar quantities to $\Sigma_5$, which correspond to evaluation at fixed Euclidean time $t$, will henceforth be implicit.  This decomposition makes manifest the CR structure induced on $\Sigma_5$, described in \eqref{eq:coframe PN space}. Here $\alpha$ is the contact one-form, whose associated Reeb vector field $U$ determines a distinguished direction within $\Sigma_3$.  
 In particular, the component of the four-dimensional connection along this direction is $A_\tau=\bm n \cdot\bm a  $.  

We emphasise that the above parametrisation and decompositions hold for any six-dimensional $(0,1)$ form, but in general the resultant $(\bm a , A_t)$   retain unconstrained dependence on $\zeta$.   This is the case for both the original $\hCS$ gauge field $\sixdfield$ and for the Maurer-Cartan $\bar{\partial} \hat{g} \hat{g}^{-1}$  form of the edge mode $\hat{g} $ for which we write $\hat{R}_{a\dot{a}} = \partial_{a\dot{a}} \hat{g} \hat{g}^{-1}  = (\hat{\bm{r}}, \hat{R}_t) $.   The St\"uckelberg gauge field $\psixdfield$, however, is the (0,1) twistorial-lift of a four-dimensional gauge field $A' \rightarrow ( \bm a', A'_t) $ for which $\bm{a}'$ and $A'_t$ are $\zeta$-independent.  These objects are    
 related via
$$
 (\hat{g} \bm{a} \hat{g}^{-1} , \hat{g}A_t \hat{g}^{-1}    )  = ( \bm{a}' + \bm{r}, A_t' + R_t )\, . 
$$
For these primed fields, the combination $\bm{q}\cdot \bm{a}' $ will play a significant role, having already appeared in the construction of the Lax representation of ASDYM. 
With this in mind, we introduce specific notation 
\begin{equation}
  \nabla_\zeta =  \bm{q}_\zeta \cdot \bm{\nabla} \, , \quad  \mathscr{A}_\zeta  = \bm{q}_\zeta \cdot \bm{a}' \, , \quad  \mathscr{D}_\zeta = \nabla_\zeta + [\mathscr{A}_\zeta , ~ ]\, .   
\end{equation}
Our goal now is to evaluate explicitly the pull-backs of various quantities to $\Sigma_5$ such that the broad approach to localisation of proposition \ref{prop: defect integrals} can be deployed.     The meromorphic differential, and its derivatives and contractions pull-back as 
\begin{equation}
    \hat{i}^* \Omega =     \phi(\zeta)  \alpha \wedge  (\bm{q} \cdot \dr \bm{y} )  \wedge \dr \zeta    \, , \quad  \hat{i}^*   \iota_V \Omega=-  \rmi \phi(\zeta)   (\bm{q} \cdot \dr \bm{y} )  \wedge \dr \zeta  
\end{equation}
\begin{equation} 
  \hat{i}^*  \bar{\partial} \Omega =  - \partial_{\bar{\zeta}}\phi(\zeta)  \alpha \wedge  (\bm{q} \cdot \dr \bm{y} )  \wedge \dr \zeta \wedge \dr \bar{\zeta} \, , \quad   \hat{i}^*   \bar{\partial}\iota_V \Omega=    - \rmi  \partial_{\bar{\zeta}}\phi(\zeta)  (\bm{q} \cdot \dr \bm{y} )  \wedge \dr \zeta \wedge \dr \bar{\zeta}  \, .
\end{equation}
 For arbitrary$(0,1)$-forms   $  \bar{\mathcal{A}} $ ,   $  \bar{\mathcal{B}} $, we then have useful computational identities    
\begin{equation}\label{eq:pull-back_identity_1}
      \hat{i}^*  \left(   \bar{\partial} \Omega \wedge \sixdfield  \right)  = \rmi\, \bm{q}\cdot \bm{a} \,   \mu_5 \, ,    \, \quad \mu_5 =\partial_{\bar{\zeta}}\phi(\zeta)  \dr^3 y  \wedge \dr \zeta \wedge \dr \bar{\zeta}  \,  .  
\end{equation}
\begin{equation}\label{eq:pullbacl_identity_2}
   \ \hat{i}^* \iota_V \left[ \bar{\partial} \Omega \wedge \tr(\bar{\mathcal{A}} \wedge \bar{\mathcal{B}} ) \right] = \rmi\, \mu_5 \, \bm{q} \cdot \tr( \bm{a}\times\bm{b} - \bm{a} B_t +  \bm{b} A_t ) 
\end{equation}

Applying these decompositions and identities to the edge mode localised symplectic form gives 
\begin{equation} 
\omega =  \frac{1}{2 \pi \rmi \c}   \int_{\Sigma_5}  \bar{\partial}  \Omega \wedge \tr(  \mathcal{J}     \Dsixd^\prime  \mathcal{J}  + 2 \mathcal{J}     \delta \sixdfield^\prime    ) =  \frac{1}{2 \pi \c}   \int_{\Sigma_5} \mu_5~ \tr (  \mathcal{J} \mathscr{D}_\zeta\mathcal{J}  + 2 \mathcal{J} \delta \mathscr{A}_\zeta)    \, . 
\end{equation}  
Likewise the moment map associated to the (generically) improper external gauge transformations is given by  
\begin{equation}\label{eq:pulled_back_charge}
   \mathcal{Q}[\epsilon] = -\frac{1}{\pi \c} \int_{\Sigma_5} \mu_5 \bm{q}\cdot  \tr \left(\epsilon  \bm{a}     \right) 
\end{equation}

For the Hamiltonian associated to the $\Sigma$ normal vector $V$ the three constituents yield 
\begin{equation}\label{eq:Ham_terms_6d}
    \begin{aligned}
        \mathcal -2\pi \rmi \c H_1 &=     \rmi   \int_{\Sigma_5} \mu_5 ~ \bm{q}\cdot  \tr \left(   (2 \bm{a}' +  \hat{\bm{r}}) \hat{R}_t   \right)  \\ 
          \mathcal -2\pi \rmi \c H_2 &=  \rmi   \int_{\Sigma_5} \mu_5\,  \bm{q} \cdot \tr \left(\bm{a}' \times  \hat{\bm{r}} -\bm{a}' \hat{R}_t + \hat{\bm{r}} A'_t  \right)   \\ 
          \mathcal -2\pi \rmi \c H_{\text{WZ}} &=  -  \int_{\Sigma_6 }  \dr ( \iota_V \Omega \wedge   L_{WZ}^{\dr}[\hat{g}]  ) =    -  \int_{I_s\times \Sigma_5  }   ( \dr   \iota_V \Omega) \wedge  \tr(\partial_s \gsix \gsix ^{-1} \dr s \wedge  \dr \gsix  \gsix ^{-1} \wedge \dr \gsix  \gsix ^{-1}  ) \\ 
 &=    \rmi  \int_{ I_s\times \Sigma_5   }  \partial_{\bar{\zeta}} \phi \dr \zeta \wedge \dr \bar{\zeta}     \wedge (\bm{q}\cdot \dr \bm{y})   \tr(\partial_s\gsix  \gsix ^{-1} \dr s \wedge  \hat{r} \wedge \hat{r}   ) \, . 
    \end{aligned}
\end{equation}
 These explicit formulae are of direct utility when discussing specific examples, as we do in \S \ref{sec:examples}.

\subsection{Defect Symplectic Forms and   the Meta-Takiff Algebra  }  

We are now in a position to leverage the defect localisation of proposition \ref{prop: defect integrals}.  This will allow us to express the full symplectic form as a sum over defect-localised contributions. To achieve this, we define the partial fraction expansions
\begin{equation}   
\Gamma( y,\zeta)
 =\phi(\zeta) \mathscr{A}_\zeta(  y)
=\sum_i\sum_{m=0}^{n_i-1}
\frac{\Gamma_i^{[m]}( y)}
{(\zeta-\zeta_i)^{m+1}} \, , \quad 
\phi(\zeta) \nabla_\zeta
 =\sum_i\sum_{m=0}^{n_i-1}
\frac{\nabla_i^{[m]}}
{(\zeta-\zeta_i)^{m+1}}\, .
\end{equation} 
On a case-by-case basis, the defect conditions determine $\Gamma_i^{[m]}$ in terms of the $\zeta$-jets of $\hat g$, \textit{i.e.} $\tfrac{1}{m!} \partial_\zeta^m \hat g|_{\zeta = \zeta_i}$. 
However, we will not impose the resulting relations, and instead remain agnostic to ensure we obtain a general statement that holds in a theory-independent fashion. 

\begin{propo}\label{prop:defect_form}
    The (pre-)symplectic form can be expressed as a sum of defect contributions 
\begin{equation}
    \omega = \sum_i \omega_i =  \frac{1}{  \rmi \c}     \sum_{i} \int_{\Sigma_3}  \dr^{3}y  \sum_{k=0}^{n_i-1}\tr \left( \sum_{l=0}^k   \mathcal{J}_i^{[l]} D_i^{[k]}   \mathcal{J}_i^{[k-l]}    +  2 \mathcal{J}_i^{[k]} \delta\Gamma_i^{[k]}     \right)  
\end{equation}
where $D_i^{[k]} = \nabla_i^{[k]}  + [  \Gamma_i^{[k]}, \, \bullet \,] $ and
\begin{equation}
    \mathcal J_i^{[m]}
=\left.
\frac{1}{m!}\partial_\zeta^m\mathcal J
\right|_{\zeta=\zeta_i},
\qquad m=0,\ldots,n_i-1 \, . 
\end{equation}
Moreover, each $\omega_i$ is independently $\delta$-closed. 
\end{propo}
\begin{proof}

This is an application of the general results of prop \ref{prop: defect integrals} whose implementation we detail here.  For a general meromorphic function $\phi(\zeta)$ with poles of order $n_i$ at distinct points $\zeta_i$, we isolate the regular non-vanishing factor at each pole $\phi_i(\zeta) =  (\zeta -\zeta_i)^{n_i}\phi(\zeta)$, and thus we have
\begin{align}
    \begin{aligned} 
   \omega &= \frac{1}{2\pi \c } \frac{2}{\rmi}  \int_{\Sigma_3} \dr^3 y \, \int_{\remsph} \dr^2 \zeta\, \partial_{\bar{\zeta} } \phi(\zeta)    \, \tr \left(
\mathcal J \mathscr{D}_\zeta \mathcal J
+2\mathcal J\delta \mathscr{A}_\zeta 
\right)  \\ 
  &= \sum_i \frac{1}{2\pi \c } \frac{2}{\rmi}  \int_{\Sigma_3} \dr^3 y \, \int_{\remsph} \dr^2 \zeta\,\partial_{\bar{\zeta} }\left( \frac{1}{(\zeta - \zeta_i)^{n_i}}  \right)  \phi_i(\zeta)  \, \tr \left(
\mathcal J \mathscr{D}_\zeta \mathcal J
+2\mathcal J\delta \mathscr{A}_\zeta 
\right)  \\ 
  &= \sum_i \frac{1}{2\pi \c } \frac{2\pi}{\rmi}  \int_{\Sigma_3} \dr^3 y \, \frac{1}{(n_i-1)!}
\partial_\zeta^{n_i-1}
\left(  \phi_i(\zeta)  \, \tr \left(
\mathcal J \mathscr{D}_\zeta \mathcal J
+2\mathcal J\delta \mathscr{A}_\zeta 
\right) \right)\Big\vert_{\zeta=\zeta_i}  
\end{aligned}
 \end{align}
The evaluation of the required residue follows as 
 \begin{equation}
     \begin{aligned}
 &  \frac{1}{(n_i-1)!}
\partial_\zeta^{n_i-1}  (\mathcal J  \phi_i(\zeta) \delta \mathscr{A}_\zeta )\vert_{\zeta=\zeta_i} = \sum_{k=0}^{n_i-1} \frac{1}{k!} \frac{1}{(n_i-1-k)! }   \partial_\zeta^k \mathcal J   \partial_\zeta^{n_i-1-k} ( \phi_i(\zeta)  \delta \mathscr{A}_\zeta )   \vert_{\zeta=\zeta_i}   \\ 
&=\sum_{k=0}^{n_i-1}  \mathcal{J}_i^{[k]}  \frac{1}{(n_i-1-k)! }  \partial_\zeta^{n_i-1-k} (  (\zeta - \zeta_i)^{n_i }  \delta \Gamma(y, \zeta)   )   \vert_{\zeta=\zeta_i} 
 \\
&=\sum_{k=0}^{n_i-1}  \mathcal{J}_i^{[k]}  \frac{1}{(n_i-1-k)! }  \partial_\zeta^{n_i-1-k} (  (\zeta - \zeta_i)^{n_i } \sum_{j}  \sum_{l_j=0}^{n_j-1 }  \frac{1}{(\zeta- \zeta_j)^{l_j+1}} \delta\Gamma_j^{[l_j]}  )     \vert_{\zeta=\zeta_i}  \\ 
&=\sum_{k=0}^{n_i-1}  \mathcal{J}_i^{[k]}  \frac{1}{(n_i-1-k)! }( \partial_\zeta^{n_i-1-k} (  \sum_{l_i=k}^{n_i -1 }  (\zeta - \zeta_i)^{n_i - l_i -1 }  \delta\Gamma_i^{[l_i]}  ) )   \vert_{\zeta=\zeta_i}  \\
&= \sum_{k=0}^{n_i-1}  \mathcal{J}_i^{[k]} \delta\Gamma_i^{[k]}  \, . 
\end{aligned}
 \end{equation}
 For identical reasons we have, 
 \begin{equation}
     \frac{1}{(n_i-1)!}
\partial_\zeta^{n_i-1}
\phi_i(\zeta) 
\tr\left(
\mathcal J  \mathscr{D}_\zeta \mathcal J  \right)   \vert_{\zeta=\zeta_i}  =  \sum_{k=0}^{n_i-1}\sum_{l=0}^k  \tr\left( \mathcal{J}_i^{[l]}  \left( \nabla_i^{[k]}  \mathcal{J}_i^{[k-l]}  + [ \Gamma_i^{[k]},  \mathcal{J}_i^{[k-l]}  ]  \right)   \right) \, , 
 \end{equation}
 thus determining the form of $\omega_i$.    

 To establish the closure of $\omega_i$, we note the Maurer-Cartan identity $\delta \mathcal{J} = \mathcal{J}^2$  descends to an action on the jets 
 $$
 \delta \mathcal{J}_i^{[k]} = \sum_{l=0}^k   \mathcal{J}_i^{[l]}  \mathcal{J}_i^{[k-l ]} \, ,
 $$
enabling the simplification 
 \begin{equation}
 \omega_i =  \frac{1}{\rmi \c}  \int_{\Sigma_3}  \dr^{3}y   \sum_{k=0}^{n_i-1}\tr\left( \sum_{l=0}^k   \mathcal{J}_i^{[l]} \nabla_i^{[k]}   \mathcal{J}_i^{[k-l]}    -2 \delta(  \mathcal{J}_i^{[k]} \Gamma_i^{[k]} )    \right)  \, .
\end{equation}
Therefore, we have 
 \begin{equation}
 \delta \omega_i =   \frac{1}{\rmi \c}      \int_{\Sigma_3}  \dr^{3}y   \sum_{k=0}^{n_i-1} \sum_{l=0}^k  \tr\left(  \sum_{m=0}^l  \mathcal{J}_i^{[m]}  \mathcal{J}_i^{[l-m]}  \nabla_i^{[k]}   \mathcal{J}_i^{[k-l]}   -   \sum_{m=0}^{k-l}   \mathcal{J}_i^{[l]}  \nabla_i^{[k]}   (\mathcal{J}_i^{[m]}  \mathcal{J}_i^{[k-l -m ]})   \right)  \, . 
\end{equation}
By assuming appropriate asymptotic behaviour of $\hat g$ in $\mathbb{R}^4$, we can integrate by parts in $\nabla_i^{[k]} $ and discard any total derivative contributions.  As a result we have
\begin{equation}
\begin{aligned}
 \rmi \c \delta \omega_i &=    \int_{\Sigma_3}  \dr^{3}y   \sum_{k=0}^{n_i-1} \sum_{l=0}^k  \tr\left(  \sum_{m=0}^l  \mathcal{J}_i^{[m]}  \mathcal{J}_i^{[l-m]}  \nabla_i^{[k]}   \mathcal{J}_i^{[k-l]}  +   \sum_{m=0}^{k-l} \mathcal{J}_i^{[m]}  \mathcal{J}_i^{[k-l -m ]}    \nabla_i^{[k]}   (\mathcal{J}_i^{[l]}  )    \right)  \\
 &=   \int_{\Sigma_3} \dr^{3}y   \sum_{k=0}^{n_i-1} \sum_{l=0}^k  \tr\left( \delta \mathcal{J}_i^{[l]} \nabla_i^{[k]}   \mathcal{J}_i^{[k-l]}  +  \delta \mathcal{J}_i^{[k-l ]}    \nabla_i^{[k]}   (\mathcal{J}_i^{[l]}  )    \right)  \\
 &= 2    \int_{\Sigma_3}   \dr^{3}y  \sum_{k=0}^{n_i-1} \sum_{l=0}^k  \tr\left( \delta \mathcal{J}_i^{[l]} \nabla_i^{[k]}   \mathcal{J}_i^{[k-l]}    \right)  \\
  &=  2   \int_{\Sigma_3}  \dr^{3}y  \sum_{k=0}^{n_i-1} \sum_{a+b+c = k}  \tr\left(  \mathcal{J}_i^{[a]}  \mathcal{J}_i^{[b]}   \nabla_i^{[k]}   \mathcal{J}_i^{[c]}    \right)   \\
  &=\frac{2}{3}   \int_{\Sigma_3}  \dr^{3}y  \sum_{k=0}^{n_i-1} \sum_{a+b+c = k} \nabla_i^{[k]}   \tr\left(  \mathcal{J}_i^{[a]}  \mathcal{J}_i^{[b]}       \mathcal{J}_i^{[c]}    \right) = 0 \, .
 \end{aligned}
\end{equation} 

\end{proof}
We now consider each \(\omega_i\) separately, treating the jets of \(\hat g\) and the Laurent coefficients \(\Gamma_i^{[k]}\) as independent variables. In particular, we temporarily disregard both the algebraic relations among Laurent coefficients arising from their common origin in \(\bm a'\), and the relations between \(\bm a'\) and \(\hat g\) imposed by the pole conditions. As a result, the variables associated with distinct defects are taken to be independent, temporarily enlarging the phase space. We will return to these points shortly, as they will be significant. 

\begin{defi}[Meta-Takiff Algebra ]
  The  {\em Meta-Takiff Algebra} is the Poisson algebra of Laurent coefficients $\Gamma_i^{[p]} $ defined on the enlarged phase space through the independent symplectic forms $\omega_i$.   
\end{defi}

\begin{propo}\label{prop:MetaTakiff}
Each defect labelled by $i$ furnishes a copy of the  Meta-Takiff Algebra  explicitly given in terms of local Laurent coefficients by 
\begin{equation}\label{eq:MetaTakiff}
 \frac{2}{\rmi \c }  \{ \Gamma_i^{[p]}(y)_{\one} ,  \Gamma_i^{[q]}(y')_{\two} \}  = - [  \Cquad,\Gamma_{i}^{[p+q]}(y)_{  \one} ] \delta^{(3)}(y-y')  +  \nabla^{[p+q]}_{i}  \delta^{(3)}(y-y')\Cquad  \, ,
\end{equation} 
where $p+q \leq n_i-1$. 
\end{propo}
\begin{proof}  
Let $\epsilon$ and $\eta$ be  $\mathfrak g$-valued test functions on $\Sigma_3$, from which we define the smeared  objects  
$$ 
\Gamma^{[k]}_i[\epsilon] =\int_{\Sigma_3} \dr^3 y \, \tr(\epsilon \Gamma^{[k]}_i ) \, . 
$$
Since here all the defects are considered as independent, we write $\Gamma^{[k]}[\epsilon]$, suppressing the defect label $i$  to avoid clutter where appropriate. Let $\mathscr{G}^{[k]}_{ \epsilon}$   be the corresponding Hamiltonian vector field  defined by its contractions: 
\begin{equation}
   \iota_{\mathscr{G}^{[k]}_{ \epsilon}  }   \mathscr{J}^{[l]}  =  A^{[k,l]}  \, , \quad  \iota_{\mathscr{G}^{[k]}_{ \epsilon}  }   \delta \Gamma^{[l]}   =  B^{[k,l]} \, . 
\end{equation}
To establish these coefficients we consider the moment map condition $ \iota_{\mathscr{G}^{[m]}_{ \epsilon} } \omega_i=  -\delta \Gamma_i^{[m]}[\epsilon]$, with
\begin{equation}
    \begin{aligned}
   \iota_{\mathscr{G}^{[m]}_{ \epsilon} } \omega_i &= \frac{1}{\rmi \c }    \sum_{k=0}^{n_i-1}   \int_{\Sigma_3}\dr^3 y  \iota_{\mathscr{G}^{[m]}_{ \epsilon} }   \tr \left( \sum_{l=0}^k   \mathcal{J}^{[l]} D^{[k]}   \mathcal{J}^{[k-l]}  +    2 \mathcal{J}^{[k]} \delta\Gamma^{[k]}     \right) \\
   &= \frac{1}{\rmi \c }    \sum_{k=0}^{n_i-1}   \int_{\Sigma_3}\dr^3 y     \tr \left( \sum_{l=0}^k \left(   A^{[m,l]} D^{[k]}   \mathcal{J}^{[k-l]}- \mathcal{J}^{[l]} D^{[k]}  A^{[m,k-l]}   \right)  +     2A^{[m, k]} \delta\Gamma^{[k]}   - 2 \mathcal{J}^{[k]}  B^{[m,k]}  \right) \, . 
    \end{aligned}
\end{equation}
From the coefficient of $\delta\Gamma^{[k]}$, we immediately have 
$$
A^{[m,k]}   = -\frac{\rmi \c}{2} \delta^{[m,k]} \epsilon\, , 
 $$
and to ensure cancellation of  the remaining terms (after integration by parts on $\Sigma_3$) that 
$$
B^{[m,k]}   = + \frac{\rmi \c}{2}  D^{[m+k]} \epsilon\, . 
$$
It then follows that 
\begin{equation}
\begin{aligned}
\{ \Gamma^{[k]}[\epsilon] , \Gamma^{[l]}[\eta] \} &\equiv - \omega_i( \mathscr{G}^{[k]}_{ \epsilon} , \mathscr{G}^{[l]}_{ \eta}  ) = - \delta_{ \mathscr{G}^{[k]}_{ \epsilon} } \Gamma^{[l]}[\eta]\\
&= -\int_{\Sigma_3} \dr^3 y \, \tr \left( \eta   \delta_{ \mathscr{G}^{[k]}_{ \epsilon} } \Gamma^{[l]} \right) =- \frac{\rmi \c}{2} \int_{\Sigma_3} \dr^3 y \, \tr \left( \eta   D^{[k+l]} \epsilon \right) \\
&= -\frac{\rmi \c}{2} \int_{\Sigma_3} \dr^3 y \, \tr \left( \eta   \nabla^{[k+l]} \epsilon \right) -\frac{\rmi \c}{2} \int_{\Sigma_3} \dr^3 y \, \tr \left( \eta   [ \Gamma^{[k+l]},  \epsilon ]\right)   \\ 
&= -\frac{\rmi \c}{2} \int_{\Sigma_3} \dr^3 y \, \tr \left( \eta   \nabla^{[k+l]} \epsilon \right) - \frac{\rmi \c}{2}\Gamma^{[k+l]}[ [\epsilon, \eta]]
\end{aligned}
\end{equation}
    
Substituting in $\epsilon = T_{A } \delta^{(3)} (y- y_1) $, $\eta = T_{B} \delta^{(3)} (y- y_2) $  we obtain 
   $$
 \frac{2}{\rmi \c } \{ \Gamma^{[p]}_{i A}  (y_1) ,  \Gamma^{[q] }_{i B }  (y_2)   \}    =   -F_{AB }{}^{C}\Gamma^{[p+q]}_{i\, C} \delta^{(3)} (y_1 - y_2)  +  \eta_{AB} \nabla^{[p+q]}_{i   } \delta^{(3)} (y_1 - y_2) 
$$
and contraction of this result with $T^{A } \otimes T^{B}$ leads to the form per the proposition\footnote{We define $\tr(T_A T_B) = \eta_{AB}$, $[T_A, T_B] = F_{AB}{}^C T_C$ and  $\Cquad = \eta^{AB} T_A \otimes T_B$ such that for $X = X^C T_C$,  $[\Cquad , X_\one] = F_{ABC} T^A \otimes T^B  X^C $. }. 
\end{proof}

\subsection{The reduced Takiff algebra and four-dimensional Maillet bracket}\label{sec:reduced_Takiff_and_4d_Maillet} 
Whilst structurally significant,   the above Meta-Takiff algebra is subject to four important qualifications: 
\begin{enumerate}
\item The defect conditions placed on $\sixdfield$ have not been implemented.  
\item There may be  residual external gauge symmetry. 
\item There remains St\"uckelberg gauge symmetry. 
\item There are necessarily relationships between the $\Gamma_i^{[p]}$ at distinct poles.
\end{enumerate}

Concerning the first point, the defect conditions imply that the data entering the defect symplectic forms, namely $\psixdfield$ and the jet structure of $\gsix$, are not independent; rather, the former is to be determined in terms of the latter. The precise manner in which this is achieved is theory-specific and forms part of the specification of the on-shell configuration space $\mathscr{Z}$. In deriving the defect symplectic forms, we have thus been working in a larger, ``upstairs'' space in which these conditions have yet to be implemented. Whilst this allows us to establish the Poisson bracket relations of the Meta-Takiff algebra in a universal, theory-independent manner, their inheritance upon restriction to $\mathscr{Z}$ requires some care. A sufficient condition is that the upstairs Hamiltonian vector fields associated to the $\Gamma_i^{[k]}[\epsilon]$ be tangent to $\mathscr{Z}$, viewed as a submanifold of the upstairs configuration space. In the examples considered below, the defect conditions are compatible with the inheritance of the algebra, with the theory-dependence residing in its explicit realisation in terms of the jet data of $\hat{g}$.

Concerning the second point, the existence and precise action of residual ``external'' gauge transformations, by which we mean external gauge transformations with support on the defects but whose moment maps vanish identically, are again theory-specific considerations. Where such transformations exist, one must quotient by them to obtain the physical symplectic structure. However, the St\"uckelberg gauge field $\psixdfield$, and hence the Meta-Takiff generators $\Gamma_i^{[k]}$, are invariant under external gauge transformations by construction. Consequently, the generators descend to the quotient and their Poisson algebra is unaffected by this reduction. 

As we shall now explain, the third and fourth points are two manifestations of the same underlying feature and their resolution necessitates a reduction of the Meta-Takiff algebra. Having treated the defects as independent in our enlarged, ``upstairs'' description, we must now account for their interdependence through the imposition of a first-class constraint associated with the St\"uckelberg gauge symmetry. For our purposes, the most expedient way to implement this reduction is to supplement the first-class constraint with a gauge-fixing condition, thereby obtaining a second-class system of constraints to which the Dirac procedure can be applied. Upon singling out a marked defect, there is a canonical choice of such a gauge-fixing, allowing us to establish a theory-independent reduced Meta-Takiff algebra.

In our subsequent study of the explicit examples of WZW$_4$ and the LMP model, we proceed in a different fashion, first establishing the reduced symplectic form expressed entirely in terms of the physical degrees of freedom of the resulting four-dimensional field theories. We then determine the explicit realisation of the $\Gamma_i^{[k]}$ in terms of these degrees of freedom and compute their Poisson brackets directly within the reduced theory. The resulting algebras will be shown to agree with the theory-independent reduced Meta-Takiff algebra established here.

\begin{rem}[Universal level-zero sum constraint]
 Since there are only three independent components in the $\zeta$-independent $\bm{a}'$ there are necessarily relationships between the $\Gamma^{[k]}_i$ which can be characterised as follows.   Assuming we have chosen our affine patch such that $\phi(\zeta) \sim \zeta^{-4}$ at infinity, asymptotically we have that 
$$
\frac{\Gamma[y, \zeta]}{\phi(\zeta)}  \sim \zeta^4 \sum_i \sum_{m=0}^{n_i -1} \frac{\Gamma^{[m]}_i}{\zeta^{m+1}} =  \zeta^3  \sum_i  \Gamma^{[0]}_i+  \mathcal{O}( \zeta^2)   \, . 
$$
On the other hand, since $\bm{q}$ is quadratic in $\zeta$, and  $\bm{a}'$ is $\zeta$-independent, it must be the case that  we have 
 $$
\frac{\Gamma[y, \zeta]}{\phi(\zeta)}= \bm{q} \cdot \bm{a}' =   \zeta^2 A  +  \zeta B  + C  \, , 
$$
for some $A,B,C$ for any value of $\zeta$.  As a consequence, we uncover  a universal relation for any choice of $\phi(\zeta)$:
$$
\mathcal{C}^{[0]}   = \sum_i \Gamma^{[0]}_i =  0  \, . 
$$
An analogous level-zero sum constraint arises in the
construction of constrained affine Gaudin models
\cite{Lacroix:2019xeh}.

For the specific examples that we detail in this manuscript, $\phi(\zeta)$ has no zeros and this is the only relation.\footnote{In general $\phi(\zeta)$ could have zeros of order $m_a$ at locations $\chi_a$.  Since $q(\zeta)$ is regular as $\zeta \rightarrow \chi_a$, it must be that    $\Gamma \sim O((\zeta - \chi_a)^{m_a})$ giving rise to    additional constraints
$$
\mathcal{C}_{a}^{[r]} = \partial_\zeta^r \Gamma \vert_{\zeta = \chi_a} \, , \quad r = 0  \dots m_a - 1 \, ,
$$
which must be imposed. 
 We will in this work not consider the cases of zeros. }
\end{rem}  

\begin{propo}
    The universal level-zero sum constraint $\mathcal{C}^{[0]}   = \sum_i \Gamma^{[0]}_i \simeq 0$ is a first-class constraint and it is associated to the St\"uckelberg gauge symmetry.
    \end{propo}
\begin{proof}
To treat the universal level-zero sum constraint, we first compute its Meta-Takiff self-bracket: 
\begin{equation}
\begin{aligned}
     \{ \mathcal{C}^{[0]}(y)_{\one} , \mathcal{C}^{[0]}(y')_{\two} \} &= \sum_i \sum_j \{ \Gamma_i^{[0]}(y)_{\one} ,\Gamma_j^{[0]}(y')_{\two} \}  =  \sum_i\{ \Gamma_i^{[0]}(y)_{\one} ,\Gamma_i^{[0]}(y')_{\two} \}     
     \\&= -\frac{\rmi \c}{2} \sum_i \left( [\Cquad,\Gamma^{[0]}_i  ]\delta^{(3)}(y-y') - \nabla_i^{[0]} \delta^{(3)}(y-y')\Cquad \right) \, , 
     \end{aligned}
\end{equation}
The same reasoning that gives the universal level-zero sum constraint equally enforces  $\sum_i \nabla_i^{[0]} \equiv 0 $, which, being field-independent, is a strict identity, and hence 
$$
  \{ \mathcal{C}^{[0]}(y)_{\one} , \mathcal{C}^{[0]}(y')_{\two} \}  = - \frac{\rmi \c}{2}    [\Cquad,\mathcal{C}^{[0]}(y)_{\one}   ]\delta^{(3)}(y-y')   \approx 0 \, , 
$$
establishes the $\mathcal{C}^{[0]} \approx 0  $ as a set of first-class constraints.   

Suppose we define a smeared constraint 
$$ 
\mathcal{C}^{[0]} [\epsilon] = \sum_i \int_{\Sigma_3} \dr^3 y \, \tr(\epsilon \Gamma^{[0]}_i ) \, . 
$$
then, as per the proof of prop. \ref{prop:MetaTakiff}, we identify this as the moment map associated to a vector field, $\mathscr{C}_{\epsilon}$ whose action is 
\begin{equation}
   \iota_{\mathscr{C}_{\epsilon} }   \mathscr{J}_i^{[k]}  =   -\frac{\rmi \c}{2} \delta^{0,k} \epsilon   \, , \quad  \iota_{\mathscr{C}_{\epsilon} }   \delta \Gamma_i^{[k]}   =   + \frac{\rmi \c}{2}  D_i^{[k]}  \epsilon \, . 
\end{equation}
If we let $g_i = \hat{g}\vert_{\zeta =\zeta_i}$ be the group-valued field associated to each defect, such that $\mathscr{J}_i^{[0]} = \delta g_i g_i^{-1}$ we see that in particular  for each defect labelled by $i$ that: 
$$
  \iota_{\mathscr{C}_{\epsilon} }   \delta g_i =- \frac{\rmi \c}{2} \epsilon g_i \, . 
$$
Thus the universal level-zero constraint corresponds to the vanishing of a moment map associated to a simultaneous left action of all the $g_i$.  This is exactly the manifestation of the St\"uckelberg redundancy which acts as  a $\zeta$-independent  left action of the St\"uckelberg field $\gsix$. 
\end{proof}

 With a choice of one defect, which we call the fixing defect and label with $i = i_{f}$,   we have a canonical gauge fixing given by $\chi^{[0]}= g_{i_{f}} - \textrm{id} \approx 0  $.  Since 
$$
\iota_{\mathscr{C}_{\epsilon} }   \delta \chi^{[0]} =   \iota_{\mathscr{C}_{\epsilon} }  \delta g_{i_f} = -\frac{\rmi \c}{2} \epsilon  g_{i_f}   =  - \frac{\rmi \c}{2} \epsilon (  \chi^{[0]} + \textrm{id}) \approx -\frac{\rmi \c}{2}   \epsilon 
$$
we see that the pair $\Phi_\mu  =(  \mathcal{C}^{[0]} ,  \mathcal{\chi}^{[0]} ) $ now constitutes a second-class set of constraints so we can proceed to establish the reduction of the Meta-Takiff algebra by Dirac procedure.

\begin{propo}
With the canonical fixing choice implemented on the $i_f$-defect, the St\"uckelberg reduced    Takiff algebra is given by 
\begin{equation} \label{eq:reducedMT}
\begin{aligned}
  \{ \Gamma_i^{[p]}(y)_{\one} ,  \Gamma_j^{[q]}(y')_{\two} \}_{red} & = \delta_{ij} \mathcal{T}_{i }^{[p,q]}  -  \delta_{j i_f}   \delta^{q 0}   \mathcal{T}_{i }^{[p,0]}   -   \delta_{i i_f}   \delta^{p 0}   \mathcal{T}_{j }^{[0,q]}   
\end{aligned} 
\end{equation}  
in which we let $\mathcal{T}_{i }^{[p,q]} =  \{ \Gamma_i^{[p]}(y)_{\one} ,  \Gamma_i^{[q]}(y')_{\two} \}$ be the results of the unreduced Meta-Takiff algebra.    In particular, this induces  off diagonal contributions between the gauge-fixing defect and the other defects and modifies the algebra on the  gauge-fixing defect:
 \begin{equation} 
\begin{aligned}
  \{ \Gamma_{i_f}^{[0]}(y)_{\one} ,  \Gamma_{i_f}^{[p]}(y')_{\two} \}_{red}   =      -    \delta^{p 0 } \mathcal{T}_{i_{f}}^{[0,0]} \ ,   \\
  \{ \Gamma_{\bar{i}}^{[p]}(y)_{\one} ,  \Gamma_{\bar{j}}^{[q]}(y')_{\two} \}_{red}  =  \delta_{  \bar{i}  \bar{j}} \mathcal{T}_{\bar{i} }^{[p,q]}  \, , \quad  \{ \Gamma_{\bar{i}}^{[p]}(y)_{\one} ,  \Gamma_{i_f}^{[q]}(y')_{\two} \}_{red}  = - \delta^{q0 }  \mathcal{T}_{\bar{i} }^{[p, 0]}
\end{aligned} 
\end{equation} 
in which  $\bar{i} $ labels the defects aside from the gauge-fixing  one.
 \end{propo} 
 \begin{proof}
Suppose that we have a set of algebra valued constraints $\Phi^{A}_{\mu} (y) $ that obey 
$$
\{ \Phi^{A}_{\mu}(y), \Phi^{B}_{\nu} (y') \} \approx M_{\mu \nu} \eta^{AB} \delta(y- y') \, . 
$$
Adapted to tensor product notation this gives
$$
\{ \Phi_{\mu}(y)_{\one}    ,\Phi_{\nu}(y')_{\two}  \} \approx M_{\mu \nu } \delta(y - y') \Cquad 
$$
such that Dirac brackets are given by 
$$
\{ f(y)_{\one} ,  g(y')_{\two}  \}_{red} = \{ f(y)_{\one} ,  g(y')_{\two}  \} - \int \dr^3 \tilde{y}  \tr_{\mathtt{3} } \left( \{ f(y)_{\one} ,  \Phi_\mu (\tilde{y})_{\mathsf{3}}  \}   M^{\mu \nu} \{  \Phi_\nu (\tilde{y})_{\mathsf{3}}  ,  g(y')_{\two}  \} \right) 
$$
with $M^{\mu \nu} $ the matrix inverse of the weakly constant $M_{\mu \nu}$ and the trace is over the auxiliary space in the tensor product labelled by $\texttt{3}$.  

 Notwithstanding that the gauge-fixing constraint is group-valued rather than algebra valued this can be applied to the case at hand by noting that  
$$
\{  \mathcal{C}^{[0]}(y)_{\one} ,  \mathcal{\chi}^{[0]}(y')_{\two}  \} \approx   \frac{\rmi \c}{2} \Cquad \delta(y-y')  \, . 
$$
One can readily establish that $\{ \chi^{[0]}(y)_{\one},\chi^{[0]}(y')_{\two}\}=0$ (as a strong identity). This follows from the observation that $\delta g_{i_f}=\mathscr{J}^{[0]}_{i_f}g_{i_f}$ and that the Hamiltonian vector fields associated to the components of $g_{i_f}(y)$ necessarily annihilate $\mathscr{J}^{[k]}_{i_f}$ for all $k$, as is immediate from the structure of the defect symplectic form.  Together with  $   \{  \mathcal{C}^{[0]}(y)_{\one}  , \mathcal{C}^{[0]}(y)_{\two}  \} \approx 0$ this establishes for the case at hand 
$$ M^{\mu \nu} =  \frac{2}{\rmi \c} \begin{pmatrix} 0 & -1 \\ 
      1  & 0 
\end{pmatrix}\, . $$   
We then have 
\begin{equation} 
\begin{aligned} 
     \{ \Gamma_i^{[p]}(y)_{\one} ,  \Gamma_j^{[q]}(y')_{\two} \}_{red} & =   \delta_{ij} \{ \Gamma_i^{[p]}(y)_{\one} ,  \Gamma_i^{[q]}(y')_{\two} \} + \frac{2}{\rmi \c} \int \dd^3 \tilde{y}  \tr_{\mathsf{3} } \left( \{  \Gamma_i^{[p]}(y)_{\one},   \mathcal{C}^{[0]}(\tilde{y})_{\mathsf{3}}  \}       \{  \chi^{[0]}(\tilde{y})_{\mathsf{3}}  ,   \Gamma_j^{[q]}(y')_{\two}  \} \right) \\ &\quad  -  \frac{2}{\rmi \c} \int \dd^3 \tilde{y}  \tr_{\mathsf{3} } \left( \{  \Gamma_i^{[p]}(y)_{\one},   \chi^{[0]}(\tilde{y})_{\mathsf{3}}  \}       \{ \mathcal{C}^{[0]}(\tilde{y})_{\mathsf{3}}  ,   \Gamma_j^{[q]}(y')_{\two}  \} \right)      \, . 
\end{aligned} 
\end{equation}  

Now we evaluate 
\begin{align}
 \{ \mathcal{C}^{[0]}(y)_{\one}  ,   \Gamma_j^{[p]}(y')_{\two}  \} =  \sum_i \{ \Gamma_i^{[0]}(y)_{\one}  ,   \Gamma_j^{[p]}(y')_{\two}  \} =    \{ \Gamma_j^{[0]}(y)_{\one}  ,   \Gamma_j^{[p]}(y')_{\two}  \} = \mathcal{T}_j^{[0,p]}  
\end{align}
 Against a smeared Takiff generator we can leverage the previously constructed vector fields 
\begin{align}
 \{ \mathcal{\chi}^{[0]}(y)   ,   \Gamma_j^{[p]}[\epsilon]  \}   =   \iota_{\mathscr{G}^{[p]}_{j, \epsilon}} \delta  \mathcal{\chi}^{[0]}(y) =  \iota_{\mathscr{G}^{[p]}_{j, \epsilon}}  \mathcal{J}_{i_f}^{[0]}(y) g_{i_f}(y) = - \frac{\rmi \c}{2} \delta^{p,0} \delta_{j, i_f} \epsilon(y) g_{i_f}(y) 
\end{align} 
and hence 
\begin{align}
 \{ \mathcal{\chi}^{[0]}(y)_{\one}   ,   \Gamma_j^{[p]}(y')_{\two}  \}   = - \frac{\rmi \c}{2} \delta^{p,0} \delta_{j, i_f} \Cquad g_{i_f}(y)_{\one}  \delta(y - y') \approx  - \frac{\rmi \c}{2} \delta^{p,0} \delta_{j, i_f} \Cquad  \delta(y - y') 
\end{align} 
Trace over the auxiliary tensor factor is performed   with   $\tr_{\texttt{3}} ( X_{\one \texttt{3}  } \mathsf{C}_{\texttt{3} \two}) = X_{\one \two}$.   Combining these we have for the first Dirac correction    \begin{align*}
    & + \frac{2}{\rmi \c} \int \dd^3 \tilde{y}  \tr_{\mathsf{3} } \left( \{  \Gamma_i^{[p]}(y)_{\one},   \mathcal{C}^{[0]}(\tilde{y})_{\mathsf{3}}  \}       \{  \chi^{[0]}(\tilde{y})_{\mathsf{3}}  ,   \Gamma_j^{[q]}(y')_{\two}  \} \right) \\
     &=  + \frac{2}{\rmi \c} \int \dd^3 \tilde{y}  \tr_{\mathsf{3} } \left( \{  \Gamma_i^{[p]}(y)_{\one},   \mathcal{C}^{[0]}(\tilde{y})_{\mathsf{3}}  \}      \left( \frac{- \rmi \c }{2}\right)    \mathsf{C}_{\texttt{3} \two}  \delta(\tilde{y} - y') \delta_{j,i_f} \delta^{0,q} \right) \\
     &= - \{  \Gamma_i^{[p]}(y)_{\one},   \mathcal{C}^{[0]}(y')_{\two}  \}     \delta_{j,i_f} \delta^{0,q}  \\
          &= -  \mathcal{T}^{[p,0]}_i  \delta_{j,i_f} \delta^{0,q}  
\end{align*}
and similar for the other Dirac correction to obtain the result of the proposition.  

 \end{proof} 

\begin{propo}\label{prop:4dMaillet}
    The reduced Takiff Algebra induces a Maillet type algebra for the operators:
    $$
    \mathscr{L}_\zeta = \bm{q}(\zeta) \cdot \left( \bm{\nabla} + \bm{a}' \right) \ . 
    $$
    In particular with $\mathscr{A}_\zeta (y ) =\bm{q}(\zeta)  \cdot\bm{a}'$ we have 
    \begin{equation}
        \{ \mathscr{A}_\zeta (y )_{\one },  \mathscr{A}_{\zeta'} (y' )_{\two }  \}_{red} = [  \mathscr{L}_\zeta(y)_{\one} , \mathscr{R}_{\zeta,\zeta'} ] - [  \mathscr{L}_{\zeta'}(y')_{\two} , \mathscr{R}_{\zeta',\zeta} ] \, ,  \label{eq:4dMaillet}
    \end{equation}
  with  the operator  
    \begin{equation} 
        \mathscr{R}_{\zeta,\zeta'}  =\mathsf{R}_{12}  \delta^{(3)}(y-y')  =  R_{\zeta , \zeta'} \Cquad \delta^{(3)}(y-y')  \, , 
    \end{equation}
defined by 
\begin{equation}
     R_{\zeta , \zeta'}  =  \frac{\rmi \c }{  2 \phi(\zeta') }  K_{\zeta,\zeta'} \, , \quad   K_{\zeta,\zeta'} = \left(  \frac{1}{\zeta'- \zeta } -\frac{1}{\zeta'- \zeta_f} \right)  
\end{equation}  
where $\zeta_f$ is the location of the gauge-fixing defect.  
\end{propo}
\begin{proof}
For shorthand we employ   $\mathscr{A} =\mathscr{A}_\zeta (y )_{\one } $,   $\mathscr{A}' =\mathscr{A}_{\zeta'} (y' )_{\two } $, $\Gamma_i =  \sum_{m=0}^{n_i-1}
\frac{\Gamma_i^{[m]}(y)_{\one}}
{(\zeta-\zeta_i)^{m+1}} $  and $\Gamma'_i =  \sum_{m=0}^{n_i-1}
\frac{\Gamma_i^{[m]}(y')_{\two}}
{(\zeta'-\zeta_i)^{m+1}} $.     The strategy is that we will separate the level-zero terms at the gauge-fixing defect from the higher levels.  Under the reduced bracket these $\Gamma_{i_f}^{[0]}$ then recombine with contributions from the remaining defects as follows:  
\begin{align}
 & \phi(\zeta) \phi(\zeta') \{  \mathscr{A},\mathscr{A}'\}_{red} = \sum_{ij} \{ \Gamma_i , \Gamma'_j \}_{red}  \nonumber \\ 
  &= \sum_{\bar{i}\bar{j}} \{ \Gamma_{\bar{i}} , \Gamma'_{\bar{j}}  \}_{red} + \sum_{\bar{i} }  \{ \Gamma_{\bar{i}} , \Gamma'_{i_f} \}_{red} + \sum_{\bar{i} }  \{ \Gamma_{i_f} , \Gamma'_{\bar{i}} \}_{red}  +   \{ \Gamma_{i_f} , \Gamma'_{i_f} \}_{red} \nn \\
 &= \sum_{\bar{i}} \{ \Gamma_{\bar{i}} , \Gamma'_{\bar{i}}  \} - \sum_{\bar{i} } \frac{1}{ (\zeta' - \zeta_f)}  \{  \Gamma_{\bar{i}} ,\Gamma^{'[0]}_{\bar{i}}   \}  - \sum_{\bar{i} }  \frac{1}{ (\zeta - \zeta_f)} \{ \Gamma^{[0]}_{\bar{i}} , \Gamma'_{\bar{i}} \}   \nonumber\\ 
& \qquad + \sum_{k_f,l_f = 1}^{n_f-1}  \frac{1}{(\zeta-\zeta_f)^{k_f+1} (\zeta'-\zeta_f)^{ l_f+1}} \{\Gamma_{i_f}^{[k_f]},\Gamma_{i_f}^{'[l_f]}   \} - \frac{1}{(\zeta - \zeta_f)(\zeta' - \zeta_f)  }  \{ \Gamma^{[0]}_{i_f} , \Gamma^{'[0]}_{i_f} \}\nonumber \\
 &= \sum_{\bar{i}} \left(   \sum_{k,l = 0 }^{n_{\bar{i}}-1} \frac{1}{(\zeta - \zeta_{\bar{i}})^{k+1}}\frac{1}{(\zeta' - \zeta_{\bar{i}})^{l+1}}  \mathcal{T}_{\bar{i}}^{[k,l]}   - \sum_{k=0}^{n_{\bar{i}}-1}  \frac{1}{  (\zeta -\zeta_{\bar{i}})^{k+1} (\zeta' - \zeta_f)} \mathcal{T}_{\bar{i}}^{[k,0]}    \nonumber \right. \\ 
&\qquad  \left.   - \sum_{l=0}^{n_{\bar{i}}-1}  \frac{1}{  (\zeta -\zeta_f) (\zeta' - \zeta_{\bar{i}})^{l+1}}     \mathcal{T}_{\bar{i}}^{[0,l ]}   \right) \nonumber \\
&\qquad  + \sum_{k_f,l_f = 1}^{n_f-1}  \frac{1}{(\zeta-\zeta_f)^{k_f+1} (\zeta'-\zeta_f)^{ l_f+1}} \mathcal{T}^{[k_f,l_f]}_{i_f} - \frac{1}{(\zeta - \zeta_f)(\zeta' - \zeta_f)  }   \mathcal{T}_{i_f}^{[0,0]} 
\end{align}
Now we may use that $\sum_i \mathcal{T}^{[0,0]}_i =\sum_{\bar{i}} \mathcal{T}^{[0,0]}_{\bar{i}}+ \mathcal{T}^{[0,0]}_{i_f} = 0    $ to obtain 
\begin{align}
  \phi(\zeta) \phi(\zeta') \{  \mathscr{A},\mathscr{A}'\}_{red}  = \sum_{\bar{i}} \sum_{k,l = 0 }^{n_{\bar{i}}-1}  f^{[k]}_{\bar{i}}(\zeta) f^{[l]}_{\bar{i}}(\zeta') \mathcal{T}_{\bar{i}}^{[k,l]}+ \sum_{k_f,l_f = 1}^{n_f-1}  \frac{1}{(\zeta-\zeta_f)^{k_f+1} (\zeta'-\zeta_f)^{ l_f+1}} \mathcal{T}^{[k_f,l_f]}_{i_f} \, ,\
 \end{align}
  where in the last line we have grouped 
  $$
    f^{[k]}_{\bar{i}}(\zeta) = \frac{1}{(\zeta - \zeta_{\bar{i}})^{k+1}} - \frac{\delta_{k0}}{\zeta - \zeta_f } \, . 
  $$
Now we have the identification that $ \mathcal{T}_{i}^{[k,l]} = \frac{\rmi \c}{2} [ D^{[k+l]}_i, \Cquad \delta(y- y') ] $ and so the strategy is to regroup terms based on the overall level $j$ in the operator $D^{[j]}$: 
\begin{align*}
 \frac{2}{\rmi \c}  \sum_{k,l = 0 }^{n_{\bar{i}}-1}  f^{[k]}_{\bar{i}}(\zeta) f^{[l]}_{\bar{i}}(\zeta') \mathcal{T}_{\bar{i}}^{[k,l]} &=     \sum_{k,l = 0 }^{n_{\bar{i}}-1}  f^{[k]}_{\bar{i}}(\zeta) f^{[l]}_{\bar{i}}(\zeta')  [ D^{[k+l]}_{\bar{i}}, \Cquad \delta(y- y') ] \\
 &= \frac{1}{(\zeta- \zeta_f )( \zeta' - \zeta_f)} [ D^{[0]}_{\bar{i}}, \Cquad \delta(y- y') ]  + \sum_{j=0}^{n_{\bar{i}}-1} n^{[j]}_{\bar{i}}   [ D^{[j]}_{\bar{i}}, \Cquad \delta(y- y') ] 
\end{align*}
where   the `degeneracy' is given by 
\begin{equation}
          n^{[j]}_{i}    =   \frac{K_{\zeta,\zeta'}}{ (\zeta -\zeta_i)^{j+1} }+ \frac{K_{\zeta',\zeta}}{ (\zeta' -\zeta_i)^{j+1}    } \, .
\end{equation}
In the same spirit 
\begin{align}
    &\frac{2}{\rmi \c}  \sum_{k_f,l_f = 1}^{n_f-1}  \frac{1}{(\zeta-\zeta_f)^{k_f+1} (\zeta'-\zeta_f)^{ l_f+1}} \mathcal{T}^{[k_f,l_f]}_{i_f}  \nonumber \\
    &=  \frac{1}{(\zeta- \zeta_f )( \zeta' - \zeta_f)} [ D^{[0]}_{i_f}, \Cquad \delta(y- y') ]      + \sum_{j_f=0}^{n_f-1}  n^{[j_f]}_{i_f}  [  D^{[j_f]}_{i_f}, \Cquad \delta(y- y')  ]    \,  .
 \end{align}
We can now use again that $D_{i_f}^{[0]} +   \sum_{\bar{i}}  D_{\bar{i}}^{[0]}  = 0 $ to conclude that 
\begin{equation}
    \frac{2}{\rmi \c}   \phi(\zeta) \phi(\zeta') \{  \mathscr{A},\mathscr{A}'\}_{red}  = \sum_i \sum_{j=0}^{n_{i}-1} n^{[j]}_{i}   [ D^{[j]}_{i}, \Cquad \delta(y- y') ] \, .  
\end{equation}
On the other hand we have that 
\begin{align*}
      \frac{2}{\rmi \c}    \phi(\zeta) \phi(\zeta') R.H.S.  &=       \frac{2}{\rmi \c}  \phi(\zeta) \phi(\zeta') \left(   [  \mathscr{L}_\zeta(y)_{\one} , \mathscr{R}_{\zeta,\zeta'} ] - [  \mathscr{L}_{\zeta'}(y')_{\two} , \mathscr{R}_{\zeta',\zeta} ] \right) \\ 
     &=  [ \phi(\zeta)   \mathscr{L}_\zeta(y)_{\one} ,  K_{\zeta,\zeta'} \Cquad \delta(y- y')  ]  -     [ \phi(\zeta')   \mathscr{L}_{\zeta'}(y')_{\two},  K_{\zeta',\zeta} \Cquad \delta(y- y')  ]   \\
         &=    [ \phi(\zeta)   \mathscr{L}_\zeta(y)_{\one}  K_{\zeta,\zeta'} +\phi(\zeta')   \mathscr{L}_{\zeta'}(y )_{\one}  K_{\zeta',\zeta}  ,\Cquad \delta(y- y')  ]  \\
             &=   \sum_i \sum_{k=0 }^{n_i-1}  [  \left( \frac{K_{\zeta,\zeta'}}{ (\zeta -\zeta_i)^{k+1} }+ \frac{K_{\zeta',\zeta}}{ (\zeta' -\zeta_i)^{k+1} } \right) D^{[k]}_i ,\Cquad \delta(y- y')  ]   \\
                          &=     \sum_i \sum_{k=0 }^{n_i-1}  [ n_i^{[k]} D^{[k]}_i ,\Cquad \delta(y- y')  ]  \, . 
\end{align*}  
 
\end{proof}

\begin{rem}\label{rem:dimred}
We can directly connect the above four-dimensional algebra to a two-dimensional Maillet algbera by invoking a dimensional reduction ansatz.  

Suppose that all fields are invariant along a two-plane for which $\bm{l}$ is a unit normal vector.   Letting $  \bm{l}\cdot \bm{y} \equiv \sigma$ be an adapted coordinate we can make the replacement that as an operator acting on fields that $\bm{\nabla} = \bm{l} \partial_\sigma$.  Then we obtain the spatial component of the two-dimensional Lax as:  
$$
\mathscr{L}_\zeta =  \bm{q}_\zeta \cdot \left( \bm{\nabla} + \bm{a}'(y) \right) \rightarrow \bm{q}_\zeta \cdot \bm{l} \left( \partial_\sigma + \mathscr{A}^{(2)}_\zeta(\sigma)  \right)  :=  \bm{q}_\zeta \cdot \bm{l}  \mathscr{L}^{(2)}_\zeta \, . 
$$
\end{rem} 
The factor $h_\zeta =\bm{q}_\zeta \cdot \bm{l}  $ is characteristic of the reduction. 
With the replacement (more properly understood as an averaging over the transverse two-plane, restricting to the zero mode sector) that
 $$
 \delta^{(3)}(y - y') \rightarrow \delta(\sigma -\sigma') \, , \quad  \bm{\nabla}  \delta^{(3)}(y - y')  \rightarrow  \bm{l} \delta'(\sigma -\sigma') \, , 
 $$
we have that  
\begin{equation}
    \{ \mathscr{A}^{(2)}_\zeta(\sigma)_{\one} ,   \mathscr{A}^{(2)}_{\zeta'}( \sigma')_{\two}    \} =     [\mathscr{L}^{(2)}_{\zeta} ( \sigma)_{\one }  ,  \mathscr{R}^{(2)}_{\zeta , \zeta'}  ]  -   [\mathscr{L}^{(2)}_{\zeta'} (  \sigma')_{\two }  ,  \mathscr{R}^{(2)}_{\zeta' , \zeta}  ] \, ,  
\end{equation}
in which 
$$
\mathscr{R}^{(2)}_{\zeta , \zeta'}  = \frac{1}{\bm{q}_{\zeta'} \cdot \bm{l} }   \mathscr{R}_{\zeta , \zeta' }    \, .  
$$ 
We can view this as dressing the twist function by a geometrical factor $\varphi(\zeta')=\bm{q}_\zeta \cdot \bm{l} \phi(\zeta')$.      Notice that even if $\phi(\zeta)$ is free of zeros,   $\varphi(\zeta')   $ will generically have two zeros at the values of spectral parameter precisely when $\bm{q}$ is orthogonal to the given choice of $\bm{l}$ - they occur at the two antipodal points on the minitwistor sphere for which the stereographic unit vector $\bm{n}_\zeta  = \pm \bm{l}$.    Of course, when $\bm{l}$ is appropriately tuned, this resultant zero can be at one of the $\zeta=\zeta_i$ poles; and in such a circumstance the theory can exhibit an enhanced symmetry (indeed this is exactly the phenomenon observed in the reduction of  WZW$_{4}$ model, which generically reduces to a PCM with a WZ term, but when the reduction is correctly aligned the two-dimensional theory is at the conformal point).

We can bring this result into canonical Maillet form 
\begin{equation}\label{eq:Maillet2d}
          \begin{split}
               \{ \mathscr{A}^{(2)}_\xi(\sigma)_{\one} ,   \mathscr{A}^{(2)}_{\xi'}( \sigma')_{\two}     \}  = & [\mathsf{r}_{\one\two } , \mathscr{A}^{(2)}_{\xi}(\sigma)_{\one} + \mathscr{A}^{(2)}_{\xi'}(\sigma)_{\two}   ]\delta(\sigma-\sigma') \\ & + [\mathsf{s}_{\one\two } , \mathscr{A}^{(2)}_{\xi}(\sigma)_{\one}  - \mathscr{A}^{(2)}_{\xi'}(\sigma)_{\two}   ]\delta(\sigma-\sigma') -2  \mathsf{s}_{\one\two } \partial_\sigma  \delta(\sigma-\sigma') \, , 
          \end{split} 
\end{equation}
 with  affine-Gaudin field-independent $ \mathsf{r}, \mathsf{s}$ matrices parametrised by a twist function 
\begin{equation}
  \mathsf{r}_{\one\two } = -  \frac{1}{2} \frac{ \psi^{-1}(\xi) +  \psi^{-1}(\xi') }{\xi'- \xi } \Cquad \, , \quad   \mathsf{s}_{\one\two } = \frac{1}{2} \frac{ \psi^{-1}(\xi) -  \psi^{-1}(\xi') }{\xi'- \xi }   \Cquad\, , 
\end{equation}
This is done by introducing 
 \begin{equation}
     \xi = \frac{1}{\zeta - \zeta_f}\, ,  
 \end{equation}
 and the canonical twist function 
\begin{equation}
    \psi(\xi) \dr \xi = \frac{2}{\rmi \c} \varphi(\zeta) \dr \zeta  = \frac{2}{\rmi \c}  \bm{q}_\zeta \cdot \bm{l} \phi(\zeta) \dr \zeta  \, , 
\end{equation} 
such that 
\begin{equation}
 \frac{\rmi \c}{2} \varphi^{-1}(\zeta')    K_{\zeta,\zeta'}  =  \frac{1}{\xi'-\xi} \psi^{-1}(\xi')
\end{equation}

\begin{ex}
Consider the meromorphic differential associated to the WZW${}_4$ theory, $$ 
   \phi(\zeta) = \frac{(\alpha - \beta)^2}{(\zeta- \alpha)^2 (\zeta -\beta)^2}  $$
   with the gauge-fixing associated to $\zeta_f = \beta$.   Let us introduce a reduction direction characterised by a spinor $\gamma$, i.e. $\bm{l}= \bm{n}_{\gamma}$ and let $$\xi_+ = \frac{1}{\gamma- \beta} \, , \quad \xi_- =  - \frac{\bar{\gamma}}{1+ \beta\bar{\gamma }} \, , \quad   \Delta= \alpha -\beta \, ,   $$
  then 
  $$
   \psi(\xi) = \frac{2}{\rmi c} \frac{1}{\xi_+ - \xi_- } \frac{ (\xi- \xi_-) ( \xi- \xi_+ ) }{(\Delta^{-1} -\xi   )^2}   \, ,    
   $$
   has a double pole at $\Delta^{-1}$, a double pole at infinity and two simple zeros.   This is brought into standard form by locating the simple zeros at $\pm 1$, and retaining the double pole at infinity: 
   $$
   \chi  = \frac{2 \xi- \xi_+ - \xi_-}{\xi_+ - \xi_-}
   $$
and with 
$$\Delta^{-1} =  \frac{1}{2} \left( \xi_+ + \xi_- + k (\xi_+ - \xi_-)  \right) $$
we have 
$$
 \psi(\xi) \dr \xi =  \frac{\rmi }{\c }\frac{1 - \chi^2 }{(\chi- k)^2 } \dr \chi  
$$
The residue at the double pole is  the level of the two-dimensional WZ term. 
 
\end{ex}

\begin{rem}
 The above example illustrates a general feature that applies for all cases.  In
   homogeneous coordinates we write  $\pi = ( 1 , \zeta) , ~ \gamma  = ( 1 , \gamma) , ~  \pi_f  = ( 1 , \zeta_f)  $. Provided the three marked points, $\gamma, \hat{\gamma}, \pi_f$,  are distinct,  the cross ratio
 $$
 \frac{\chi  - 1 }{\chi + 1  } = \frac{\langle \pi \gamma \rangle\langle \pi_f \hat{\gamma} \rangle }{\langle \pi_f \gamma \rangle\langle \pi \hat{\gamma} \rangle } \, , 
 $$
   defines a natural choice of spectral parameter for the reduced theory.  This has the properties that  
 $$
 \chi[ \pi = \gamma ] = 1 , \quad  \chi[ \pi = \hat{\gamma} ] =  -1 , \quad  \chi[ \pi = \pi_f] \rightarrow \infty \, . 
 $$
\end{rem}
     

\section{Fundamental Solutions and the Cauchy Transport Operator }
Central to the study of integrable models are the fundamental solutions to the linear problem associated with the flatness conditions of the Lax connection~\cite{Lax1968, AKNS1973, ZakharovShabat1979}. In two-dimensional integrable field theories ($\text{IFT}_2$) the role of these solutions is well established (see for instance~\cite{FaddeevTakhtajan1987, BabelonBernardTalon2003, Driezen:2021cpd}). In this section, we begin by briefly recalling the two-dimensional story, so as to motivate an analogous construction for the anti-self-duality equations in four dimensions.  We then go on to present a class of solutions - the Cauchy transport operators - to the auxiliary linear problem relevant for the $\text{IFT}_4$ and establish their Poisson algebra.  
\subsection{Fundamental Solutions, Transport Operators and Monodromy in $\text{IFT}_2$}\label{subsec: 2d fundamental solution} 
\begin{defi}
An $\text{IFT}_2$   is \emph{Lax integrable} if there exists a $\mathfrak{g}^{\mathbb{C}}$-valued one-form connection whose local connection one-form $ \mathscr{A}=     \mathscr{A}_t\,\dr t+\mathscr{A}_\sigma\,\dr\sigma$ depends meromorphically on a spectral parameter  $\xi$, and whose flatness  for all values of $\xi$
is equivalent to the equations of motion.
\end{defi}
The flatness condition can equally be viewed as the integrability condition of a pair of linear equations, namely the associated \emph{auxiliary linear problem},
\begin{equation}\label{eq: 2d auxiliarly linear problem}
  \big(\partial_\sigma+  \mathscr{A}_\sigma \big)\Psi^{-1}=0\,,\qquad
  \big(\partial_t+  \mathscr{A}_t\big)\Psi^{-1}=0\,,
\end{equation}
for a $G^{\mathbb{C}}$-valued function $\Psi_\xi (\sigma,t )$, in which, anticipating the conventions of the rest of this section, we have placed the inverse on $\Psi$.   

We will define a \emph{fundamental solution} to be a solution to the   spatial component of \eqref{eq: 2d auxiliarly linear problem}.  Reflecting that  $\partial_{\sigma}$ has non-trivial kernel, namely the constant functions,  the   choice of fundamental solution $\Psi$ is defined subject only to left multiplication by a constant (i.e. $\sigma$-independent) $G^\mathbb{C}$ element.  Given a solution, we can resolve this by normalisation by the value  at a chosen base point $\sigma_0$, 
\[
  U_\xi(\sigma,\sigma_0  )
  =\Psi_\xi^{-1}(\sigma,t )\Psi_\xi(\sigma_0,t )\, , \quad U_\zeta (\sigma_0, \sigma_0)=  \textrm{id} \, . 
\]
Let us reconstruct this from a different perspective, in which the choice of base point is encoded in a choice of Green's function for the spatial derivative:
\begin{equation}
    G_{\sigma,\sigma_0}(\sigma')
  =\Theta(\sigma-\sigma')-\Theta(\sigma_0-\sigma')\,, \quad  \partial_\sigma G_{\sigma,\sigma_0}(\sigma')=\delta(\sigma-\sigma') \, .  
\end{equation}
Then we can view $U_\xi(\sigma,\sigma_0  )$ as the solution to the
Volterra integral equation  
\begin{equation}\label{eq:2d Volterra integral equation}
\begin{aligned}
  U_\xi(\sigma,\sigma_0 )
  &= \mathbf{1} - \int_{\mathbb{R}} \dr \hat{\sigma} \,
    G_{\sigma,\sigma_0}(\hat{\sigma})\,
    \mathscr{A}_\xi (\hat{\sigma}   )\,U_\xi(\hat{\sigma}  ,\sigma_0 )\\ 
    &= \mathbf{1} - \int_{\sigma_0}^\sigma  \dr \hat{\sigma} \,  
    \mathscr{A}_\xi (\hat{\sigma}   )\,U_\xi(\hat{\sigma}  ,\sigma_0 )  
    \,,
\end{aligned}
\end{equation}
in which we have used notation $\mathscr{A}_\sigma(\sigma; \xi) \equiv  \mathscr{A}_\xi ( \sigma   )  $.    
  Iterating \eqref{eq:2d Volterra integral equation} gives the Born series solution
\begin{equation}\label{eq: 2d Born series for soln}
\begin{aligned}
  U_\xi (\sigma,\sigma_0 )
  = \mathbf{1}
  + \sum_{n=1}^{\infty}(-1)^n
    \int_{\mathbb{R}^n}
    &\left(\prod_{j=1}^{n}\dr \sigma_j\,G_{\sigma_{j+1},\sigma_0}(\sigma_j)\right)\\
    &\times
   \mathscr{A}_\xi (\sigma_n )\cdots
     \mathscr{A}_\xi  (\sigma_1 )\,,
\end{aligned}
\end{equation}
where we identify $\sigma_{n+1}=\sigma$ in each term.   This provides the formal series definition of the Wilson line operator 
\begin{equation}
  U_\xi (\sigma,\sigma_0 )
  =\mathcal{P}\exp\!\left(-\int_{\sigma_0}^\sigma   \dr \hat{\sigma} \mathscr{A}_\xi  (\hat{\sigma})  \right)\, .
\end{equation}
More generally, we may regard the base point $\sigma_0$ as a variable $\sigma'$, thereby obtaining a two-point  \emph{ transport operator}. This satisfies the composition law and acts on fundamental solutions according to 
 \begin{equation*}
     \Psi_\xi (\sigma,t ) \, U_\xi (\sigma , \sigma'  ) = \Psi_\xi(\sigma',t  ) \, , \qquad U_\xi (\sigma , \sigma'  ) \, U_\xi (\sigma' , \sigma''   )  = U_\xi (\sigma , \sigma'' ) \, .
\end{equation*} 
These operators play a crucial role in encoding classes of non-local conserved charges in integrable models. 

The time evolution of the transport operator is determined by the time component of the linear problem, reading
\begin{equation} \label{2dtransporttimeevo}
  \partial_t U_\xi (\sigma,\sigma' )=U_\xi(\sigma,\sigma' )\,\mathscr{A}_t(\sigma';\xi )-\mathscr{A}_t(\sigma ;\xi ) \,U_\xi(\sigma,\sigma' )\,.
\end{equation}
Thus the time derivative is expressed in terms of the transport and the
values of $\mathscr{A}_t$ at its endpoints.  When the spatial direction is $\mathbb{R}_\sigma$ and appropriate fall-off assumptions are in place then the  \emph{  full-line transport operator} $T_\xi = U_\xi(\infty , -\infty) $ is conserved\footnote{When the  spatial direction is an $\mathbb{S}^1 _\sigma$, and the Lax is periodic, the   monodromy $T_\xi =  U_\xi(0 , 2\pi ) $   obeys  $   \partial_t T_\xi= \big[T_\xi  ,\mathscr{A}_t(0;\xi)\big]$ such that traces of its powers   are conserved.}.

To establish integrability in the sense of Liouville one must further show that these charges are in involution and provide a sufficiently large family of independent conserved quantities. 
In particular, one requires that, for any powers $n,m$ (modulo Cayley-Hamilton relations)
\begin{equation}\label{eq:2d charges in involution}
\{\tr T_\xi^n,\tr T_{\xi'}^m\}=0 \, .
\end{equation}
 A crucial task then is to establish the Poisson algebra of these full-line operators, which is done by first understanding the Poisson algebra of the transport operators.  A standard result (that we will expand on later) is that these can be extracted from the Poisson algebra of the spatial component of the Lax as     
\begin{equation}\label{eq:2d T bracket}
\begin{aligned}
  \big\{U_{\xi}(\sigma,\sigma')_{\one}, U_{\xi'}(\rho,\rho')_{\two}\big\}
  =\int_{\sigma'}^{\sigma}\!\dr \hat{\sigma}  \int_{\rho'}^{\rho}\!\dr\hat{\rho} \,
   & U_\xi (\sigma, \hat{\sigma}  )_{\one}\,U_{\xi'}(\rho,\hat{\rho})_{\two}\,
   \big\{\mathscr{A}_\xi( \hat{\sigma}  )_{\one},\mathscr{A}_{\xi'} (\hat{\rho})_{\two}\big\}\\
   &\times  U_\xi ( \hat{\sigma}  ,\sigma')_{\one}\, U_{\xi'} (\hat{\rho},\rho')_{\two}\,.
\end{aligned}
\end{equation}
 
  In general the right-hand side of \eqref{eq:2d T bracket} is a non-local functional of $\mathscr{A}$ on both intervals which cannot be written in terms of transport operators alone, so there is no structural reason for \eqref{eq:2d charges in involution} to hold.   It is therefore natural to ask that the Poisson bracket of transport operators close on the transport operators themselves.
The seminal work   of Maillet~\cite{Maillet1986} showed that this is the case when the spatial Lax connection obeys the algebra \eqref{eq:Maillet2d} parametrised by field-independent $\mathsf{r}$,$\mathsf{s}$ matrices.

To apply this to the full-line transport operators $T_\xi$ (or the monodromy in the case of a periodic spatial direction) requires more consideration.   In both cases, one must take limits in which the endpoints of the transport operators coincide, leading to ambiguities in the Poisson bracket arising from the non-ultralocal terms.  Maillet showed that this could be remedied with a symmetric point-split average procedure to reveal  the exchange algebra (a generalised RTT relation for the non-ultralocal models relevant here)
\begin{equation}\label{eq: Maillet sym arg result}
  \{T_{\xi ,\one},T_{\xi' , \two}\}_{\mathrm{av}}=\big[ T_{\xi ,\one} T_{\xi' , \two},\mathsf{r}_{\one\two}\big] \,,
\end{equation}
from which  involutivity can then be demonstrated by invoking the Leibniz rule for this bracket. 
The symmetrisation prescription must also be applied consistently to nested brackets to preserve the Jacobi identity as was established in  \cite{Maillet1986}. For two half-line transport operators sharing a common endpoint, the same symmetrisation prescription yields an exchange algebra governed by $  \mathsf{s}_{12}$.


\subsection{The Cauchy Transport Operator} \label{subsec: CTO}

The previous section motivates the following question: given the Lax formulation of the anti-self-duality equations as presented in proposition \ref{prop:Lax3plus1}, can we characterise the fundamental solutions to  
\begin{equation}\label{eq:ASDYM linear problem i}
\mathscr{L}_\zeta   \Psi^{-1}_\zeta  = 0  \, ,    \quad \mathscr{L}_\zeta(y) = \bm{q}_{\zeta} \cdot (\bm{\nabla} + \bm{a}') \, ,
\end{equation}
in much the same way as in the previous discussion? At this point we recognise a key geometrical feature; \eqref{eq:ASDYM linear problem i} defines a $\bar{\partial}$-problem. We remarked previously that the surfaces $\Sigma_5 \cong \mathbb{R}^3 \times \remsph$ come equipped with a CR structure.  As a consequence,  for a \emph{fixed value} of $\zeta$, we can equip the $\mathbb{R}^3$ surface with a preferential decomposition, $\mathbb{R}_{\tau_\zeta} \times \mathbb{C}_{z_\zeta}$, where the real line is identified by the stereographic vector  $ \bm{n}(\zeta, \bar{\zeta})  $ and the transverse complex plane is equipped with the complex structure selected by the null vectors $\bm q(\zeta)$ and $\bm{\bar q}(\bar\zeta)$. We may introduce adapted coordinates on $\mathbb{R}_{\tau_\zeta} \times \mathbb{C}_{z_\zeta}$, given by   
\begin{equation}
\tau_\zeta=\bm n\cdot\bm y\, ,\qquad
\dr z_\zeta=\frac{1}{\bm q\cdot\bm{\bar q}} \, \bm q\cdot\dr\bm y\, ,\qquad
\dr\bar z_\zeta=\frac{1}{\bm q\cdot\bm{\bar q}}\, \bm{\bar q}\cdot\dr\bm y\, .  
\end{equation}
 Then with $\mathscr{A}_\zeta = \bm q(\zeta)\cdot \bm{a}' $ we have 
\begin{equation}
\partial_{\bar{z}_\zeta} \Psi_\zeta^{-1} = - \mathscr{A}_{\zeta}\Psi_\zeta^{-1} \; .
\end{equation}
 
This exposes a key difference when compared to the $\text{IFT}_{2}$ counterpart. The operator $\partial_{\bar{z}_\zeta} $ has a kernel given by the space of holomorphic functions on $\mathbb{C}_{z_\zeta}$, and consequently solutions are defined up to a left action 
$$  \Psi_\zeta  \rightarrow g \Psi_\zeta \, ,  \quad   \partial_{\bar{z}_\zeta}   g = 0 \, , \quad g \in G^\mathbb{C}  \; .$$
As such $\Psi_{\zeta}$ is uniquely defined up to the left multiplication by a holomorphic group-valued function $g$. Unlike in 2d, resolving this ambiguity requires not just fixing the value of the solution at a single point, but also all of its derivatives. We therefore restrict ourselves to working with bounded holomorphic functions on $\mathbb{C}_{z_{\zeta}}$, for which fixing a base point again resolves the ambiguity in the kernel\footnote{This is equivalent to considering the one-point compactification,  $\mathbb{CP}^1_{z_\zeta} = \mathbb{C}_{z_\zeta} \bigcup \{ \infty \}$,  and asserting that the fundamental solution extends smoothly to this compactification and  resolves the ambiguity to one that is fixed by a choice of base point  $\remsph$ to normalise the fundamental solution.}.
Using this prescription, we define the following quantity,
\begin{equation}
    U_{\zeta}(z,z_0) = \Psi_{\zeta}^{-1}(z) \Psi_{\zeta}(z_{0}) \; ,
\end{equation}
which we dub the \emph{Cauchy transport operator} (CTO). 

It is desirable to attain a formal solution for $U_{\zeta}(z,z_0)$ as a series in $\mathscr{A}_\zeta$\footnote{We suppress $t$, $\tau$ and complex conjugate arguments, writing $U_\zeta(z,\tilde z)$ for $U_\zeta(z_\zeta,\bar z_\zeta,\tilde z_\zeta,\bar{\tilde z}_\zeta,\tau_\zeta,t)$ and similarly for $\mathscr A_\zeta$. The subscript $\zeta$ identifies the transverse plane. These functions need not be holomorphic in $z$.}. To do so, we start by introducing the Cauchy--Green one-form, which for two points $z,z_0\in\mathbb C_{z_\zeta}$ is given by
\begin{equation}
   G_{z ,z_0} (\hat{z}) \dr \hat{z}
=
-\frac{1}{\pi}
\left(
\frac{\dr \hat{z}}{z -\hat{z}}
+
\frac{\dr \hat{z}}{\hat{z}-z_0}
\right)
=
-\frac{1}{\pi}
\frac{z -z_0}{(z -\hat{z})(\hat{z}-z_0)}
\,\dr \hat{z} .
\end{equation}
Working with the area measure $\dr^2 z=\tfrac{\rmi}{2}\dr z\wedge\dr\bar z$, the endpoint derivatives of $G_{z,z_0}(\hat z)$ are\footnote{
We use the distributional identity
\begin{equation}\label{eq:CTOCauchy}
  \int_{\mathbb{C}_{z_\zeta} }\dr^2 z_\zeta   \delta^{(2)}(z_\zeta - w_\zeta)  f(z_\zeta , \bar{z}_\zeta  ) = \frac{1}{\pi} \int_{\mathbb{C}_{z_\zeta}} \dr^2 z_\zeta \partial_{\bar z_\zeta} \left( \frac{1}{z_\zeta - w_\zeta }  \right) f(z_\zeta , \bar{z}_\zeta  ) = f(w_\zeta, \bar w_\zeta)   
\end{equation}
where $\dr^2 z_\zeta=\dr x\wedge\dr y$ for $z_\zeta=x+\rmi y$.}
\begin{equation}
\label{eq:dCauchy}
    \partial_{\bar z_0}G_{z,z_0}(\hat z)=\delta^{(2)}(z_0-\hat z)
    \, , \qquad
    \partial_{\bar z}G_{z,z_0}(\hat z)=-\delta^{(2)}(z-\hat z)\, ,
\end{equation}
and differentiation in the integration variable gives
\begin{equation}\label{eq:dmidrho}
    \partial_{\bar{\hat z}}G_{z_1,z_0}(\hat z)
    =\delta^{(2)}(\hat z-z_1)-\delta^{(2)}(\hat z-z_0)\, .
\end{equation}
Using the above, we can recast \eqref{eq:ASDYM linear problem i} as the following integral equation
\begin{equation}\label{eq:BornSeries}
    U_\zeta(z , z_0) = \mathbf 1 + \int_{\mathbb{C}} \dr^2 \hat{z}  \;G_{z ,  z_0}(\hat{z}) \mathscr{A}_\zeta (\hat{z})    U_\zeta(\hat{z}, z_0)  \, ,
\end{equation}  
iteration of which leads to the following solution 
\[ 
U_\zeta(z, z_0)
= 
\mathbf 1
+
\sum_{m=1}^{\infty} 
\int_{\mathbb C^m}  
\prod_{j=1}^{\leftarrow m}
  \, ( \dr^2  z_j   G_{z_{j+1} , z_0}(z_j)  
\mathscr{A}_\zeta(z_j) ) \vert_{  z_{m+1} = z }    \, . 
\] 
Keeping the matrix ordering explicit, we obtain
\[
\begin{split}
U(z , z_0)
={}&
\mathbf 1
+
\sum_{m=1}^{\infty}(-1)^m
\int_{\mathbb C^m}
\frac{z- z_0}{
(z-z_m)
(z_m-z_{m-1})
\cdots
(z_2-z_1)
(z_1- z_0)}
\\
&\hspace{1.7cm}\times
\mathscr{A}_\zeta(z_m)
\cdots
\mathscr{A}_\zeta(z_1) \prod_{j=1}^{m}
\frac{\rmi\,\dr z_j\wedge\dr\bar z_j}{2\pi}
\\
 &=  
\sum_{m=0}^{\infty} 
\int_{\mathbb C^m}   \dr^{2m} \mathbf{z} g^{(m)}(z, z_0, \mathbf{z} ) 
\prod_{j=1}^{\leftarrow m}   
\mathscr{A}_\zeta(z_j)  \, . 
\end{split}
\]   
Here $\dr^{2m}\mathbf z=\prod_{j=1}^m\dr^2 z_j$, $g^{(0)}=1$ and, for $m\geq 1$,
\[
 g^{(m)}(z,z_0,\mathbf z)
 =\prod_{j=1}^m G_{z_{j+1},z_0}(z_j)\bigg|_{z_{m+1}=z}
 =\left(-\frac{1}{\pi}\right)^m
 \frac{z-z_0}{\prod_{j=0}^{m}(z_{j+1}-z_j)}\bigg|_{z_{m+1}=z}\, .
\]
Throughout this discussion, we work at the level of formal series, without addressing either convergence of the series or convergence of the integrals appearing in its individual terms.

Although one can simply view $z_0$ as a fixed reference base point for which $U_\zeta( z=z_0, z_0)= \mathbf{1}$, the CTO treats both arguments democratically, and enjoys many two-sided properties as a result.  To this end we establish several identities which will be employed extensively in the subsequent analysis of the CTO Poisson algebra: 
\begin{propo}\label{prop:CTOproperties}
      The solution $U_\zeta(z,\tilde{z})$ satisfies the following properties
      \begin{enumerate}
          \item[i)] $ \partial_{\bar{z}} U_\zeta(z, \tilde{z})= - \mathscr{A}_\zeta(z) U_\zeta(z, \tilde{z}) $ 
           \item[ii)] $ \partial_{\bar{\tilde{z}}} U_\zeta(z, \tilde{z})=  U_\zeta(z, \tilde{z})  \mathscr{A}_\zeta(\tilde{z})  $ 
         \item[iii)]  $\partial_{\bar{\hat z}}  [ U_\zeta (z, \hat{z}) X(\hat{z}) U_\zeta (\hat{z}, \tilde{z}) ]  =   U_\zeta (z,\hat{z})  [ \partial_{\bar{\hat z}} + \mathscr{A}_\zeta (\hat{z}) , X(\hat{z}) ] U_\zeta (\hat{z},\tilde{z})  $      \item[iv)] $ U_\zeta(z,\hat{z} ) U_\zeta(\hat{z} , \tilde{z}) = U_\zeta (z ,\tilde{z} )$  
                 \item[v)] $\delta U_\zeta (z, \tilde{z}) =  \int \dr^2 \hat{z} G_{z, \tilde{z}}(\hat{z} )     U_\zeta (z,\hat{z} ) \delta \mathscr{A}_\zeta (\hat{z} )  U_{\zeta}(\hat{z}  , \tilde{z} ) $ 
        \item[vi)] $\partial_zU_\zeta(z,\tilde{z}) = \frac{1}{\pi}  \int  \dr^2\hat{z}  \frac{\mathscr{A}_\zeta(\hat{z} )}{(z-\hat{z} )^2} \,U_\zeta(\hat{z} ,\tilde{z}) $  .  
      \end{enumerate}            
  \end{propo} 
   
\begin{figure}[h!]
    \centering
\begin{tikzpicture}[scale=0.8,
                        line cap=round,
                        line join=round,
                        font=\normalsize]
  \definecolor{ctoInk}{RGB}{29,41,53}
  \definecolor{ctoSphere}{RGB}{99,121,139}
  \definecolor{ctoAxis}{RGB}{185,88,21}
  \definecolor{ctoNormal}{RGB}{25,78,151}
  \definecolor{ctoTag}{RGB}{0,0,0}
  \def\realLabel{\mathbb{R}_{\tau_\zeta} }
  \def\planeLabel{\mathbb{C}_{z_\zeta}} 

  \def\radCTO{2.25}
  \def\angCTO{42}
  \coordinate (O) at (0,0);
  \coordinate (N) at (\angCTO:\radCTO);
  \coordinate (R) at (\angCTO:5.78);
  \coordinate (L) at ({180+\angCTO}:3.42);

  \coordinate (A) at (-4.05,2.39);
  \coordinate (B) at (-1.63,4.32);
  \coordinate (D) at ( 4.58,-0.42);
  \coordinate (C) at ($(B)+(D)-(A)$);
  \coordinate (Z0) at (-1.0,3.03);
  \coordinate (Z)  at ( 5.0,1.74);

  \draw[ctoAxis,line width=0.9pt] (L) -- ({180+\angCTO}:\radCTO);
  \draw[draw=ctoSphere,fill=ctoSphere!4,line width=0.65pt]
    (O) circle[radius=\radCTO cm];
  \draw[ctoSphere!85,line width=0.5pt,dash pattern=on 3pt off 3pt]
    (\radCTO,0) arc[start angle=0,end angle=180,
                     x radius=\radCTO cm,y radius=0.64cm];
  \draw[ctoSphere!85,line width=0.55pt]
    (-\radCTO,0) arc[start angle=180,end angle=360,
                      x radius=\radCTO cm,y radius=0.64cm];
  \draw[ctoAxis!80,line width=0.8pt,dash pattern=on 4pt off 2.7pt]
    ({180+\angCTO}:\radCTO) -- (O);

  \draw[draw=ctoInk,fill=ctoNormal!6,fill opacity=0.78,line width=0.8pt]
    (A) -- (B) -- (C) -- (D) -- cycle;
  \fill[ctoInk] (Z0) circle[radius=1.85pt]
    node[above right,inner sep=3pt] {$z_0$};
  \fill[ctoInk] (Z) circle[radius=1.85pt]
    node[right,inner sep=4pt] {$z$};
  \node[ctoInk,below right] at ($(D)!0.15!(C)$) {$\planeLabel$};

  \draw[ctoAxis,line width=0.95pt] (N) -- (R)
    node[below right,inner sep=3pt] {$\realLabel$};
  \draw[ctoNormal,line width=1.25pt,
        -{Stealth[length=3.0mm,width=2.2mm]},shorten >=1.6pt]
    (O) -- (N);
  \node[ctoNormal] at ($(N)+(-0.04,-0.62)$) {$\tau  \bm{n}_\zeta$};
  \fill[ctoNormal] (O) circle[radius=1.35pt];
  \fill[ctoInk] (N) circle[radius=2.0pt];

  \node[ctoTag,font=\large,inner sep=5pt] (PNtag) at (-4.03,4.53)
    {$\mathbb{R}^3$};
  \draw[ctoTag,line width=0.65pt,rounded corners=2pt]
    (PNtag.south west) -| (PNtag.north east);
\end{tikzpicture} 
\caption{The choice of a fixed value of $\zeta$ defines a preferential unit vector $\bm{n}_\zeta$ and a splitting of $\mathbb{R}^3 = \mathbb{R}_{\tau_\zeta} \times \mathbb{C}_{z_\zeta}$ .  The CTO is defined by a choice of transverse complex plane corresponding to a fixed value of $\tau$ and by two marked points $z$ and $z_0$ in this plane. }
\label{fig:CTOpicture}
\end{figure}
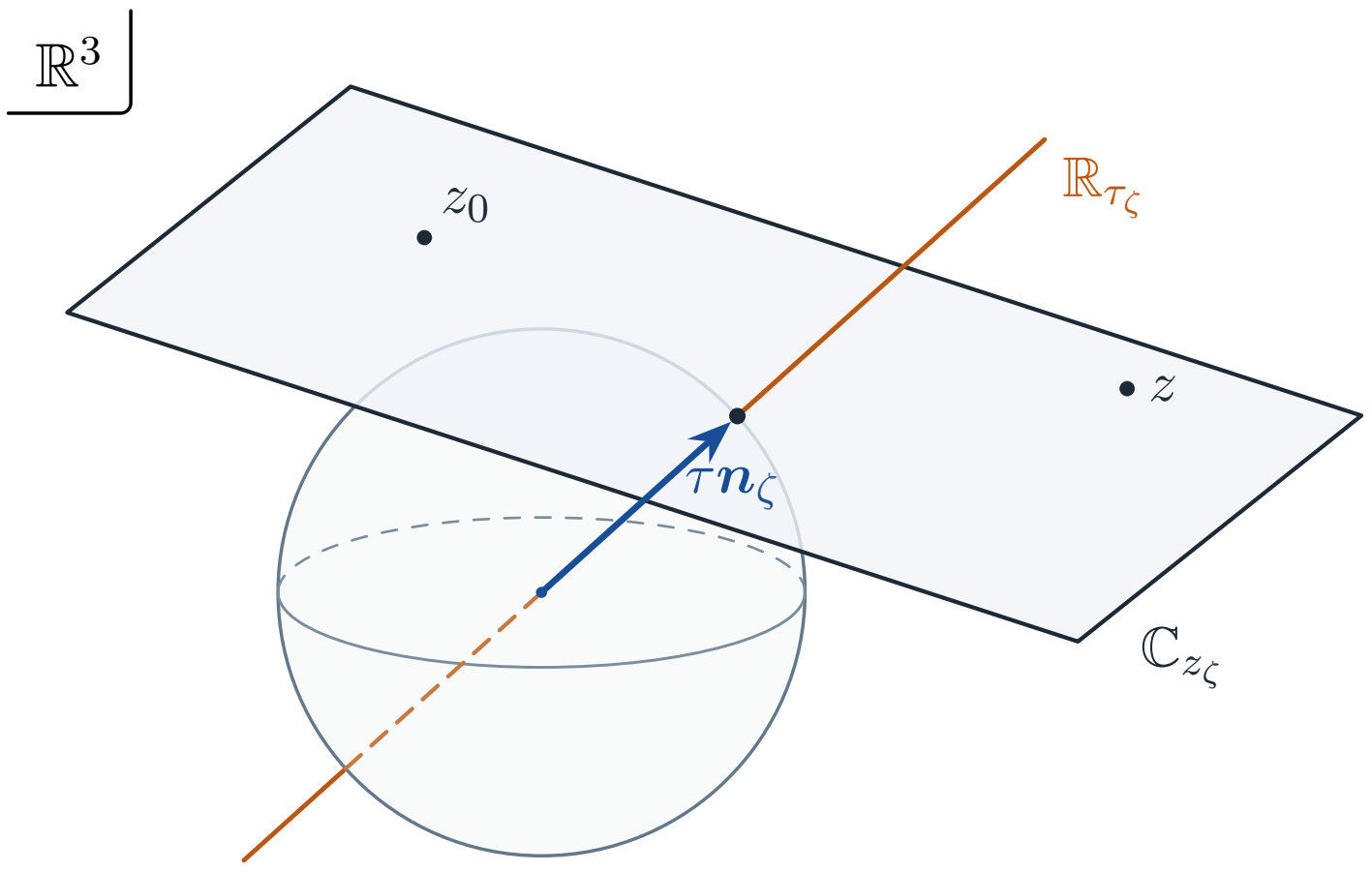

\begin{proof} 
Part (i) follows by differentiating \eqref{eq:BornSeries} and using \eqref{eq:dCauchy}. To see this directly in the formal Born series, we differentiate term by term and obtain
\[ \begin{split}
\partial_{\bar{z}} U(z,\tilde{z}) &=\sum_{m=1}^{\infty}(-1)^m
\int_{\mathbb C^m}
\frac{ \pi (z_m-\tilde{z}) \delta^{(2)}(z- z_m)}{
(z_m-z_{m-1})
\cdots
(z_2-z_1)
(z_1-\tilde{z})}
\\
 &\hspace{1.7cm}\times
\mathscr{A}_\zeta(z_m)
\cdots
\mathscr{A}_\zeta(z_1) \prod_{j=1}^{m}
\frac{\rmi\,\dr z_j\wedge\dr\bar z_j}{2\pi}\, ,  \\
&= \sum_{m=1}^{\infty} - (-1)^{m-1} 
\int_{\mathbb C^{m-1}}
\frac{    (z -\tilde{z})  }{
(z-z_{m-1})
\cdots
(z_2-z_1)
(z_1-\tilde{z})}
\\
 &\hspace{1.7cm}\times
\mathscr{A}_\zeta(z) \mathscr{A}_\zeta(z_{m-1})
\cdots
\mathscr{A}_\zeta(z_1) \prod_{j=1}^{m-1}
\frac{\rmi\,\dr z_j\wedge\dr\bar z_j}{2\pi}\, ,  \\
&= -\mathscr{A}_\zeta(z) \sum_{m=1}^{\infty}   (-1)^{m-1} 
\int_{\mathbb C^{m-1}}
\frac{    (z -\tilde{z})  }{
(z-z_{m-1})
\cdots
(z_2-z_1)
(z_1-\tilde{z})}
\\
 &\hspace{1.7cm}\times
 \mathscr{A}_\zeta(z_{m-1})
\cdots
\mathscr{A}_\zeta(z_1) \prod_{j=1}^{m-1}
\frac{\rmi\,\dr z_j\wedge\dr\bar z_j}{2\pi}\, ,  \\
&=  -\mathscr{A}_\zeta(z)  U(z, \tilde{z})  
\end{split}   
\] 
thus establishing 
$  \partial_{\bar{z}} U(z,\tilde{z}) =  -\mathscr{A}_\zeta(z)  U(z, \tilde{z})  $.  
The result for the differentiation at the other leg follows in the same fashion thus establishing {\em (i)} and {\em (ii)}.    From these {\em (iii)} is an immediate corollary. 
To establish transitivity \emph{(iv)}, collect the terms of order $l$ in the product
$U(z,\hat z)U(\hat z,\tilde z)$. Write $x_0=\tilde z$, $x_{l+1}=z$ and
$\Delta=\prod_{j=0}^l(x_{j+1}-x_j)$. If the right factor contributes $n$ insertions, the link from $x_n$ to $x_{n+1}$ is split at $\hat z$. Summing over the possible splits, the coefficient of $\mathscr A_\zeta(x_l)\cdots\mathscr A_\zeta(x_1)$ with respect to $\dr^{2l}\mathbf x$ is
\[
\begin{aligned}
 h(z,\hat z,\tilde z;\mathbf x)
 &=\left(-\frac{1}{\pi}\right)^l
 \frac{(z-\hat z)(\hat z-\tilde z)}{\Delta}
 \sum_{n=0}^{l}\frac{x_{n+1}-x_n}{(x_{n+1}-\hat z)(\hat z-x_n)}\\
 &=\left(-\frac{1}{\pi}\right)^l
 \frac{(z-\hat z)(\hat z-\tilde z)}{\Delta}
 \sum_{n=0}^{l}\left(\frac{1}{x_{n+1}-\hat z}-\frac{1}{x_n-\hat z}\right)\\
 &=\left(-\frac{1}{\pi}\right)^l\frac{z-\tilde z}{\Delta}
 =g^{(l)}(z,\tilde z,\mathbf x)\, .
\end{aligned}
\]
Thus $U(z,\hat z)U(\hat z,\tilde z)=U(z,\tilde z)$ order by order.

For the variation formula \emph{(v)}, vary the insertion at $x$ in a term of order $l+1$. Let $p$ and $q$ be the numbers of insertions to its left and right, respectively, with $p+q=l$. In the ordering of the integration variables we then have $\mathbf z=(\mathbf v,x,\mathbf u)$, where $\mathbf u$ labels the $p$ insertions on the left and $\mathbf v$ the $q$ on the right. The kernel factorises as
\[
 g^{(l+1)}(z,\tilde z,\mathbf z)
 =g^{(p)}(z,x,\mathbf u)\,G_{z,\tilde z}(x)\,g^{(q)}(x,\tilde z,\mathbf v)\, .
\]
Summing over $p$ and $q$ reconstructs $U(z,x)$ and $U(x,\tilde z)$ on the two sides of $\delta\mathscr A_\zeta(x)$, leaving the integral over $x$ in \emph{(v)}.

Property  \textit{(vi)}  follows directly by differentiation with respect to $z$ of the integral equation \eqref{eq:BornSeries} that defines $U$: 
\begin{equation}
    \partial_z U_\zeta( z , \tilde{z} ) = \int_{\mathbb{C}} \dr^2 \hat{z}     \partial_z G_{z,  \tilde{z}}(\hat{z}) \mathscr{A}_\zeta (\hat{z})    U_\zeta(\hat{z}, \tilde{z})  = \frac{1}{\pi }  \int_{\mathbb{C}} \dr^2 \hat{z} \frac{1}{(z-\hat{z})^2} \mathscr{A}_\zeta (\hat{z})    U_\zeta(\hat{z}, \tilde{z})  \,  .  
\end{equation}
The singular kernel $(z-\hat z)^{-2}$ is understood in the principal-value sense.
\end{proof}
 \begin{rem}
 The underlying construction presented above parallels aspects of the work introduced in \cite{Mason:2010yk} and developed in a form particularly close to the present one in \cite{Bullimore:2011ni}. These constructions discuss holomorphic generalisations of non-Abelian Wilson loops defined over the twistor line. As the twistor correspondence identifies a twistor line with a point in spacetime,  the operators considered in these works are local on spacetime.
 
This contrasts with the CTOs introduced here, which are
inherently non-local in spacetime. Indeed, although a CTO
$U_\zeta(z,z_0)$ is labelled by a pair of points, its functional
dependence on the gauge field extends over the entire transverse
complex plane $\mathbb{C}_{z_\zeta}$ containing them. This is
immediately apparent from the Born series representation, in
which the Cauchy-Green kernel has support on the whole complex
plane. This geometric picture is illustrated in
Figure~\ref{fig:CTOpicture}.
\end{rem}

\noindent 

\subsection{Poisson algebra of Cauchy transport operators }
We now arrive at one of the principal results of this work, namely that the Cauchy Transport Operators provide a higher-dimensional analogue of the familiar transport operators of two-dimensional integrable field theories. Remarkably, despite their intrinsically non-local construction over complex planes in three-dimensional space, their Poisson brackets admit a closed exchange algebra. The following theorem establishes this algebra and provides the higher-dimensional counterpart of the Maillet structure reviewed in the preceding section.
\begin{theo}[Cauchy transport exchange algebra]
For $i=0,1$, write the endpoints $y_i,y'_i\in\mathbb R^3$ in the two adapted coordinate systems as
\begin{equation} \label{eq: y in terms of zs}
\begin{aligned}
     \bm{y}_i &=  \tau  \bm{n}_\zeta + z_i \bm{\bar{q}}_\zeta + \bar{z}_i \bm{q}_\zeta  = \tilde{\tau}_i   \bm{n}_{\zeta'} + \tilde{z}_i \bm{\bar{q}}_{\zeta'} + \bar{\tilde{z}}_i \bm{q}_{\zeta'}    \\ 
    \bm{y}'_i &=  \tau'  \bm{n}_{\zeta'} + w_i \bm{\bar{q}}_{\zeta'} + \bar{w}_i \bm{ q}_{\zeta'} =  \tilde{\tau}'_i  \bm{n}_\zeta + \tilde{w}_i \bm{\bar{q}}_\zeta + \bar{\tilde{w}}_i \bm{ q}_\zeta   \,  .    
\end{aligned}
\end{equation}
  When the Poisson bracket of Lax operators takes the form of proposition \ref{prop:4dMaillet}, the Poisson algebra of  CTOs $U_{\one} (z_1, z_0) \equiv U_\zeta(z_1, z_0, \tau)\otimes \mathbf{1} $ and   $U_{\two \,}  (w_1, w_0)\equiv \mathbf{1}  \otimes U_{\zeta'}(w_1, w_0, \tau' )$  is given by 
 \begin{equation}
\begin{aligned}
    & \{ U_{\one}(z_1, z_0), U_{\two \,}( w_1, w_0   ) \}   \\ 
&=     \mu_{\zeta' \zeta}  \delta(\tau  - \tilde{\tau}'_1 )   G_{z_1, z_0}( \tilde{w}_1  )  U_{\one}(z_1 , \tilde{w}_1   )  \Cquad U_{\two \,} ( w_1  , w_{  0}  )  U_{\one}(\tilde{w}_1 ,z_0 ) \\
&\phantom{=} -  \mu_{\zeta' \zeta}  \delta(\tau  - \tilde{\tau}'_0 )  G_{z_1, z_0}( \tilde{w}_0  )  U_{\one}(z_1 , \tilde{w}_0   )   U_{\two \,} ( w_1  , w_{  0}  )  \Cquad   U_{\one}(\tilde{w}_0 ,z_0 )\\ 
&\phantom{=} -  \mu_{\zeta \zeta'}  \delta(\tau' - \tilde{\tau}_1  )   G_{w_1,w_0}(\tilde{z}_1)  U_{\two \,} (w_1 , \tilde{z}_1   )   \Cquad U_{\one}( z_1  , z_{  0}  )  U_{\two \,} (\tilde{z}_1   ,w_0)\\
&\phantom{=} + \mu_{\zeta \zeta'}  \delta(\tau' - \tilde{\tau}_0  )   G_{w_1,w_0}(\tilde{z}_0)  U_{\two \,} (w_1 , \tilde{z}_0   )    U_{\one}( z_1  , z_{  0}  )  \Cquad  U_{\two \,} (\tilde{z}_0   ,w_0)    \, , 
\end{aligned} 
  \end{equation}
where the coefficient of the exchange kernel is
$$ 
\mu_{\zeta\zeta'}=\frac{\rmi\,\c\, K_{\zeta,\zeta'}}{2(1+\zeta'\bar\zeta')^2\,\phi(\zeta')}\, .
$$
 \end{theo}
 \begin{rem}
     Before providing the proof, several remarks are in order. First, all Poisson brackets here are understood to be the reduced ones obtained after taking the  quotient by the St\"uckelberg redundancy.   Secondly, the presence of the $\delta$-functions of $\tau$ on the right hand side is significant and readily admits a simple geometric interpretation; we observe that the $\delta$-function
    \[
    \delta(\tau-\tilde{\tau}'_i)
    = \delta\big(\tau-\bm{n}_\zeta\cdot\bm{y}'_i\big)
    \]
    has support precisely when the endpoint $\bm{y}'_i$ of the
    second CTO  lies exactly on the transverse complex plane defined by the first CTO.   Third, the Cauchy kernels become singular when the end points of two CTOs coincide.  Such configurations will be important in what follows, but necessitate a  prescription that we will develop below. 
 \end{rem}

   \begin{proof}
   To evaluate  this we view the Poisson bracket as a derivation acting on its  second argument, i.e.   $ \{ U_{\one}(z_1, z_0), U_{\two \,}( w_1, w_0   ) \}     \equiv \delta_1 U_{\two \,}( w_1, w_0   )$   allowing us to twice invoke property  \textit{(v)} of prop \ref{prop:CTOproperties}: 
      \begin{equation}
      \begin{aligned}
                \{ U_{\one}(z_1, z_0), U_{\two \,}( w_1, w_0   ) \} &= \int \dr^2 \hat{w} G_{w_1, w_0}(\hat{w})   U_{\two \,}(w_1 , \hat{w} ) \{  U_{\one}(z_1, z_0) , \mathscr{A}(\hat{w})_{\two \,} \}   U_{\two \,}( \hat{w}, w_0  ) \\
                &= \int \dr^2 \hat{w} \dr^2 \hat{z} \  G_{w_1, w_0}(\hat{w}) G_{z_1, z_0}(\hat{z}) \,  \\ 
                &\qquad \qquad \times  U_{\two \,}(w_1 , \hat{w} )  U_{\one}(z_1 , \hat{z} ) \{ \mathscr{A}(\hat{z})_{\one} , \mathscr{A}(\hat{w})_{\two \,} \}   U_{\one}( \hat{z}, z_0  )    U_{\two \,}( \hat{w}, w_0  )\, . 
      \end{aligned} 
\end{equation}
      We now invoke the algebra of proposition \ref{prop:4dMaillet},  
\begin{equation}      \begin{aligned}
        \{ U_{\one}(z_1, z_0), U_{\two \,}( w_1, w_0   ) \} &=  \int \dr^2 \hat{w} \dr^2 \hat{z} \  G_{w_1, w_0}(\hat{w}) G_{z_1, z_0}(\hat{z})  U_{\two \,}(w_1 , \hat{w} )  U_{\one}(z_1 , \hat{z} )  \,  \\  
        &\qquad \times \left( [  \partial_{\bar{\hat{z} }} + \mathscr{A}(\hat{z})_{\one} , \mathscr{R}_{\zeta,\zeta'} ] - [   \partial_{\bar{\hat{w} }} + \mathscr{A}(\hat{w})_{\two \,}, \mathscr{R}_{\zeta',\zeta} ]   \right) \,  \\   
     &\qquad   \qquad \times U_{\one}( \hat{z}, z_0  )    U_{\two \,}( \hat{w}, w_0  ) \, . 
           \end{aligned}
\end{equation}
Implicit in $\mathscr{R}_{\zeta,\zeta'}(\hat{z}, \hat{w}) =  \tfrac{1}{2}\rmi   \c \phi(\zeta')^{-1} K_{\zeta,\zeta'} \delta^{(3)}(\hat{y} -\hat{y}') \Cquad $ is a three-dimensional delta function  between the points 
$$
\hat{y} =\tau  \bm{n}_\zeta + \hat{z}  \bm{\bar{q}}_\zeta + \bar{\hat{z}} \bm{q}_\zeta  \, , \quad \hat{y}' =  \tau'  \bm{n}_{\zeta'} + \hat{w}  \bm{\bar{q}}_{\zeta'} + \bar{\hat{w}}  \bm{ q}_{\zeta'} \, .  
$$

 Now we can employ \textit{(iii)} of prop \ref{prop:CTOproperties} to immediately simplify the result 
 \begin{equation}      \begin{aligned}
        \{ U_{\one}(z_1,z_0),U_{\two}(w_1,w_0)\}
        &=\int \dr^2\hat w\,\dr^2\hat z\,G_{w_1,w_0}(\hat w)G_{z_1,z_0}(\hat z)\\ 
        &\quad\times\Big[ \partial_{\bar{\hat{z}} } \left(  U_{\two \,}(w_1 , \hat{w} )  U_{\one}(z_1 , \hat{z} )\mathscr{R}_{\zeta,\zeta'} U_{\one}( \hat{z}, z_0  )    U_{\two \,}( \hat{w}, w_0  )  \right) \\ & \qquad   -   \partial_{\bar{\hat{w}} } \left(  U_{\two \,}(w_1 , \hat{w} )  U_{\one}(z_1 , \hat{z} )\mathscr{R}_{\zeta',\zeta} U_{\one}( \hat{z}, z_0  )    U_{\two \,}( \hat{w}, w_0  )  \right)\Big] \, . 
           \end{aligned}
\end{equation}
Integrating by parts and using \eqref{eq:dmidrho} gives four endpoint terms. The $\hat z$ derivative enters with a plus sign before integration by parts, so the contribution at $z_1$ is
\begin{align*}
  &\phantom{=}-\int \dr^2 \hat{w} \dr^2 \hat{z}  \delta^{(2)}( \hat{z} - z_1)  G_{w_1, w_0}(\hat{w})U_{\two}(w_1 , \hat{w} )  U_{\one}(z_1 , \hat{z} )\mathscr{R}_{\zeta,\zeta'} U_{\one}( \hat{z}, z_0  )    U_{\two}( \hat{w}, w_0  )   \\
   & =  -\int \dr^2 \hat{w}  G_{w_1, w_0}(\hat{w})U_{\two}(w_1 , \hat{w} )  U_{\one}(z_1 ,
   z_1  )\mathscr{R}_{\zeta,\zeta'} U_{\one}( 
  z_1, z_0  )    U_{\two}( \hat{w}, w_0  ) \\
    & =  -\int \dr^2 \hat{w}  G_{w_1, w_0}(\hat{w})U_{\two}(w_1 , \hat{w} )  \mathscr{R}_{\zeta,\zeta'} U_{\one}( 
  z_1, z_0  )    U_{\two}( \hat{w}, w_0  ) \, . 
\end{align*}
The delta function in $\mathscr{R}_{\zeta,\zeta'}$ is   also localised to $\delta^{(3)}(y_1 -\hat{y}')$ following the integration over $\hat{z}$.  Adapting to the coordinates at hand we have 
\begin{equation}
 \delta^{(3)}( y_1 - \hat{y}') = \frac{1}{(1+ \zeta' \bar{\zeta'})^2} \delta(\tau' - \tilde{\tau}_1 ) \delta^{(2)}(\hat{w} - \tilde{z}_1 )  \, .   
\end{equation}
The $\hat w$ integral therefore gives
\begin{equation}
    -\mu_{\zeta\zeta'}\,\delta(\tau'-\tilde\tau_1)\,G_{w_1,w_0}(\tilde z_1)\,
    U_{\two}(w_1,\tilde z_1)\,\Cquad\, U_{\one}(z_1,z_0)\,U_{\two}(\tilde z_1,w_0)\, .
\end{equation}
Here $\mu_{\zeta\zeta'}$ is the coefficient $\rmi\,\c\,K_{\zeta,\zeta'}/(2\phi(\zeta'))$ in $\mathscr R_{\zeta,\zeta'}$ multiplied by the Jacobian $(1+\zeta'\bar\zeta')^{-2}$. The contribution at $z_0$ has the opposite sign. The minus sign in front of the $\hat w$ derivative reverses the pair of signs at $w_1$ and $w_0$.
    \end{proof}

The time evolution of transport operators in $\text{IFT}_2$ is governed by flatness of the Lax connection, as expressed in eq.~\eqref{2dtransporttimeevo}. The ASDYM Lax equations imply a corresponding relation for Cauchy transport operators, with the time derivative replaced by the complex derivative $(\partial_t+\rmi\partial_{\tau_\zeta})$  which notably depends on the spectral parameter that defines the CTO in question.

\begin{propo}\label{prop:CTOtimeevolution}
    When $A'$ obeys the anti-self-dual Yang--Mills equations, the CTO satisfies
    \begin{equation}
 \left(\partial_t+\rmi\partial_{\tau_\zeta}\right)U_\zeta(z_1,z_0)
 =U_\zeta(z_1,z_0)\,\mathscr B_{\zeta,\bar\zeta}(z_0)
  -\mathscr B_{\zeta,\bar\zeta}(z_1)\,U_\zeta(z_1,z_0)\, ,
    \end{equation}
in which under the $3+1$ splitting we use       $\mathscr{B}_{\zeta,\bar{\zeta}} =A'_t + \rmi  \bm{n}_\zeta \cdot \bm{a}' $.  
\end{propo}

\begin{proof}
As the  time  evolution along $V$ can be considered as a derivation we employ part \textit{(v)} of prop \ref{prop:CTOproperties}: 
 $$
 \partial_t U_\zeta (z_1, z_0) =  \int \dr^2 \hat{z} G_{z_1, z_0}(\hat{z})     U_\zeta (z_1,\hat{z})  \partial_t(\mathscr{A}_\zeta (\hat{z}) )  U_{\zeta}( \hat{z} , z_0 )  \, . 
$$
Let us recall the four-dimensional Lax formulation of the ASDYM equations adapted to the  `3+1' splitting of proposition \ref{prop:Lax3plus1} for which 
$$
[\mathscr{L}_\zeta, \widetilde{\mathscr{M}}_{\zeta,\bar{\zeta}} ] = 0 \, , \quad \mathscr{L}_\zeta = \partial_{\bar{z}_\zeta} + \mathscr{A}_\zeta \, , \quad \widetilde{\mathscr{M}}_{\zeta,\bar{\zeta}} = \partial_t + \rmi \partial_{\tau_\zeta} +  \mathscr{B}_{\zeta,\bar{\zeta}} \, ,
$$
and these imply \[
  \left(  \partial_t + \rmi \partial_{\tau_\zeta} \right)   \mathscr{A}_\zeta =   \partial_{\bar{z}_\zeta} \mathscr{B}_{\zeta,\bar{\zeta}}  +  [ \mathscr{A}_\zeta, \mathscr{B}_{\zeta,\bar{\zeta}}   ]\, . 
\]
   Using   \textit{(iii)} of prop \ref{prop:CTOproperties} this leads to
\begin{equation}
\begin{aligned}
         \left(  \partial_t + \rmi \partial_{\tau_\zeta} \right)   U_\zeta (z_1, z_0) & =    \int \dr^2 \hat{z} G_{z_1, z_0}(\hat{z})     U_\zeta (z_1,\hat{z}) [\partial_{\bar{\hat z}} +\mathscr{A}_\zeta,     \mathscr{B}_{\zeta,\bar{\zeta}}  ](\hat{z})   U_{\zeta}( \hat{z} , z_0 )  \\ 
         &=    \int \dr^2 \hat{z} G_{z_1,z_0}(\hat{z})    \partial_{\bar{\hat{z}}} \left[   U_\zeta (z_1,\hat{z})  \mathscr{B}_{\zeta,\bar{\zeta}}  (\hat{z})  U_{\zeta}( \hat{z} , z_0 )   \right]  \, . 
\end{aligned}
\end{equation}
Integrating by parts transfers the derivative to $G$ with a minus sign. By \eqref{eq:dmidrho} the term at $z_0$ is therefore positive and the term at $z_1$ negative, in agreement with \eqref{2dtransporttimeevo}.
\end{proof}

\subsection{$\mathbb{R}^3$ coordinatisation} \label{subsec: affine parameterisation of CTO} Labelling a  CTO, $ U_{\zeta}( z_1,  z_ 0 , \tau )$, in the coordinates adapted from the Cauchy-Riemann structure induced on $\mathbb{PN}$, along $\mathbb{R}^{3} \cong\mathbb{C}_{z_\zeta} \times \mathbb{R}_{\tau_\zeta}$ proved effective in establishing its analytical properties. Each CTOs depends on two independent spacetime points and  defines a non-local operator. As such, in the interest of making this spacetime dependence more manifest, it is advantageous in certain scenarios to work directly in terms of the spacetime coordinates $\{ \bm{y}_0, \bm{y}_1, \bm{y}'_0 , \bm{y}'_1\} $ defined in eq.~\eqref{eq: y in terms of zs}.  With this in mind we  note that the arguments of the CTO can be understood as being labelled by two points in $\mathbb{R}^3$ according to 
$$
U_\zeta(z_1,  z_0, \tau) = U_\zeta \left(\frac{\bm{q}_\zeta\cdot \bm{y}_1}{ \bm{q}_\zeta\cdot  \bar{\bm{q}}_\zeta } ,   \frac{\bm{q}_\zeta\cdot \bm{y}_0}{ \bm{q}_\zeta\cdot  \bar{\bm{q}}_\zeta }   ,   \bm{n}_\zeta \cdot \bm{y}_i \right) \equiv U_\zeta(y_1,  y_0) \, ,
$$
where the requirement that   $\bm{n}_\zeta \cdot (\bm{y}_1 - \bm{y}_0)  = 0  $ is understood . 

For the operator $\nabla_\zeta = \bm{q}_\zeta \cdot \bm{\nabla}$ we introduce the Green distribution $H_\zeta(y_1, y_0; x ) $ supported on the characteristic plane  of the $\bm{y}_i$, obeying 
$$
\nabla_\zeta H_\zeta(y_1, y_0; x )  =  \delta^{(3)}(y_1 - x) - \delta^{(3)}(y_0 - x) \,  ,
$$
 given explicitly by 
$$
2 \pi H_\zeta(y_1, y_0; x )  =  \frac{\delta \left( \bm{n}_\zeta \cdot ( \bm{y}_0 - \bm{x} ) \right)  }{\bm{q}_\zeta \cdot ( \bm{y}_0 - \bm{x} )  } - \frac{\delta\left(  \bm{n}_\zeta \cdot ( \bm{y}_1 - \bm{x} ) \right)  }{\bm{q}_\zeta \cdot ( \bm{y}_1 - \bm{x} )  }  \, ,
$$
although we often use the convenient shorthand 
$$ H(x') = H_\zeta(y_1, y_0; x' )  \, ,  \quad  H'(x ) = H_{\zeta'} (y'_1, y'_0; x ) \, .  $$
To present the exchange we strip the three-dimensional $\delta$-function from the $\mathscr{R}$ operator of proposition \eqref{prop:4dMaillet} and define 
$$
\mathscr{R}_{\zeta,\zeta'}=\mathsf{R}_{12}  \delta^{(3)}(y-y')  =  R_{\zeta , \zeta'} \Cquad \delta^{(3)}(y-y')  \, ,
$$
$$
 \mathscr{R}_{\zeta',\zeta}=\mathsf{R}'_{12}  \delta^{(3)}(y-y')  =  R'_{\zeta' , \zeta} \Cquad \delta^{(3)}(y-y')  \, . 
$$
Then we have 
\begin{equation}\label{eq:Poisson_algebra_of_CTOsv1}
\begin{aligned}
      \{ U_{\one}(y_1, y_0), U_{\two}( y'_1, y'_0   ) \}    =    & ~ H(y'_1)       U_{\one}(y_1 , y'_1   )  \mathsf{R}'_{12}    U_{\one}(y'_1 , y_0 )   U_{\two} (y'_1 , y'_0 )  \\
&\phantom{=} -    H(  y'_0)   U_{\two} ( y'_1  , y'_0  ) U_{\one}(y_1, y'_0  )  \mathsf{R}'_{\one \two}      U_{\one}(y'_0 , y_0 )\\ 
&\phantom{=} -    H'(  y_1)   U_{\two} (y'_1   ,y_1)    \mathsf{R}_{\one \two}     U_{\one}( y_1 , y_0  )  U_{\two} (y_1   ,y'_0)\\
&\phantom{=} +    H'( y_0)   U_{\two} (y'_1   ,y_0)       U_{\one}( y_1 , y_0  )  \mathsf{R}_{12}  U_{\two} (y_0  , y'_0)    \, .  
\end{aligned} 
  \end{equation}
Notice that the $\mathsf{R}$ operators appear dressed by the transport operators in these expressions.   This allows us to establish the following presentation

\begin{propo}
The Poisson bracket of two CTOs denoted by  
  $$
  \mathsf{U}_\one \equiv U_{\zeta, 
  \one }(y_1, y_0) \, \quad  \mathsf{U}'_\two  \equiv U_{\zeta', \two }(y'_1, y'_0) 
  $$
can be expressed as  
\begin{equation}
\begin{aligned}\label{eq:Poisson_algebra_of_CTOs}
     \{  \mathsf{U}_\one   , \mathsf{U}'_\two  \}    =    R_{\zeta' \zeta}  \left(  \frac{\delta  \mathsf{U}_\one }{\delta    \mathscr{A}_{\two}(y'_1) } \mathsf{U}'_\two      -      \mathsf{U}'_\two  \frac{\delta  \mathsf{U}_\one }{\delta    \mathscr{A}_{\two}(y'_0) }    \right)  -  R_{\zeta \zeta'}   \left(  \frac{\delta  \mathsf{U}'_\two }{\delta    \mathscr{A}'_{\one}(y_1) } \mathsf{U}_\one      -     \mathsf{U}_\one    \frac{\delta  \mathsf{U}'_\two }{\delta    \mathscr{A}'_{\one}(y_0) }    \right)   \, . 
\end{aligned}  
  \end{equation}
  in which $\mathscr{A}'_{\one}(y) \equiv  \mathscr{A}_{\zeta'} ^A(y)  T_{A \one} $, $\mathscr{A}_{\two}(y) \equiv  \mathscr{A}_\zeta ^A(y)  T_{A \two} $ and functional derivatives are projected in the tensor product as 
  $$
  \frac{\delta  }{\delta    \mathscr{A}'_{\one}(y) } \equiv  T^A_{\one}  \frac{\delta  }{\delta    \mathscr{A}^A_{\zeta'}(y) }  \, . 
  $$
\end{propo}
\begin{proof}
The stated result follows from eq.~\eqref{eq:Poisson_algebra_of_CTOsv1} under the observation that
\begin{equation}
     H(  x)  U_{\zeta, \one}(y_1, x )  \mathsf{R}'_{\one \two}      U_{\zeta,  \one}(x, y_0 ) =  \tr_{\one}\left( \mathsf{R}'_{\one \two}   T^A_\one \right)  \frac{\delta U_{\one}(y_1, y_0 )  }{\delta \mathscr{A}^A_{\zeta}(x) } = R_{\zeta' \zeta}  \frac{\delta U_{\zeta, \one}(y_1, y_0 )  }{\delta \mathscr{A}_{\zeta, \two}(x) }  \, . 
\end{equation}
  where $\mathsf{R}'_{\one \two}  =R_{\zeta' \zeta} \Cquad$.  To see this we recall property (v) of proposition \ref{prop:CTOproperties},
$$\delta U_\zeta (z, \tilde{z}) =  \int \dr^2 \hat{z} G_{z, \tilde{z}}(\hat{z} )     U_\zeta (z,\hat{z} ) \delta \mathscr{A}_\zeta (\hat{z} )  U_{\zeta}(\hat{z}  , \tilde{z} ) $$
which we pass to a manifestly three-dimensional presentation as  
\begin{equation}
\begin{aligned}
       \delta U_\zeta (y_1, y_0) &=  \frac{1}{2 |q_\zeta|^2} \int \dr^3 \hat{y} 
\delta( \bm{n}_\zeta\cdot (\hat{\bm{y}}  - \bm{y}_1) ) 
G_{z, \tilde{z}}(\hat{z} )      U_\zeta (y_1,\hat{y} ) \delta \mathscr{A}_\zeta (\hat{y} )  U_{\zeta}(\hat{y}  , y_0 ) \\
&=   \int \dr^3 \hat{y} 
 H_\zeta(y_1, y_0, \hat{y} )      U_\zeta (y_1,\hat{y} ) \delta \mathscr{A}_\zeta (\hat{y} )  U_{\zeta}(\hat{y}  , y_0 ) 
\end{aligned}
\end{equation}
whence we obtain 
\begin{align}
     \frac{\delta U_\zeta (y_1, y_0) }{\delta \mathscr{A}^A_\zeta (x )  } &=  \int \dr^3 \hat{y} 
 H_\zeta(y_1, y_0, \hat{y} )      U_\zeta (y_1,\hat{y} ) T_A \delta^{(3)}(\hat{y}- x)   U_{\zeta}(\hat{y}  , y_0 ) \nn  \\
 &=  H_\zeta(y_1, y_0, x )      U_\zeta (y_1,x ) T_A    U_{\zeta}(x  , y_0 )\, . 
\end{align}
Then we use that $  
\tr_\one( \Cquad  T_\one^{A}) T_{A, \one} = \Cquad   
$
to complete the result. 
 
 \end{proof}
  \begin{rem}
The presentation \eqref{eq:Poisson_algebra_of_CTOs} makes
no explicit reference to the Green distribution underlying the construction of the CTOs. 
Interestingly, the exchange algebra of conventional transport
operators in $\mathrm{IFT}_2$ admits precisely the same
presentation  (see appendix A of \cite{DoreyVicedo2007} for a calculation that is readily adaptable to this end). The role of $H_\zeta$ in the functional derivative is played by the difference of Heaviside functions
$\Theta(\sigma-\sigma_1)-\Theta(\sigma -\sigma_0)$.
\end{rem}

\subsection{Full-line CTOs and coincident end-point limits }

In what follows it is important to recognise that the CTOs are \emph{not} conventional line operators;  although their endpoint locations necessarily define a line in $\mathbb{R}^3$ , their construction involves integration of fields across an entire  complex $\mathbb{C}_{z_\zeta}$ plane  in which this line is embedded.  With this caveat in mind, there is,  nonetheless, useful mileage in adapting the presentation of CTOs to this.    If we let $\bm{l}_\zeta$ be the  unit vector defined by the line running between the endpoints, we can instead label these by affine parameter along this line,  
$$
  \bm{y}_i  =  u_i \bm{l}_\zeta  + \bm{x}  
$$
with the specification 
$$
\bm{n}\cdot \bm{x} = \tau \, ,\quad \bm{n}\cdot\bm{l} = 0 \, , \quad \bm{l}\cdot \bm{l}= 1 \, , \quad \bm{x}\cdot \bm{l} = 0 \, . 
$$

For a fixed value of $\zeta$ the vector $\bm{l}_\zeta$ is simply a unit vector in the two-dimensional perpendicular plane to $\bm{n}_\zeta$ for which $\bm{q}_\zeta$ forms a complex null basis. Thus we can parametrise the possible choices of $\bm{l}_\zeta$ for a given $\zeta$ in terms of an angle $\theta$ as 
\begin{equation}\label{eq:langle}
  \bm{l}_\zeta (\theta) = \frac{1}{\sqrt{2 |q_\zeta|^2 }  }  \left(  \exp(-i\theta ) \bm{q}_\zeta + \exp(i\theta ) \bm{\bar{q}}_\zeta  \right) \,. 
   \end{equation}
We introduce a vector orthogonal to $\bm{l}$,
$$
\bm{m}_\zeta (\theta) =   \frac{\rmi   }{\sqrt{2 |q_\zeta|^2 }  }   \left(  \exp(-i\theta ) \bm{q}_\zeta -  \exp(i\theta ) \bm{\bar{q}}_\zeta  \right)  \,. 
$$
The choices of $\bm{x}$ are then labelled by a real parameter $s$: 
$$
\bm{x}_\zeta(\theta, s,\tau_\zeta) =   \tau_\zeta  \bm{n}  +    s  \bm{m}_\zeta (\theta) 
$$
In this way $\bm{x}$ is understood to be the unique point along the line $y_1-y_0$ which is the nearest to the origin of the $\mathbb{C}_{z_\zeta}$ plane, and the parameter $s$ can be understood as this minimal distance between these $s^2 = | \bm{x} - \tau \bm{n}_\zeta|^2$.    In this fashion we are able to label the CTO by the parameters $\zeta,\tau, u_0, u_1, s , \theta$.

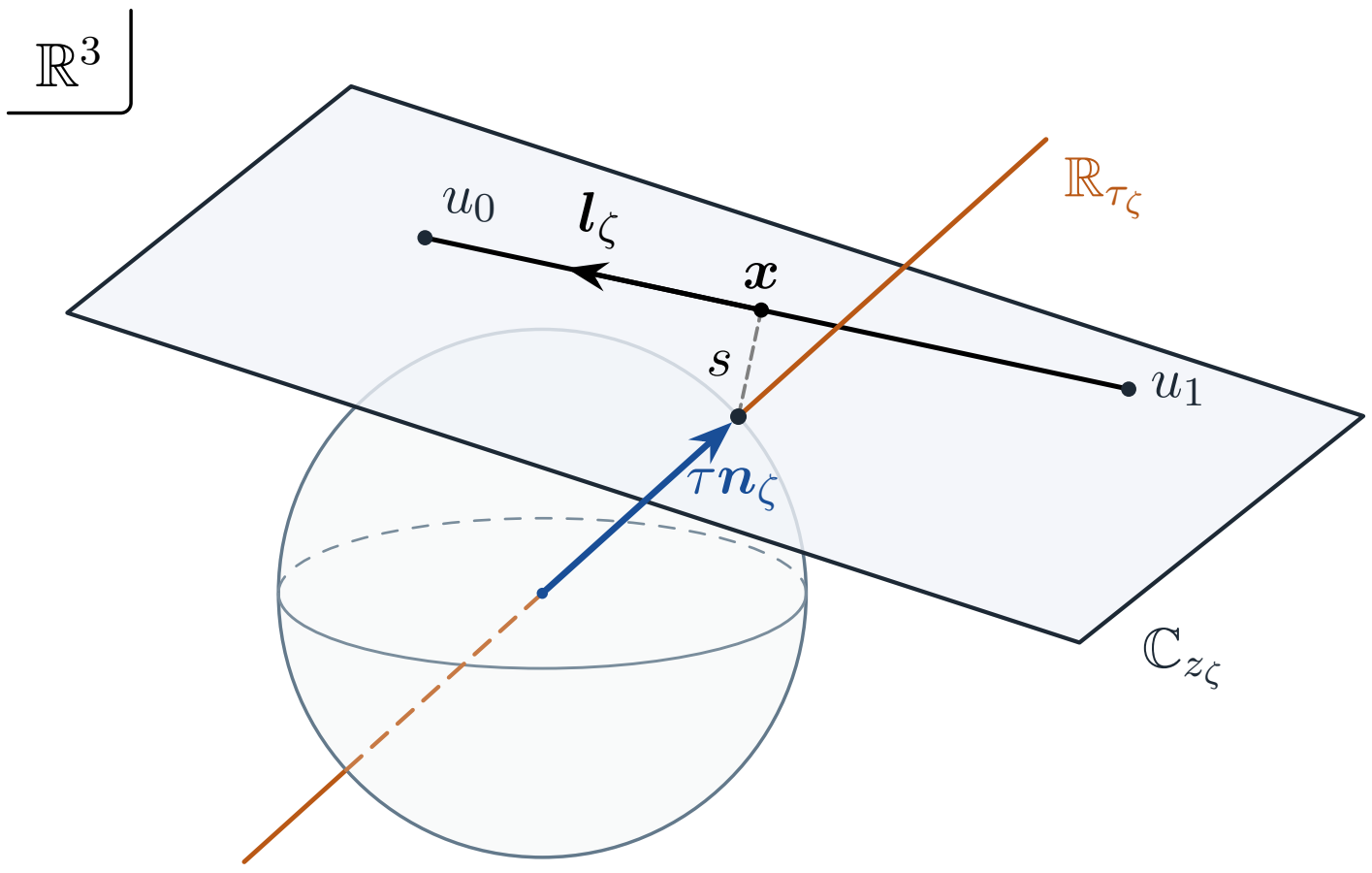
\begin{figure}[h!]
    \centering
\begin{tikzpicture}[scale=0.8,
                        line cap=round,
                        line join=round,
                        font=\normalsize]
  \definecolor{ctoInk}{RGB}{29,41,53}
  \definecolor{ctoSphere}{RGB}{99,121,139}
  \definecolor{ctoAxis}{RGB}{185,88,21}
  \definecolor{ctoNormal}{RGB}{25,78,151}
  \definecolor{ctoTag}{RGB}{0,0,0}
  \def\realLabel{\mathbb{R}_{\tau_\zeta} }
  \def\planeLabel{\mathbb{C}_{z_\zeta}} 

  \def\radCTO{2.25}
  \def\angCTO{42}
  \coordinate (O) at (0,0);
  \coordinate (N) at (\angCTO:\radCTO);
  \coordinate (R) at (\angCTO:5.78);
  \coordinate (L) at ({180+\angCTO}:3.42);

  \coordinate (A) at (-4.05,2.39);
  \coordinate (B) at (-1.63,4.32);
  \coordinate (D) at ( 4.58,-0.42);
  \coordinate (C) at ($(B)+(D)-(A)$);
  \coordinate (Z0) at (-1.0,3.03);
  \coordinate (Z)  at ( 5.0,1.74);

  \draw[ctoAxis,line width=0.9pt] (L) -- ({180+\angCTO}:\radCTO);
  \draw[draw=ctoSphere,fill=ctoSphere!4,line width=0.65pt]
    (O) circle[radius=\radCTO cm];
  \draw[ctoSphere!85,line width=0.5pt,dash pattern=on 3pt off 3pt]
    (\radCTO,0) arc[start angle=0,end angle=180,
                     x radius=\radCTO cm,y radius=0.64cm];
  \draw[ctoSphere!85,line width=0.55pt]
    (-\radCTO,0) arc[start angle=180,end angle=360,
                      x radius=\radCTO cm,y radius=0.64cm];
  \draw[ctoAxis!80,line width=0.8pt,dash pattern=on 4pt off 2.7pt]
    ({180+\angCTO}:\radCTO) -- (O);

  \draw[draw=ctoInk,fill=ctoNormal!6,fill opacity=0.78,line width=0.8pt]
    (A) -- (B) -- (C) -- (D) -- cycle;
  \coordinate (X) at ($(Z0)!(N)!(Z)$);
  \draw[gray,line width=0.7pt,dash pattern=on 2.4pt off 1.4pt]
    (N) -- node[midway,left,black,inner sep=3pt] {$s$} (X);
  \draw[black,line width=0.95pt] (Z) -- (Z0);
  \draw[black,line width=0.95pt,-{Stealth[length=2.8mm,width=2mm]}]
    (X) -- ($(X)!0.58!(Z0)$);
  \node[black,above,inner sep=5pt] at ($(X)!0.48!(Z0)$) {$\bm{l}_\zeta$};
  \fill[black] (X) circle[radius=1.85pt]
    node[above,inner sep=4pt] {$\bm{x}$};

  \fill[ctoInk] (Z0) circle[radius=1.85pt]
    node[above right,inner sep=3pt] {$u_0$};
  \fill[ctoInk] (Z) circle[radius=1.85pt]
    node[right,inner sep=4pt] {$u_1$};
  \node[ctoInk,below right] at ($(D)!0.15!(C)$) {$\planeLabel$};

  \draw[ctoAxis,line width=0.95pt] (N) -- (R)
    node[below right,inner sep=3pt] {$\realLabel$};
  \draw[ctoNormal,line width=1.25pt,
        -{Stealth[length=3.0mm,width=2.2mm]},shorten >=1.6pt]
    (O) -- (N);
  \node[ctoNormal] at ($(N)+(-0.04,-0.62)$) {$\tau  \bm{n}_\zeta$};
  \fill[ctoNormal] (O) circle[radius=1.35pt];
  \fill[ctoInk] (N) circle[radius=2.0pt];

  \node[ctoTag,font=\large,inner sep=5pt] (PNtag) at (-4.03,4.53)
    {$\mathbb{R}^3$};
  \draw[ctoTag,line width=0.65pt,rounded corners=2pt]
    (PNtag.south west) -| (PNtag.north east);
\end{tikzpicture} 
\caption{The endpoints of a Cauchy transport operator,   labelled by $u_0$ and $u_1$,  lie on an affine line
inside the plane $\mathbb{C}_{z_\zeta}$ orthogonal to $\bm n_\zeta$ and passing
through $\tau_\zeta \bm n_\zeta$.
The point $\bm x$ is the closest point on the affine line to $\tau_\zeta \bm n_\zeta$,
so $\bm x \cdot \bm \ell_\zeta = 0$, and the perpendicular separation has magnitude $s$.}
\label{fig:cto-r3-endpoints}  
\end{figure}

 For a fixed value of $\zeta, \tau, s, \theta$ there exists an appealing large separation limit where we take the affine parameters $u_0 \rightarrow - 
\infty$ and $u_1 \rightarrow  + \infty $ for which we will call the corresponding object a {\em full-line Cauchy Transport Operator} denoted
$$
T_\zeta(\tau_\zeta , s, \theta) = \lim_{\substack{u_0\to-\infty\\u_1\to+\infty}} U_\zeta( u_1, u_0,  \tau_\zeta , s, \theta) \, . 
$$

One of the consequences of working with the affine description of the CTO and taking this full-line limit is that we might anticipate the familiar properties of transport operators in $\textrm{IFT}_{2}$ to emerge.   Indeed,  if we were to assume   that $\mathscr{B}_{\zeta , \bar{\zeta}} =A_t + \rmi  \bm{n}_\zeta \cdot \bm{a}' $ falls off in this asymptotic limit, then   the time evolution of proposition \ref{prop:CTOtimeevolution} would amount to a chiral conservation law
$$
(\partial_t  +  \rmi \partial_\tau)  T_\zeta(\tau , s, \theta) =  0\, . 
$$ 
This gives a chiral conservation law for $T_\zeta$, i.e. conservation along a complex direction embedded within $\mathbb{R}^4$.  Importantly since   $\tau = \bm{n}_\zeta \cdot \bm{y}$,  this   complex direction  rotates with  the stereographic vector $\bm{n}_\zeta $ as $\zeta$ varies. 

To establish the bracket of these full-line CTOs will require careful treatment of the singularities produced when endpoints become coincident, as they must do if they are both taken to be at $\infty$.   Indeed,  even for finite CTOs, and not just in the  full-line limit, one should consider carefully the resolution of coincident endpoint singularities.

We proceed by considering three illustrative cases 
\begin{enumerate}
    \item Generic non-parallel CTOs; for these we will see that the Cauchy kernels entering the Poisson bracket provide suppression in the full-line limit. 
        \item  Collinear full-line CTOs;  we consider two collinear finite CTOs, and take the full-line limit by first invoking the same point-split average procedure.   Once a point-split average prescription is used to resolve a singularity arising at the coincident end-point, we find that, in a similar fashion to the $\text{IFT}_{2}$ case, these are sensitive to something akin to Maillet's $\mathsf{r}_{\one\two}$ operator.    
    \item Collinear touching half-line CTOs;  we consider two CTOs orientated along the same line with one extending from a finite affine point $\tilde{u}$ to positive infinity and the other from negative infinity to $\tilde{u}$.  These will be sensitive, in a similar fashion to the $\text{IFT}_{2}$ case, to something akin to Maillet's $\mathsf{s}_{\one\two}$ operator. 
\end{enumerate}

These results are structurally significant and could indeed pave the way for an understanding of how non-local symmetry algebras (e.g. Yangians) of $\text{IFT}_{2}$ are manifest in four dimensions.   A wider exploration of this line of reasoning merits separate investigation outside of the scope of the current manuscript.

\subsubsection*{Generic non-parallel full-line CTOs}

We now consider two CTOs labelled by 
$$
\bm{y}_i = u_i \bm{l}_\zeta + \bm{x}  \, , \quad \bm{y}'_i = u'_i \bm{l}'_{\zeta'} + \bm{x}'   \, , 
$$
for which we will take the full-line limit.   Provided that $ \bm{l}_\zeta   $ and $  \bm{l}'_{\zeta'}$ are not parallel in the full-line limit, when the affine parameters are scaled to infinity, the endpoints of these CTOs will be infinitely separated.  Since the Poisson algebra depends, through the kernels $G$, on the separation of endpoints, one anticipates that such operators may have trivial Poisson brackets with each other. 

To see this directly, notice that all terms entering the Poisson bracket contain factors of the form
$$
\delta(\bm{n}_\zeta \cdot \bm{\Delta}_{ij}) C_{ij} \,  ,  \quad  C_{ij} = \frac{1}{ \bm{q}_\zeta \cdot \bm{\Delta}_{ij} }  
$$
for   $\bm{\Delta}_{ij} = \bm{y}_i - \bm{y}'_j $.   For any vector we have 
\begin{equation} 
  \frac{( \bm{q}_\zeta \cdot \bm{v}  ) ( \bar{\bm{q}}_\zeta \cdot \bm{v}) }{ \bm{q}_\zeta \cdot\bar{\bm{q}}_\zeta}  = \frac{1}{2} \left( v^2 - (\bm{n}_\zeta\cdot \bm{v})^2 \right)\, , 
 \end{equation}
 so when restricted to the support of the delta function 
 \begin{equation}
     |C_{ij}|^2 =  \frac{2}{ |q_\zeta|^2  |\bm{\Delta}_{ij}|^2 } \, . 
 \end{equation}
Since we are interested in the growth of
$|\bm{\Delta}_{ij}|$ in the $|u_i| \rightarrow \infty$ full-line limit,   the fixed
offsets $\bm{x}$ and $\bm{x}'$ may be neglected to leading order (denoted by   $\approx$) and 
$$
|\bm{\Delta}_{ij}|^2 \approx  | u_i \bm{l}_\zeta  - u'_j \bm{l}'_{\zeta'} |^2  = u_i^2 + u'_j{}^2 -2 u_i u'_j \cos\gamma  = ( u_i - u'_j \cos\gamma)^2 + u'_j{}^2  \sin^2\gamma \geq  u'_j{}^2  \sin^2\gamma 
$$
in which we have used the cosine rule, the fact that $\bm{l}$ and $\bm{l}'$ are unit vectors, and introduced $\gamma$ as the angle subtended by them. Equally we can establish that asymptotically $ |\bm{\Delta}_{ij}|^2  \geq u_i{}^2  \sin^2\gamma$.    This shows that for $\sin \gamma \neq 0$, i.e. non-parallel lines,   $|C_{ij}|^2$ decays as $|u_i|^{-2}$ in the large affine parameter limit.  The same argument also establishes that the fall-off is of $|u'_j|^2$.   
Thus, for non-parallel configurations, the Cauchy kernels entering the exchange algebra are suppressed by an inverse power of the affine parameters in the full-line limit.  This suppression is not, however, present in the collinear cases to which we now turn. 
\subsubsection*{Collinear CTOs}
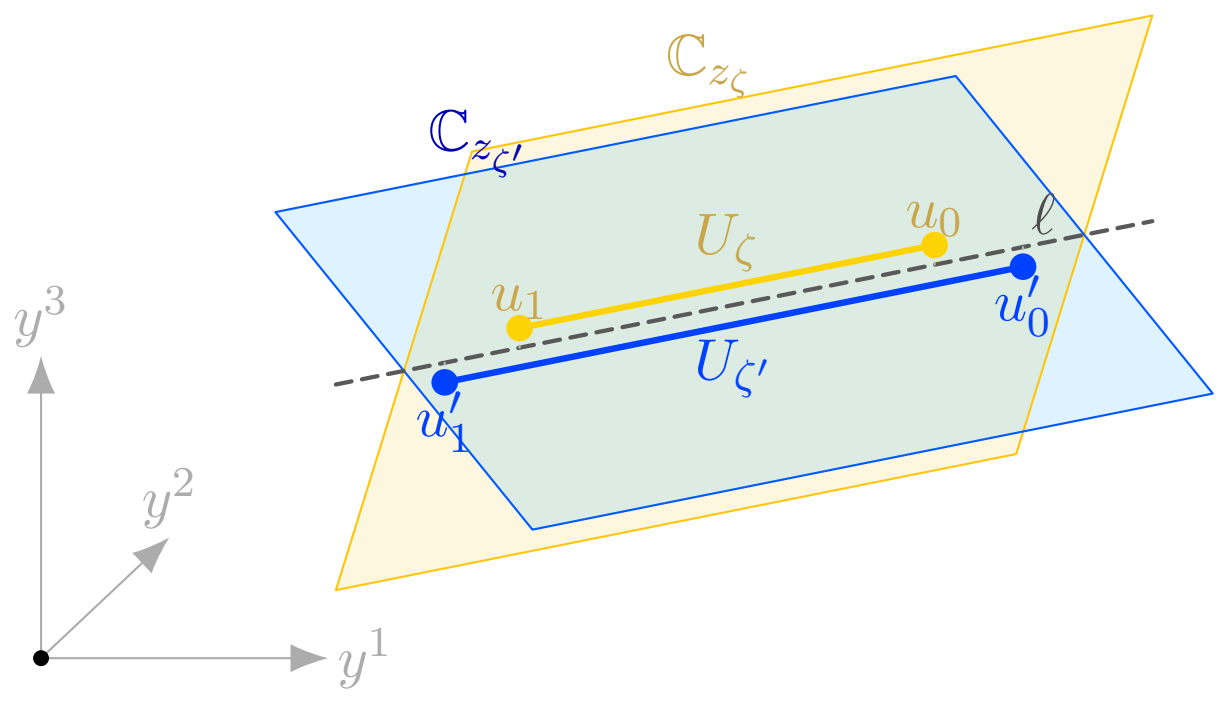
\begin{figure}[h!]
\begin{centering}
\begin{tikzpicture}[x=1cm,y=1cm,line cap=round,line join=round,>=Latex,axis/.style={gray!65,thin,-{Latex[length=2.5mm]}},planeG/.style={yellow!55!orange,thin},planeB/.style={blue!65!cyan,thin},ctoY/.style={yellow!70!orange,very thick},ctoB/.style={blue!75!cyan,very thick},common/.style={black!65,densely dashed,thick},guide/.style={gray!55,densely dotted,thin},every node/.style={inner sep=1.5pt}]
\coordinate (O) at (0.6,0.7);
\draw[axis] (O) -- ++(1.9,0) node[right] {$y^1$};
\draw[axis] (O) -- ++(0,2.0) node[above] {$y^3$};
\draw[axis] (O) -- ++(0.85,0.8) node[above] {$y^2$};
\fill (O) circle (1.5pt);
\coordinate (P) at (3.0,2.6);
\coordinate (Q) at (7.5,3.5);
\coordinate (GA) at ($(P)+(-0.45,-1.45)$);
\coordinate (GB) at ($(Q)+(-0.45,-1.45)$);
\coordinate (GC) at ($(Q)+(0.45,1.45)$);
\coordinate (GD) at ($(P)+(0.45,1.45)$);
\coordinate (BA) at ($(P)+(-0.85,1.05)$);
\coordinate (BB) at ($(Q)+(-0.85,1.05)$);
\coordinate (BC) at ($(Q)+(0.85,-1.05)$);
\coordinate (BD) at ($(P)+(0.85,-1.05)$);
\fill[yellow!55!orange,opacity=0.13] (GA)--(GB)--(GC)--(GD)--cycle;
\fill[blue!35!cyan,opacity=0.13] (BA)--(BB)--(BC)--(BD)--cycle;
\draw[planeG] (GA)--(GB)--(GC)--(GD)--cycle;
\draw[planeB] (BA)--(BB)--(BC)--(BD)--cycle;
\node[yellow!55!orange!75!black] at ($(GD)!0.35!(GC)+(0,0.25)$) {$\mathbb C_{z_\zeta}$};
\node[blue!70!black] at ($(BA)!0.30!(BB)+(0,0.18)$) {$\mathbb C_{z_{\zeta'}}$};
\draw[common] ($(P)!-0.10!(Q)$) -- ($(P)!1.10!(Q)$);
\node[black!70,above] at ($(P)!0.94!(Q)$) {$\ell$};
\coordinate (Yone) at ($(P)!0.17!(Q)$);
\coordinate (Yzero) at ($(P)!0.78!(Q)$);
\coordinate (Bone) at ($(P)!0.06!(Q)$);
\coordinate (Bzero) at ($(P)!0.91!(Q)$);
\coordinate (offY) at (0,0.13);
\coordinate (offB) at (0,-0.13);
\foreach \X in {Yone,Yzero} {\draw[guide] (\X) -- ($(\X)+(offY)$);}
\foreach \X in {Bone,Bzero} {\draw[guide] (\X) -- ($(\X)+(offB)$);}
\draw[ctoY] ($(Yone)+(offY)$) -- ($(Yzero)+(offY)$);
\fill[yellow!70!orange] ($(Yone)+(offY)$) circle (2.5pt);
\fill[yellow!70!orange] ($(Yzero)+(offY)$) circle (2.5pt);
\node[yellow!55!orange!75!black,above] at ($(Yone)+(offY)$) {$u_1$};
\node[yellow!55!orange!75!black,above] at ($(Yzero)+(offY)$) {$u_0$};
\draw[ctoB] ($(Bone)+(offB)$) -- ($(Bzero)+(offB)$);
\fill[blue!75!cyan] ($(Bone)+(offB)$) circle (2.5pt);
\fill[blue!75!cyan] ($(Bzero)+(offB)$) circle (2.5pt);
\node[blue!75!cyan,below] at ($(Bone)+(offB)$) {$u'_1$};
\node[blue!75!cyan,below] at ($(Bzero)+(offB)$) {$u'_0$};
\node[yellow!55!orange!75!black,above] at ($(Yone)!0.5!(Yzero)+(0,0.17)$) {$U_\zeta$};
\node[blue!75!cyan,below] at ($(Bone)!0.5!(Bzero)+(0,-0.17)$) {$U_{\zeta'}$}; 
\end{tikzpicture}
\caption{A collinear configuration of CTOs.}
\label{fig:CTOcollinear}
\end{centering}
\end{figure}

Provided that $\bm{n}_\zeta\times \bm{n}_{\zeta'}  \neq 0  $, $\zeta$ and $\zeta'$ are neither equal nor antipodal. 
Then for given $\tau_\zeta$ and $\tau_{\zeta'}$ the two complex planes  $\mathbb{C}_{z_\zeta}$ and $\mathbb{C}_{z_{\zeta'}}$ intersect on a common line orientated along  $\bm{l} \propto \bm{n}_\zeta\times \bm{n}_{\zeta'}   $.  By fixing the position and orientation of the CTO appropriately we can arrange  $U_\zeta( y_1, y_0) $ and $U_{\zeta'}(y'_1 , y'_0)$  to be collinear configurations as illustrated in fig.~\ref{fig:CTOcollinear}.  Again we emphasise that although we draw the CTO according to the line between its endpoints, its construction involves field configurations across the whole transverse plane. 

In this scenario we can then adopt a shared affine parametrisation 
$$
\bm{y}_i = u_i \bm{l} + \bm{x} \, , \quad   \bm{y}'_i = u'_i \bm{l} + \bm{x} \, ,  
$$
with the properties that $ \bm{n}_\zeta \cdot l = \bm{n}_{\zeta'}\cdot l =0 $, $\bm{n}_\zeta \cdot \bm{x} = \tau_\zeta$, and $\bm{n}_{\zeta'} \cdot \bm{x} = \tau_{\zeta'} $.  

One may wonder whether there are any other choices of $\zeta''$ for which a CTO, with some value of $\tau_{\zeta''}$, is collinear with the above two.   To exhibit this geometrically, we may choose spatial and stereographic coordinates such that $\bm{n}_\zeta=(1,0,0)$ corresponds to $\zeta=0$. Thus with $\zeta' = r' e^{\rmi \psi'} $ we have 
$$
\bm{l} =  ( 0 , \cos \psi', \sin \psi' ) \, . 
$$
Now, suppose that we have an affine parametrisation of $U_{\zeta''}$ with $\bm{y}_i'' = v_i \bm{l}_{\zeta''} + \bm{x}''  $. For this to be coincident would require firstly that $\bm{n}_{\zeta''} \cdot \bm{l} = 0 $, and since
$$
\bm{n}_{\zeta''} \cdot \bm{l} = 2 \frac{r''} {1 +r''^2} \sin(\psi' -\psi'') 
$$
we conclude that the only option available is $\zeta''= r'' e^{\rmi \psi'} $.  Then, with $\bm{l}_{\zeta''}$ being fully determined by $\zeta''$ in terms of a single angle $\theta''$, as in eq.~\eqref{eq:langle}, we find that demanding $\bm{l}_{\zeta''} = \bm{l}$  fixes $\theta'' = \psi' + \frac{\pi}{2}$.  Finally, $\bm{x}''$ is completely fixed to co-locate the origins.  There is thus a real one-parameter family of spectral parameters 
$$
 \zeta''  = r'' \exp^{\rmi \psi' }\, , \quad   r'' \in \mathbb{R} \cup \{ \infty \}  \, 
$$
for which the corresponding CTOs can be chosen to be collinear.   Indeed, letting $r'' = \tan \tfrac{\alpha}{2} $  we have that the corresponding stereographic vectors are  given by
$$
n_{\zeta''} = \{ \cos \alpha, - \sin \alpha \sin \psi',   \sin \alpha \cos \psi' \} \, .
$$
Thus, associated with any fixed affine line in $\mathbb{R}^3$ is a real one-parameter family of CTOs whose admissible spectral parameters lie on a great circle on the spectral sphere.

 We now turn to the calculation of the Poisson bracket between such collinear CTOs. By construction, these configurations lie on the support of all the $\delta(\tau- \tilde{\tau}')$ that enter the right-hand side of the Poisson bracket relation. 
Formally imposing collinearity therefore produces factors of $\delta(0)$. In what follows we suppress these factors, indicating this formal prescription by replacing equality with the symbol $\sim$. 

Now we evaluate the Cauchy Green function in this affine parametrisation:
\begin{align}
  -  \pi   G_{z_1,z_0}(\tilde{w}_1) &= \frac{1}{z_1 - \tilde{w}_1} - \frac{1}{z_0 - \tilde{w}_1} \nonumber \\  
  &=\frac{|q_\zeta|^2 }{ \bm{q}_\zeta \cdot \bm{l} } \left( \frac{1}{u_1 - u'_1}  -   \frac{1}{u_0 - u'_1} \right)   \equiv    -  2 \pi   \frac{|q_\zeta|^2 }{ \bm{q}_\zeta \cdot \bm{l} } \varrho_{u_1, u_0}(u'_1)\, , 
\end{align}
which makes the advantage of the shared affine parametrisation apparent. 
Despite the two CTOs being defined with respect to distinct complex structures, their exchange
algebra can be expressed in terms of a common real kernel $\varrho$, with the dependence on the spectral parameters absorbed into its prefactors. As a consequence the Poisson algebra becomes 
\begin{equation}
\begin{aligned}
    \{ U_{\zeta}( u_1,  u_ 0    )_{\one}, U_{\zeta'}( u'_1, u'_0  )_{\two}\}   
&\sim     r_{\zeta'  \zeta }    \varrho_{u_1,u_0}(u'_1)  U_{\zeta }(u_1 , u'_1 )   \Cquad U_{\zeta'}( u'_1  , u'_{  0}  )  U_{\zeta }(u'_1  ,u_0) \\
&\phantom{=} -   r_{\zeta'  \zeta }     \varrho_{u_1,u_0}(u'_0)  U_{\zeta }(u_1  , u'_0 )  U_{\zeta'}(u'_1 ,u'_0)      \Cquad   U_{\zeta }(u'_0, u_0) \\ 
&\phantom{=} -   r_{\zeta  \zeta'}    \varrho_{u'_1,u'_0}(u_1 )  U_{\zeta' }(u'_1, u_1 )    \Cquad  U_{\zeta}( u_1  , u_{  0}  )  U_{\zeta' }(u_1 ,u'_0)\\
&\phantom{=} +  r_{\zeta   \zeta' }   \varrho_{u'_1 , u'_0}(u_0)  U_{\zeta' }(u'_1, u_0 )  U_{\zeta}(u_1 ,u_0)      \Cquad   U_{\zeta' }(u_0 ,u'_0)    \, ,   
\end{aligned} 
\end{equation} 
in which the spectral parameter functions contained in $\mathscr{R}_{\zeta' , \zeta}$ are modified by a geometric factor determined by the direction of the common affine line,
$$ 
  r_{\zeta'  \zeta }  = \frac{1  }{ \bm{q}_\zeta \cdot \bm{l} }  R_{\zeta'  \zeta }   \, . 
$$
Note that the same geometric factor appeared in the dimensional reduction of both the Lax and $\mathscr{R}$ operators from four to two dimensions, and indeed will reappear below in the reduction of CTOs to conventional transport operators of $\mathrm{IFT}_2$.  It is remarkable that, associated to each affine line in
$\mathbb{R}^3$, we thus uncover a closed exchange algebra of CTOs, parametrised by a great circle in the spectral sphere, entirely within $\mathrm{IFT}_4$, and without recourse to dimensional reduction.

\subsubsection*{Coincident intervals}

An important question is whether the exchange algebra established above extends to CTOs defined on a common interval of the affine line, distinguished only by their spectral parameters. Already for finite intervals this question is of considerable interest, as it is precisely such an algebra that one would wish to invoke in establishing the involution of traces of CTOs. Moreover, some prescription for taking coincident endpoints is essential if we are to establish an exchange algebra for full-line CTOs, for which the endpoints of both operators
are ultimately taken to spatial infinity.

As in $\mathrm{IFT}_2$, the coincident endpoint limit of the exchange algebra requires careful treatment. Here, however, the difficulty is particularly acute since the Cauchy kernels $\varrho$ develop simple poles as the endpoints approach one another. Motivated by the
symmetrisation prescription of Maillet, we shall explore whether a suitable point-splitting procedure allows us to extract a finite exchange algebra in this limit.
 
To this end, we will now assume that  $u_1$ and $u_1'$ are well separated from $u_0$ and $u_0'$  by a large characteristic length $L$ and consider the  strictly nested configuration  $u_1 > u'_1 >>> u'_0 > u_0$ with $\epsilon, \delta $ small and positive: 
$$
u_{1} = L + \delta   \, , \quad u'_{1} = L -  \delta ,\qquad u'_{0} = - L  +  \epsilon  \, , \quad  u_{0} = -L -\epsilon    \, .
$$
Working to order $O(L^0)$ we have\footnote{For ease of presentation, in what follows we suppress
the overall factor of $-1/(2\pi)$ arising from the normalisation of the Cauchy kernels.}
$$
  \varrho_{u_1,u_0}(u'_1)  \sim \frac{1}{2 \delta} \, , \quad   \varrho_{u_1,u_0}(u'_0)   \sim  \frac{1}{2\epsilon} \, , \quad   
   \varrho_{u'_1,u'_0}(u_1 )  \sim - \frac{1}{2 \delta}  \, , \quad    \varrho_{u'_1 u'_0}(u_0)    \sim - \frac{1}{2 \epsilon}  \,. 
$$
Thus the Green's functions have simple poles arising from coincident end points. 

Accordingly, let us introduce
$$
T_\zeta = U_\zeta(L,-L) \, ,
$$
together with the Lie algebra valued quantity $X_\zeta(u)$ defined by the infinitesimal expansion
$$
U_\zeta(u+\epsilon,u)
= \textrm{id}+\epsilon X_\zeta(u)+O(\epsilon^2) \, .
$$
By the composition property of the CTOs we equally have
$$
U_\zeta(u,u-\epsilon)
= \textrm{id}+\epsilon X_\zeta(u)+O(\epsilon^2) \, .
$$

To compress notation further we introduce 
$$
T_{\zeta, \one}  = \mathsf{T}  \, ,  \quad T_{\zeta', \two}  = \mathsf{T} ' \, , \quad  X_{\zeta, \one}(\pm L) =   \mathsf{X}_\pm \, , \quad   X_{\zeta', \two}  (\pm L) =  \mathsf{X}_\pm' \, . 
$$
Taking the large $L$ and the small $\epsilon, \delta $ limits we obtain for this nested configuration 
\begin{equation}
 \begin{aligned}
   \{\mathsf{T} , T' \}\vert_{nested}   &\sim \frac{1}{\epsilon} A + \frac{1}{\delta} B   +  \frac{\epsilon}{\delta} D   + \frac{\delta}{\epsilon} E  +    F    + \mathcal{O}(\epsilon,  \delta ,L^{-1}) \, , 
\end{aligned} 
\end{equation} 
with 
 \begin{equation}\begin{aligned}
     A &=- ( r_{\zeta \zeta' }+r_{\zeta' \zeta } )  \mathsf{T} \mathsf{T}' \Cquad     \\ 
     B&= ( r_{\zeta \zeta' }+r_{\zeta' \zeta } )  \Cquad \mathsf{T} \mathsf{T}'  \\ 
     D&= (r_{\zeta \zeta' } + r_{\zeta'\zeta })  (- \Cquad \mathsf{T} \mathsf{T}'\mathsf{X}'_-   + \Cquad  \mathsf{T} \mathsf{X}_- \mathsf{T}' )  \\
     E&=- (r_{\zeta \zeta' } + r_{\zeta'\zeta })  ( \mathsf{X}_+ \mathsf{T} \mathsf{T}' \Cquad- \mathsf{T} \mathsf{X}_+' \mathsf{T}' \Cquad) \\ 
     F&= r_{\zeta' \zeta } (  2 \mathsf{X}_+ \Cquad   - \Cquad  \mathsf{X}_+'     - \Cquad  \mathsf{X}_+ ) \mathsf{T} \mathsf{T}' +r_{\zeta \zeta'}  (- 2 \mathsf{X}'_+ \Cquad   + \Cquad \mathsf{X}_+  + \Cquad    \mathsf{X}_+'   )  \mathsf{T} \mathsf{T}'   \\
   &~ - r_{\zeta' \zeta } \mathsf{T} \mathsf{T}' (-   \mathsf{X}_-   \Cquad - \mathsf{X}_-' \Cquad + 2   \Cquad \mathsf{X}_- ) - r_{\zeta \zeta'} \mathsf{T}\mathsf{T}' (  \mathsf{X}_-' \Cquad + \mathsf{X}_- \Cquad - 2 \Cquad \mathsf{X}_-' )  \, . 
     \end{aligned}
 \end{equation}
Notice that, in addition to the anticipated singular terms, this expansion contains finite contributions that depend on the relative rates at which the two pairs of endpoints are brought together, as well as a finite remainder $F$. 

\begin{figure}[htbp]
\centering

\begin{minipage}[t]{0.48\linewidth}
\centering
\resizebox{0.96\linewidth}{!}{%
\begin{tikzpicture}[x=1cm,y=1cm,line cap=round,line join=round,
  ctoY/.style={yellow!70!orange,very thick},
  ctoB/.style={blue!75!cyan,very thick},
  affine/.style={gray!75,thick,<-},
  guide/.style={gray!45,densely dotted,thin}]
\draw[affine] (-.2,0) -- (6.3,0) node[right,gray!75] {$u$};
\draw[guide] (.4,0) -- (.4,.52);
\draw[guide] (5.7,0) -- (5.7,.52);
\draw[guide] (1.45,0) -- (1.45,-.52);
\draw[guide] (4.65,0) -- (4.65,-.52);
\draw[ctoY] (.4,.52) -- (5.7,.52);
\fill[yellow!70!orange] (.4,.52) circle (2.2pt);
\fill[yellow!70!orange] (5.7,.52) circle (2.2pt);
\node[above,yellow!70!orange!75!black] at (.4,.52) {$u_1$};
\node[above,yellow!70!orange!75!black] at (5.7,.52) {$u_0$};
\node[above,yellow!60!orange!75!black] at (3.05,.52) {$U_{\zeta}(u_1,u_0)$};
\draw[ctoB] (1.45,-.52) -- (4.65,-.52);
\fill[blue!75!cyan] (1.45,-.52) circle (2.2pt);
\fill[blue!75!cyan] (4.65,-.52) circle (2.2pt);
\node[below,blue!75!cyan] at (1.45,-.52) {$u'_1$};
\node[below,blue!75!cyan] at (4.65,-.52) {$u'_0$};
\node[below,blue!75!cyan] at (3.05,-.52) [yshift=-17pt]
  {$U_{\zeta'}(u'_1,u'_0)$};
\end{tikzpicture}%
}
\end{minipage}%
\hfill
\begin{minipage}[t]{0.48\linewidth}
\centering
\resizebox{0.96\linewidth}{!}{%
\begin{tikzpicture}[x=1cm,y=1cm,line cap=round,line join=round,
  ctoY/.style={yellow!70!orange,very thick},
  ctoB/.style={blue!75!cyan,very thick},
  affine/.style={gray!75,thick,<-},
  guide/.style={gray!45,densely dotted,thin}]
\draw[affine] (-.2,0) -- (6.3,0) node[right,gray!75] {$u$};
\draw[guide] (.4,0) -- (.4,.52);
\draw[guide] (4.65,0) -- (4.65,.52);
\draw[guide] (1.45,0) -- (1.45,-.52);
\draw[guide] (5.7,0) -- (5.7,-.52);
\draw[ctoY] (.4,.52) -- (4.65,.52);
\fill[yellow!70!orange] (.4,.52) circle (2.2pt);
\fill[yellow!70!orange] (4.65,.52) circle (2.2pt);
\node[above,yellow!70!orange!75!black] at (.4,.52) {$u_1$};
\node[above,yellow!70!orange!75!black] at (4.65,.52) {$u_0$};
\node[above,yellow!60!orange!75!black] at (2.525,.52) {$U_{\zeta}(u_1,u_0)$};
\draw[ctoB] (1.45,-.52) -- (5.7,-.52);
\fill[blue!75!cyan] (1.45,-.52) circle (2.2pt);
\fill[blue!75!cyan] (5.7,-.52) circle (2.2pt);
\node[below,blue!75!cyan] at (1.45,-.52) {$u'_1$};
\node[below,blue!75!cyan] at (5.7,-.52) {$u'_0$};
\node[below,blue!75!cyan] at (3.575,-.52) [yshift=-17pt]
  {$U_{\zeta'}(u'_1,u'_0)$};
\end{tikzpicture}%
}
\end{minipage}

\vspace{0.7em}

\begin{minipage}[t]{0.48\linewidth}
\centering
\resizebox{0.96\linewidth}{!}{%
\begin{tikzpicture}[x=1cm,y=1cm,line cap=round,line join=round,
  ctoY/.style={yellow!70!orange,very thick},
  ctoB/.style={blue!75!cyan,very thick},
  affine/.style={gray!75,thick,<-},
  guide/.style={gray!45,densely dotted,thin}]
\draw[affine] (-.2,0)--(6.3,0) node[right,gray!75]{$u$};
\draw[guide] (1.45,0)--(1.45,.52);
\draw[guide] (4.65,0)--(4.65,.52);
\draw[guide] (.4,0)--(.4,-.52);
\draw[guide] (5.7,0)--(5.7,-.52);
\draw[ctoY] (1.45,.52)--(4.65,.52);
\fill[yellow!70!orange] (1.45,.52) circle(2.2pt);
\fill[yellow!70!orange] (4.65,.52) circle(2.2pt);
\node[above,yellow!70!orange!75!black] at (1.45,.52) {$u_1$};
\node[above,yellow!70!orange!75!black] at (4.65,.52) {$u_0$};
\node[above,yellow!60!orange!75!black] at (3.05,.52)
  {$U_\zeta(u_1,u_0)$};
\draw[ctoB] (.4,-.52)--(5.7,-.52);
\fill[blue!75!cyan] (.4,-.52) circle(2.2pt);
\fill[blue!75!cyan] (5.7,-.52) circle(2.2pt);
\node[below,blue!75!cyan] at (.4,-.52) {$u'_1$};
\node[below,blue!75!cyan] at (5.7,-.52) {$u'_0$};
\node[below,blue!75!cyan] at (3.05,-.52) [yshift=-17pt]
  {$U_{\zeta'}(u'_1,u'_0)$};
\end{tikzpicture}%
}
\end{minipage}%
\hfill
\begin{minipage}[t]{0.48\linewidth}
\centering
\resizebox{0.96\linewidth}{!}{%
\begin{tikzpicture}[x=1cm,y=1cm,line cap=round,line join=round,
  ctoY/.style={yellow!70!orange,very thick},
  ctoB/.style={blue!75!cyan,very thick},
  affine/.style={gray!75,thick,<-},
  guide/.style={gray!45,densely dotted,thin}]
\draw[affine] (-.2,0)--(6.3,0) node[right,gray!75]{$u$};
\draw[guide] (1.45,0)--(1.45,.52);
\draw[guide] (5.7,0)--(5.7,.52);
\draw[guide] (.4,0)--(.4,-.52);
\draw[guide] (4.65,0)--(4.65,-.52);
\draw[ctoY] (1.45,.52)--(5.7,.52);
\fill[yellow!70!orange] (1.45,.52) circle(2.2pt);
\fill[yellow!70!orange] (5.7,.52) circle(2.2pt);
\node[above,yellow!70!orange!75!black] at (1.45,.52) {$u_1$};
\node[above,yellow!70!orange!75!black] at (5.7,.52) {$u_0$};
\node[above,yellow!60!orange!75!black] at (3.575,.52)
  {$U_\zeta(u_1,u_0)$};
\draw[ctoB] (.4,-.52)--(4.65,-.52);
\fill[blue!75!cyan] (.4,-.52) circle(2.2pt);
\fill[blue!75!cyan] (4.65,-.52) circle(2.2pt);
\node[below,blue!75!cyan] at (.4,-.52) {$u'_1$};
\node[below,blue!75!cyan] at (4.65,-.52) {$u'_0$};
\node[below,blue!75!cyan] at (2.525,-.52) [yshift=-17pt]
  {$U_{\zeta'}(u'_1,u'_0)$};
\end{tikzpicture}%
}
\end{minipage}

\caption{Point split orderings: Nested ordering (top left); Interlaced (top right);  Anti-nested   (bottom left); Anti-interlaced (bottom right).}
\label{fig:cto-affine-orderings}
\end{figure}
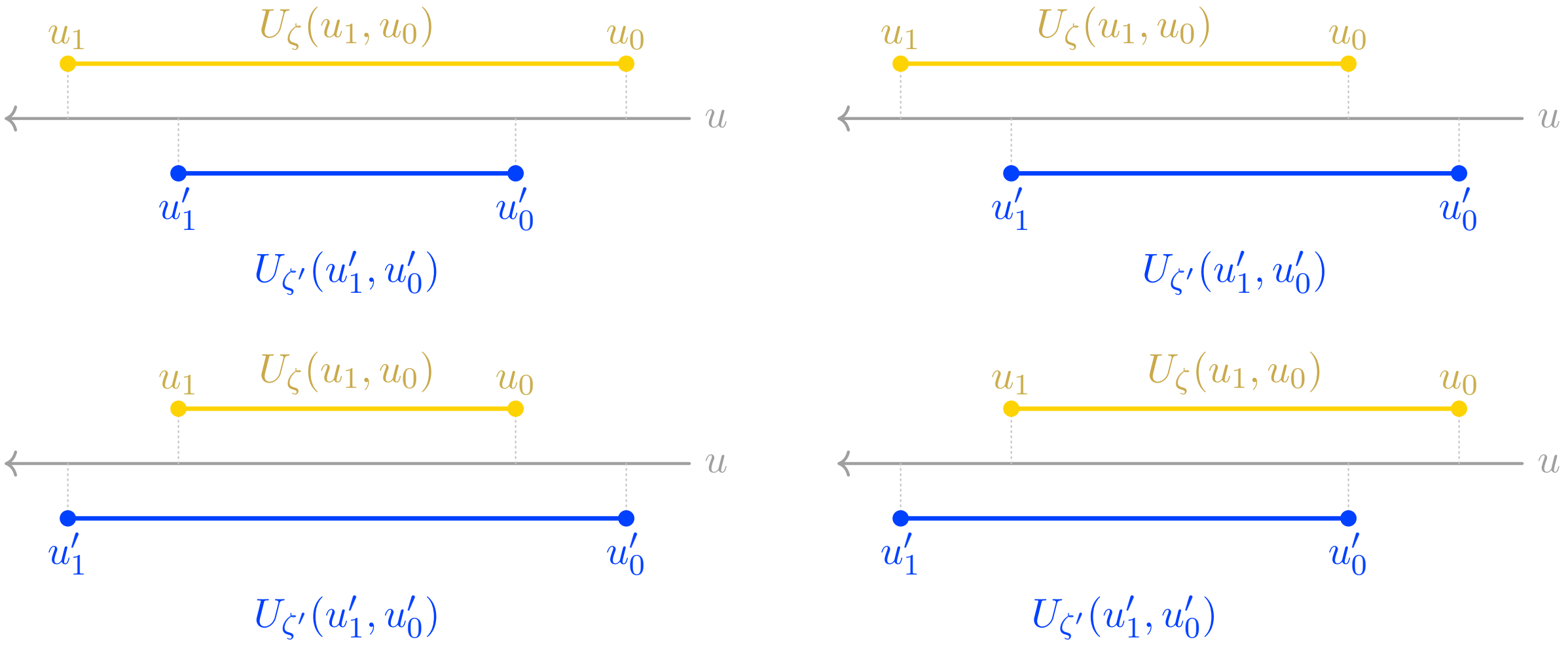

Both the singular terms and the prescription-dependent finite contributions are sensitive to the ordering of the endpoints.  There are three other prescriptions we could have chosen: interlaced, anti-interlaced and  anti-nested displayed in figure  \ref{fig:cto-affine-orderings}.  
In each case the result can be obtained from the above by performing a sign flip on either $\epsilon$, or $\delta$, or both. As a result the various orderings can be expressed in terms of the same tensor structures but with different coefficients indicated in table~\ref{tab:cto-configurations}.

\begin{table}[h!]
\centering
    \renewcommand{\arraystretch}{1.5} 
\begin{tabular}{lccccc}
\hline
Coefficient  & $A$ & $B$ & $D$& $E$ & $F$   \\
\hline  
Nested           & $\frac{1}{\epsilon} $ & $\frac{1}{\delta} $  & $\frac{\epsilon}{\delta} $  & $\frac{\delta}{\epsilon} $ & $1$ \\
Interlaced       & $-\frac{1}{\epsilon} $ & $\frac{1}{\delta} $& $-\frac{\epsilon}{\delta} $ & $-\frac{\delta}{\epsilon} $& $1$ \\
Anti-interlaced  & $\frac{1}{\epsilon} $ & $-\frac{1}{\delta} $ & $-\frac{\epsilon}{\delta} $ & $-\frac{\delta}{\epsilon} $ & $1$ \\
Anti-nested      & $-\frac{1}{\epsilon} $ & $-\frac{1}{\delta} $ & $\frac{\epsilon}{\delta} $  & $\frac{\delta}{\epsilon} $ & $1$\\
Average & $0$ & $0$ & $0$ & $0$ & $1$ \\
\hline
\end{tabular}
\caption{The weights of various contributions according to ordering prescription.}
\label{tab:cto-configurations}
\end{table}

The arithmetic average over the four point-splitting prescriptions serves to cancel both the leading singularities and the potentially ambiguous contributions proportional to \(\epsilon/\delta\) and \(\delta/\epsilon\). The resulting finite bracket admits a quadratic endpoint form (reinstating an overall normalisation),
\begin{equation}\label{eq:rtt_average}
 \begin{aligned}
  4\pi \{\mathsf{T} , \mathsf{T}' \} \vert_{av}  &\sim     \mathsf{T} \mathsf{T}' r(- L ,\zeta ,\zeta' ) - r(L ,\zeta ,\zeta' )  \mathsf{T} \mathsf{T}' \, 
\end{aligned} 
\end{equation} 
with  
\begin{equation}
\begin{aligned}
  r(L,\zeta,\zeta')
&= r_{\zeta'\zeta}
  \left(2\mathsf{X}_+\Cquad
  - \Cquad\mathsf{X}'_+
  - \Cquad\mathsf{X}_+\right)  + r_{\zeta\zeta'}
  \left(-2\mathsf{X}'_+\Cquad
  + \Cquad\mathsf{X}_+
  + \Cquad\mathsf{X}'_+\right) \, ,
\end{aligned}
\end{equation}
\begin{equation}
\begin{aligned}
  r(-L,\zeta,\zeta')
&= r_{\zeta'\zeta}
  \left(2\Cquad\mathsf{X}_-
  - \mathsf{X}'_-\Cquad
  - \mathsf{X}_-\Cquad\right) + r_{\zeta\zeta'}
  \left(-2\Cquad\mathsf{X}'_-
  + \mathsf{X}_-\Cquad
  + \mathsf{X}'_-\Cquad\right) \, .
\end{aligned}
\end{equation}

The result \eqref{eq:rtt_average} is rather compelling. It precisely mirrors the structure of the general coincident-interval Poisson algebra of transport operators obtained by Maillet \cite{Maillet1986}. As is also the case in \cite{Forger:1991ty}, the $r$-matrices depend on the endpoints of the interval and are dynamical, in the sense that they depend on the fields of the underlying theory. Particularly striking in the present construction is that this field dependence emerges through the resolution of the coincident endpoint singularities, despite the field independence of the $\mathscr{R}$-operator entering the Poisson algebra of Lax operators.

A further interesting universal feature arises if we also consider the $O(L^{-1})$ contribution that arises from retaining the subleading terms of the kernel e.g. 
$$
  \varrho_{u_1,u_0}(u'_1)  =  \frac{1}{2 \delta} + \frac{1}{2 L + \epsilon -  \delta}  \sim  \frac{1}{2 \delta} + \frac{1}{2 L }  \, . 
$$ 
The terms here retained as the limit $\epsilon \rightarrow 0$ is taken, again invoking the point split average, are   independent of the $\mathsf{X}$'s and modify the result to be 

\begin{equation}\label{eq:rtt_average2}
 \begin{aligned}
  4\pi \{\mathsf{T} , \mathsf{T}' \} \vert_{av}  &\sim     \mathsf{T} \mathsf{T}' r(- L ,\zeta ,\zeta' ) - r(L ,\zeta ,\zeta' )  \mathsf{T} \mathsf{T}' + \frac{r_{\zeta \zeta'} - r_{\zeta' \zeta} }{L} [\Cquad ,  \mathsf{T} \mathsf{T}'  ] \, . 
\end{aligned} 
\end{equation} 
This additional contribution takes the form of a standard RTT relation governed by a non-dynamical $r$-matrix.  In fact, we can say
considerably more. What appears here is  \emph{exactly} the two-dimensional Maillet kernel $ \mathsf{r}_{12}$ which was obtained by dimensional reduction in remark \ref{rem:dimred}, since  
$$
 \frac{r_{\zeta \zeta'} - r_{\zeta' \zeta} }{L} [\Cquad ,  \mathsf{T} \mathsf{T}'  ] = -\frac{2}{L} [ \mathsf{r}_{\one \two},\mathsf{T} \mathsf{T}'   ]\, . 
$$
The remarkable feature here is that no dimensional reduction has been applied!  Depending on the asymptotic behaviour of the CTOs and the endpoint $r$-matrices, it may indeed constitute the dominant contribution in the large-$L$ limit.

 \subsubsection*{Adjacent intervals}

\begin{figure}[htbp]
\centering
\begin{minipage}[t]{0.49\linewidth}\centering
\resizebox{\linewidth}{!}{%
\begin{tikzpicture}[x=1cm,y=1cm,line cap=round,line join=round,
  ctoY/.style={yellow!70!orange,very thick},
  ctoB/.style={blue!75!cyan,very thick},
  affine/.style={gray!75,thick,<-},
  guide/.style={gray!45,densely dotted,thin}]
\draw[affine] (-.2,0) -- (6.3,0) node[right,gray!75] {$u$};
\draw[guide] (.4,0) -- (.4,.52);
\draw[guide] (2.90,0) -- (2.90,.52);
\draw[guide] (3.35,0) -- (3.35,-.52);
\draw[guide] (5.7,0) -- (5.7,-.52);
\draw[ctoY] (.4,.52) -- (2.90,.52);
\fill[yellow!70!orange] (.4,.52) circle (2.2pt);
\fill[yellow!70!orange] (2.90,.52) circle (2.2pt);
\node[above,yellow!70!orange!75!black] at (.4,.52) {$u_1$};
\node[above,yellow!70!orange!75!black] at (2.90,.52) {$u_0$};
\node[above,yellow!60!orange!75!black] at (1.65,.52) {$U_{\zeta}(u_1,u_0)$};
\draw[ctoB] (3.35,-.52) -- (5.7,-.52);
\fill[blue!75!cyan] (3.35,-.52) circle (2.2pt);
\fill[blue!75!cyan] (5.7,-.52) circle (2.2pt);
\node[below,blue!75!cyan] at (3.35,-.52) {$u'_1$};
\node[below,blue!75!cyan] at (5.7,-.52) {$u'_0$};
\node[below,blue!75!cyan] at (4.525,-.52) [yshift=-17pt] {$U_{\zeta'}(u'_1,u'_0)$};
\node[black] at (3.05,-2.05) {\small Underlap: $u_1>u_0>u'_1>u'_0$};
\end{tikzpicture}%
}
\end{minipage}%
\hfill%
\begin{minipage}[t]{0.49\linewidth}\centering
\resizebox{\linewidth}{!}{%
\begin{tikzpicture}[x=1cm,y=1cm,line cap=round,line join=round,
  ctoY/.style={yellow!70!orange,very thick},
  ctoB/.style={blue!75!cyan,very thick},
  affine/.style={gray!75,thick,<-},
  guide/.style={gray!45,densely dotted,thin}]
\draw[affine] (-.2,0) -- (6.3,0) node[right,gray!75] {$u$};
\draw[guide] (.4,0) -- (.4,.52);
\draw[guide] (3.35,0) -- (3.35,.52);
\draw[guide] (2.90,0) -- (2.90,-.52);
\draw[guide] (5.7,0) -- (5.7,-.52);
\draw[ctoY] (.4,.52) -- (3.35,.52);
\fill[yellow!70!orange] (.4,.52) circle (2.2pt);
\fill[yellow!70!orange] (3.35,.52) circle (2.2pt);
\node[above,yellow!70!orange!75!black] at (.4,.52) {$u_1$};
\node[above,yellow!70!orange!75!black] at (3.35,.52) {$u_0$};
\node[above,yellow!60!orange!75!black] at (1.875,.52) {$U_{\zeta}(u_1,u_0)$};
\draw[ctoB] (2.90,-.52) -- (5.7,-.52);
\fill[blue!75!cyan] (2.90,-.52) circle (2.2pt);
\fill[blue!75!cyan] (5.7,-.52) circle (2.2pt);
\node[below,blue!75!cyan] at (2.90,-.52) {$u'_1$};
\node[below,blue!75!cyan] at (5.7,-.52) {$u'_0$};
\node[below,blue!75!cyan] at (4.30,-.52) [yshift=-17pt] {$U_{\zeta'}(u'_1,u'_0)$};
\node[black] at (3.05,-2.05) {\small Overlap: $u_1>u'_1>u_0>u'_0$};
\end{tikzpicture}%
}
\end{minipage}
\caption{Point-split CTO intervals approaching a common endpoint. Left: underlap ($u_0-u'_1= 2 \epsilon>0$). Right: overlap ($u'_1-u_0=2 \epsilon>0$). The affine coordinate $u$ increases towards the left.}
\label{fig:cto-touching-underlap-overlap}
\end{figure}
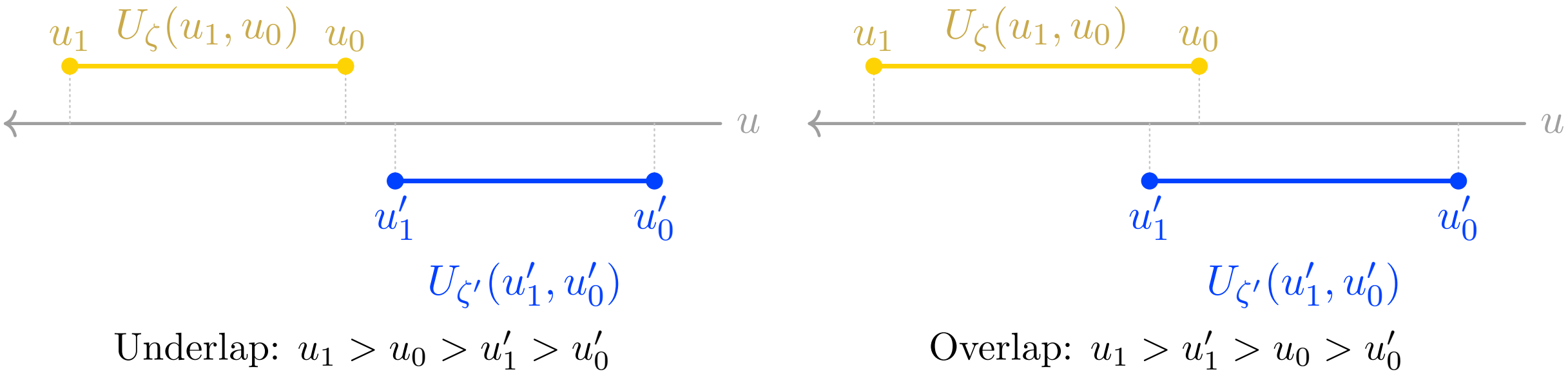

 This picture is further reinforced by considering collinear CTOs defined on adjacent intervals sharing a common endpoint. In IFT$_2$, the exchange algebra of transport operators on coincident intervals is governed by the Maillet $\mathsf{r}$-matrix. 
 In contrast to this, when the operators lie on adjacent intervals, the algebra is instead determined by the Maillet $\mathsf{s}$-matrix, which we recall is given by: 
 $$
 \frac{r_{\zeta \zeta'} + r_{\zeta' \zeta}}{2} \Cquad=- \mathsf{s}_{\one \two} \, . 
 $$
 It is therefore natural to ask whether
a similar distinction emerges in $\mathrm{IFT}_4$.  To this end  we consider adjacent intervals with $u_1 >> u_0 >> u_0'$: 
$$
\{ U_{\zeta, \one} ( u_1, u_0) , U_{\zeta', \two}(u_0, u_0') \} 
$$
Again, we investigate this by considering a point-splitting resolution of the coincident endpoint. 
This can be done via an overlap or underlap, as per figure \ref{fig:cto-touching-underlap-overlap}.

Let us first resolve the coincident point in the overlap configuration with  
$$
u_0 = \tilde{u} - \epsilon \, , \quad u_1' = \tilde{u} +\epsilon \, .
$$
In this case, there are divergences in the Green function associated with the joining point, and any contributions from the distant endpoints are suppressed 
$$
 \varrho_{u_1,u_0}[u'_0] \sim 0  \, , \quad  \varrho_{u_1,u_0}[u'_1]\sim - \frac{1}{u_0 - u'_1}= \frac{1}{2 \epsilon}  \, , \quad \varrho_{u'_1,u'_0}[u_0]  \sim  \frac{1}{u'_1 - u_0} = \frac{1}{2 \epsilon}    \, , \quad \varrho_{u'_1,u'_0}[u_1] \sim 0  \, ,
$$
and hence in the semi-infinite limit the Poisson bracket reduces to   
\begin{equation} 
\begin{aligned}
    & \{ U_{\zeta}( u_1,  u_ 0    )_{\one}, U_{\zeta'}( u'_1, u'_0  )_{\two}\}\vert_{over}  \\ 
&\sim  \frac{1}{2\epsilon}     r_{\zeta'  \zeta}    U_{\zeta }(u_1 , u'_1 )    \Cquad  U_{\zeta'}( u'_1  , u'_{  0}  )  U_{\zeta }(u'_1  ,u_0)   \\  
&\phantom{=} + \frac{1}{2\epsilon}     r_{\zeta  \zeta' }     U_{\zeta' }(u'_1, u_0 )  U_{\zeta}(u_1 ,u_0)      \Cquad   U_{\zeta' }(u_0 ,u'_0)  \, .
\end{aligned} 
\end{equation}

Let us introduce the shorthand $ \mathsf{S}=  U_{\zeta}( u_1,  \tilde{u}   )_{\one}  $ and $\mathsf{S}' =U_{\zeta'}( \tilde{u}  , u'_{  0}  )_{\two}     $ and  $\mathsf{Y}  = X_\zeta(\tilde{u})_{\one} $  and $\mathsf{Y}' = X_{\zeta'}(\tilde{u})_{\two}  $ in terms of which we find 
\begin{equation} 
\begin{aligned}
    &   \{ \mathsf{S} ,\mathsf{S}'\}\vert_{over}  \\ 
&\sim    \frac{1}{\epsilon}(   r_{\zeta  \zeta'} +  r_{\zeta' \zeta }  ) \mathsf{S} \Cquad \mathsf{S}'  +  r_{\zeta' \zeta}  \mathsf{S} (-\mathsf{Y} \Cquad + \Cquad \mathsf{Y}' + 2 \Cquad \mathsf{Y}   ) \mathsf{S}' +  r_{\zeta \zeta'}  \mathsf{S}( 2 \mathsf{Y}' \Cquad +  \mathsf{Y} \Cquad - \Cquad  \mathsf{Y}') \mathsf{S}'    
\end{aligned} 
\end{equation} 
Notice that the leading divergence here is exactly proportional to $ \mathsf{S} \mathsf{s}_{12} \mathsf{S}'  $.

The underlap configuration immediately follows simply by the replacement of $\epsilon \rightarrow- \epsilon$.  Hence taking the average of these two point-split resolutions we obtain a cancellation of the leading divergence and the result\footnote{If we further set $u_1 = L $ and $u'_0 = - L$ we can extract the two additional   contributions that come from retaining the $O(L^{-1})$ terms in the Cauchy kernels.   The first is universal and of the familiar form
$\mathsf{S}\mathsf{s}_{12}\mathsf{S}'$, whilst the second is more involved and requires the introduction of CTOs defined on the complementary half-intervals. In contrast to the case of coincident intervals, however, the infinitesimal CTOs $\mathsf{Y}$ and $\mathsf{Y}'$ entering the leading contribution are evaluated at the fixed joining point $\tilde{u}$ and hence there is no reason to anticipate their suppression in the semi-infinite limit.} 
\begin{equation}
    \{ \mathsf{S},  \mathsf{S}'\}\vert_{av} \sim   \mathsf{S} \left(   r_{\zeta'  \zeta} (  \Cquad(\mathsf{Y}+ \mathsf{Y}')  +    [ \Cquad, \mathsf{Y} ]  )   +  r_{\zeta \zeta'}  (  [\mathsf{Y}' ,\Cquad ] + (\mathsf{Y}+ \mathsf{Y}') \Cquad  ) \right)   \mathsf{S}'    \, . 
\end{equation}
Restoring the overall normalisation we can recast this result using the two-dimensional Maillet kernels 
as 
\begin{equation}
   2\pi  \{ \mathsf{S},  \mathsf{S}'\}\vert_{av} \sim   \mathsf{S} \left( [\mathsf{Y} + \mathsf{Y}', \mathsf{r}_{\one \two} ] + \mathsf{s}_{\one \two} \mathsf{Y} +    \mathsf{Y}' \mathsf{s}_{\one \two}   \right)     \mathsf{S}'    \, .
\end{equation}

\subsection*{Outlook}
We thus find, intrinsically within $\mathrm{IFT}_4$, a four-dimensional avatar of the exchange relations familiar from two-dimensional integrable field theories. To fully establish this algebra and elucidate its relationship to an underlying symmetry structure, however, three issues remain to be addressed:
\begin{enumerate}
    \item A resolution of the $\delta(0)$ factors intrinsic to the collinear configuration, which have been formally suppressed throughout the preceding analysis.  

    \item An extension of the point-splitting and averaging prescription to nested Poisson brackets compatible with the Jacobi identity. This question is particularly delicate given the dynamical
    nature of the endpoint $r$-matrices.

    \item A characterisation of the admissible asymptotic behaviour of the endpoint $r$-matrices in the full-line limit, or alternatively a direct construction of the exchange algebra of full-line CTOs without recourse to a limiting procedure from finite intervals.
\end{enumerate}
We leave these questions for future investigation.
 \subsection{Dimensional Reduction}\label{subsec:reduction}

To close the circle of this section, we now give an elegant demonstration of how the integral equation that defines the $\text{IFT}_4$ CTO reduces under a reduction ansatz to the Volterra equation that defines the transport operator in   $\text{IFT}_2$.

In remark \ref{rem:dimred} we took fields to be invariant along the plane normal to  the unit vector $\bm{l}$.  In the adapted coordinate $\sigma \equiv \bm{l}\cdot \bm{y}$, the spatial component of the two-dimensional Lax  connection is obtained from the four-dimensional one via 
 $$ 
  \mathscr{A}_\zeta(y) \rightarrow  \bm{q}_\zeta \cdot \bm{l}  \mathscr{A}^{(2)}_\xi(\sigma) \, . 
$$  
We switch freely between labelling by the original four-dimensional spectral parameter $\zeta$, and $\xi = 1/(\zeta - \zeta_f) $ that is more natural from the reduced perspective (see discussion surrounding remark \ref{rem:dimred}).  

Let us suppose that the CTO in question is ``aligned" to this ansatz, i.e. that the line $\bm{l}$ defined by the endpoints of the CTO is exactly the reduction direction.  Then the affine endpoints of the CTO, previously denoted $u_i$, are renamed in accordance, $\sigma_i$, i.e.  $U_{\zeta}(z_1 ,z_0) \equiv U_\xi (\sigma_1, \sigma_0) $.    

Even when fields are constrained by this reduction ansatz, the integral equation, eq~\eqref{eq:BornSeries}, that defines the CTO still involves integration over the full transverse complex $\mathbb{C}_{z_\zeta}$ plane parameterised as  
$$
\hat{z} = \frac{(\hat{\sigma}-\rmi \hat{s} ) e^{i \theta}}{ \sqrt{2 |q_\zeta|^2}}  \, , \quad \dr ^2 \hat{z} = \frac{\dr \hat{\sigma} \dr  \hat{s} }{   2 |q_\zeta|^2}  \, ,
$$
with the Cauchy-Green function
$$
G_{z_1 ,  z_0}(\hat{z}) = \frac{ \sqrt{2 |q_\zeta|^2  } e^{- \rmi \theta }}{2\pi} \left( \frac{1}{ \sigma_1 - \hat{\sigma}- \rmi (s-\hat{s})  } - \frac{1}{ \sigma_0 - \hat{\sigma}- \rmi(s-\hat{s})  }  \right) \, . 
 $$

Then the integral equation eq~\eqref{eq:BornSeries} of the CTO becomes (after shifting $\hat{s} \rightarrow \hat{s} +s)$
\begin{equation}\label{eq:BornSeriesred}
\begin{aligned}
    U_\xi(u_1 , u_0) &= \mathbf 1 -  \frac{1}{\pi}  e^{- \rmi \theta  } \int \frac{\dr \hat{\sigma} \dr \hat{s} }{  \sqrt{  2 |q_\zeta|^2} }    \left( \frac{1}{ \sigma_1 - \hat{\sigma}- \rmi  \hat{s} } - \frac{1}{ \sigma_0 - \hat{\sigma}- \rmi \hat{s}  }  \right)  \bm{q}_\zeta \cdot \bm{l}  \mathscr{A}^{(2)}_\xi(\hat{\sigma})   U_\xi(\hat{\sigma}, \sigma_0)  \\ 
    &= \mathbf 1 -  \frac{1}{2\pi}  \int  \dr \hat{\sigma} \dr \hat{s}    \left( \frac{1}{ \sigma_1 - \hat{\sigma}- \rmi  \hat{s} } - \frac{1}{ \sigma_0 - \hat{\sigma}- \rmi \hat{s}  }  \right) \mathscr{A}^{(2)}_\xi(\hat{\sigma})   U_\xi(\hat{\sigma}, \sigma_0)  \, , 
    \end{aligned}
\end{equation}
in which we use $ \bm{q}_\zeta \cdot \bm{l}   = e^{\rmi \theta}  \tfrac{\sqrt{|q_\zeta|^2} }{ \sqrt{2}}$ to cancel factors. 
The transverse $\hat{s}$ integral is elementary using the step function   
$$
P.V. \int_{-\infty}^\infty \dr \hat{s} \frac{1}{x + \rmi \hat{s} } = \pi  \textrm{sign}(x) \, , 
$$
leading to\footnote{In fact, because the Cauchy kernel involves the difference of two such transverse integrands, the resulting integral is absolutely convergent and requires no principal-value prescription.}
\begin{equation}
    U_\xi(u_1 , u_0)  = \mathbf 1  -  \frac{1}{2 }  \int  \dr \hat{\sigma} \left(  \textrm{sign}(\sigma_1 - \hat{\sigma}) -  \textrm{sign}(\sigma_0 - \hat{\sigma})  \right)  \mathscr{A}^{(2)}_\xi(\hat{\sigma})   U_\xi(\hat{\sigma}, \sigma_0)  \, . 
\end{equation} 
The step functions provide a boxcar window leading to a Volterra integral equation  
\begin{equation}\label{eq:BornSeriesred3}
 U_\xi(u_1 , u_0) = \mathbf 1 -    \int_{\sigma_0}^{\sigma_1} \dr \hat{v}   \mathscr{A}^{(2)}_\xi(\hat{\sigma})   U_\xi(\hat{\sigma}, \sigma_0)    \, , 
\end{equation}
 recovering exactly the Volterra equation that defined the transport operators of $\text{IFT}_{2}$ .  
 

\section{Examples}\label{sec:examples}

We have already mentioned Examples~\ref{ex:WZW4} and~\ref{ex:LMP} which provide the actions for two choices of polar divisor. In this section, we compute the symplectic form and the spatial Lax current on their physical fields to demonstrate that the construction developed in the preceding sections  agrees with what one obtains directly from the four-dimensional actions.  The notation used throughout is $V=\partial_t$, a dot denotes $V$ acting on a field, and we take spatial boundary terms of $\Sigma_3$ to vanish. We will make use of $\omega=\delta\theta$ and $\iota_{\mathscr F}\omega=-\delta F$ as in \eqref{eq: Hamiltonian vec field defn}, as well as the following localisation formulas stemming from the pull-back \eqref{eq:pull-back_identity_1}, Propositions~\ref{prop:defect_form} and~\ref{prop:external_moment}, with
$\mathcal J=\delta\gsix\,\gsix^{-1}=\gsix \mathcal{K}\gsix^{-1}$,
$\mathscr A_\zeta=\q{\zeta}\cdot\threedfield'$ and
$a_q(\zeta)=\q{\zeta}\cdot\threedfield(\zeta)$:
\begin{align}
 \omega
 &= \frac{1}{\rmi\c}\int_{\Sigma_3}\dr^3y\,
    \sum_i \frac{1}{(n_i-1)!}
    \left.
    \partial_\zeta^{n_i-1}
    \left[
      \phi_i(\zeta)\,
      \tr\left(\mathcal K\wedge\delta a_q+\mathcal J\wedge\delta \mathscr A_\zeta
      \right)
    \right]\right|_{\zeta=\zeta_i},
 \label{eq:ex_res_omega}\\
 \mathcal Q[\epsilon]
 &= -\frac{2}{\rmi\c}\int_{\Sigma_3}\dr^3y\,
    \sum_i \frac{1}{(n_i-1)!}
    \left.
    \partial_\zeta^{n_i-1}
    \left[
      \phi_i(\zeta)\,\tr(\epsilon a_q)
    \right]\right|_{\zeta=\zeta_i}.
 \label{eq:ex_res_moment}
\end{align}

Both primed and unpromed connections enter $\omega$ while the unprimed connection enters the external charge. This distinction determines which jets of the gauge parameter survive.

\subsection{The 4d Wess-Zumino-Witten Model} \label{subsec:ex-wzw}

For the two double poles of \eqref{eq:phiwzw}, we mentioned using the internal gauge transformations to fix $\gsix|_\beta=\id$, as well as using the shift symmetry to fix the first jets to zero, being left with $g=\gsix|_\alpha$ as the field content of the four-dimensional theory.  

\begin{rem} Let $\epsilon_i$ ($i\in\{\alpha,\beta\})$ denote the gauge parameter evaluated on the poles and $\epsilon^{[1]}_i\equiv\partial_\zeta \hat\epsilon|_i$ its first jets. While external transformations in general lead to nonzero moments due to the contributions from the poles, one can see from~\eqref{eq:ex_res_moment} that the parameters $\hat\epsilon$ corresponding to a right action which are restricted to respect $\epsilon_\alpha=0=\epsilon_\beta$ but $\epsilon^{[1]}_\alpha\neq0\neq\epsilon^{[1]}_\beta$ correspond to zero charges due to the Dirichlet conditions $a_q|_\alpha=0=a_q|_\beta$. These respect the fixing $\gsix|_\beta=\id$, leave $g$ invariant and correspond to the shifts $\delta _{\hat\epsilon} u=\epsilon^{[1]}_\alpha,\delta_{\hat \epsilon}\tilde u=\epsilon^{[1]}_\beta$. These are exactly the redundancies we use to set $u=0=\tilde u$.
\end{rem}

Let $R=\dr g\,g^{-1}$ and $L=g^{-1}\dr g$. We write the decomposition $i^*R=\bm r\cdot\dr\y$, $\iota _V R\equiv R_t=\dot g\,g^{-1}$, $J=\delta g\,g^{-1}$ and let $s=\bm{\kappa}\cdot \bm{r}$ where we define $\bm \kappa$ by
$$
 i^*\kappa_{\alpha,\beta}\wedge(\bm b\cdot\dr\y)
   =(\bm\kappa\cdot\bm b)\,\dr^3y,\qquad
 i^*(\iota_V\kappa_{\alpha,\beta})=\bm\kappa\cdot\dr\y \,,
$$
for any vector $\bm b$. Explicitly, it reads
\begin{equation}
      \rmi \bm{\kappa}   = \bm{q}_\alpha' +  \frac{2}{\beta-\alpha} \bm{q}_\alpha= -\bm{q}_\beta' +  \frac{2}{\beta-\alpha} \bm{q}_\beta    \, ,
\end{equation}
while the equations of motion take the component form
\begin{equation}\label{eq:EQMforHam}
    -\dot{s} + \bm{\kappa}\cdot \bm{\nabla}R_t =  [ s, R_t] \, ,\quad 
      \dot{R_t}  +[ s,R_t] =   \bm{\kappa}\cdot(\bm{r}\times \bm{r}) - \bm{\nabla}\cdot \bm{r}   \, .
\end{equation}

\begin{propo}\label{prop:ex_WZW_phase_space}
On the reduced $\WZWfour$ phase space, the symplectic form and the Hamiltonian generating translations along $V$ are
\begin{align}
 \omega_{\WZWfour}
 &=\frac{1}{\c}\int_{\Sigma_3}\dr^3y\,
 \tr\left(J\wedge\delta R_t-(R_t+s)J\wedge J\right), \label{eq:ex_WZW_omega}\\
 H_V&=-\frac{1}{\c}\left\{
 \frac12\int_{\Sigma_3}\dr^3y\,\tr(R_t^2-\bm r\cdot\bm r)
 +\int_{\Sigma_3\times I}\iota_V\kappa_{\alpha,\beta}
                    \wedge L_{\mathrm{WZ}}[\tilde g]\right\}.
 \label{eq:ex_WZW_Ham}
\end{align}
Here $L_{\mathrm{WZ}}[\tilde g]=\tfrac13\tr\,(\tilde g^{-1}\dr\tilde g)^{3}$ and $I=[0,1]$, with the extension $\tilde g$ running from the identity to $g$, with a positive boundary orientation.
\end{propo}
\begin{proof}
Direct variation of the action~\eqref{eq:WZW4} provides the symplectic potential which yields~\eqref{eq:ex_WZW_omega}. The details can be found in Appendix~\ref{app:symp_calculations}. For the Hamiltonian, the contraction of $\omega_{\WZWfour}$ with $X_V$, upon using~\eqref{eq:EQMforHam} and discarding a total spatial derivative, gives
$$ \c \iota_{X_V} \omega_{\WZWfour}  =  \frac12 \delta \int_{\Sigma_{3}} \dr^3 y \tr \left( R_t^2  - \bm{r}\cdot\bm{r}  \right) -  \int_{\Sigma_{3}} \dr^3 y   \tr\left(J\bm{\kappa} \cdot( \bm{r}\times \bm{r} ) \right)\,.$$
We note that $\dr^3 y  \tr \left(J \bm{\kappa} \cdot( \bm{r}\times \bm{r} ) \right) =  i^* ( \iota_V\kappa_{\alpha,\beta} \tr(J \dr R ) )  = \delta i^*( \iota_V\kappa_{\alpha,\beta} B  )$, for $\dd B=L_{\text{WZ}}[\tilde g]$. Using $\dr\iota_V\kappa_{\alpha,\beta} = 0 $ this leads to~\eqref{eq:ex_WZW_Ham}.

\end{proof}

{\textbf{Comparing with localisation}.} The two defect conditions read
$\alpha^a A'_{a\dot a}=-\alpha^a R_{a\dot a}$ and $\beta^a A'_{a\dot a}=0$.
Since $\langle\alpha\beta\rangle=\beta-\alpha\ne0$, these determine $A'$ in terms of $g$
\begin{equation}
 A'_{a\dot a}=-\frac{\beta_a\alpha^b}{\beta-\alpha}\,R_{b\dot a}.
 \label{eq:ex_WZW_connection}
\end{equation}
 In  these variables we have $\threedfield|_\beta=\threedfield'$. We state the solutions to the defect conditions needed below
\begin{equation}\label{eq:ex_WZW_sols_to_BC}
\begin{aligned}
 \mathscr A_\alpha
   &=-(\nabla_\alpha g)g^{-1},\qquad
     \mathscr A_\beta=0,\qquad a_q(\alpha)=a_q(\beta)=0,\\
 \left.A_t\right|_\alpha
   &=\bm\kappa\cdot\left.\threedfield\right|_\alpha
    =\tfrac12 g^{-1}(s+R_t)g\, ,\quad 
 \left.A_t\right|_\beta=A'_t=-\bm\kappa\cdot\threedfield'
    =\tfrac12(s-R_t).
\end{aligned}
\end{equation}

\begin{propo}
   For the pole data~\eqref{eq:phiwzw} and defect conditions~\eqref{eq:WZW_BC} the six-dimensional symplectic form~\eqref{eq:ex_res_omega} and Hamiltonian~\eqref{eq:Ham_terms_6d} localise to the expressions of Proposition~\ref{prop:ex_WZW_phase_space}.
\end{propo}
\begin{proof}
    To evaluate~\eqref{eq:ex_res_omega} note that the first jets at both poles vanish and only
the pole at $\alpha$ contributes. There $\mathcal J|_\alpha=J$,
$\mathcal K|_\alpha=K=g^{-1}Jg$, and the double-pole derivative gives
$\partial_\zeta(\phi_\alpha\q{\zeta})|_\alpha=\rmi\bm\kappa$. Thus,
$$
\begin{aligned}
 \omega_{\WZWfour}
 &=\frac{1}{\rmi\c}\int_{\Sigma_3}\dr^3y\,
   \rmi\bm\kappa\cdot\tr\big(
      K\wedge\delta\bm a_\alpha+J\wedge\delta\bm a'\big)=\frac{1}{\c}\int_{\Sigma_3}\dr^3y\,
   \tr\big(K\wedge\delta(A_t|_\alpha)-J\wedge\delta A'_t\big)\,.
\end{aligned}
$$
Using~\eqref{eq:ex_WZW_sols_to_BC} the integrand becomes $\tr(J\wedge\delta R_t-(R_t+s)J\wedge J)$, proving~\eqref{eq:ex_WZW_omega}. For the Hamiltonian, the expressions $H_V^{(1)}+H_V^{(2)}$ of~\eqref{eq:Ham_terms_6d} combine upon localisation to give the integrand $-\tr (R_t^2-\bm{r}\cdot\bm{r})/(2\c)$, while $H_V^{(\text{WZ})}$ reproduces the Wess-Zumino term in~\eqref{eq:ex_WZW_Ham}.
\end{proof}

\noindent
\textbf{Semilocal symmetries.} We argue that the improper external transformations of the six-dimensional theory whose parameters are restricted to preserve the defect conditions at each pole ($\alpha^a\partial_{a\dot a}\epsilon _\alpha=0$ and $\beta^a\partial_{a\dot a}\epsilon_\beta=0$) descend to semilocal symmetries of the four-dimensional theory. Noting that $\partial_\zeta \bm{a}\vert_{\alpha, \beta} = 0 $ and $ a_q \vert_{\alpha,\beta} =0$, we use~\eqref{eq:ex_res_moment} to calculate their moments, which read
\begin{equation}
     \mathcal Q[\epsilon] =    -\frac{2}{\c} \int_{\Sigma_3} \dd^3 y \, \tr\left[ \epsilon_\alpha  \bm{\kappa} \cdot  \bm{a}|_{\alpha} - \epsilon_\beta \bm{\kappa}  \cdot  \bm{a}|_{\beta}   \right]   =    -\frac{2}{\c}\int_{\Sigma_3} \dd^3 y  \,\tr \left[ \epsilon_\alpha  A_t|_\alpha + \epsilon_\beta A_t|_\beta  \right] \,.
\end{equation}

By defining\footnote{We have $(P_++P_-)(B)=\kappa_{\alpha,\beta}\wedge B.$} $P_\pm(B)=\tfrac12(\kappa_{\alpha,\beta}\wedge B\pm\star_4 B)$ we get the following independent contributions at each pole
\begin{equation}
    {\cal Q}_\alpha = -\frac{2}{\c} \int_{\Sigma_3}i^* \tr \left(\epsilon_\alpha P_+(L)\right) \quad \& \quad {\cal Q}_\beta = -\frac{2}{\c} \int_{\Sigma_3}i^* \tr \left(\epsilon_\beta P_{-}(R)\right)  \,.
\end{equation}
\begin{propo}
    The above charges are moment maps corresponding to the left and right chiral symmetries of $\WZWfour$,
    $$\delta g=g \epsilon_\alpha - \epsilon_\beta g,$$
    where the transformation parameters are semi-local functions respecting $P_-(\dd \epsilon_\alpha)=0=P_+(\dd \epsilon_\beta)$.
\end{propo}
\begin{proof}
    The vector fields $X_\alpha,X_\beta$ generating these transformations in $\WZWfour$ satisfy $\iota_{X_\alpha}{K}=\epsilon_\alpha$, $\iota_{X_\beta}J=-\epsilon_\beta$ where ${K}=g^{-1}Jg$. Using the identity $\delta L=\dd {K}+[L,{K}]$ and the field space Maurer-Cartan identity $\delta {K}=-{K}\wedge {K}$ the symplectic form can be written in form notation as $\omega_{\WZWfour}=-\tfrac{1}{\c}\int_{\Sigma_3}i^*\tr (-{K}\wedge\star_4\dd {K}+2{K}\wedge {K}P_+(L))$. Contracting with $X_\alpha$ yields
    $$\iota_{X_\alpha}\omega_{\WZWfour}=\frac{2}{\c}\int_{\Sigma_3} i^* \tr \left( {K}P_{-}(\dd \epsilon_\alpha)\right)-\delta {\cal Q}_\alpha\,,$$
    after discarding a total spatial derivative. A similar equation is obtained by passing to the $J$ frame and interchanging $\alpha\leftrightarrow\beta,{K}\leftrightarrow J, P_-\leftrightarrow P_+$.
    This proves the proposition after the conditions stated are imposed, which are equivalent to the conditions at each defect. 
\end{proof}


\subsection{The 4d WZW Current Algebra} \label{subsec:ex-wzw-currents}
We can derive the algebra of observables directly from the coefficients of the field-space variations.

\begin{propo}\label{theo:algebra_obsevables_WZW4}
Let $F,G$  be smooth functionals on the reduced $\WZWfour$ phase space, with associated Hamiltonian vector fields $X_F,X_G$  defined by $ \iota_{X_F}\omega_{\WZWfour}=-\delta F$  and  similarly for $G$. 
Then 
\begin{align}\label{eq:ex_algebra_of_observables_WZW4}
   \{ F , G \}=\c\int_{\Sigma_{3}} \dr^3 y \tr\left(  F_t G_J - G_t F_J  - [F_t , G_t] (s+ R_t) \right) 
\end{align} 
where $F_J$ and $F_t$ (and similarly for $G$) are the coefficients of a general variation 
$$  
    \delta F = \int_{\Sigma_{3}} \dr^3 y \,\tr\left( F_J J + F_t \delta R_t \right) \, . 
$$
\end{propo}

\begin{proof}
    Contraction of the symplectic form eq.~\eqref{eq:ex_WZW_omega} with the  Hamiltonian vector field $X_F$ yields 
$$  
 \delta F = -\c ^{-1}\int_{\Sigma_{3}} \dr^3 y \,\tr\left(  \iota_{X_F} J \delta R_t - J\iota_{X_F} \delta R_t  - [\iota_{X_F} J, J](s+R_t) \right) .  
$$
Matching coefficients  we have $\iota_{X_F} J = -\c F_t$, $\iota_{X_F} \delta R_t  = \c F_J -\c [ F_{t} , s + R_t ]$ and similarly for the components of $G$,
leading to the Poisson brackets~\eqref{eq:ex_algebra_of_observables_WZW4} by virtue of $\{F,G\}=\iota_{X_G}\delta F$.
\end{proof}

We can now state the algebra of the fundamental fields of the theory using~\eqref{eq:ex_algebra_of_observables_WZW4}, where we consider all derivatives on $ \delta^{(3)}(y-y')$ to be acting on $\y$ 

\begingroup
\small
\setlength{\jot}{1pt}
\begin{equation}\label{eq:ex_WZW4_algebra_of_fields}
\begin{aligned}
 &\{s(y)_{\one},s(y')_{\two}\}=0,\quad
   \{R_t(y)_{\one},R_t(y')_{\two}\}
   =\c [s(y)_{\one}+R_t(y)_{\one},\Cquad]\,\delta^3(y-y'),\\
 &\{s(y)_{\one},R_t(y')_{\two}\}
   =\{R_t(y)_{\one},s(y')_{\two}\}
   =\c \bigl([s(y)_{\one},\Cquad]\,\delta^3(y-y')
     -\bm\kappa\cdot\bm\nabla\delta^3(y-y')\,\Cquad\bigr),\\
 &\{\bm r(y)_{\one},\bm r(y')_{\two}\}=\bm{0},\quad
   \{\mathsf A'_t(y)_{\one},\mathsf A'_t(y')_{\two}\}
   =\tfrac{\c}{2}\bigl(\bm\kappa\cdot\bm\nabla\delta^3(y-y')\,\Cquad
     -[\mathsf A'_t(y)_{\one},\Cquad]\,\delta^3(y-y')\bigr),\\
 &\{\bm r(y)_{\one},\mathsf A'_t(y')_{\two}\}
   =\{\mathsf A'_t(y)_{\one},\bm r(y')_{\two}\}
   =\tfrac{\c}{2}\bigl(\bm\nabla\delta^3(y-y')\,\Cquad
     -[\bm r(y)_{\one},\Cquad]\,\delta^3(y-y')\bigr).
\end{aligned}
\end{equation}
\endgroup

\noindent
{\textbf{The spectral current.}} For the pole data~\eqref{eq:phiwzw} we can define the affine spectral parameter
\begin{equation}
     \lambda= \frac{\zeta - \beta}{(\alpha -\zeta) ( \beta - \alpha) }\,,
\end{equation}
which gives rise to the current\footnote{Where we choose the branch $\sqrt{\phi}=\tfrac{\alpha-\beta}{(\zeta-\alpha)(\zeta-\beta)}$.} $\mathscr{J}_\lambda=2\rmi\sqrt\phi\,\mathscr A_\zeta$. Expanding the quadratic $\mathscr A_\zeta$ in $\lambda$ and using $A'_t= -\bm{\kappa}\cdot\bm{a}'$ gives
\begin{equation}\label{eq:ex_WZW_spectral_current}
\begin{split}
     \mathscr{J}_\lambda&=2A'_t+2\rmi\lambda\,\mathscr A_\alpha
          +\frac{2\rmi\,\mathscr A_\beta}{(\beta-\alpha)^2\lambda}=s-R_t-2\rmi\lambda\,\q{\alpha}\cdot\bm r\equiv \mathscr{J}^{[0]}(y)+\lambda \mathscr{J}^{[1]}(y)\,.
          \end{split}
\end{equation}
The second equality follows from $\mathscr A_\beta=0$ and $\mathscr A_\alpha=-(\nabla_\alpha g)g^{-1}=-\q{\alpha}\cdot\bm r$.

\begin{propo}[Spectral current algebra]
    On the reduced $\WZWfour$ phase space the spectral current satisfies the algebra
    \begin{equation}\label{eq:spectral_algebra_WZW4}
        -\c ^{-1} \{\mathscr{J}_\lambda(y)_{\one}, \mathscr{J}_{\lambda'}(y')_{\two} \} = [\Cquad, \mathscr{J}_{ \lambda +\lambda'}(y)_{\two} ]   \delta^{(3)}(y-y')   -  (\nabla_{\lambda} + \nabla_{\lambda'})  \delta^{(3)}(y- y')\Cquad \, ,
    \end{equation}
    where $\nabla_\lambda=\bm\kappa\cdot\bm\nabla-2\rmi\lambda\nabla_\alpha$.
\end{propo}
\begin{proof}
    Using $\delta\bm r=\bm\nabla J+[J,\bm r]$ the variation of the current is $\delta \mathscr J_\lambda = \nabla_\lambda J+[J,\mathscr{J}_\lambda+R_t]-\delta R_t$. We employ proposition~\ref{theo:algebra_obsevables_WZW4} for $F=\mathscr J_\lambda[\epsilon]$ and $G=\mathscr J_{\lambda'}[\eta]$ where the smearing with a test function is defined as usual. We also make use of $\mathscr J_\lambda+\mathscr J_{\lambda'}-(s-R_t)
=\mathscr J_{\lambda+\lambda'}$ which after an integration by parts leads to the bracket
$$\frac{1}{\c}\{\mathscr J_\lambda[\epsilon],\mathscr J_{\lambda'}[\eta]\}
 =\int_{\Sigma_3}\dr^3y\,\tr\left(
 [\epsilon,\eta]\mathscr J_{\lambda+\lambda'}
 +\epsilon(\nabla_\lambda+\nabla_{\lambda'})\eta\right).$$
 Now removing the smearing converts the first term to $-[\Cquad,\mathscr J_{\lambda+\lambda'}(y)_{\two}]\delta^{(3)}(y-y')$ while the second one produces the last term in~\eqref{eq:spectral_algebra_WZW4}. As a check, this reproduces four times the bracket of $A'_t$ with itself in~\eqref{eq:ex_WZW4_algebra_of_fields} for $\lambda=\lambda'=0$ since $\mathscr{J}_0=2A'_t$.
\end{proof}

As was mentioned in \S~\eqref{sec:reduced_Takiff_and_4d_Maillet}, the symplectic form and current algebra obtained above are in terms of the reduced physical content of the specific $\WZWfour$ theory. It should be the case that once we impose the constraints related to the defect conditions on the Meta-Takiff algebra~\eqref{eq:MetaTakiff}, which is formulated on an enlarged phase space, we find agreement with the spectral algebra derived above.

{\textbf{Comparison with the reduced Takiff algebra.}} The Laurent coefficients of $\Gamma=\phi\mathscr A_\zeta$ and $\phi\nabla_\zeta$ are particularly simple in this example. A prime on $\q{\zeta}$ denotes acting with $\partial_\zeta$. The identity
\[
 \q{\alpha}'+\frac{2\q{\alpha}}{\beta-\alpha}
  =\rmi\bm \kappa
  =-\q{\beta}'+\frac{2\q{\beta}}{\beta-\alpha}
\]
and \eqref{eq:ex_WZW_sols_to_BC} give all four coefficients, summarised in Table~\ref{tab:Laurent_coeffs_of_WZW4}.

\begin{table}[h!]
\centering
\begin{tabular}{|c|c|c|}\hline
 $(p,m)$ & $\Gamma_p^{[m]}$ & $\nabla_p^{[m]}$ \\ \hline
 $(\alpha,0)$& $\rmi(R_t-s)/2$& $\rmi\bm \kappa\cdot\bm\nabla$\\\hline
 $(\alpha,1)$&$-\bm{q}_\alpha\cdot \bm{r}$ & $\nabla_\alpha$\\\hline
 $(\beta,0)$&$-\Gamma_\alpha^{[0]}$ & $-\rmi\bm \kappa\cdot\bm\nabla$\\\hline
 $(\beta,1)$&0 & $\nabla_\beta$\\\hline
\end{tabular}\caption{Laurent coefficients for the $\text{WZW}_4$ example.}\label{tab:Laurent_coeffs_of_WZW4}

\end{table}

\begin{propo}
    The spectral current algebra~\eqref{eq:spectral_algebra_WZW4} realises the reduced Meta-Takiff algebra~\eqref{eq:reducedMT}. The independent components satisfy for $p,q\in\{0,1\}$ 
    \begin{equation}
 -\frac{2}{\rmi\c}
 \{\Gamma_\alpha^{[p]}(y)_{\one},\Gamma_\alpha^{[q]}(y')_{\two}\}_{\rm red}
 =[\Cquad,\Gamma_\alpha^{[p+q]}(y)_{\one}] \delta^{(3)}(y-y')
   -\nabla_\alpha^{[p+q]} \delta^{(3)}(y-y')\Cquad ,
 \label{eq:ex_WZW_gamma_brackets}
\end{equation}
\end{propo}
\begin{proof}
    From Table~\ref{tab:Laurent_coeffs_of_WZW4} we have $\mathscr J_\lambda=2\rmi (\Gamma^{[0]}_\alpha+\lambda\Gamma^{[1]}_\alpha)$ and $\nabla_\lambda+\nabla_{\lambda'}=-2\rmi (\nabla^{[0]}_\alpha+(\lambda+\lambda')\nabla^{[1]}_\alpha)$. Matching the coefficients of the constant term, $\lambda$,$\lambda'$ and their product in~\eqref{eq:spectral_algebra_WZW4} yields~\eqref{eq:ex_WZW_gamma_brackets}. In particular, the level-one currents Poisson commute since they only depend on $g$. 
Since $\mathscr A_\zeta$ is quadratic and $\phi=O(\zeta^{-4})$ at infinity,
$\Gamma={\mathcal O}(\zeta^{-2})$. Its simple-pole coefficients therefore satisfy the constraint
$\mathcal C^{[0]}=\Gamma_\alpha^{[0]}+\Gamma_\beta^{[0]}=0$.
Substituting $\Gamma_\beta^{[0]}=-\Gamma_\alpha^{[0]}$ in
\eqref{eq:ex_WZW_gamma_brackets} gives all brackets with $\Gamma_\beta^{[0]}$.
The condition at the fixing defect gives the further relation
$\Gamma_\beta^{[1]}=\mathscr A_\beta=0$. Since
$\nabla_\beta^{[1]}=\nabla_\beta$, the unreduced $p=0,q=1$ bracket at
$\beta$ still contains $\tfrac{\rmi\c}{2}\,\nabla_\beta\delta^{(3)}(y-y')\Cquad$.
The Dirac correction in~\eqref{eq:reducedMT} cancels this term, so the
bracket with $\Gamma_\beta^{[1]}$ vanishes on the physical fields.
\end{proof}

\begin{cor}
In terms of $\mathscr{L}_\zeta(y) = \nabla_\zeta+\mathscr A_\zeta$  the Poisson bracket of currents can be expressed as 
\begin{equation}\label{eq:BBbracket}
    \{ \mathscr{A}_\zeta(y)_{\one} ,   \mathscr{A}_{\zeta'}( y')_{\two}   \} = [\mathscr{L}_{\zeta}(y)_{\one }  , \widehat{\mathscr{R}}_{\zeta , \zeta'}  ]  -  [\mathscr{L}_{\zeta'}(y')_{\two }  , \widehat{\mathscr{R}}_{\zeta' , \zeta}  ]
\end{equation}
in which 
\begin{equation}
    \widehat{\mathscr{R}}_{\zeta , \zeta'} = \frac{\rmi \c}{ 2 \phi^{\frac{1}{2}}(\zeta') }\frac{\lambda[\zeta]} { \lambda[\zeta]- \lambda[\zeta'] } \delta^{(3)}(y- y') \Cquad
\end{equation}
\end{cor}
\begin{proof}
    This follows directly from rescaling the spectral current algebra written in terms of $\mathscr{J}$ by factors of $\phi(\zeta)$.  Note that it is also in agreement with the general form of  proposition \ref{prop:4dMaillet} with the observation that with $\zeta_f =\beta$, the location of the gauge-fixing defect, $
    K(\zeta, \zeta') = \sqrt{\phi(\zeta')} \lambda[\zeta](\lambda[\zeta] - \lambda[\zeta'])^{-1}$.
\end{proof}

 It is useful to note that the components of $\bm{a}'$ can be obtained by the  inversion $\bm{a}'(y) = \bm{\mathcal{E}}_\zeta  \mathscr{A}_\zeta(y)$ with $\bm{\mathcal{E}}_\zeta   = - \bm{q}'' + \bm{q}' \partial_\zeta - \bm{q} \partial_\zeta^2$ and in particular 
$$
\{ a^{\prime i}_{\one} (y) , a^{\prime  j}_{\two} (y') \} = \mathcal{E}^i_\zeta \mathcal{E}^j_{\zeta'} \{ \mathscr{A}(\zeta,y)_{\one},   \mathscr{A}(\zeta',y')_{\two}  \} \, .  
$$ 
%


\subsection{The Leznov–Mukhtarov–Parkes Model} \label{subsec:ex-lmp}

Consider \eqref{eq:twist_function_LMP} and the defect conditions
$\sixdfield|_\alpha=\partial_0\sixdfield|_\alpha=0$ as in the twistor construction of the LMP model~\cite[Sec.~3.2]{Bittleston:2020hfv}~\cite[Sec.~6.1]{Cole:2024sje}.
The sole defect fixes the internal action by $\gsix|_\alpha=\id$ and leaves the first jet\footnote{With the identification $\pi_a=(1,\zeta)$ $\partial_0\gsix=\partial_\zeta\gsix$ holds throughout the section, as $\gsix$ has weight zero. Higher derivatives need care as they introduce projectively weighted factors.}
$u=(\gsix^{-1}\partial_\zeta\gsix)|_\alpha$ as a physical field.
Solving the defect conditions gives
$A'_{a\dot a}=\alpha_a\alpha^b\partial_{b\dot a}u$. We denote $\nabla'_\alpha=(\partial_\zeta\q{\zeta})|_\alpha\cdot\bm\nabla$,
and likewise for $\nabla''_\alpha$. In the $3+1$ splitting, the solution takes the form
\begin{equation}
 \threedfield'=-\rmi\big(\q{\alpha}\dot u+\q{\alpha}\times\bm\nabla u\big),
 \qquad A'_t=\rmi\nabla_\alpha u .
 \label{eq:ex_LMP_connection}
\end{equation}
Since $\q{\zeta}$ is quadratic, its contraction with \eqref{eq:ex_LMP_connection} gives an exact polynomial in $\zeta-\alpha$,
\begin{equation}
 \mathscr A_\zeta=-(\zeta-\alpha)\nabla_\alpha u
       +\tfrac12(\zeta-\alpha)^2(\rmi\dot u-\nabla'_\alpha u).
 \label{eq:ex_LMP_polynomial}
\end{equation}
In particular $\partial_\zeta\mathscr A_\zeta|_\alpha=-\nabla_\alpha u$,
whereas the differentiated defect condition gives $\partial_\zeta a_q|_\alpha=0$.

\begin{propo}\label{prop:ex_LMP_phase_space}
The fourth-order defect induces the following symplectic form and translation Hamiltonian on the physical LMP phase space
\begin{align}
 \omega_{\mathrm{LMP}}
 &=\frac{k}{\rmi\c}\int_{\Sigma_3}\dr^3y\,
  \tr\left(\rmi\,\delta u\wedge\delta\dot u
      +(\nabla_\alpha u)[\delta u,\delta u]\right), \label{eq:ex_LMP_omega}\\
 H_V&=-\frac{k}{\c}\int_{\Sigma_3}\dr^3y\,
  \tr\left(\tfrac12\dot u^2-\tfrac12\bm\nabla u\cdot\bm\nabla u
       -\tfrac23 u[\nabla_\alpha u,\nabla'_\alpha u]\right).
 \label{eq:ex_LMP_Ham}
\end{align}
Here $[\delta u,\delta u](X,Y)=2[\delta_Xu,\delta_Yu]$.
\end{propo}
\begin{proof}
Using the cyclicity of the trace to compute $ \delta\tr(u[\dr u,\dr u])
 =3\tr(\delta u[\dr u,\dr u])
   -2\dr\tr(\delta u[u,\dr u])$, the variation of the action~\eqref{eq:ex_LMP_action} yields the symplectic potential (keeping in mind that $\epsilon_{\dot a\dot b}\theta_\alpha^{\dot a}\wedge\theta_\alpha^{\dot b}$ is closed)
   \begin{equation}
       \theta_{\text{LMP}}=-\frac{k}{\c}\int_{\Sigma_3}i^*\Bigl(
   \tr(\delta u\,\star_4\dr u)
   +\tfrac13\epsilon_{\dot a\dot b}\theta_\alpha^{\dot a}\wedge\theta_\alpha^{\dot b}
       \wedge\tr\bigl(\delta u[u,\dr u]\bigr)\Bigr).
   \end{equation}
   Varying the above and discarding the total derivative stemming from $ \delta\tr(\delta u[u,\dr u])
 =\tfrac12\dr\tr(u[\delta u,\delta u])
  -\tfrac32\tr(\dr u[\delta u,\delta u])$, together with the pull-backs $i^*(\star_4\dr u)=\dot u\,\dr^3y$ and
$i^*(\epsilon_{\dot a\dot b}\theta_\alpha^{\dot a}\wedge\theta_\alpha^{\dot b}
\wedge\dr u)=-2\rmi(\nabla_\alpha u)\,\dr^3y$, we obtain~\eqref{eq:ex_LMP_omega}.

  For the Hamiltonian, we have $\iota_{X_V}\delta u=\dot u$ and
$\iota_{X_V}\delta\dot u=\ddot u$. Contracting~\eqref{eq:ex_LMP_omega} gives
$$\frac{\c}{k}\iota_{X_V}\omega_{\mathrm{LMP}}
 =\int_{\Sigma_3}\dr^3y\,\tr\Bigl(
   \dot u\,\delta\dot u-\delta u\bigl(\ddot u
                          +2\rmi[\nabla_\alpha u,\dot u]\bigr)\Bigr)\,,$$
where the first term is already a total variation $\dot u\,\delta\dot u=\tfrac12\delta (\dot u^2)$. The variation of the action, after employing vector identities of $\bm{q}_\alpha$ and its derivatives, produces the equations of motion $ \ddot u+2\rmi[\nabla_\alpha u,\dot u]
 =-\bm\nabla^2u+2[\nabla_\alpha u,\nabla'_\alpha u]$. Cyclicity, integration by parts and commutativity of $\nabla_\alpha$ and $\nabla_\alpha'$ show that
 $$ \int_{\Sigma_3}\dr^3y\,\tr\bigl(\delta u[\nabla_\alpha u,\nabla'_\alpha u]\bigr)=\frac{1}{3}\delta\int_{\Sigma_3}\dr^3y\,\tr\bigl(u[\nabla_\alpha u,\nabla'_\alpha u]\bigr)\,,$$
      which, together with an integration by parts of the Laplacian, produces the expression~\eqref{eq:ex_LMP_Ham}.                    
\end{proof}

\begin{propo}[Comparison with localisation] For the fourth-order pole~\eqref{eq:twist_function_LMP} and the LMP
boundary conditions, the localised form~\eqref{eq:ex_res_omega} and Hamiltonian expressions~\eqref{eq:Ham_terms_6d} agree with~\eqref{eq:ex_LMP_omega} and~\eqref{eq:ex_LMP_Ham}.
\end{propo}
\begin{proof}
In evaluating\footnote{For the LMP example with~\eqref{eq:twist_function_LMP} we use 
   $ \int_{\mathbb{CP}^1} \dd \zeta \wedge \dd \bar{\zeta} \partial _{\bar\zeta} \phi(\zeta) \chi (\zeta)= - \tfrac{\pi i k}{3}\partial^3_{\zeta} \chi(\zeta) |_{\zeta=\alpha}\,,$ for a smooth function $\chi$ on $\CP^1$
which follows from $
    \partial_{\bar{\zeta}}\tfrac{1}{(\zeta-\alpha)^4} =- \tfrac{\pi  }{3!}\partial^3_{\zeta} \delta^{(2)}(\zeta-\alpha)$.}~\eqref{eq:ex_res_omega} the only nonzero contribution comes from $k/3!$ times the third derivative of the trace evaluated at $\alpha$ and $ {\cal K}|_{\alpha} = 0 = {\cal J}|_{\alpha}$,$\partial _\zeta{\cal K}|_{\alpha}=\delta u = \partial_\zeta {\cal J} |_{\alpha}$. The boundary conditions give
$a_q|_\alpha=\partial_\zeta a_q|_\alpha=\mathscr A_\alpha=0$ and
$\partial_\zeta\mathscr A_\zeta|_\alpha=-\nabla_\alpha u$ due to~\eqref{eq:ex_LMP_polynomial}. These lead to the expression
$$\frac{2\rmi\c}{k}\,\omega=\int_{\Sigma_3}\dr^3y\,\tr\Bigl(
    \delta u\wedge\left.\delta\partial_\zeta^2(a_q+\mathscr A_\zeta)\right|_\alpha
   -\left.\partial_\zeta^2\mathcal J\right|_\alpha\wedge\nabla_\alpha\delta u
 \Bigr).$$
Differentiating $a_q$ and $\mathcal J$ and using~\eqref{eq:ex_LMP_polynomial} gives
\begin{equation}\label{eq:ex_LMP_second_jets}
\begin{aligned}
 \left.\partial_\zeta^2a_q\right|_\alpha
 &=\rmi\dot u+\nabla'_\alpha u-2(\nabla_\alpha u)u
       +\nabla_\alpha\bigl(\left.\partial_\zeta^2\gsix\right|_\alpha\bigr),\\
 \left.\partial_\zeta^2\mathcal J\right|_\alpha
 &=\delta\bigl(\left.\partial_\zeta^2\gsix\right|_\alpha\bigr)-2(\delta u)u .
\end{aligned}
\end{equation}
Adding $\partial_\zeta^2\mathscr A_\zeta|_\alpha=\rmi\dot u-\nabla'_\alpha u$
cancels $\nabla'_\alpha u$, while the second derivatives of $\gsix$ also cancel. Substituting and using cyclicity gives
$$
 \frac{\rmi\c}{k}\,\omega=\int_{\Sigma_3}\dr^3y\,
 \Bigl\{\tr\bigl(\rmi\,\delta u\wedge\delta\dot u
              +(\nabla_\alpha u)[\delta u,\delta u]\bigr)
    +\tfrac12\nabla_\alpha\tr\bigl(
       \delta u\wedge\left.\partial_\zeta^2\mathcal J\right|_\alpha\bigr)\Bigr\}\,,
$$
which after discarding the total spatial derivative agrees with~\eqref{eq:ex_LMP_omega}.

As for the Hamiltonian, the terms $H_V^{(1)}+H_V^{(2)}$ reproduce the expression~\eqref{eq:ex_LMP_Ham} with the last term inside the trace having coefficient $-1$. Then $H_V^{(\text{WZ})}$ after performing the integral on the unit interval of the extended fields, yields the same last term ($u[\nabla_\alpha u,\nabla'_\alpha u]$) with multiplicity $1/3$, thereby proving~\eqref{eq:ex_LMP_Ham}. The details are found in Appendix~\ref{app:ex_Ham_calcs}.
\end{proof}

\noindent
{\textbf{Semilocal symmetries.}} We now turn to the improper external transformations descending to semi-local symmetries acting on the physical LMP phase space. Unlike the $\WZWfour$ example, the higher order of the pole leads to the first jet of the transformation parameter, which we denote as $\epsilon_\alpha^{[1]}=\partial_\zeta\hat\epsilon|_\alpha$, entering the moment map. In this case, respecting the defect conditions imposes the following constraints on $\epsilon_\alpha$
\begin{equation}\label{eq:ex_gauge_parameter_conditions_LMP}
    \begin{aligned}
 \nabla_\alpha\epsilon_\alpha &= 0,
 & \nabla_\alpha\epsilon_\alpha^{[1]} &= -\nabla_\alpha'\epsilon_\alpha,\\
 \rmi\dot{\epsilon}_\alpha &= \nabla_\alpha'\epsilon_\alpha,
 & \rmi\dot{\epsilon}_\alpha^{[1]}
   &= \nabla_\alpha'\epsilon_\alpha^{[1]}+\nabla_\alpha''\epsilon_\alpha .
\end{aligned}
\end{equation}
Such an external transformation with $h=\exp \epsilon$ does not respect the gauge-fixing condition $\id=\gsix |_\alpha\mapsto (\gsix h)_\alpha=h|_\alpha$. In order to restore it, one has to perform an internal transformation $\gsix\mapsto \check{h}^{-1}\gsix h$ with $\check{h}=h|_\alpha$. This leads to the finite action on the physical first jet
\begin{equation}\label{eq:ex_LMP_finite_transformation}
    u\mapsto h|_\alpha^{-1}uh|_\alpha+h^{-1}|_\alpha\partial_\zeta h|_\alpha\, .
\end{equation}
Direct calculation of the formula~\eqref{eq:ex_res_moment} for the fourth order pole leads to the following expression for the moment map of the external improper transformations (the details of the calculation are in Appendix~\ref{app:ex_gauge_and_symmetries})
\begin{equation}
\begin{aligned}
 \mathcal Q[\epsilon]
 =-\frac{k}{\rmi\c}\int_{\Sigma_3}\dr^3y\,\tr\!\Bigl[
   &\epsilon_\alpha^{[1]}
     \bigl(\rmi\dot u+\nabla_\alpha'u+[u,\nabla_\alpha u]\bigr)+\epsilon_\alpha
     \bigl(\nabla_\alpha''u-\rmi[u,\dot u]-\tfrac23[u,[u,\nabla_\alpha u]]\bigr)
 \Bigr].
\end{aligned}
\label{eq:ex-lmp-physical-charge}
\end{equation}
\begin{propo}
    For external gauge parameters satisfying the constraints~\eqref{eq:ex_gauge_parameter_conditions_LMP}, the above charge is a moment map for a semilocal symmetry generated by a vector field $X_\epsilon$: $\iota_{X_\epsilon}\delta u = \epsilon^{[1]}_\alpha +[u,\epsilon_\alpha]\equiv\delta_\epsilon u$ corresponding to the finite transformation~\eqref{eq:ex_LMP_finite_transformation}.
\end{propo}
\begin{proof}
    Contracting the symplectic form with $X_{\epsilon}$ yields
    \[   \iota_{X_\epsilon}\omega_{\text{LMP}} = \frac{k}{\rmi \c} \int_{\Sigma _3}\dd^3y\, {\rm Tr} \Bigl\{ \rmi \delta_\epsilon u \delta \dot u -\rmi \delta u \partial_t (\delta_\epsilon u)+2\nabla_\alpha u[\delta_\epsilon u,\delta u]\Bigr\}\, .
\]
Integration by parts and the constraints~\eqref{eq:ex_gauge_parameter_conditions_LMP} give 
    \begin{align}
        &\int_{\Sigma_3}\dd^3y\,\mathrm{Tr}\left[
       \epsilon^{[1]}_\alpha\bm{q}'_\alpha\cdot\bm{\nabla}u
       +\epsilon_\alpha\bm{q}''_\alpha\cdot\bm{\nabla}u\right]
       =-\rmi\int_{\Sigma_3}\dd^3y\,\mathrm{Tr}(\dot\epsilon^{[1]}_\alpha u)\,,
       \nonumber\\
       &\delta\int_{\Sigma_3}\dd^3y\,\mathrm{Tr}
       \bigl(\epsilon^{[1]}_\alpha[u,\bm{q}_\alpha\cdot\bm{\nabla}u]\bigr)=\int_{\Sigma_3}\dd^3y\,\mathrm{Tr}\left[
       \delta u\left(2[\bm{q}_\alpha\cdot\bm{\nabla}u,\epsilon^{[1]}_\alpha]
          -\rmi[u,\dot\epsilon_\alpha]\right)\right]\,.\nonumber
    \end{align}
For the cubic term, the above and
$\nabla_\alpha\epsilon_\alpha=0$ give
\begin{align}
    -\frac23\delta\int_{\Sigma_3}\dd^3y\,\mathrm{Tr}
       \bigl(\epsilon_\alpha[u,[u,\nabla_\alpha u]]\bigr)&=
2\int_{\Sigma_3}\dd^3y\,\mathrm{Tr}
       \bigl(\delta u[\nabla_\alpha u,[u,\epsilon_\alpha]]\bigr).
\end{align}
Combining these identities with the variation of the $\dot u$ terms while using
$\partial_t(\delta_\epsilon u)
=\dot\epsilon^{[1]}_\alpha+[\dot u,\epsilon_\alpha]+[u,\dot\epsilon_\alpha]$ shows that $\delta{\cal Q}_\epsilon=-\iota_{X_\epsilon}\omega_{\text{LMP}}$.
\end{proof}

\subsection{The LMP Current Algebra} \label{subsec:ex-lmp-currents}
Similarly to the $\WZWfour$ example, we can use the reduced symplectic form on the physical phase space to obtain the algebra of observables of the LMP model. 
\begin{propo}[Algebra of LMP observables]\label{theo:LMP_algebra_of_observables}
    Let $F,G$ be smooth functionals on the reduced LMP phase space, with Hamiltonian vector fields $X_F,X_G$ defined by $\iota_{X_F}\omega_{\text{LMP}}=-\delta F$ and similarly for $G$. Then their Poisson algebra is
    \begin{equation}\label{eq:ex_LMP_algebra_of_observables}
        \{F,G\}=\frac{\c}{k}\int_{\Sigma_3}\dr^3y\,
 \tr\bigl(F_{\dot u}G_u-G_{\dot u}F_u
           -2\rmi(\nabla_\alpha u)[F_{\dot u},G_{\dot u}]\bigr)\,,
    \end{equation}
    with $F_u$ and $F_{\dot u}$ (and similarly for $G$) the coefficients of a general variation
    $$\delta F=\int_{\Sigma_3}\dr^3y\,\tr\bigl(F_u\,\delta u+F_{\dot u}\,\delta\dot u\bigr).$$
\end{propo}
\begin{proof}
   Contraction with~\eqref{eq:ex_LMP_omega} gives
\[
\iota_{X_F}\omega_{\text{LMP}}
=\frac{k}{\c}\int_{\Sigma_3}\dr^3y\,
 \tr\Bigl((X_Fu)\,\delta\dot u
   -\bigl(X_F\dot u+2\rmi[\nabla_\alpha u,X_Fu]\bigr)\delta u\Bigr).
\]
Matching the coefficients with $-\delta F$ yields
\[
X_F u=-\frac{\c}{k}F_{\dot u}\,, \quad X_F \dot u=\frac{\c}{k}(F_u+2\rmi [\nabla_\alpha u,F_{\dot u}])\, .
\]
Substituting these expressions and their counterparts for $G$ into
$\{F,G\}=\int_{\Sigma_3}\dd^3y\,
\tr (F_u X_G u+F_{\dot u}X_G \dot u)$ and using cyclicity of the trace
proves \eqref{eq:ex_LMP_algebra_of_observables}.
\end{proof}
These expressions give the following fundamental brackets
\begin{equation}\label{eq:ex_LMP_field_brackets}
\begin{aligned}
 \{u(y)_{\one},u(y')_{\two}\}&=0,\quad
 \{u(y)_{\one},\dot u(y')_{\two}\}
   =-\frac{\c}{k}\Cquad\,\delta^{(3)}(y-y'),\\
 \{\dot u(y)_{\one},\dot u(y')_{\two}\}
   &=\frac{2\rmi\c}{k}[(\nabla_\alpha u)(y)_{\one},\Cquad]\,\delta^{(3)}(y-y').
\end{aligned}
\end{equation}

We also note that for the Hamiltonian~\eqref{eq:ex_LMP_Ham} has $(H_V)_{\dot u}=-\tfrac{k}{c}\dot u$ and so it satisfies $\{u,H_V\}=\dot u$.\\

\noindent
\textbf{The spectral current.} For the fourth order pole in~\eqref{eq:twist_function_LMP} we consider
\begin{equation}
    \lambda=\frac{1}{\zeta-\alpha}\,,
\end{equation}
and set $\mathcal D_\lambda=\nabla_\alpha'+2\lambda \nabla_\alpha$. The current is defined in the same way, $\mathscr J_\lambda=2\rmi \sqrt{\phi}\mathscr A_\zeta$ with $\sqrt{\phi}=\sqrt{k}/(\zeta-\alpha)^2$, and its components read
\begin{equation}\label{eq:ex_LMP_spectral_current}
    \mathscr J_\lambda =-\sqrt{k}\bigl(\dot u+\rmi\mathcal D_\lambda u\bigr)
     \equiv\mathscr J^{[0]}+\lambda\mathscr J^{[1]}\, .
\end{equation}

\begin{propo}[Spectral current algebra]
    On the LMP reduced phase space, the spectral current satisfies
    \begin{equation}\label{eq:ex_LMP_spectral_algebra}
        \frac{\rmi k}{\c}
 \{\mathscr J_\lambda(y)_{\one},\mathscr J_{\lambda'}(y')_{\two}\}_{\rm red}
 =-\rmi\sqrt{k}\,[\Cquad,\mathscr J^{[1]}(y)_{\two}]\,\delta^{(3)}(y-y')+2k\bigl(\nabla'_\alpha+(\lambda+\lambda')\nabla_\alpha\bigr)
            \delta^{(3)}(y-y')\,\Cquad .
    \end{equation}
\end{propo}
\begin{proof}
   The proof is identical to the one provided for the $\WZWfour$ current algebra. Varying the smeared current we get $\delta\mathscr J_\lambda[\epsilon]
=\sqrt{k}\int_{\Sigma_3}\dd^3y\,\tr
[\rmi(\mathcal D_\lambda\epsilon)\delta u
-\epsilon\delta\dot u]$. Using~\eqref{eq:ex_LMP_algebra_of_observables} with $F=\mathcal J_\lambda [\epsilon]$ and $G=\mathcal J_{\lambda'}[\eta]$ as well as $\mathcal D_\lambda+\mathcal D_{\lambda'}=2(\nabla'_\alpha+
(\lambda+\lambda')\nabla_\alpha)$ proves~\eqref{eq:ex_LMP_spectral_algebra}.
\end{proof}

\noindent
\textbf{Comparing with the Meta-Takiff algebra.} 
Reading off the Laurent coefficients of $k(\zeta-\alpha)^{-4}\mathscr A_\zeta$ and $k(\zeta-\alpha)^{-4}\nabla_\zeta$ gives Table~\ref{tab:ex_LMP_Laurent}. Here $\Gamma_\alpha^{[0]}=0$ is the universal constraint for a single pole, and $\Gamma_\alpha^{[3]}=k\mathscr A_\alpha=0$ follows from \eqref{eq:ex_LMP_polynomial}.
\begin{table}[h!]
\centering
\begin{tabular}{|c|c|c|}\hline 
$m$&$\Gamma_\alpha^{[m]}$&$\nabla_\alpha^{[m]}$\\ \hline
 0&0&0\\\hline
 1&$\tfrac{k}{2}(\rmi\dot u-\nabla'_\alpha u)$&$\tfrac{k}{2}\nabla''_\alpha$\\\hline
 2&$-k\nabla_\alpha u $&$k\nabla'_\alpha$\\ \hline
 3&0&$k\nabla_\alpha$\\ \hline
\end{tabular}\caption{Laurent coefficients for the $\text{LMP}$ example.}
\label{tab:ex_LMP_Laurent}
\end{table}

\begin{propo}
 For the fourth order pole at $\alpha$, the reduced Meta-Takiff algebra~\eqref{eq:reducedMT} reproduces the spectral current algebra~\eqref{eq:ex_LMP_spectral_algebra}.   
\end{propo}
\begin{proof}
    The constraint is $\mathcal C^{[0]}=\Gamma^{[0]}_\alpha=0$ and after fixing $\gsix|_\alpha=\id$, $\chi^{[0]}=0$. For the two independent currents $\Gamma^{[1]}_\alpha$ and $\Gamma^{[2]}_\alpha$ Table~\ref{tab:ex_LMP_Laurent} yields
    \begin{align}
 -\frac{2}{\rmi\c}
 \{\Gamma_\alpha^{[1]}(y)_{\one},\Gamma_\alpha^{[1]}(y')_{\two}\}_{\rm red}
 &=[\Cquad,\Gamma_\alpha^{[2]}(y)_{\one}]\delta ^{(3)}(y-y')
                    -k\nabla'_\alpha\delta ^{(3)}(y-y')\Cquad,\nonumber\\
 -\frac{2}{\rmi\c}
 \{\Gamma_\alpha^{[1]}(y)_{\one},\Gamma_\alpha^{[2]}(y')_{\two}\}_{\rm red}
 &=-k\nabla_\alpha\delta ^{(3)}(y-y')\Cquad,\qquad
 \{\Gamma_\alpha^{[2]}(y)_{\one},\Gamma_\alpha^{[2]}(y')_{\two}\}_{\rm red}=0 .
 \label{eq:ex_LMP_gamma_brackets}
\end{align}
We also have for the current, $\mathscr J_\lambda
=\tfrac{2\rmi}{\sqrt{\phi(\zeta)}}\Gamma(y,\zeta)
=\tfrac{2\rmi}{\sqrt{k}}
(\Gamma_\alpha^{[1]}+\lambda\Gamma_\alpha^{[2]})$ and bilinearity of the brackets therefore leads to
$$
\frac{\rmi k}{\c}\{\mathscr J_\lambda(y)_{\one},
\mathscr J_{\lambda'}(y')_{\two}\}_{\mathrm{red}}
=-2[\Cquad,\Gamma_\alpha^{[2]}(y)_{\one}]\delta^{(3)}(y-y')+2k\bigl(
\nabla'_\alpha
+(\lambda+\lambda')\nabla_\alpha
\bigr)\delta^{(3)}(y-y')\Cquad.
$$
Since $\Gamma_\alpha^{[2]}=-\tfrac{\rmi\sqrt{k}}2\mathscr J^{[1]}$, we use $[\Cquad,X_{\one}]=-[\Cquad,X_{\two}]$ to convert the first term into 
$-\rmi\sqrt{k}[\Cquad,\mathscr J^{[1]}(y)_{\two}]$,
proving agreement with \eqref{eq:ex_LMP_spectral_algebra}.
\end{proof}



\subsection*{Acknowledgements}
R.A.C. gratefully acknowledges the support of the Engineering and Physical Sciences Research Council (UKRI1723).
The work of DCT has been supported in part by STFC Consolidated grant ST/X000648/1. The work of D.C. is supported by the FAPESP grant 2026/02614-6.   JS thanks King's College London for ongoing hospitality and affiliation, and thanks G. Watts for useful discussions on this work.  

 DCT wishes to  thank the organisers of the Durham meeting of the \href{https://indico.global/event/17183/}{Classical and Quantum Integrability Network (CQIN)}, and  the Liverpool meeting of \href{https://netlify.app}{Fundamental Physics UK (FPUK)}  for hospitality and the opportunity for DCT to present preliminary results of this work.
 
The authors thank Beno\^{i}t Vicedo for communications on a draft of this manuscript.  

  During the course of this project, large language models were used to cross-check calculations and refine aspects of the presentation. All figures were produced using \LaTeX{} TikZ code developed with the assistance of ChatGPT Astra (OpenAI). The authors take full responsibility for the scientific content of this work.

\appendix

\section{Localisation calculations for the examples}\label{app:ex-calculations}

\subsection{Symplectic form calculations}\label{app:symp_calculations}

{\textbf{WZW}$_4$.} By varying the action~\eqref{eq:WZW4} we have
\begin{equation}
\begin{split}
  -\c\delta S_{\text{WZW}_4}&=-\int_{\mathbb{R}^4} \tr K(\dd \star_4 L-\kappa_{\alpha,\beta}\wedge L\wedge L) + \int_{\Sigma_3}i^*\Bigl[ \tr (K\star_4 L) +\int_{I}\kappa_{\alpha,\beta}\wedge \tr (\tilde{K}\tilde{L}\wedge \tilde{L})\Bigr]\, , 
\end{split}
\end{equation}
where $K=g^{-1}Jg$, a tilde denotes the extensions of the corresponding objects and we have used 
\begin{equation}
    \int _{\mathbb{R}^4\times I}\dd \bigl[ \kappa_{\alpha,\beta} \wedge \tr (\tilde{K}\tilde{L}\wedge \tilde{L})\bigr] = \int_{\mathbb{R}^4}\kappa_{\alpha,\beta} \wedge \tr (KL\wedge L) + \int _{\Sigma_3 \times I}i^*\kappa_{\alpha,\beta} \wedge \tr (\tilde{K} \tilde{L}\wedge \tilde{L})\, .
\end{equation}
The first term yields the equations of motion and the symplectic potential is given by 
\begin{equation}
    \theta_{\text{WZW}_4} = -\frac{1}{\c}\int_{\Sigma_3} i^*\Bigl[ \tr (K\star_4 L) +\int_{I}\kappa_{\alpha,\beta}\wedge \tr (\tilde{K}\tilde{L}\wedge \tilde{L})\Bigr]\, .
\end{equation}
We find
 
\begin{equation}
\begin{split}
  \omega_{\text{WZW}_4} = \delta \theta_{\text{WZW}_4} &=-\frac{1}{\c}\int_{\Sigma_3} i^* \tr\bigl(-J J \star_4 R - J \star_4 \dd J + \kappa_{\alpha,\beta}\wedge J J R\bigr)\, .
    \end{split}
\end{equation}

Using $i ^*(\star_4 R)=R_t \dd ^3y$, $i^* (\star_4 \dd J)=\dot J \dd ^3y$, $i^* (\kappa_{\alpha,\beta} \wedge R) =s \dd^3y$ and $\delta R_t=\dot J + [J,R_t]$, we obtain~\eqref{eq:ex_WZW_omega}.

\subsection{Hamiltonian Calculations}\label{app:ex_Ham_calcs}

{\textbf{LMP.}} Denoting $\hat{\bm{r}}=\bm{\nabla}\gsix \gsix^{-1}$, the sum of $H_V^{(1)}$ and $H_V^{(2)}$ is
$$H_V^{(1)}+H_V^{(2)}=-\frac{k}{3!\,\rmi\c}\int_{\Sigma_3}\dr^3y\,
 \left.\partial_\zeta^3\tr\Bigl(
   (\gsix^{-1}\dot{\gsix})a_q
   +(\q{\zeta}\times\threedfield'+A'_t\q{\zeta})\cdot\hat{\bm r}
 \Bigr)\right|_\alpha .$$

 At $\alpha$ both factors vanish since $\gsix|_\alpha=\id$,
$a_q|_\alpha=0$ and $\q{\alpha}\times\threedfield'+A'_t\q{\alpha}=0$
by~\eqref{eq:ex_LMP_connection}, while also $\partial_\zeta a_q|_\alpha=0$. All surviving terms all have coefficient 3 and so the above expression reduces to $-k/2\rmi\c$ times the integral of
$$\tr\Bigl(
 \dot u\,\left.\partial_\zeta^2a_q\right|_\alpha
 +(\q{\alpha}''\times\threedfield'+A'_t\q{\alpha}'')\cdot\bm\nabla u
 +(\q{\alpha}'\times\threedfield'+A'_t\q{\alpha}')\cdot
       \left.\partial_\zeta^2\hat{\bm r}\right|_\alpha\Bigr).$$

Substituting the solution~\eqref{eq:ex_LMP_connection} and using the vector identities $\q{\alpha}\times\q{\alpha}'=\rmi\q{\alpha}$ and
$\q{\alpha}\cdot\q{\alpha}''=-1$ we find
$$
\begin{aligned}
\q{\alpha}'\times\threedfield'+A'_t\q{\alpha}'
 &=-\q{\alpha}(\dot u+\rmi\nabla'_\alpha u)
            +\rmi\q{\alpha}'\nabla_\alpha u,\\
 \tr\bigl((\q{\alpha}''\times\threedfield'+A'_t\q{\alpha}'')
               \cdot\bm\nabla u\bigr)
 &=-\tr\bigl(\dot u\,\nabla'_\alpha u+\rmi\bm\nabla u\cdot\bm\nabla u\bigr).
\end{aligned}
$$
For the second derivatives, we use~\eqref{eq:ex_LMP_second_jets} and
$\partial_\zeta^2\hat{\bm r}|_\alpha
=\bm\nabla(\partial_\zeta^2\gsix|_\alpha)-2(\bm\nabla u)u$ to find that the mixed $\dot u$ terms cancel. The second jet $\partial_\zeta^2\gsix|_\alpha$ appears only through
total spatial derivatives as $\rmi\nabla'_\alpha\tr\bigl((\nabla_\alpha u)\,\partial_\zeta^2\gsix|_\alpha\bigr)
 -\rmi\nabla_\alpha\tr\bigl((\nabla'_\alpha u)\,\partial_\zeta^2\gsix|_\alpha\bigr),$ since $[\nabla_\alpha,\nabla'_\alpha]=0$, and its integral therefore vanishes. This fact together with the cancellation of the second and third jets in the computation of the semi-local charges (Appendix~\ref{app:ex_gauge_and_symmetries}) provides a consistency check that there is indeed a residual external gauge symmetry which we used to set the corresponding jets of $\log \gsix$ to zero. We obtain the expression
 $$H_V^{(1)}+H_V^{(2)}=-\frac{k}{\c}\int_{\Sigma_3}\dr^3y\,
 \tr\Bigl(\tfrac12\dot u^2-\tfrac12\bm\nabla u\cdot\bm\nabla u
                         -u[\nabla_\alpha u,\nabla'_\alpha u]\Bigr)\, .$$
For the WZ term $H_V^{(\text{WZ})}$, we extend the group-valued field as $\tilde g$, from the identity at $\tau=0$
to $\gsix$ at $\tau=1$, with $\tilde g|_\alpha=\id$ for all $\tau$, and orient the extension by $\dr\tau\wedge\dr^3y$. All three factors of $\tilde g^{-1}\dr\tilde g$ in
$L_{\mathrm{WZ}}[\tilde g]$ vanish at $\alpha$, so $\partial_\zeta^3 |_\alpha$ differentiates each factor once with an overall factor of $3!$. With
$\tilde u=(\tilde g^{-1}\partial_\zeta\tilde g)|_\alpha$, this gives
$$ \left.\frac{1}{3!}\partial_\zeta^3
   \bigl((\q{\zeta}\cdot\dr\y)\wedge L_{\mathrm{WZ}}[\tilde g]\bigr)
   \right|_\alpha
 =-\tr\bigl(\partial_\tau\tilde u\,\q{\alpha}\cdot
       (\bm\nabla\tilde u\times\bm\nabla\tilde u)\bigr)\,
       \dr\tau\wedge\dr^3y \,,$$
     where the minus sign arises from moving $\dr\tau$ past $\q{\zeta}\cdot\dr\y$. Using
$\q{\alpha}\cdot(\bm\nabla\tilde u\times\bm\nabla\tilde u)
=-\rmi[\nabla_\alpha\tilde u,\nabla'_\alpha\tilde u]$ we find
$$
 H_V^{(\text{WZ})}=-\frac{k}{\c}\int_0^1\dr\tau\int_{\Sigma_3}\dr^3y\,
   \tr\bigl(\partial_\tau\tilde u
          [\nabla_\alpha\tilde u,\nabla'_\alpha\tilde u]\bigr)=-\frac{k}{3\c}\int_{\Sigma_3}\dr^3y\,
   \tr\bigl(u[\nabla_\alpha u,\nabla'_\alpha u]\bigr).$$

The last step uses that differentiation of the spatial integral of
$\tr(\tilde u[\nabla_\alpha\tilde u,\nabla'_\alpha\tilde u])$ gives
three equal contributions after spatial integration by parts, and the
endpoint values of $\tilde u$ are $0$ and $u$. Adding the above contributions $H_V^{(1)}+H_V^{(2)}+ H_V^{(\text{WZ})}$ leads to~\eqref{eq:ex_LMP_Ham}.

\subsection{Semi-local symmetries and moment maps}\label{app:ex_gauge_and_symmetries}

\textbf{LMP.} Since $a_q|_\alpha=\partial_\zeta a_q|_\alpha=0$,
\eqref{eq:ex_res_moment} becomes
\[
 \mathcal Q[\epsilon]
 =-\frac{k}{\rmi\c}\int_{\Sigma_3}\dr^3y\,
 \tr\!\left(
   \epsilon_\alpha^{[1]}\,\partial_\zeta^2 a_q|_\alpha
   +\tfrac13\epsilon_\alpha\,\partial_\zeta^3 a_q|_\alpha
 \right).
\]
To eliminate the jets of the unprimed field $a_q$, we differentiate
$\gsix a_q=\mathscr A_\zeta\gsix+\nabla_\zeta\gsix$.
After spatial integration by parts, the terms containing $\partial_\zeta^2\gsix|_\alpha$
multiply either $\nabla_\alpha\epsilon_\alpha^{[1]}+\nabla_\alpha'\epsilon_\alpha$
or $\nabla_\alpha\epsilon_\alpha$, and therefore vanish, while the terms containing
$\partial_\zeta^3\gsix|_\alpha$ also multiply $\nabla_\alpha\epsilon_\alpha$.
The parameter constraints therefore eliminate all these terms,
leaving the charge in terms of the physical field $u$,
\begin{equation}
\begin{aligned}
 \mathcal Q[\epsilon]
 =-\frac{k}{\rmi\c}\int_{\Sigma_3}\dr^3y\,\tr\!\Bigl[
   &\epsilon_\alpha^{[1]}
     \bigl(\rmi\dot u+\nabla_\alpha'u+[u,\nabla_\alpha u]\bigr)+\epsilon_\alpha
     \bigl(\nabla_\alpha''u-\rmi[u,\dot u]-\tfrac23[u,[u,\nabla_\alpha u]]\bigr)
 \Bigr].
\end{aligned}
\label{eq:ex-lmp-physical-charge}
\end{equation}

  
\printbibliography

@article{Moosavian:2025nyv,
    author = "Moosavian, Seyed Faroogh and Yamazaki, Masahito and Zhou, Yehao",
    title = "{Hyperbolic Monopoles, (Semi-)Holomorphic Chern-Simons Theories, and Generalized Chiral Potts Models}",
    eprint = "2502.17545",
    archivePrefix = "arXiv",
    primaryClass = "hep-th",
    month = "2",
    year = "2025"
}

@article{Zuckerman:1986vzu,
    author = "Zuckerman, Gregg J.",
    title = "{Action Pinciples and Global Geometry}",
    reportNumber = "Print-89-0321 (YALE)",
    journal = "Conf. Proc. C",
    volume = "8607214",
    pages = "259--284",
    year = "1986"
}

@article{Vicedo:2017cge,
    author = "Vicedo, Benoit",
    title = "{On integrable field theories as dihedral affine Gaudin models}",
    eprint = "1701.04856",
    archivePrefix = "arXiv",
    primaryClass = "hep-th",
    doi = "10.1093/imrn/rny128",
    journal = "Int. Math. Res. Not.",
    volume = "2020",
    number = "15",
    pages = "4513--4601",
    year = "2020"
}

@article{Lacroix:2019xeh,
    author = "Lacroix, Sylvain",
    title = "{Constrained affine Gaudin models and diagonal Yang{\textendash}Baxter deformations}",
    eprint = "1907.04836",
    archivePrefix = "arXiv",
    primaryClass = "hep-th",
    reportNumber = "ZMP-HH/19-12",
    doi = "10.1088/1751-8121/ab876e",
    journal = "J. Phys. A",
    volume = "53",
    number = "25",
    pages = "255203",
    year = "2020"
}

@article{Stedman:2026awg,
    author = "Stedman, Jake",
    title = "{Hamiltonian Analysis of Doubled 4d Chern-Simons}",
    eprint = "2601.18647",
    archivePrefix = "arXiv",
    primaryClass = "hep-th",
    month = "1",
    year = "2026"
}

@article{Lacroix:2020flf,
    author = "Lacroix, Sylvain and Vicedo, Benoit",
    title = "{Integrable $\mathcal{E}$-Models, 4d Chern-Simons Theory and Affine Gaudin Models. I.~Lagrangian Aspects}",
    eprint = "2011.13809",
    archivePrefix = "arXiv",
    primaryClass = "hep-th",
    reportNumber = "ZMP-HH/20-22",
    doi = "10.3842/SIGMA.2021.058",
    journal = "SIGMA",
    volume = "17",
    pages = "058",
    year = "2021"
}

@article{Schmidtt:2020dbf,
    author = "Schmidtt, David M.",
    title = "{Symmetric space {\ensuremath{\lambda}}-model exchange algebra from 4d holomorphic Chern-Simons theory}",
    eprint = "2109.05637",
    archivePrefix = "arXiv",
    primaryClass = "hep-th",
    doi = "10.1007/JHEP12(2021)004",
    journal = "JHEP",
    volume = "21",
    pages = "004",
    year = "2020"
}

@article{Nair:1991ab,
    author = "Nair, V. P. and Schiff, Jeremy",
    title = "{Kahler Chern-Simons theory and symmetries of antiselfdual gauge fields}",
    reportNumber = "CU-TP-521",
    doi = "10.1016/0550-3213(92)90239-8",
    journal = "Nucl. Phys. B",
    volume = "371",
    pages = "329--352",
    year = "1992"
}

@article{Nair:1990aa,
    author = "Nair, V. P. and Schiff, Jeremy",
    title = "{A Kahler-{Chern-Simons} Theory and Quantization of Instanton Moduli Spaces}",
    reportNumber = "CU-TP-456-REV, CU-TP-456",
    doi = "10.1016/0370-2693(90)90624-F",
    journal = "Phys. Lett. B",
    volume = "246",
    pages = "423--429",
    year = "1990"
}

@article{Liniado:2023uoo,
    author = "Liniado, Joaquin and Vicedo, Benoit",
    title = "{Integrable Degenerate ${\mathcal{E}}$-Models from 4d Chern{\textendash}Simons Theory}",
    eprint = "2301.09583",
    archivePrefix = "arXiv",
    primaryClass = "hep-th",
    doi = "10.1007/s00023-023-01317-x",
    journal = "Annales Henri Poincare",
    volume = "24",
    number = "10",
    pages = "3421--3459",
    year = "2023"
}

@article{Axelrod:1989xt,
    author = "Axelrod, Scott and Della Pietra, Steve and Witten, Edward",
    title = "{Geometric quantization of Chern-Simons gauge theory}",
    reportNumber = "IASSNS-HEP-89/57",
    journal = "J. Diff. Geom.",
    volume = "33",
    number = "3",
    pages = "787--902",
    year = "1991"
}

@article{AKNS1973,
    author = "Ablowitz, M. J. and Kaup, D. J. and Newell, A. C. and Segur, H.",
    title = "{Nonlinear-Evolution Equations of Physical Significance}",
    journal = "Phys. Rev. Lett.",
    volume = "31",
    pages = "125--127",
    year = "1973",
    doi = "10.1103/PhysRevLett.31.125"
}

@article{Adamo:2017qyl,
    author = "Adamo, T.",
    title = "{Lectures on twistor theory}",
    journal = "PoS",
    volume = "Modave2017",
    pages = "003",
    year = "2018",
    doi = "10.22323/1.323.0003",
    eprint = "1712.02196",
    archivePrefix = "arXiv",
    primaryClass = "hep-th"
}

@book{BabelonBernardTalon2003,
    author = "Babelon, O. and Bernard, D. and Talon, M.",
    title = "{Introduction to Classical Integrable Systems}",
    series = "Cambridge Monographs on Mathematical Physics",
    publisher = "Cambridge University Press",
    year = "2003",
    doi = "10.1017/CBO9780511535024"
}

@article{BarnichHenneauxSchomblond1991,
    author = "Barnich, G. and Henneaux, M. and Schomblond, C.",
    title = "{Covariant description of the canonical formalism}",
    journal = "Phys. Rev. D",
    volume = "44",
    pages = "R939--R941",
    year = "1991",
    doi = "10.1103/PhysRevD.44.R939"
}

@article{Benini:2020skc,
    author = "Benini, M. and Schenkel, A. and Vicedo, B.",
    title = "{Homotopical Analysis of 4d Chern-Simons Theory and Integrable Field Theories}",
    journal = "Commun. Math. Phys.",
    volume = "389",
    number = "3",
    pages = "1417--1443",
    year = "2022"
}

@article{Bittleston:2020hfv,
    author = "Bittleston, R. and Skinner, D.",
    title = "{Twistors, the ASD Yang-Mills equations and 4d Chern-Simons theory}",
    journal = "JHEP",
    volume = "02",
    pages = "227",
    year = "2023",
    doi = "10.1007/JHEP02(2023)227",
    eprint = "2011.04638",
    archivePrefix = "arXiv",
    primaryClass = "hep-th"
}

@misc{Bullimore:2011ni,
    author = "Bullimore, M. and Skinner, D.",
    title = "{Holomorphic Linking, Loop Equations and Scattering Amplitudes in Twistor Space}",
    year = "2011",
    eprint = "1101.1329",
    archivePrefix = "arXiv",
    primaryClass = "hep-th"
}

@article{Caudrelier:2020xtn,
    author = "Caudrelier, V. and Stoppato, M. and Vicedo, B.",
    title = "{On the Zakharov{\textendash}Mikhailov action: $4\hbox {d}$ Chern{\textendash}Simons origin and covariant Poisson algebra of the Lax connection}",
    journal = "Lett. Math. Phys.",
    volume = "111",
    number = "3",
    pages = "82",
    year = "2021",
    doi = "10.1007/s11005-021-01425-x",
    eprint = "2012.04431",
    archivePrefix = "arXiv",
    primaryClass = "hep-th"
}

@article{DoreyVicedo2007,
    author = "Dorey, N. and Vicedo, B.",
    title = "{A Symplectic Structure for String Theory on Integrable Backgrounds}",
    journal = "JHEP",
    volume = "03",
    pages = "045",
    year = "2007",
    doi = "10.1088/1126-6708/2007/03/045",
    eprint = "hep-th/0606287",
    archivePrefix = "arXiv"
}

@article{Forger:1991ty,
    author = "Forger, M. and Bordemann, M. and Laartz, J. and Schaper, U.",
    title = "{The Lie-Poisson structure of integrable classical nonlinear sigma models}",
    eprint = "hep-th/9201051",
    archivePrefix = "arXiv",
    reportNumber = "FREIBURG-THEP-91-11",
    doi = "10.1007/BF02097062",
    journal = "Commun. Math. Phys.",
    volume = "152",
    pages = "167--190",
    year = "1993"
}

@article{Chatzis:2025lly,
    author = "Chatzis, D. and Marley, J. M. and Thompson, D. C.",
    title = "{From Diamond Gaugings to Dualisations}",
    journal ="{Int. J. Mod. Phys. A}",
    volume = "",
    number = "",
     pages = "",
    year = "2026",
    doi = "10.1142/S0217751X26501964",
    eprint = "2512.17751",
    archivePrefix = "arXiv",
    primaryClass = "hep-th"
}

@article{Cole:2023umd,
    author = "Cole, L. T. and Cullinan, R. A. and Hoare, B. and Liniado, J. and Thompson, D. C.",
    title = "{Integrable deformations from twistor space}",
    journal = "SciPost Phys.",
    volume = "17",
    number = "1",
    pages = "008",
    year = "2024",
    doi = "10.21468/SciPostPhys.17.1.008",
    eprint = "2311.17551",
    archivePrefix = "arXiv",
    primaryClass = "hep-th"
}

@article{Cole:2024sje,
    author = "Cole, L. T. and Cullinan, R. A. and Hoare, B. and Liniado, J. and Thompson, D. C.",
    title = "{Gauging the diamond: integrable coset models from twistor space}",
    journal = "JHEP",
    volume = "12",
    pages = "202",
    year = "2024",
    doi = "10.1007/JHEP12(2024)202",
    eprint = "2407.09479",
    archivePrefix = "arXiv",
    primaryClass = "hep-th"
}

@misc{Costello:2013zra,
    author = "Costello, K.",
    title = "{Supersymmetric gauge theory and the Yangian}",
    year = "2013",
    eprint = "1303.2632",
    archivePrefix = "arXiv",
    primaryClass = "hep-th"
}

@article{Costello:2013sla,
    author = "Costello, K.",
    title = "{Integrable lattice models from four-dimensional field theories}",
    journal = "Proc. Symp. Pure Math.",
    volume = "88",
    pages = "3",
    year = "2014",
    eprint = "1308.0370",
    archivePrefix = "arXiv",
    primaryClass = "hep-th"
}

@article{Costello:2017dso,
    author = "Costello, K. and Witten, E. and Yamazaki, M.",
    title = "{Gauge theory and integrability, I}",
    journal = "ICCM Not.",
    volume = "6",
    pages = "46--119",
    year = "2018",
    eprint = "1709.09993",
    archivePrefix = "arXiv",
    primaryClass = "hep-th"
}

@article{Costello:2018gyb,
    author = "Costello, K. and Witten, E. and Yamazaki, M.",
    title = "{Gauge theory and integrability, II}",
    journal = "ICCM Not.",
    volume = "6",
    pages = "120--149",
    year = "2018",
    eprint = "1802.01579",
    archivePrefix = "arXiv",
    primaryClass = "hep-th"
}

@misc{CY3,
    author = "Costello, K. and Yamazaki, M.",
    title = "{Gauge theory and integrability, III}",
    year = "2019",
    eprint = "1908.02289",
    archivePrefix = "arXiv",
    primaryClass = "hep-th"
}

@misc{Costello2020,
    author = "Costello, K.",
    title = "{Topological strings, twistors and Skyrmions}",
    howpublished = "Talk presented at the Western Hemisphere Colloquium on Geometry and Physics",
    month = "27 April",
    year = "2020",
    url = "https://web.math.ucsb.edu/~drm/WHCGP/"
}

@incollection{CrnkovicWitten1987,
    author = "Crnkovic, C. and Witten, E.",
    title = "{Covariant description of canonical formalism in geometrical theories}",
    booktitle = "Three Hundred Years of Gravitation",
    pages = "676--684",
    publisher = "Cambridge University Press",
    year = "1987"
}

@article{DLMV,
    author = "Delduc, F. and Lacroix, S. and Magro, M. and Vicedo, B.",
    title = "{A unifying 2D action for integrable $\sigma$-models from 4D Chern-Simons theory}",
    journal = "Lett. Math. Phys.",
    volume = "110",
    number = "7",
    pages = "1645--1687",
    year = "2020",
    eprint = "1909.13824",
    archivePrefix = "arXiv",
    primaryClass = "hep-th"
}

@article{Driezen:2021cpd,
    author = "Driezen, S.",
    title = "{Modave Lectures on Classical Integrability in 2d Field Theories}",
    journal = "PoS",
    volume = "Modave2021",
    pages = "002",
    year = "2022",
    doi = "10.22323/1.404.0002",
    eprint = "2112.14628",
    archivePrefix = "arXiv",
    primaryClass = "hep-th"
}

@book{FaddeevTakhtajan1987,
    author = "Faddeev, L. D. and Takhtajan, L. A.",
    title = "{Hamiltonian Methods in the Theory of Solitons}",
    publisher = "Springer-Verlag",
    address = "Berlin",
    year = "1987"
}

@article{Harlow:2019yfa,
    author = "Harlow, D. and Wu, J. Q.",
    title = "{Covariant phase space with boundaries}",
    journal = "JHEP",
    volume = "10",
    pages = "146",
    year = "2020",
    doi = "10.1007/JHEP10(2020)146",
    eprint = "1906.08616",
    archivePrefix = "arXiv",
    primaryClass = "hep-th"
}

@article{Hitchin:1982gh,
    author = "Hitchin, N. J.",
    title = "{Monopoles and Geodesics}",
    journal = "Commun. Math. Phys.",
    volume = "83",
    pages = "579--602",
    year = "1982",
    doi = "10.1007/BF01208717"
}

@article{Iyer:1994ys,
    author = "Iyer, Vivek and Wald, Robert M.",
    title = "{Some properties of Noether charge and a proposal for dynamical black hole entropy}",
    eprint = "gr-qc/9403028",
    archivePrefix = "arXiv",
    doi = "10.1103/PhysRevD.50.846",
    journal = "Phys. Rev. D",
    volume = "50",
    pages = "846--864",
    year = "1994"
}

@book{KrieglMichor1997,
    author = "Kriegl, Andreas and Michor, Peter W.",
    title = "{The Convenient Setting of Global Analysis}",
    series = "Mathematical Surveys and Monographs",
    volume = "53",
    publisher = "American Mathematical Society",
    year = "1997"
}

@article{Lax1968,
    author = "Lax, P. D.",
    title = "{Integrals of nonlinear equations of evolution and solitary waves}",
    journal = "Comm. Pure Appl. Math.",
    volume = "21",
    pages = "467--490",
    year = "1968",
    doi = "10.1002/cpa.3160210503"
}

@article{LeeWald1990,
    author = "Lee, J. and Wald, R. M.",
    title = "{Local symmetries and constraints}",
    journal = "J. Math. Phys.",
    volume = "31",
    pages = "725--743",
    year = "1990",
    doi = "10.1063/1.528801"
}

@article{Maillet1986,
    author = "Maillet, J.-M.",
    title = "{New integrable canonical structures in two-dimensional models}",
    journal = "Nucl. Phys. B",
    volume = "269",
    pages = "54--76",
    year = "1986"
}

@article{Mason:2010yk,
    author = "Mason, L. J. and Skinner, D.",
    title = "{The Complete Planar S-matrix of N=4 SYM as a Wilson Loop in Twistor Space}",
    journal = "JHEP",
    volume = "12",
    pages = "018",
    year = "2010",
    doi = "10.1007/JHEP12(2010)018",
    eprint = "1009.2225",
    archivePrefix = "arXiv",
    primaryClass = "hep-th"
}

@book{Mason:1991rf,
    author = "Mason, L. J. and Woodhouse, N. M. J.",
    title = "{Integrability, self-duality, and twistor theory}",
    publisher = "Oxford University Press",
    year = "1991"
}

@article{Nahm:1979yw,
    author = "Nahm, W.",
    title = "{A Simple Formalism for the BPS Monopole}",
    journal = "Phys. Lett. B",
    volume = "90",
    pages = "413--414",
    year = "1980",
    doi = "10.1016/0370-2693(80)90961-2"
}

@phdthesis{Nekrasov,
    author = "Nekrasov, N.",
    title = "{Four dimensional holomorphic theories}",
    school = "Princeton University",
    year = "1996",
    url = "http://media.scgp.stonybrook.edu/papers/prdiss96.pdf"
}

@article{Penrose:1967wn,
    author = "Penrose, R.",
    title = "{Twistor algebra}",
    journal = "J. Math. Phys.",
    volume = "8",
    pages = "345",
    year = "1967",
    doi = "10.1063/1.1705200"
}

@article{Vicedo:2019dej,
    author = "Vicedo, B.",
    title = "{4D Chern{\textendash}Simons theory and affine Gaudin models}",
    journal = "Lett. Math. Phys.",
    volume = "111",
    number = "1",
    pages = "24",
    year = "2021",
    doi = "10.1007/s11005-021-01354-9"
}

@article{Wald:1993nt,
    author = "Wald, Robert M.",
    title = "{Black hole entropy is the Noether charge}",
    eprint = "gr-qc/9307038",
    archivePrefix = "arXiv",
    reportNumber = "EFI-93-42",
    doi = "10.1103/PhysRevD.48.R3427",
    journal = "Phys. Rev. D",
    volume = "48",
    number = "8",
    pages = "R3427--R3431",
    year = "1993"
}

@article{Ward:1977ta,
    author = "Ward, R. S.",
    title = "{On Self-dual gauge fields}",
    journal = "Phys. Lett. A",
    volume = "61",
    pages = "81--82",
    year = "1977",
    doi = "10.1016/0375-9601(77)90842-8"
}

@article{Ward:1985gz,
    author = "Ward, R. S.",
    title = "{Integrable and solvable systems, and relations among them}",
    journal = "Phil. Trans. Roy. Soc. Lond. A",
    volume = "315",
    pages = "451--457",
    year = "1985"
}

@book{Ward:1990vs,
    author = "Ward, R. S. and Wells, Jr., R. O.",
    title = "{Twistor geometry and field theory}",
    publisher = "Cambridge University Press",
    year = "1990"
}

@article{Witten:1989wf,
    author = "Witten, E.",
    title = "{Gauge Theories and Integrable Lattice Models}",
    journal = "Nucl. Phys. B",
    volume = "322",
    pages = "629--697",
    year = "1989",
    doi = "10.1016/0550-3213(89)90232-0"
}

@article{Witten:1988hf,
    author = "Witten, Edward",
    editor = "Mitra, Asoke N.",
    title = "{Quantum Field Theory and the Jones Polynomial}",
    reportNumber = "IASSNS-HEP-88-33",
    doi = "10.1007/BF01217730",
    journal = "Commun. Math. Phys.",
    volume = "121",
    pages = "351--399",
    year = "1989"
}

@article{ZakharovShabat1979,
    author = "Zakharov, V. E. and Shabat, A. B.",
    title = "{Integration of nonlinear equations of mathematical physics by the method of inverse scattering.~II}",
    journal = "Funct. Anal. Appl.",
    volume = "13",
    pages = "166--174",
    year = "1979",
    doi = "10.1007/BF01077483"
}

@article{Leznov:1986up,
    author = "Leznov, A. N.",
    title = "{On Equivalence of Four-dimensional Selfduality Equations to Continual Analog of the Main Chiral Field Problem. (In Russian)}",
    reportNumber = "IFVE-86-188",
    doi = "10.1007/BF01017594",
    journal = "Teor. Mat. Fiz.",
    volume = "73",
    pages = "302--307",
    year = "1987"
}

@article{Leznov:1986mx,
    author = "Leznov, A. N. and Mukhtarov, M. A.",
    title = "{Deformation of Algebras and Solution of Selfduality Equation}",
    doi = "10.1063/1.527748",
    journal = "J. Math. Phys.",
    volume = "28",
    pages = "2574--2578",
    year = "1987"
}

@article{Parkes:1992rz,
    author = "Parkes, Andrew",
    title = "{A Cubic action for selfdual Yang-Mills}",
    eprint = "hep-th/9203074",
    archivePrefix = "arXiv",
    reportNumber = "ETH-TH-92-14",
    doi = "10.1016/0370-2693(92)91773-3",
    journal = "Phys. Lett. B",
    volume = "286",
    pages = "265--270",
    year = "1992"
}

@article{He:2021xoo,
    author = "He, Yi-Jun and Tian, Jia and Chen, Bin",
    title = "{Deformed integrable models from holomorphic Chern-Simons theory}",
    eprint = "2105.06826",
    archivePrefix = "arXiv",
    primaryClass = "hep-th",
    doi = "10.1007/s11433-022-1931-x",
    journal = "Sci. China Phys. Mech. Astron.",
    volume = "65",
    number = "10",
    pages = "100413",
    year = "2022"
}

@article{Cole:2024skp,
    author = "Cole, Lewis T. and Weck, Peter",
    title = "{Integrability in gravity from Chern-Simons theory}",
    eprint = "2407.08782",
    archivePrefix = "arXiv",
    primaryClass = "hep-th",
    doi = "10.1007/JHEP10(2024)080",
    journal = "JHEP",
    volume = "10",
    pages = "080",
    year = "2024"
}

@article{Ashwinkumar:2026zrr,
    author = "Ashwinkumar, Meer and Pal, Jitendra",
    title = "{Yang-Baxter sigma model from twistor space}",
    eprint = "2602.11288",
    archivePrefix = "arXiv",
    primaryClass = "hep-th",
    doi = "10.1103/99hb-q8bd",
    journal = "Phys. Rev. D",
    volume = "114",
    number = "4",
    pages = "046008",
    year = "2026"
}

@article{MAILLET1986401,
title = {Hamiltonian structures for integrable classical theories from graded Kac-Moody algebras},
journal = {Physics Letters B},
volume = {167},
number = {4},
pages = {401-405},
year = {1986},
issn = {0370-2693},
doi = {https://doi.org/10.1016/0370-2693(86)91289-X},
url = {https://www.sciencedirect.com/science/article/pii/037026938691289X},
author = {Jean-Michel Maillet}
}

@article{Penna_2021,
   title={Twistor Actions for Integrable Systems},
   volume={2021},
   ISSN={1029-8479},
   url={http://dx.doi.org/10.1007/JHEP09(2021)140},
   DOI={10.1007/jhep09(2021)140},
   number={9},
   journal={Journal of High Energy Physics},
   publisher={Springer Science and Business Media LLC},
   author={Penna, Robert F.},
   year={2021},
   month=Sept }

@article{Donaldson:1985zz,
    author = "Donaldson, S. K.",
    title = "{Anti self-dual Yang-Mills connections over complex surfaces and stable vector bundles }",
    doi = "10.1112/plms/s3-50.1.1",
    journal = "Proc. Lond. Math. Soc.",
    volume = "50",
    pages = "1--26",
    year = "1985"
}

@article{Losev:1995cr,
    author = "Losev, Andrei and Moore, Gregory W. and Nekrasov, Nikita and Shatashvili, Samson",
    editor = "Bars, I. and Bouwknegt, P. and Minahan, J. and Nemeschansky, D. and Pilch, K. and Saleur, H. and Warner, N. P.",
    title = "{Four-Dimensional Avatars of Two-Dimensional RCFT}",
    eprint = "hep-th/9509151",
    archivePrefix = "arXiv",
    reportNumber = "PUPT-1564, ITEP-5-95, YCTP-P-15-95",
    doi = "10.1016/0920-5632(96)00015-1",
    journal = "Nucl. Phys. B Proc. Suppl.",
    volume = "46",
    pages = "130--145",
    year = "1996"
}
\end{document}